\documentclass[a4paper,12pt]{article}
\usepackage[utf8]{inputenc}
\usepackage[T1]{fontenc}
\usepackage[english]{babel}
\usepackage{lmodern}
\usepackage{mathtools,bm,mathrsfs,amssymb}
\usepackage{booktabs,microtype,enumitem,slashed}
\usepackage{comment,tikz}
\usetikzlibrary{arrows.meta,positioning}
\usepackage[margin=0.85in]{geometry}
\usepackage[numbers,square,sort&compress]{natbib}
\usepackage[colorlinks=true,linkcolor=black,citecolor=black,urlcolor=black]{hyperref}
\usepackage[nameinlink,capitalize]{cleveref}
\allowdisplaybreaks[2]
\newcommand{\dd}{\mathop{}\!\mathrm{d}}
\DeclareMathOperator{\Tr}{Tr}
\DeclareMathOperator{\tr}{tr}
\newcommand{\cH}{\mathcal H}

\title{On the Null-Cone Description of Gravity with Matter in Higher Dimensions}
\author{Dmitry S. Ageev$^{a,b}$\\[3pt]
\small $^a$Steklov Mathematical Institute, Russian Academy of Sciences,\\
\small Gubkin str. 8, 119991 Moscow, Russia\\
\small $^b$Institute for Theoretical and Mathematical Physics,\\
\small Lomonosov Moscow State University, 119991 Moscow, Russia\\
\small \texttt{ageev@mi-ras.ru}}
\date{}
\begin{document}
\maketitle
\begin{abstract}
Recently, a particularly elegant approach to the algebraic quantization of gravity in finite spacetime regions has been proposed by Chandrasekaran \cite{Chandrasekaran2026}, based on the geometry and canonical structure of intersecting null cones. Motivated by this development, we take a step towards a generalization of the null-cone framework to gravity coupled to matter in arbitrary spacetime dimension. In the setting of Einstein gravity coupled to a nonlinear sigma model, we develop the characteristic formulation and reduced phase-space description of the coupled theory, and examine the algebra of gravitationally dressed observables. For some cases we extend the Lorentzian construction of black-hole entropy to higher dimensions, investigating the dimension dependence of logarithmic corrections and, under additional assumptions, the statistical and spectral properties of the resulting quantum ensembles. We further examine the relation between these geometrically defined ensembles and conventional black-hole ensembles at fixed ADM mass.
\end{abstract}
\newpage
\tableofcontents
\newpage

\section{Introduction}
\label{sec:introduction}

The area law of black-hole thermodynamics provides one of the principal motivations for expecting the quantum description of a finite gravitational region to differ substantially from that of quantum field theory on a fixed spacetime background \cite{Bekenstein1973,Hawking1975}. In particular, it raises the question of whether the number of independent quantum states compatible with a geometric restriction on the size of a spacetime region is finite, and how this number can be understood directly from the gravitational dynamics. Addressing this question requires more than establishing a relation between entropy and geometry: one must identify the physical observables associated with the region, construct an appropriate representation of their algebra, and characterize the states admitted by the geometric restriction. Arguments for the local finite dimensionality of the gravitational Hilbert space and investigations of causal-diamond ensembles provide complementary perspectives on this problem \cite{BaoCarrollSingh2017,JacobsonVisser2023}. The covariant entropy bound \cite{Bousso1999} establishes a further connection between entropy and null geometry, although such a bound does not in itself provide a construction of the underlying Hilbert space. A description based directly on gravitational initial data must additionally account for the dynamics of the region and the composition of gravitational amplitudes across intermediate boundaries.

Recently, a new approach to these questions has been proposed by Chandrasekaran \cite{Chandrasekaran2026}, who develops an algebraic framework for the quantization of gravity based on the geometry and canonical structure of intersecting null cones. Central to this construction is a gravitational clock defined through the normalized affine interval required for the null generators to reach a cut of prescribed area density. The Raychaudhuri equation \cite{Raychaudhuri1955,Sachs1961} relates this interval to the focusing of the null congruence, thereby providing a mechanism through which a restriction on the clock constrains both the corner area and the gravitational radiative data. A complementary role is played by the corner area itself, which, with the normalization fixed by the Einstein action, generates relative boosts of the normal frames \cite{CarlipTeitelboim1995,ChandrasekaranFlanagan2024}. The analytic continuation of this relative boost within the Lorentzian gluing construction supplies an area-dependent statistical weight, providing a starting point for the calculation of gravitational entropy and its semiclassical corrections.

An important aspect of the proposal is the relation between the geometric restriction, the representation of the physical observable algebra and the composition of gravitational amplitudes. In the revised vacuum construction of Ref.~\cite{Chandrasekaran2026}, the radiative sector at fixed area is represented on a Fock space, while its extension to the full observable algebra is tied to the composition of amplitudes obtained from the reduced gravitational action. This approach complements the perturbative constructions of gravitational subregion algebras and their associated traces \cite{ChandrasekaranPeningtonWitten2023,ChandrasekaranLongoPeningtonWitten2023,ChandrasekaranFlanagan2026}, as well as the developments in the canonical description and quantization of null geometry \cite{CiambelliFreidelLeigh2024b,CiambelliKlinger2026}. The questions of convergence in the gluing construction and renormalization of the gravitational clock have also been addressed in the recent studies \cite{Mogni2026,Silva2026}. These considerations are particularly relevant to the distinction between imposing a bound on a geometric observable and establishing that the corresponding spectral subspace is finite dimensional.

Motivated by these developments, in the present work we take a step towards a generalization of the null-cone framework to gravity coupled to matter in arbitrary spacetime dimension. Although these two extensions can be addressed within a common characteristic formulation, they give rise to rather different questions concerning the quantum description. The inclusion of matter modifies the focusing of the null generators through the null projection of the stress tensor, raising the question of how much information about the matter degrees of freedom is accessible through geometric observables. The dependence on spacetime dimension, in turn, enters the relation between the affine geometry and the corner area, the structure of the gravitational radiative sector, and the fluctuation determinants and collective-coordinate measures governing the semiclassical entropy. We therefore develop the classical matter-coupled formulation in arbitrary dimension and examine selected aspects of its quantization, before specializing to vacuum Einstein gravity for the black-hole entropy calculation. In particular, the scalar fields are not included among the quantum fluctuations entering the one-loop gravitational determinant considered in this work.

The starting point of our classical analysis is Einstein gravity minimally coupled to a nonlinear sigma model with a positive-definite target-space metric in $D=n+2\geq3$ spacetime dimensions. Building on the characteristic formulation of general relativity \cite{Sachs1962,Reisenberger2008,Reisenberger2013}, we integrate the Raychaudhuri constraint on an expanding null hypersurface in a coordinate adapted to the local areal radius, thereby reconstructing the affine parametrization in terms of the conformal metric and scalar field profiles. This reconstruction provides a natural generalization of the gravitational clock and its relation to the total corner area, with an angular averaging prescription involving the dimension-dependent weight $R^{n-1}$, where $R$ denotes the local areal radius at the final cut. We complement the focusing equation with the remaining characteristic transport equations, which determine the normal connection, the geometry in the other null direction and the transverse derivatives of the scalar fields. This allows us to distinguish the information encoded in the gravitational clock from that contained in the more complete characteristic description of the coupled system. Throughout the analysis, we distinguish reconstruction along a single null hypersurface from the existence of a common spacetime development of intersecting null boundaries with prescribed caps or regular vertices, which requires the additional compatibility and regularity conditions of the characteristic initial value problem \cite{Rendall1990,ChoquetBruhat2010,Cabet2014,Chrusciel2014}.

The inclusion of matter brings into focus an inverse problem concerning the extent to which the matter configuration can be reconstructed from gravitational observables. While geometric reconstruction of scalar fields has been studied in a variety of settings \cite{KrongosTorre2015}, the null-cone formulation makes it possible to address this question directly in terms of the information supplied by focusing and the remaining characteristic constraints. We construct examples of distinct scalar field configurations producing identical spacetime metrics and stress tensors, including configurations that are not related by target-space isometries. We further examine the reconstruction of the scalar kinetic tensor from the null energy flux in all directions and derive estimates on the length of the scalar field trajectories in target space between finite cuts. Although a bound on the gravitational clock provides control over certain integrated properties of the matter profiles, it does not generally control all their derivatives, as illustrated by configurations with focusing concentrated near the final cut or with increasingly fine angular structure.

The implications of these classical observations for the quantum theory depend crucially on the global structure of the matter configuration space and its representation. An explicit illustration is provided by an exactly quantizable reduction to a single scalar canonical pair, for which a bound on the gravitational clock above its minimum selects an infinite-dimensional spectral subspace supported on a bounded momentum interval when the scalar target is noncompact. The corresponding compact scalar reduction, despite admitting the same local expression for the focusing constraint, instead gives rise to a finite-dimensional allowed subspace. These examples clarify some of the additional requirements that must be addressed in extending the geometrically defined state-counting prescription to gravity coupled to matter. Quantization of matter in two-dimensional dilaton gravity provides a complementary setting for investigating related questions \cite{BakKimYi2023}, whereas the reduced canonical system considered here originates from characteristic initial data for Einstein gravity in three or more spacetime dimensions.

To develop the canonical description underlying these considerations, we construct the reduced symplectic structure of the coupled theory, retaining variations of the local area density, boundary embeddings and normal frames. Our analysis builds on the covariant phase-space formalism and the canonical description of gravitational degrees of freedom at null boundaries and corners \cite{LeeWald1990,IyerWald1994,HopfmullerFreidel2017,DonnellyFreidel2016,Reisenberger2008,ChandrasekaranFlanagan2024,CiambelliFreidelLeigh2024a}. Particular attention is devoted to the canonical variables associated with finite null segments, the boundary and corner charges, the conditions under which boundary evolution admits an integrable Hamiltonian, and the contributions arising from a time-dependent reconstruction of the spacetime fields \cite{WaldZoupas2000,HarlowWu2020,Speranza2018}. Within this reduced phase-space description, we also investigate observables whose localization is defined relationally with respect to the dynamical geometry, rather than through fixed coordinate labels \cite{DonnellyGiddings2016,CarrozzaEcclesHoehn2024}. The distinction between canonical variables and gravitationally dressed observables is particularly important in the coupled theory: even when the radiative symplectic structure separates into gravitational and scalar contributions at fixed local area density, the affine location of an insertion depends on both sectors through the focusing constraint. This field-dependent localization gives rise to nontrivial mixed Poisson brackets and remains relevant in the exact quantization of the restricted scalar system. Towards the completion of this work, we became aware of Ref.~\cite{CiambelliFreidelLeigh2024a}, which overlaps with aspects of our canonical analysis of null gravity coupled to matter. Our analysis intersects with the canonical formulation of null gravity coupled to matter and the dressing-time construction developed in Ref.~\cite{CiambelliFreidelLeigh2024a}, but pursues a complementary direction, employing the normalized affine interval as a geometric restriction on the admissible null data and examining its implications for matter reconstruction, the reduced symplectic structure and quantum state counting.

The second part of the paper is devoted to the higher-dimensional generalization of the Lorentzian black-hole entropy calculation. We consider vacuum Einstein gravity with vanishing cosmological constant in $D\geq4$ spacetime dimensions and perform the semiclassical expansion about a large Schwarzschild--Tangherlini black hole \cite{Tangherlini1963}. A central distinction in this calculation is that between the statistical weight determined by the Einstein corner charge, the multiplicities of the admissible quantum states, and the normalization of the Lorentzian trace. The extension of the finite-dimensionality argument to higher dimensions is formulated conditionally upon the existence of a physical representation admitting the required clock and area operators, a nonvanishing response of freely falling radiative observables to relative corner boosts, and an appropriate convergence prescription for the composition of gravitational amplitudes. In this respect, the construction is related to the broader question of reconstructing gravitational Hilbert spaces from the gluing properties of gravitational path integrals \cite{ColafranceschiDongMarolfWang2024}, although the Lorentzian composition assumptions employed here are distinct.

For the semiclassical evaluation of the Lorentzian trace, we develop a replica calculation in which the cyclically joined geometries share a corner of prescribed area. The local contribution to the one-loop fluctuation determinant is evaluated using a covariant prescription with a smooth conical regulator, drawing on the developments in Lorentzian gravitational replicas, conical geometry and heat-kernel methods \cite{ColinEllerinDongMarolfRangamaniWang2021,FursaevSolodukhin1995,FursaevPatrushevSolodukhin2013,BH_Vassilevich2003}. Particular care is taken to retain the off-shell curvature dependence of the graviton and ghost operators before performing the replica variation \cite{BH_BastianelliBonezziMelis2022}, a distinction that becomes especially important in higher even spacetime dimensions. The identification of the resulting covariant determinant with the physical reduced gravitational trace requires an additional matching condition on the two functional measures at logarithmic order. A further contribution arises from the collective radius mode shared by the replicas. While its Jacobian acquires a nontrivial dependence on the overall length scale in dimensions other than four, its combination with the removal of the corresponding mode from the ordinary Gaussian determinant yields, within the specified prescription, a contribution of $-\tfrac12\log s$ to the logarithm of the spectral density per unit dimensionless area, where $s=A/(4G_D\hbar)$.

Under additional assumptions concerning the equilibrium scaling of the geometrically restricted ensemble, the semiclassical spectral density determines not only the logarithmic correction to the entropy but also the limiting joint statistics of the gravitational clock and the corner area. This statistical description makes it possible to distinguish the von Neumann entropy of the state defined by the Lorentzian trace from the logarithm of the total number of admissible quantum states, and to characterize the minimum dimension of a subspace required to retain a prescribed fraction of the probability of the original state. It also provides access to the large-area behavior of the R\'enyi entropies, for which the limit of large area and the limit of replica number approaching unity need not commute. Within the stated measure prescription, the logarithmic entropy coefficient is given by $c_D=\tfrac12+K_D^{\rm cone}/(D-2)$, where $K_D^{\rm cone}$ denotes the local conical contribution per logarithm of the horizon radius. In particular, the calculation yields $c_5=1/2$ and $c_6=241/5040$. The nonvanishing correction in five dimensions, despite the absence of a local conical heat-kernel logarithm, illustrates the importance of accounting for the collective-coordinate measure and the statistical integration over the allowed area distribution.

Finally, we investigate the relation between the geometrically defined Lorentzian ensemble and the more conventional description of black-hole states at fixed asymptotic conserved charges. In particular, we consider the conversion to a density of states at fixed physical ADM mass, with the angular momenta summed over, as appropriate for comparison with the mixed-ensemble calculation of Ref.~\cite{BH_Sen2013}. This conversion requires accounting for the angular-momentum fluctuations about the spherical saddle, the Jacobian relating area and mass, and the quantum correction to the classical relation between geometric horizon area and physical ADM mass. The distinction between the conical response of the gravitational fluctuation determinant and its integrated value on the smooth stationary exterior becomes particularly important in six dimensions, where the difference between the two coefficients contributes to the logarithmic shift of the geometric area at fixed physical mass. Agreement with the stationary-exterior calculation after this conversion provides a consistency check of the relation between the two descriptions, although it does not independently establish the matching of the reduced and covariant replica measures. More generally, the semiclassical calculation does not by itself construct the continuum representation of the gravitational clock and observable algebra required for a complete quantum generalization of the null-cone framework.

The remainder of the paper is organized as follows. In Sec.~\ref{letter:geometry}, we develop the characteristic formulation of Einstein gravity coupled to a nonlinear sigma model and examine the information about the matter configuration accessible through geometric observables. Section~\ref{letter:phase} is devoted to the reduced phase-space description, boundary and corner charges, and the algebra of gravitationally dressed observables. In Sec.~\ref{sec:bhentropy}, we develop the higher-dimensional Lorentzian black-hole entropy calculation, including the replica construction, logarithmic corrections, spectral statistics and the conversion to the ensemble at fixed physical ADM mass. Section~\ref{sec:bhdiscussion} discusses the limitations of the state-counting construction in vacuum and in the presence of matter, while Sec.~\ref{sec:conclusions} summarizes our conclusions. Appendices~\ref{app:palatini}--\ref{app:boundary} contain the first-order, canonical and boundary constructions, and Appendices~\ref{app:bhfocusing}--\ref{app:bhmass} develop the vacuum focusing estimates and the heat-kernel calculations relevant to the semiclassical\footnote{ The author used AI tools in preparing the manuscript and takes full responsibility for its content, accuracy, and scientific conclusions. } entropy.\footnote{The revised null-cone construction \cite{Chandrasekaran2026} and the recent related studies \cite{Mogni2026,Silva2026} address several questions concerning continuum focusing, gluing and the renormalization of the gravitational clock, some of which are also examined in the present work. Our principal emphasis, however, is on the extension of the null-cone framework to gravity coupled to scalar matter and the dimension dependence of the vacuum entropy calculation.}

\section{Null initial data and matter fields}
\label{letter:geometry}

The relation between the affine parametrization of null generators
and the evolution of their transverse geometry lies at the heart
of the construction of geometric observables in the null-cone
formulation of gravity \cite{Chandrasekaran2026}. In the presence
of matter, this relation acquires an additional dependence on
the stress tensor, raising the question of which aspects of the
matter configuration are encoded in the geometry of a null
hypersurface and, in particular, which of them can be accessed
through measurements of the affine interval between cuts of
prescribed area density.

We consider Einstein gravity in $D=n+2$ spacetime dimensions,
with $n\geq1$, minimally coupled to a nonlinear sigma model. Its smooth scalar
field $\Phi:M\to\mathcal T$ is defined on the Lorentzian spacetime $(M,g)$
and takes values in a Riemannian target manifold $(\mathcal T,H)$ with positive-definite
metric $H_{IJ}$. The dynamics of the coupled system is governed
by the action
\begin{equation}
 I=\int_M\dd^Dx\sqrt{-g}\left[
 \frac{R[g]-2\Lambda}{16\pi G}
 -\frac12H_{IJ}(\Phi)g^{ab}
 \partial_a\Phi^I\partial_b\Phi^J
 -V(\Phi)\right]+I_{\partial M},
 \label{cl:action}
\end{equation}
where $R[g]$ is the spacetime Ricci scalar, $G$ is Newton's
constant in $D$ dimensions, $\Lambda$ is the cosmological
constant, and $V:\mathcal T\to\mathbb R$ is a smooth potential
on the target manifold. The boundary contribution $I_{\partial M}$
specifies the variational problem appropriate to the finite
spacetime region under consideration, including the boundary
and corner terms required by the choice of
reference frame.

Throughout this work, we adopt the metric signature
$(-,+,\ldots,+)$ and the curvature convention
$[\nabla_c,\nabla_d]X^a=R^a{}_{bcd}X^b$, with
$R_{bd}=R^a{}_{bad}$, where $\nabla$ denotes the Levi-Civita
connection of the spacetime metric. Variation of
\eqref{cl:action} with respect to the metric and the scalar
field yields, respectively, the trace-reversed Einstein equations
and the nonlinear sigma-model equation,
\begin{equation}
 \begin{aligned}
 R_{ab}
 &=8\pi G
 \langle\partial_a\Phi,\partial_b\Phi\rangle_H
 +\frac2n(\Lambda+8\pi GV)g_{ab},\\
 g^{ab}\bigl(
 \nabla_a\partial_b\Phi^I
 +\Gamma^I{}_{JK}(H)
 \partial_a\Phi^J\partial_b\Phi^K\bigr)
 &=H^{IJ}\partial_JV,
 \end{aligned}
 \label{cl:equations}
\end{equation}
where $\Gamma^I{}_{JK}(H)$ are the Christoffel symbols of the
target-space Levi-Civita connection, $H^{IJ}$ is the inverse
target metric, and the inner product and its associated norm
for vectors $X,Y\in T_{\Phi(x)}\mathcal T$ are denoted by
$\langle X,Y\rangle_H=H_{IJ}X^IY^J$ and
$|X|_H^2=\langle X,X\rangle_H$, respectively.

The first-order formulation of the coupled theory, together
with the boundary action~\eqref{app:palatini:boundary} and the canonical decomposition
associated with the spacelike caps, is developed in
Appendix~\ref{app:palatini}, where we also specify the physical
solution space~\eqref{pc:physicalspace} incorporating the boundary embeddings and
reference frames. The conditions under which overlapping
descriptions of this solution space can be consistently
joined are discussed in Appendix~\ref{app:sewing}, while
the present section is concerned primarily with the
field equations on the null hypersurface and the dependence
on the matter fields of their geometric observables.

Consider a smooth null hypersurface $\mathcal N$ in a region
where the congruence of its null generators remains regular,
with no caustics or intersections of distinct generators.
We introduce an affine parameter $\lambda$ along each generator
and coordinates $y^A$, $A=1,\ldots,n$, on the space of generators,
which are held constant along the null flow, so that
\begin{equation}
 k=\partial_\lambda,\qquad
 \nabla_k k=0,\qquad
 k(y^A)=0.
\end{equation}
The intrinsic geometry transverse to the null direction is
described by the positive-definite metric $q_{AB}(\lambda,y)$
induced on spacelike cuts of $\mathcal N$, whose evolution
along the generators comprises both changes in the local
area density and deformations of the conformal geometry.

To separate these two contributions, we equip the space of
generators with a fixed, smooth, positive reference measure
$\dd\mu_0$ and decompose the induced metric according to
\begin{equation}
 q_{AB}(\lambda,y)=r(\lambda,y)^2h_{AB}(\lambda,y),
 \qquad
 \dd A=r^n\dd\mu_0,
\end{equation}
where the conformal metric $h_{AB}$ is normalized by requiring
its volume measure to coincide with $\dd\mu_0$ at every value
of $\lambda$. The local areal radius $r$ is defined relative to
the chosen reference measure as the $n$th root of
the local area density, whereas $h_{AB}$ describes the remaining
conformal geometry of the cut. In spherical symmetry,
with $\dd\mu_0$ chosen to be the volume measure of the unit
$n$-sphere, $r$ reduces to the usual areal radius, although
the decomposition itself requires neither spherical symmetry
nor an angle-independent local areal radius.

Denoting differentiation with respect to $\lambda$ at fixed
generator label $y$ by a prime, we characterize the evolution
of the transverse geometry through the null second fundamental
form $B_{AB}=\frac12q'_{AB}$, whose trace and trace-free parts
define the expansion $\theta$ and the shear $\sigma^A{}_B$,
respectively. Since the reference measure is independent of
$\lambda$, the normalization of the conformal metric implies
$\tr(h^{-1}h')=0$, and the expansion and shear can consequently
be expressed as
\begin{equation}
 \theta=q^{AB}B_{AB}=\frac{nr'}{r},
 \qquad
 \sigma^A{}_B
 =B^A{}_B-\frac{\theta}{n}\delta^A{}_B
 =\frac12(h^{-1}h')^A{}_B,
\end{equation}
where angular indices on the null second fundamental form
are raised with $q^{AB}$, and the trace of $h^{-1}h'$ is
taken over the $n$-dimensional tangent space of the cut.
The decomposition thus isolates the expansion, which measures
the fractional rate of change of the area density, from the
shear, which measures the anisotropic deformation of the
transverse geometry at fixed local area density.

The coupling between these two aspects of the null
geometry and the matter configuration is governed by the
Raychaudhuri equation \cite{Raychaudhuri1955,Sachs1961}, which, for an affinely parametrized
and hypersurface-orthogonal null congruence, takes the form
\begin{equation}
 \theta'
 =-\frac{\theta^2}{n}
 -\sigma^A{}_B\sigma^B{}_A
 -R_{ab}k^ak^b.
\end{equation}
For the minimally coupled sigma model, the curvature term
is determined by the null projection of the stress tensor,
since contracting the Einstein equations \eqref{cl:equations}
with $k^ak^b$ gives
\begin{equation}
 R_{ab}k^ak^b
 =8\pi G T_{kk}
 =8\pi G|\Phi'|_H^2,
\end{equation}
where $T_{kk}=T_{ab}k^ak^b$ denotes the null energy flux
of the matter fields, and $\Phi'=\dd\Phi(k)$ is the tangent
vector to the curve in target space obtained by restricting
the scalar field to a given null generator.

Expressing the expansion and shear in terms of the local
areal radius and the conformal metric, the Raychaudhuri equation
reduces to the Raychaudhuri constraint
\begin{equation}
 r''=-\frac{r}{n}\mathcal Q_\lambda,
 \qquad
 \mathcal Q_\lambda=
 \frac14\tr[(h^{-1}h')^2]
 +8\pi G|\Phi'|_H^2.
 \label{cl:raychaudhuri}
\end{equation}
We refer to $\mathcal Q_\lambda$ as the focusing
term, since it combines the squared gravitational shear
with the null energy flux of the scalar fields and thereby
determines the departure of the local areal radius from linear
evolution in the affine parameter. The positive-definiteness
of both the transverse metric and the target-space metric
ensures that the two contributions to $\mathcal Q_\lambda$
are individually nonnegative, so that $r''\leq0$ wherever
$r>0$, independently of the detailed form of the scalar
potential.

From the perspective of the null initial value
problem \cite{Sachs1962,ChoquetBruhat2010}, \eqref{cl:raychaudhuri} constitutes a second-order
ordinary differential equation along each null generator,
with the conformal metric $h_{AB}(\lambda,y)$ and the scalar
field $\Phi(\lambda,y)$ entering as prescribed field
profiles. Given these profiles and the initial local areal radius and its affine derivative
\begin{equation}
 r_i(y)=r(\lambda_i,y),
 \qquad
 p_i(y)=r'(\lambda_i,y),
\end{equation}
specified on an initial cut at $\lambda=\lambda_i$, the
Raychaudhuri constraint determines the subsequent evolution
of the local areal radius, which may equivalently be represented
by the Volterra integral equation
\begin{equation}
 \begin{aligned}
 r(\lambda,y)
 ={}&r_i(y)+(\lambda-\lambda_i)p_i(y)\\
 &-\frac1n\int_{\lambda_i}^{\lambda}
 (\lambda-s)r(s,y)\mathcal Q_\lambda(s,y)\dd s.
 \end{aligned}
\end{equation}
This representation exhibits explicitly the integrated
effect of gravitational focusing: the deviation from
the evolution in the absence of focusing
$r_i+(\lambda-\lambda_i)p_i$ is determined by the shear and
matter flux encountered along the portion of the generator
between the initial cut and the point under consideration.

A particularly important feature of the Raychaudhuri
constraint is that its dependence on the matter configuration
is exhausted by the single stress-tensor projection
\begin{equation}
 T_{kk}=|\Phi'|_H^2,
\end{equation}
which measures the squared speed of the curve traced by the scalar field in target space without, by itself, determining either its
position or its direction of motion. In particular, neither
the scalar potential nor the cosmological constant contributes
explicitly to focusing along the null generators, because both enter the
trace-reversed Einstein equations through terms proportional
to the spacetime metric, whose contraction with $k^ak^b$
vanishes. This absence should not be interpreted as a complete
decoupling of the potential from the null geometry,
since the remaining Einstein equations and the sigma-model
equation retain its contribution and can therefore affect
the profiles that enter \eqref{cl:raychaudhuri}.

The distinction between the gravitational and matter
contributions becomes especially transparent in three
spacetime dimensions, where the spacelike cuts are
one-dimensional and the trace-free part of the null second
fundamental form vanishes identically. Although the
gravitational shear is absent in this case, the Raychaudhuri
constraint remains nontrivial in the presence of scalar matter,
with the null energy flux providing the sole source of
focusing and hence a nontrivial dependence of the affine
geometry on the matter configuration. For the quantum description of pure gravity in three-dimensional causal diamonds, see Ref.~\cite{AndradeSilvaJacobson2023}; the absence of shear does not remove the scalar degrees of freedom in the system considered here.

While the affine description developed above determines
the area density reached after a given affine interval,
the construction of a gravitational clock requires us to
address the converse problem, namely to determine the
affine interval necessary for the congruence to attain a
prescribed transverse area density. It is therefore natural
to reformulate the field equations on the null hypersurface using the local
areal radius itself as the coordinate along the null generator, thereby
exchanging the problem of reconstructing the area from the
affine parametrization for that of reconstructing the affine
parametrization from the null initial data. The use of an area parameter
for vacuum null initial data and the associated affine reconstruction
are developed in Ref.~\cite{Reisenberger2013}.

To this end, we restrict attention to an expanding portion
of $\mathcal N$ on which the affine derivative of the local areal
radius,
\begin{equation}
 p(\lambda,y):=\partial_\lambda r(\lambda,y),
 \qquad p(\lambda,y)>0,
\end{equation}
remains strictly positive, ensuring that the correspondence
between $r$ and $\lambda$ is locally invertible along every
generator. We take this portion of the null hypersurface
to be bounded by an initial and a final cut, whose local
areal radii are related by
$r_i(y)=\epsilon R(y)$, where $R(y)>0$ denotes the local
areal radius of the final cut and $0<\epsilon<1$ is a fixed
dimensionless parameter specifying the relative location
of the initial cut in terms of the area density. Thus,
the corresponding area elements satisfy
$\dd A_i=\epsilon^n\dd A_f$ under the identification of the
two cuts along the generators, while the case $\epsilon=0$
is understood as a limit in which the initial cut approaches a regular vertex whenever the null
hypersurface admits such a vertex.
The associated variations of the two cuts are specified in
\eqref{pc:cutvariation} of Appendix~\ref{app:finitecuts}.

These geometric data define the dimensionless areal coordinate
\begin{equation}
 v=\frac{r(\lambda,y)}{R(y)}
 \in[\epsilon,1],
\end{equation}
which places the initial and final cuts at $v=\epsilon$
and $v=1$, respectively, irrespective of the angular
dependence of their local area densities. In the resulting
parametrization, the conformal metric and the scalar field
are regarded as functions of $(v,y)$, whereas the affine
parameter $\lambda=\lambda(v,y)$ becomes a quantity to be
reconstructed by solving the Raychaudhuri constraint.
The dependence of this reconstruction on the gravitational
and matter profiles provides the basis for defining a
gravitational clock and for examining the geometric
restrictions that a bound on its reading imposes on the
null initial data.

The advantage of the areal parametrization is that the
Raychaudhuri constraint can now be integrated
directly, without first solving a second-order differential
equation for the local areal radius. Indeed, using the relation
$\partial_\lambda=(p/R)\partial_v$, which follows from the
definition of $v$, we can rewrite \eqref{cl:raychaudhuri}
as a first-order equation for the affine derivative $p$.
Introducing the focusing term in the areal parametrization,
\begin{equation}
 \mathcal Q_v(v,y)
 =\frac14\tr[(h^{-1}\partial_vh)^2]
 +8\pi G|\partial_v\Phi|_H^2,
\end{equation}
so that $\mathcal Q_\lambda=(p/R)^2\mathcal Q_v$, the
Raychaudhuri constraint takes the form
\begin{equation}
 \partial_v\log p=-\frac{v}{n}\mathcal Q_v.
\end{equation}
It is therefore natural to define the dimensionless
focusing integral
\begin{equation}
 \Xi(v,y)=\frac1n\int_\epsilon^v
 s\mathcal Q_v(s,y)\dd s,
\end{equation}
which measures the cumulative contribution of the
gravitational shear and the scalar field derivatives along the null generators
between the initial cut and the cut labeled by $v$.
Integrating the equation for $p$ and using
$\partial_v\lambda=R/p$, we obtain the exact relations
\begin{equation}
 \begin{aligned}
 p(v,y)&=p_i(y)e^{-\Xi(v,y)},\\
 \frac{\partial\lambda}{\partial v}
 &=\frac{R(y)}{p_i(y)}e^{\Xi(v,y)},
 \end{aligned}
 \label{cl:clockconstraint}
\end{equation}
where $p_i(y)=p(\epsilon,y)>0$ denotes the affine derivative
of the local areal radius at the initial cut.

The two relations in \eqref{cl:clockconstraint} express
two effects of gravitational focusing:
as shear and matter flux accumulate along a null generator,
the affine rate of growth of its local areal radius decreases,
while the affine interval required to produce a prescribed
increment of that scale increases. In the areal parametrization,
this dependence is encoded entirely in the functional
$\Xi(v,y)$, which determines the reconstruction of the affine
coordinate from the field profiles $h_{AB}(v,y)$
and $\Phi(v,y)$, up to the origin and normalization of the
affine parameter on each generator.

To characterize the affine separation between the initial
and final cuts independently of this remaining parametrization
freedom, we introduce the gravitational clock
\begin{equation}
 \begin{aligned}
 u_*(y)
 &=p_i(y)\bigl[\lambda(1,y)-\lambda(\epsilon,y)\bigr]\\
 &=R(y)\int_\epsilon^1e^{\Xi(v,y)}\dd v.
 \end{aligned}
 \label{cl:clock}
\end{equation}
The normalization by the initial affine derivative is essential for
interpreting $u_*(y)$ as a geometric observable associated
with a given generator and the two prescribed cuts.
Under a generator-dependent affine transformation
$\lambda\mapsto\widetilde\lambda=a(y)\lambda+b(y)$,
with $a(y)>0$, the initial affine derivative transforms as
$\widetilde p_i=p_i/a(y)$, whereas the affine interval
between the cuts is multiplied by $a(y)$, leaving their
product invariant. The gravitational clock is thus independent
of both the affine origin and the affine normalization,
although it retains its dependence on the reference measure
$\dd\mu_0$ and on the geometric prescription specifying
the initial and final cuts.

For a null cone emanating from a regular spacetime point,
the normalization of the clock admits a particularly
natural geometric interpretation in terms of an observer
at the vertex. Let $x_0$ denote the vertex and let $t^a$
be a unit timelike vector at $x_0$, with $g_{ab}t^at^b=-1$,
which determines the observer's celestial sphere, namely
the space of null directions at $x_0$ normalized with
respect to $t^a$. Choosing the affine parameter to vanish
at the vertex and normalizing the tangent vectors of the
null generators by $|k\cdot t|=1$, the regularity of the
spacetime metric implies that the induced metric on
sufficiently small affine cuts has the expansion
\begin{equation}
 q_{AB}(\lambda,y)
 =\lambda^2s^{(t)}_{AB}(y)+O(\lambda^4),
\end{equation}
where $s^{(t)}_{AB}$ is the standard unit-sphere metric
on the observer's celestial sphere, and the angular
coordinates $y^A$ identify its null directions with the
generators of the cone.

Denoting the volume measure of $s^{(t)}_{AB}$ by
$\dd\Omega_t$, the corresponding area element near the
vertex satisfies
\begin{equation}
 \dd A
 =\lambda^n\bigl(1+O(\lambda^2)\bigr)\dd\Omega_t.
\end{equation}
Comparison with the decomposition $\dd A=r^n\dd\mu_0$
then determines the leading behavior of the local areal
radius,
\begin{equation}
 \begin{aligned}
 r(\lambda,y)
 &=\lambda
 \left(\frac{\dd\Omega_t}{\dd\mu_0}\right)^{1/n}
 +O(\lambda^3),\\
 r'(0,y)
 &=\left(\frac{\dd\Omega_t}{\dd\mu_0}\right)^{1/n},
 \end{aligned}
\end{equation}
where the ratio of the two measures is understood as a
positive function on the space of generators.
In particular, choosing the reference measure to coincide
with the angular measure determined by the observer,
$\dd\mu_0=\dd\Omega_t$, gives $r'(0,y)=1$ on every generator,
so that in the limit in which the initial cut approaches a regular vertex $\epsilon=0$ the
normalized clock \eqref{cl:clock} reduces to the affine
interval measured from the vertex in the normalization
associated with $t^a$.

The regularity of the vertex also imposes compatibility
conditions on the scalar field profiles, since
the restrictions of the scalar field to different generators
must arise from a single smooth spacetime field at $x_0$.
In local coordinates on the target manifold, the scalar
field consequently admits the expansion
\begin{equation}
 \Phi^I(\lambda,y)
 =\Phi^I(x_0)
 +\lambda k^a(y)\partial_a\Phi^I(x_0)
 +O(\lambda^2),
\end{equation}
where $k^a(y)$ denotes the normalized initial tangent
vector of the generator labeled by $y$.
The limiting scalar field value is therefore independent of the
angular direction, while the angular dependence of the
leading derivative along a null generator is determined by the
contraction of a common spacetime gradient with the
corresponding null directions. In particular, field
profiles that extend smoothly to a regular vertex cannot
be prescribed independently on all generators without
respecting these compatibility conditions. For the corresponding geometric regularity conditions at a cone vertex in vacuum, see Refs.~\cite{ChoquetBruhat2010,Chrusciel2014}.

Although the normalization at a regular vertex provides a natural
normalization of the gravitational clock, its construction does not
require the initial cut to approach a vertex and applies
equally to finite null segments with $\epsilon>0$.
Its domain of validity is instead determined by the
monotonicity of the local areal radius, which must be
distinguished from the regularity of the null hypersurface
itself. While the affine description remains well defined
as long as the congruence is regular, the areal coordinate
becomes degenerate wherever $p=0$, or equivalently,
wherever the expansion $\theta=nr'/r$ vanishes at positive
$r$. Such a zero of the expansion can occur before the
formation of a caustic, so the areal parametrization describes
the strictly expanding branch of the null geometry
rather than the entire domain accessible in affine
coordinates.

Within this expanding branch, the positivity of the
focusing term has an important consequence
for the geometric interpretation of the clock.
Since $\mathcal Q_v\geq0$, the focusing integral
$\Xi(v,y)$ is a nonnegative, nondecreasing function of $v$,
and the exact expression \eqref{cl:clock} immediately yields
the pointwise inequality
\begin{equation}
 u_*(y)\geq(1-\epsilon)R(y).
\end{equation}
The right-hand side is the normalized affine interval
associated with a generator in the absence of focusing connecting the same
two local areal radii. Thus, for fixed initial affine derivative of the local areal radius and fixed local areal radius at the final cut, both gravitational
shear and scalar field derivatives along the null generators can only increase
the affine interval relative to its value in the absence of focusing.
Equality holds precisely when the focusing term vanishes
along the intervening generator segment, which, owing to
the separate nonnegativity of its gravitational and matter
contributions, requires the absence of shear and variation of the
scalar field along the null generators on that segment.

To promote this inequality along each generator to a restriction
on the total area of the final cut, one must account for
the angular distribution of the local areal radius, since
a generally nonspherical cut is characterized not by a
single radius but by the positive function $R(y)$.
Let $S$ denote the space of generators, identified with
the final cut by following each generator to its endpoint,
and assume that the reference measure has finite total
volume
\begin{equation}
 \mu_0(S)=\int_S\dd\mu_0,
\end{equation}
so that the physical area of the final cut is given by
\begin{equation}
 A=\int_S R(y)^n\dd\mu_0.
\end{equation}
An averaging prescription appropriate to this
$n$-dimensional transverse geometry is obtained by weighting
the normalized clock with $R^{n-1}$, which relates its
pointwise lower bound directly to the physical area density
$R^n\dd\mu_0$.

Defining the averaged gravitational clock $u_{\mathrm{av}}$ by
this prescription and applying H\"older's inequality to
the normalization integral,
\begin{equation}
 \int_S R^{n-1}\dd\mu_0
 \leq
 A^{(n-1)/n}\mu_0(S)^{1/n},
\end{equation}
we obtain the sharp geometric bound
\begin{equation}
 \begin{aligned}
 u_{\mathrm{av}}
 &:=\frac{\displaystyle\int_S R^{n-1}u_*\dd\mu_0}
          {\displaystyle\int_S R^{n-1}\dd\mu_0}\\
 &\geq(1-\epsilon)
 \frac{A}{\displaystyle\int_S R^{n-1}\dd\mu_0}\\
 &\geq(1-\epsilon)
 \left(\frac{A}{\mu_0(S)}\right)^{1/n}.
 \end{aligned}
 \label{cl:areabound}
\end{equation}
Consequently, a restriction on the averaged clock reading,
$u_{\mathrm{av}}\leq L$, induces an upper bound on the
physical area of the final cut,
\begin{equation}
 A\leq\mu_0(S)
 \left(\frac{L}{1-\epsilon}\right)^n,
\end{equation}
without requiring spherical symmetry or an angle-independent
distribution of the area density.

The conditions for saturation of \eqref{cl:areabound}
reflect the two distinct inequalities entering its derivation.
The first requires the focusing term to
vanish along every generator, whereas the second, for
$n>1$, requires the local areal radius at the final cut $R(y)$ to be independent
of the angular direction. In three spacetime dimensions,
where $n=1$, the averaging weight is constant and the
second inequality is identically saturated, so that no
additional restriction on the angular distribution of
the final area density is necessary.

The dimension dependence of the weight $R^{n-1}$ is not
merely a convenient choice of normalization, but is related
to the requirement that a bounded averaged clock control
the total area for arbitrary angular distributions of
$R(y)$. More precisely, among averaging prescriptions with
power-law weights $R^\alpha$, the exponent $\alpha=n-1$
is the smallest for which a universal bound of the form
\eqref{cl:areabound} holds for general
data on a single null hypersurface. The corresponding moment inequality
and the construction demonstrating the sharpness of this
exponent are presented in Technical Note~A, with the
qualification that the field configurations used
in the sharpness argument need not extend to a complete
causal diamond bounded by two regular point cones.

The construction above establishes how data along
the null generators determine the gravitational clock and how a
restriction on its reading translates into a geometric
restriction on the size of the null hypersurface.
In the presence of sigma-model matter, however, the same
construction also reveals an important limitation of the
information accessible through the clock: the scalar field
enters the focusing integral only through the squared
norm of its derivative along each generator, and hence
the clock is sensitive to the speed of the target-space
trajectory without resolving its position or direction
of motion.

For a canonically normalized real scalar field, this
insensitivity is particularly transparent, since at fixed
conformal metric on the null hypersurface, local areal radius at the final cut and initial affine derivative of the local areal radius, the focusing integral is
unchanged under constant shifts of the scalar field or
reversal of the sign of its derivative along the null generator.
These invariances concern the Raychaudhuri constraint
itself and need not extend to the full coupled dynamics,
particularly in the presence of a nonconstant scalar
potential. To determine which additional aspects of the
matter configuration are encoded in the null
geometry, it is therefore necessary to go beyond the
Raychaudhuri equation and examine the remaining Einstein
equations, which govern the transport of the transverse
geometric data along the null hypersurface.

\textit{Transport equations on the null hypersurface.---}
The Raychaudhuri constraint determines the evolution
of the intrinsic area density of a null hypersurface, but does
not specify how its intrinsic geometry is embedded in the
surrounding spacetime or how the scalar field configuration varies
in directions transverse to the null generators. To reconstruct
this additional information, we must supplement the Raychaudhuri
equation with the remaining field equations on the null hypersurface, which
govern the transport of the transverse geometric data and
the transverse derivatives of the scalar field along the
null hypersurface.

A convenient framework for this reconstruction is provided
by affine Gaussian null coordinates $(\lambda,w,y^A)$ adapted
to the hypersurface $\mathcal N=\{w=0\}$, where $\lambda$
retains its interpretation as an affine parameter along the
null generators, $y^A$ label the generators, and $w$ is a
coordinate extending away from $\mathcal N$ in the other
null direction. In these coordinates, the spacetime metric
takes the form
\begin{equation}
 \dd s^2=-2\dd\lambda\dd w+w^2F\dd\lambda^2
 +2wb_A\dd\lambda\dd y^A+q_{AB}\dd y^A\dd y^B,
\end{equation}
where $F$, $b_A$ and $q_{AB}$ are smooth functions of
$(\lambda,w,y)$, and the quadratic dependence of
$g_{\lambda\lambda}$ on $w$ ensures that $\lambda$ is
an affine parameter on $\mathcal N$. Restricted to the
hypersurface, the metric $q_{AB}$ coincides with the
intrinsic induced metric on the cut introduced above, while the coordinate
vector fields
\begin{equation}
 k=\partial_\lambda,\qquad
 \ell=\partial_w
\end{equation}
define a pair of null normals to the spacelike cuts,
normalized such that $k\cdot\ell=-1$ on $\mathcal N$.

The two null directions give rise to complementary
descriptions of the evolution of the geometry of the cut.
Whereas the null second fundamental form
$B_{AB}=\frac12\partial_\lambda q_{AB}$ characterizes
the variation of the induced metric along the generators
of $\mathcal N$, the corresponding second fundamental
form in the other null direction is defined by
\begin{equation}
 C_{AB}=\frac12\partial_wq_{AB}\big|_{w=0},
 \qquad
 \bar\theta=q^{AB}C_{AB},
\end{equation}
where $\bar\theta$ denotes the expansion in the other null direction
and measures the fractional rate of change of the area
density under an infinitesimal displacement along $\ell$.
In analogy with the decomposition of $B_{AB}$, the
trace-free part of $C_{AB}$ describes the shear associated
with this other null direction.

The variation of the null normal frame along the spacelike
cuts is encoded in the normal connection one-form
$\omega_A$, while the matter variable complementary to the
derivative along the null generator $\Phi'$ is the derivative of the
scalar field along $\ell$. These quantities are given by
\begin{equation}
 \omega_A=-\ell_b\nabla_Ak^b
 =\frac12b_A\big|_{w=0},
 \qquad
 \Pi=\partial_w\Phi\big|_{w=0},
\end{equation}
where $\nabla_A$ denotes spacetime covariant differentiation
in the direction tangent to the cut. Geometrically,
$\omega_A$ is the connection associated with local boosts
of the two null normals, whereas
$\Pi=\dd\Phi(\ell)$ is a target-space tangent vector
describing the variation of the scalar field in the
other null direction.

In what follows, all geometric and matter quantities
are evaluated on $\mathcal N$ unless stated otherwise,
and angular indices are raised and lowered with the
induced metric $q_{AB}$. We denote by $D_A$ the Levi-Civita
covariant derivative associated with $q_{AB}$, extended
to target-space-valued fields by including the pullback
of the target-space connection. Similarly, $D_\lambda$
denotes target-covariant differentiation along a null
generator, so that its action on the scalar field derivative in
the other null direction is given in local target-space coordinates by
\begin{equation}
 (D_\lambda\Pi)^I
 =\partial_\lambda\Pi^I
 +\Gamma^I{}_{JK}(H)\Phi'^J\Pi^K.
\end{equation}
The distinction between ordinary differentiation and
target-covariant differentiation is essential for a
nonlinear sigma model, since the vectors $\Phi'$ and
$\Pi$ belong to tangent spaces of $\mathcal T$ that vary
with the scalar field configuration along the hypersurface.

Once the intrinsic metric and scalar field profiles
$(q_{AB},\Phi)$ satisfying the Raychaudhuri
constraint have been specified, the remaining Einstein
equations can be organized into a sequence of transport
equations along the generators. The first equation in
this sequence follows from the mixed null--angular
projection of the Einstein equations, which determines
the evolution of the normal connection (cf.~Ref.~\cite{HopfmullerFreidel2018} for the null conservation laws) according to
\begin{equation}
 (\partial_\lambda+\theta)\omega_A
 =D_A\theta-D_BB^B{}_A
 +8\pi G\langle\Phi',D_A\Phi\rangle_H.
 \label{cl:codazzi}
\end{equation}
The geometric terms on the right-hand side describe
the angular variation of the expansion along the generators and
shear, while the matter contribution couples the derivative
of the scalar field along the null generator to its derivatives
tangent to the spacelike cut. In contrast to the focusing
term, which depends only on the squared norm
of $\Phi'$, this equation is sensitive to the relative
orientation in target space of the derivatives of the scalar
field along the generator and tangent to the cut.

Since the expansion satisfies
$\theta=\partial_\lambda\log r^n$, the integrating factor
for \eqref{cl:codazzi} is the local area density $r^n$,
and the normal connection is therefore determined by
the intrinsic metric and scalar field profiles together with its
initial value on a reference cut. This reconstruction
provides the geometric input required by the angular
components of the Einstein equations, which govern the
transport of the second fundamental form in the other null
direction $C_{AB}$.

More explicitly, the projection of the spacetime Ricci
tensor onto the tangent space of the cuts yields
\begin{equation}
 \begin{aligned}
 2\partial_\lambda C_{AB}
 ={}&R_{AB}^{\mathrm{spacetime}}-R_{AB}[q]
 +2D_{(A}\omega_{B)}+2\omega_A\omega_B\\
 &-\theta C_{AB}-\bar\theta B_{AB}
 +4B_{(A}{}^EC_{B)E},\\
 R_{AB}^{\mathrm{spacetime}}
 ={}&8\pi G\langle D_A\Phi,D_B\Phi\rangle_H
 +\frac2n(\Lambda+8\pi GV)q_{AB},
 \end{aligned}
 \label{cl:transverseshear}
\end{equation}
where $R_{AB}[q]$ denotes the intrinsic Ricci tensor of
the induced metric on the cut, $R_{AB}^{\mathrm{spacetime}}$ denotes
the tangential projection of the spacetime Ricci tensor,
and parentheses indicate symmetrization with unit weight.
For prescribed intrinsic geometry and a normal connection
reconstructed from \eqref{cl:codazzi}, this constitutes
a linear first-order transport system for the components
of $C_{AB}$, whose sources include the intrinsic curvature
of the cuts, the normal connection, the angular gradients
of the scalar field, and its potential energy.

The trace of \eqref{cl:transverseshear} has a particularly
important geometric interpretation, since it determines
how the expansion in the other null direction $\bar\theta$ evolves
along the original null generators. Taking this trace
requires accounting for the $\lambda$-dependence of the
inverse induced metric on the cut through
$\partial_\lambda q^{AB}=-2B^{AB}$, because the expansion
$\bar\theta=q^{AB}C_{AB}$ involves both the second fundamental form
in the other null direction and the evolving intrinsic
geometry. Using this identity, one obtains the
cross-focusing equation (cf.~\cite{Hayward1994} for the
four-dimensional formulation)
\begin{equation}
 \begin{aligned}
 (\partial_\lambda+\theta)\bar\theta
 ={}&-\frac12R[q]+D_A\omega^A+|\omega|^2+\Lambda\\
 &+8\pi G\left(\frac12|D\Phi|_H^2+V\right),
 \end{aligned}
 \label{cl:crossfocusing}
\end{equation}
where $R[q]=q^{AB}R_{AB}[q]$ is the intrinsic scalar
curvature of the cut, and we have introduced the
abbreviations
\begin{equation}
 |\omega|^2=q^{AB}\omega_A\omega_B,
 \qquad
 |D\Phi|_H^2
 =q^{AB}\langle D_A\Phi,D_B\Phi\rangle_H.
\end{equation}
The latter quantity is the squared norm of the
differential of the scalar field restricted to the
spacelike cut, with the contraction performed using
both the intrinsic metric $q_{AB}$ and the target
metric $H_{IJ}$.

The cross-focusing equation complements the Raychaudhuri
equation in a physically significant way:
whereas the latter is sensitive only to the shear and
the null energy flux of the scalar field along $k$, the former contains
the intrinsic curvature of the cuts and the normal
connection, together with explicit contributions from
the angular scalar field gradients, the scalar potential and
the cosmological constant. Consequently, matter
configurations that produce identical focusing along the
null generators need not produce identical transverse geometry,
even when the intrinsic metric on the null hypersurface is held
fixed.

Having reconstructed the second fundamental form in the
other null direction, we can turn to the matter equation
itself and determine the evolution of the scalar field
derivative in the other null direction $\Pi$. Restricting the nonlinear
sigma-model equation in \eqref{cl:equations} to
$\mathcal N$ and resolving its derivatives with respect
to the two null directions and the tangent space of
the cuts gives
\begin{equation}
 \begin{aligned}
 (2D_\lambda+\theta)\Pi
 ={}&D^AD_A\Phi+2\omega^AD_A\Phi\\
 &-\bar\theta\Phi'-\operatorname{grad}_HV,
 \end{aligned}
 \label{cl:mattertransport}
\end{equation}
where $D^AD_A\Phi$ is the target-covariant angular Laplacian
of $\Phi$ on a spacelike cut, and
$\operatorname{grad}_HV$ is the gradient of the potential
with respect to the target metric, with components
\begin{equation}
 (\operatorname{grad}_HV)^I
 =H^{IJ}\partial_JV.
\end{equation}
In local coordinates on the target manifold, this
covariant Laplacian can be written explicitly as
\begin{equation}
 (D^AD_A\Phi)^I
 =q^{AB}\left(
 \partial_A\partial_B\Phi^I
 -\Gamma^C{}_{AB}(q)\partial_C\Phi^I
 +\Gamma^I{}_{JK}(H)
 \partial_A\Phi^J\partial_B\Phi^K
 \right),
\end{equation}
where $\Gamma^C{}_{AB}(q)$ are the Christoffel symbols
of the induced metric on the cut. This expression makes clear
that, for a curved target manifold, this operator
is the target-covariant generalization of the angular Laplacian
that appears in the scalar field
equation restricted to the null hypersurface.

Equation \eqref{cl:mattertransport} is a first-order
transport equation for a target-space vector along the
curve traced by the scalar field on each generator.
Its sources are determined by the intrinsic scalar
field profile, the normal connection and the expansion in the
other null direction reconstructed in the preceding steps, as well
as by the target-space gradient of the scalar potential.
In particular, the potential contributes directly to
the transverse evolution of the scalar field even though
it is absent from the Raychaudhuri constraint.

The expansion term in \eqref{cl:mattertransport} can be
absorbed by introducing the integrating factor
$r^{n/2}$, since
\begin{equation}
 (2D_\lambda+\theta)\Pi
 =2r^{-n/2}D_\lambda\left(r^{n/2}\Pi\right).
\end{equation}
The resulting equation can be integrated using parallel
transport with respect to the pullback target connection,
thereby accounting for the fact that the source terms
at different points of a generator belong to different
target-space tangent spaces. The explicit solution,
presented in Technical Note~A, exhibits the dependence
of $\Pi$ on the preceding field profiles and
on its initial value $\Pi_i$ specified at the reference
cut.

The final step of this local reconstruction concerns the
metric coefficient $F$ appearing in the Gaussian null
coordinate expansion. Once the intrinsic and transverse
geometric data and the scalar field derivative in the other null direction have
been determined, the mixed component along the two
null normals of the Einstein equations fixes the value
of $F$ on $\mathcal N$ according to
\begin{equation}
 \begin{aligned}
 F={}&2|\omega|^2+D_A\omega^A
 -\partial_\lambda\bar\theta-B^{AB}C_{AB}\\
 &-8\pi G\langle\Phi',\Pi\rangle_H
 +\frac2n(\Lambda+8\pi GV).
 \end{aligned}
 \label{cl:metricF}
\end{equation}
In addition to the geometric contributions involving
the two null second fundamental forms and the normal
connection, this expression contains the mixed kinetic
term $\langle\Phi',\Pi\rangle_H$, which couples the
derivatives of the scalar field along the two
null directions. The reconstruction of this coefficient
therefore requires information about the matter fields that is not
contained in the focusing term or in
the cross-focusing equation alone.
The corresponding nonaffine reconstruction is developed in
Appendix~\ref{app:boundaryenergy}, particularly in
\eqref{bh:lapseandshift} and
\eqref{bh:transverse}--\eqref{bh:reconstruction}.

The distinct roles played by the matter contributions
in these transport equations can be understood directly
from the corresponding projections of the stress tensor.
For the minimally coupled nonlinear sigma model defined
by \eqref{cl:action}, the stress tensor is given by
\begin{equation}
 T_{ab}
 =\langle\partial_a\Phi,\partial_b\Phi\rangle_H
 -g_{ab}\left(
 \frac12g^{cd}
 \langle\partial_c\Phi,\partial_d\Phi\rangle_H
 +V(\Phi)\right).
\end{equation}
Resolving this tensor with respect to the normalized
null pair $(k,\ell)$ and the directions tangent to a
spacelike cut, we obtain the projections
\begin{equation}
 \begin{aligned}
 T_{kk}&=|\Phi'|_H^2,\\
 T_{kA}&=\langle\Phi',D_A\Phi\rangle_H,\\
 T_{k\ell}&=\frac12|D\Phi|_H^2+V,
 \end{aligned}
\end{equation}
where $T_{kk}=T_{ab}k^ak^b$,
$T_{kA}=T_{ab}k^a(\partial_A)^b$, and
$T_{k\ell}=T_{ab}k^a\ell^b$. The absence of the mixed
kinetic term involving both null derivatives from $T_{k\ell}$
follows from the decomposition
\begin{equation}
 g^{ab}\langle\partial_a\Phi,\partial_b\Phi\rangle_H
 =-2\langle\Phi',\Pi\rangle_H+|D\Phi|_H^2,
\end{equation}
since the normalization $k\cdot\ell=-1$ ensures that
the mixed kinetic contribution from the trace term
in $T_{ab}$ cancels the corresponding contribution
from its first term.

The field equations on the null hypersurface thus involve different components of the matter stress tensor. The Raychaudhuri constraint contains
the null energy flux $T_{kk}$, the transport equation
for the normal connection contains the mixed
null--angular projection $T_{kA}$, and the cross-focusing equation contains $T_{k\ell}$, which depends on the squared angular gradient of the scalar field and the scalar
potential. The angular Einstein equations additionally
retain the tensorial information contained in
$\langle D_A\Phi,D_B\Phi\rangle_H$, while the reconstruction
of $F$ involves the contraction of the scalar field derivatives
along the two null normals. Thus, although the gravitational clock
is sensitive to only part of
the matter configuration, the remaining field equations on the
null hypersurface encode further information about the
scalar field gradients and potential energy.

The transport system developed above reconstructs
these quantities along a single null hypersurface once
compatible initial values of $\omega_A$, $C_{AB}$
and $\Pi$ have been supplied on a reference cut.
In a finite region bounded by intersecting null
hypersurfaces, however, these initial transverse data
are not independent of the null initial data on the
other boundary component, since the two faces must
represent restrictions of a common spacetime geometry
and scalar field configuration.

Consider, in particular, two null hypersurfaces meeting
at a common spacelike corner $S$. After identifying
their angular coordinates, the induced metrics and
the restrictions of the scalar field must agree on $S$,
while the derivatives along the null generators associated with
one face determine the derivatives in the other null direction
of the other, once the relative normalization of the
null generators has been fixed. The same relation
holds between their null second fundamental forms,
so that the expansion and shear in the other null direction on
one branch are related to the expansion along the generators
and shear of the other by the appropriate normalization of
the normal frame.

The matching data at the corner therefore include
not only the intrinsic metric and scalar field value, but
also the angular identification of the two faces,
their null expansions and second fundamental forms,
the relative normalization of their null generators,
and the normal connection. The dependence of these
quantities on the choice of normal frame is
particularly transparent under a local boost of
the normalized null pair, parametrized by a smooth
function $a(y)$ that is constant along each affine
generator. Under such a transformation,
\begin{equation}
 k\mapsto e^{a(y)}k,\qquad
 \ell\mapsto e^{-a(y)}\ell,\qquad
 \omega_A\mapsto\omega_A+D_Aa,
\end{equation}
where the opposite rescalings preserve the normalization
$k\cdot\ell=-1$, and the condition $\partial_\lambda a=0$
preserves the affine parametrization of the generators
up to a generator-dependent constant rescaling.
The inhomogeneous transformation of $\omega_A$ reflects
its interpretation as a connection on the normal bundle
of the spacelike cut, rather than as an intrinsic
tensor determined solely by the induced metric.
For the corresponding identification of the two branches, see
\eqref{pc:cornerregistration}, and for matching consistently
identified normal directions across an interface, see
\eqref{bh:cutmatching} in Appendix~\ref{app:sewing}.

Although the transport equations on the null hypersurface and
the corner matching conditions provide the local
ingredients required to relate the geometry and matter
data on intersecting null boundaries, they do not by themselves
establish the existence of a complete regular causal
diamond. In particular, the reconstruction along one
null hypersurface does not guarantee that the
other null congruence reaches a prescribed
regular vertex without encountering a caustic or another
obstruction to smooth continuation. A complete diamond
must instead arise from null initial data admitting
a common development under the coupled Einstein--sigma-model
equations, subject to the appropriate compatibility and
regularity conditions of the null initial value
problem
\cite{ChoquetBruhat2010,Cabet2014,Rendall1990,Chrusciel2014}. These references give local results for characteristic initial data; the cited point-cone existence results concern vacuum gravity. We do not use them as an existence theorem for a complete Einstein--sigma-model diamond.
This requirement is incorporated in \eqref{pc:physicalspace}
and the gluing construction \eqref{bh:gluedspace}.

The distinction between focusing along the null generators,
transverse transport and the existence of a common
spacetime development is essential for interpreting
geometric restrictions on finite regions in the presence
of matter. In particular, a restriction on the gravitational
clock constrains only one part of the null
geometry, whereas the transverse equations can retain
information about the matter fields that is entirely absent from the
focusing integral. The consequences of
this distinction become especially transparent in
spherical symmetry, where the absence of gravitational
shear allows the contributions of null energy flux of the scalar field
and potential energy to be separated explicitly.

\medskip
\noindent\textit{Spherical symmetry and vacuum energy.---}
The distinction between the dependence on the matter fields of
focusing along the null generators and that retained by the remaining field
equations on the null hypersurface becomes particularly transparent
in spherical symmetry, where the gravitational shear vanishes
and the evolution of the transverse geometry is described
entirely by the areal radius. Consider the double-null metric
\begin{equation}
 \dd s^2=-2e^{2b(u,w)}\dd u\dd w
 +r(u,w)^2\dd\Omega_n^2,
\end{equation}
where $u$ and $w$ are null coordinates, $b(u,w)$ determines
their relative normalization, and $\dd\Omega_n^2$ is the
metric of the unit $n$-sphere. For a collection of canonically
normalized, spherically symmetric scalar fields
$\Phi=\Phi(u,w)$, the null Einstein constraints along the generators
reduce to
\begin{equation}
 r_{ii}-2b_ir_i=-\frac{8\pi G}{n}r|\Phi_i|^2,
 \qquad i=u,w,
\end{equation}
where subscripts denote partial derivatives with respect
to the corresponding null coordinate, without summation
over $i$, and $|\Phi_i|^2$ is the squared norm of the
scalar field derivative with respect to the canonical target
metric. As in the general formulation on null hypersurfaces,
neither the scalar potential $V$ nor the cosmological
constant $\Lambda$ appears explicitly in these constraints,
although both contribute to the mixed evolution equations
through the combination $2(\Lambda+8\pi GV)/n$.

A useful quantity for examining the gravitational
contribution of the scalar potential is the generalized
Misner--Sharp mass, which characterizes the quasilocal
energy enclosed by a sphere of areal radius $r$
\cite{MisnerSharp1964,Hayward1996}. Its higher-dimensional
form and balance laws follow from the Einstein limit of the
construction in Ref.~\cite{MaedaNozawa2008}.
Writing $\Omega_n=\operatorname{vol}(S^n)$ for the volume
of the unit $n$-sphere and subtracting the contribution
associated with the bare cosmological constant, we obtain
the mass function and its corresponding balance equations,
\begin{equation}
 \begin{aligned}
 m={}&\frac{n\Omega_n}{16\pi G}r^{n-1}
 \left(1+2e^{-2b}r_ur_w
 -\frac{2\Lambda r^2}{n(n+1)}\right),\\
 m_u={}&\Omega_nr^n
 \left(Vr_u-e^{-2b}r_w|\Phi_u|^2\right),\\
 m_w={}&\Omega_nr^n
 \left(Vr_w-e^{-2b}r_u|\Phi_w|^2\right).
 \end{aligned}
 \label{cl:massbalance}
\end{equation}
These relations distinguish the contributions of null energy
flux of the scalar field and potential energy to the quasilocal mass,
demonstrating that the latter can remain gravitationally
observable even in the absence of focusing due to the scalar field along
the null generators.

To isolate this effect, consider a constant scalar
field configuration $\Phi=\Phi_0$ situated at a stationary point
of the potential, so that $\operatorname{grad}_HV(\Phi_0)=0$.
Introducing the notation
\begin{equation}
 V_0=V(\Phi_0),\qquad
 \Lambda_{\rm eff}=\Lambda+8\pi GV_0,
\end{equation}
the stress tensor takes the vacuum-energy form
$T_{ab}=-V_0g_{ab}$, while its contraction with any null
vector vanishes identically, $T_{kk}=0$. The mass balance
equations \eqref{cl:massbalance} can then be integrated
directly, yielding
\begin{equation}
 m=m_0+\frac{\Omega_nV_0}{n+1}r^{n+1},
\end{equation}
where $m_0$ is an integration constant, and the second term
represents the potential energy enclosed by the sphere
of radius $r$.

On a regular round null cone, with the observer normalization
and reference angular measure chosen as in the preceding
discussion, the absence of both shear and null matter flux
implies $r(\lambda)=\lambda$. The expansion in the other null direction,
however, retains an explicit dependence on the effective
cosmological constant and, for $n>1$, is given by
\begin{equation}
 \bar\theta=-\frac{n}{2r}
 +\frac{\Lambda_{\rm eff}}{n+1}r.
\end{equation}
Thus, although the intrinsic affine evolution of the round
cone is insensitive to the vacuum energy, both the transverse
expansion and the quasilocal mass encode its contribution
to the surrounding spacetime geometry.

The interpretation of this observation requires specifying
which geometric quantities are held fixed when comparing
different causal diamonds. For $\Lambda_{\rm eff}>0$, consider
a de Sitter diamond whose past and future vertices are located
at proper times $-\tau$ and $\tau$ along a central timelike
geodesic. Denoting the inverse de Sitter curvature radius by
$H_{\rm dS}$ and the areal radius of the common corner by
$r_S$, one obtains
\begin{equation}
 H_{\rm dS}^2=\frac{2\Lambda_{\rm eff}}{n(n+1)},
 \qquad
 r_S=\frac{\tanh(H_{\rm dS}\tau)}{H_{\rm dS}},
 \qquad
 u_*=(1-\epsilon)r_S.
\end{equation}
At fixed corner radius $r_S$ and ratio of the initial and final local areal radii $\epsilon$,
the gravitational clock is independent of the vacuum
energy, whereas at fixed central proper-time duration
$2\tau$, the clock acquires a dependence on
$\Lambda_{\rm eff}$ through the location of the corner.
These two comparisons correspond to inequivalent families
of spacetime regions, illustrating that the absence of
vacuum energy from the Raychaudhuri constraint
does not imply its absence from every geometrically
defined observable.

\medskip
\noindent\textit{Reconstructing the scalar field from the geometry.---}
The preceding analysis of the field equations on the null hypersurface establishes how
the scalar field configuration enters the reconstruction of
the geometry of a null hypersurface, but also suggests
a converse question concerning the extent to which the
matter data can themselves be reconstructed from geometric
observables. In addressing this inverse problem, it is
important to distinguish the information accessible through
measurements of the gravitational clock from that which remains
undetermined even when substantially more geometric
information, including the complete spacetime metric,
is available. Geometric conditions and reconstruction formulas
for a single scalar field coupled to gravity are developed in
Ref.~\cite{KrongosTorre2015}.

Consider an expanding null generator along which the local
areal radius $r$ is strictly increasing, and fix an initial local
areal radius $r_0$ together with the corresponding derivative of the local areal radius
with respect to affine parameter $p_0=r'(\lambda(r_0))>0$. Rather than specifying the
normalized affine interval to a single final cut, suppose
that this interval is known for a continuous family of
nested cuts whose local areal radii are labeled by
$R\geq r_0$. The corresponding family of normalized
clock readings is described by the function
\begin{equation}
 U(R)=p_0\bigl[\lambda(R)-\lambda(r_0)\bigr],
\end{equation}
where $\lambda(R)$ denotes the affine parameter at which
the generator reaches the prescribed local areal radius $R$,
and the initial cut and its normalization are held fixed
throughout the family.

Writing $p(R)=\dd r/\dd\lambda|_{r=R}$ for the affine derivative
at the corresponding cut, differentiation of the clock
gives
\begin{equation}
 U'(R)=\frac{p_0}{p(R)},
\end{equation}
where the prime on $U$ denotes differentiation with respect
to $R$, rather than the affine parameter. Consequently,
the first derivative of this family of clock readings determines
the affine derivative relative to its initial value, while
its logarithmic derivative measures the local rate of
focusing in the areal parametrization.

Using $\partial_\lambda=p(R)\partial_R$ in the Raychaudhuri
constraint \eqref{cl:raychaudhuri}, we obtain the inverse
relations
\begin{equation}
 \begin{aligned}
 U'(R)&=\frac{p_0}{p(R)},\\
 \frac nR\frac{\dd}{\dd R}\log U'(R)
 &=\frac14\tr[(h^{-1}\partial_Rh)^2]+8\pi GT_{RR},
 \end{aligned}
 \label{cl:nestedinverse}
\end{equation}
where the derivative $\partial_R$ is taken along the
generator using the local areal radius as a coordinate,
and the corresponding matter projection is
\begin{equation}
 T_{RR}
 =T_{ab}
 \left(\frac{\partial}{\partial R}\right)^a
 \left(\frac{\partial}{\partial R}\right)^b
 =|\partial_R\Phi|_H^2.
\end{equation}
In contrast to an individual clock reading, which contains
an integrated measure of focusing, a continuous family
of clock measurements on nested cuts therefore determines the
local focusing term along the generator. If the conformal
metric $h_{AB}$ is also known independently, its shear
contribution can be subtracted from
\eqref{cl:nestedinverse}, allowing the squared speed of
the curve traced by the scalar field in target space to be reconstructed.

This reconstruction nevertheless has two distinct limitations,
one associated with the stability of the inverse procedure
and the other with the intrinsic incompleteness of the
information being reconstructed. Since the local focusing
term depends on the second derivative of $U(R)$, its
determination can be sensitive to measurement errors and
short-scale fluctuations in the clock readings. More
fundamentally, even exact knowledge of the squared
target-space speed does not, in general, determine the
position of the curve traced by the scalar field in target space or its direction of
motion, so that the inverse problem remains nonunique
independently of the accuracy with which the geometric
observables are known.

\medskip
\noindent\textit{Distinct scalar field configurations with
the same geometry.---}
The simplest realization of this nonuniqueness occurs
when the matter theory possesses a noncompact translation
symmetry in target space, allowing the scalar field configuration
to vary without changing its stress tensor. Consider a
canonically normalized massless real scalar field with
$V=\Lambda=0$ in a spatially flat Friedmann--Robertson--Walker
spacetime,
\begin{equation}
 \dd s^2=-\dd t^2+a(t)^2\delta_{ij}\dd x^i\dd x^j,
\end{equation}
where $t$ is cosmological proper time, $a(t)$ is the scale
factor, and $i,j=1,\ldots,n+1$ label the spatial directions.
The coupled Einstein--scalar field equations admit the exact
homogeneous solution
\begin{equation}
 \begin{aligned}
 a(t)&=a_0\left(\frac{t}{t_0}\right)^{1/(n+1)},\\
 \phi(t)&=q\pm
 \sqrt{\frac{n}{8\pi G(n+1)}}
 \log\left(\frac{t}{t_0}\right),
 \end{aligned}
\end{equation}
where $t>0$, $t_0>0$ is a fixed reference time,
$a_0=a(t_0)$, and $q=\phi(t_0)$ is an arbitrary scalar field
value at that time.

Since the stress tensor depends only on derivatives of
the scalar field, the integration constant $q$ is absent
from the spacetime metric and therefore from all observables
constructed solely from its geometry. This independence
can be seen explicitly in the affine geometry of a null
cone emanating from a regular vertex at $t=t_0$, with
$\lambda=0$ at the vertex and the affine normalization
fixed by the comoving observer. The local areal radius
along an outgoing generator has the near-vertex expansion
\begin{equation}
 r(\lambda)
 =\lambda
 -\frac{\lambda^3}{6(n+1)t_0^2}
 +O(\lambda^4),
\end{equation}
whose leading correction to the evolution in the absence of focusing
measures the null energy flux of the scalar field at the vertex.
Neither this correction nor any higher-order contribution
to the affine geometry contains information about the
absolute scalar field value $q$, despite the fact that different
values of $q$ correspond to distinct scalar field configurations.

In this example, the geometrically indistinguishable
configurations belong to the same orbit of a global
symmetry of the matter theory, but for a multidimensional
target manifold a stronger form of nonuniqueness becomes
possible, in which distinct curves traced by the scalar fields in target space generate
identical stress tensors without being related by any
target-space isometry.

To exhibit this possibility, consider a plane-wave spacetime
in Rosen coordinates,
\begin{equation}
 \dd s^2=-2\dd u\dd v
 +R(v)^2\delta_{AB}\dd y^A\dd y^B,
 \qquad
 \Phi=X(v),
\end{equation}
where $X(v)$ is a smooth curve in the target manifold,
$R(v)>0$ is the transverse scale factor on the coordinate
patch under consideration, and $u$ and $v$ are null
coordinates unrelated to the dimensionless areal coordinate
introduced previously. In this example, a dot denotes
differentiation with respect to the null coordinate $v$.

For $V=\Lambda=0$, the sigma-model field equation is satisfied
identically for an arbitrary target-space curve $X(v)$,
since the scalar field derivatives are proportional to the null
covector $\dd v$, and both the spacetime wave operator
acting on the scalar components and the target-connection
term vanish for this ansatz. The only potentially
nonvanishing component of the matter stress tensor is
therefore
\begin{equation}
 T_{vv}=|\dot X|_H^2,
\end{equation}
while the corresponding component of the spacetime Ricci
tensor is
\begin{equation}
 R_{vv}=-n\frac{\ddot R}{R}.
\end{equation}
The entire coupled Einstein--sigma-model system consequently
reduces to the ordinary differential equation
\begin{equation}
 \ddot R+\frac{8\pi G}{n}|\dot X|_H^2R=0,
\end{equation}
which determines the transverse geometry in terms of
the squared speed of the target-space trajectory, without
retaining information about the shape of the trajectory
itself.

In particular, for a trajectory with constant target-space
speed $s=|\dot X|_H>0$, the general solution for the
transverse scale factor takes the form
\begin{equation}
 R(v)=R_0\cos(\omega v)
 +\frac{\dot R_0}{\omega}\sin(\omega v),
 \qquad
 \omega^2=\frac{8\pi G}{n}s^2,
\end{equation}
where $R_0=R(0)$ and $\dot R_0=\dot R(0)$ are the initial
geometric data, and the solution is restricted to a
regular interval on which $R(v)>0$.

As a concrete example, take the target manifold to be
the Euclidean plane $\mathcal T=\mathbb R^2$ with its
standard metric, and consider the straight and circular
trajectories
\begin{equation}
 \begin{aligned}
 X_{\mathrm{lin}}(v)&=(sv,0),\\
 X_{\mathrm{circ}}(v)&=
 \rho_{\mathcal T}\left(
 \cos\frac{sv}{\rho_{\mathcal T}},
 \sin\frac{sv}{\rho_{\mathcal T}}
 \right),
 \end{aligned}
\end{equation}
where $\rho_{\mathcal T}>0$ is the radius of the circular
trajectory in target space. Although the two curves have
different geometric shapes, they possess the same constant
speed $s$ and hence generate exactly the same stress
tensor and spacetime metric for identical initial values
of $R$ and $\dot R$. Nevertheless, the corresponding scalar
field configurations cannot be related by a target-space
isometry, since such an isometry preserves geodesics
and therefore cannot transform a straight trajectory
into a circular one.

This construction establishes that the complete spacetime
metric, even when supplemented by the complete stress
tensor, need not determine the underlying scalar
field configuration modulo global target-space isometries.
The result concerns an exact planar null hypersurface patch
rather than a regular null cone emanating from a point,
and therefore establishes nonuniqueness of the coupled
field equations without imposing the additional
regularity conditions at the vertex of the null-cone construction.

\medskip
\noindent\textit{Reconstructing the scalar kinetic tensor from all null directions.---}
While the preceding examples demonstrate the limitations
of reconstructing a curve traced by the scalar field in target space from its speed along
individual null generators, a natural question is whether
the combined information carried by every null direction
at a spacetime point is sufficient to determine the local
matter data. The relevant object for this question is the
pullback of the target metric to spacetime,
\begin{equation}
 M_{ab}
 =(\Phi^*H)_{ab}
 =H_{IJ}(\Phi)\partial_a\Phi^I\partial_b\Phi^J,
\end{equation}
which is a symmetric covariant tensor encoding the inner
products of the spacetime derivatives of the scalar field.
Since the null projection of the stress tensor is given by
\begin{equation}
 T_{kk}=M_{ab}k^ak^b
\end{equation}
for every null vector $k^a$, the problem of reconstructing
the local kinetic information from the stress tensor contracted with all null directions
reduces to an algebraic inverse problem for the symmetric
tensor $M_{ab}$.

At a fixed spacetime point, choose a local orthonormal frame
with metric components $\operatorname{diag}(-1,1,\ldots,1)$
and write $d=D-1=n+1$ for the number of spatial dimensions.
Every future-directed null vector normalized with respect
to the timelike vector of this frame can then be represented
as
\begin{equation}
 k^a=(1,e^i),
 \qquad
 \delta_{ij}e^ie^j=1,
\end{equation}
where $e$ belongs to the unit sphere $S^{d-1}$ of spatial
directions. The complete angular distribution of the null
energy flux is consequently described by the function
\begin{equation}
 f(e)=M_{ab}(1,e)^a(1,e)^b,
\end{equation}
whose angular dependence encodes the temporal, mixed
temporal-spatial, and spatial components of the pullback
tensor.

To make this correspondence explicit, introduce normalized
angular averaging over the sphere,
\begin{equation}
 \langle F\rangle
 =\frac{1}{\operatorname{vol}(S^{d-1})}
 \int_{S^{d-1}}F(e)\dd\Omega,
\end{equation}
where $F$ is an arbitrary integrable function of the null
direction and $\dd\Omega$ is the standard sphere measure.
The rotational invariance of this measure gives the
angular moment identities
\begin{equation}
 \begin{aligned}
 \langle e_i\rangle&=0,\\
 \langle e_ie_j\rangle&=\frac{\delta_{ij}}{d},\\
 \langle e_ie_je_ke_l\rangle
 &=\frac{
 \delta_{ij}\delta_{kl}
 +\delta_{ik}\delta_{jl}
 +\delta_{il}\delta_{jk}
 }{d(d+2)},
 \end{aligned}
\end{equation}
from which one obtains the reconstruction formulas
\begin{equation}
 \begin{aligned}
 f(e)&=M_{00}+2M_{0i}e^i+M_{ij}e^ie^j,\\
 M_{0i}&=\frac d2\langle fe_i\rangle,\\
 M_{ij}^{\mathrm{TF}}
 &=\frac{d(d+2)}2
 \left\langle f\left(e_ie_j-\frac{\delta_{ij}}d\right)
 \right\rangle,\\
 M_{00}+\frac{M_{ii}}d&=\langle f\rangle,
 \end{aligned}
 \label{cl:nulltomography}
\end{equation}
where
\begin{equation}
 M_{ij}^{\mathrm{TF}}
 =M_{ij}-\frac{\delta_{ij}}dM_{kk}
\end{equation}
denotes the trace-free part of the spatial components of
$M_{ab}$, with repeated spatial indices summed using the
Euclidean metric $\delta_{ij}$.

Equations \eqref{cl:nulltomography} establish a direct
correspondence between the angular multipoles of the null
energy flux and the components of the pullback tensor:
the monopole determines a combination of the temporal
component and spatial trace, the dipole determines the
mixed temporal-spatial components, and the quadrupole
determines the spatial trace-free tensor. Since the
angular distribution $f(e)$ is quadratic in the components
of $e$, no higher multipoles are required for this
reconstruction.

There remains, however, a one-parameter ambiguity associated
with the fact that contractions with null vectors cannot
distinguish a symmetric tensor from the same tensor shifted
by a multiple of the spacetime metric. More precisely,
the transformation
\begin{equation}
 M_{ab}\longmapsto M_{ab}+cg_{ab},
\end{equation}
where $c$ is a real number at the point under consideration,
leaves the entire angular distribution $f(e)$ unchanged
because $g_{ab}k^ak^b=0$ in every null direction.
Conversely, the reconstruction formulas
\eqref{cl:nulltomography} show that this is the only
algebraic ambiguity for a general symmetric tensor.

For the pullback tensor of a nonlinear sigma model, however,
the positivity of the target metric imposes additional
restrictions that can eliminate this ambiguity. In
particular, $M_{ab}$ is a positive-semidefinite bilinear
form on the spacetime tangent space,
\begin{equation}
 M_{ab}X^aX^b=|\dd\Phi(X)|_H^2\geq0,
\end{equation}
for every spacetime vector $X^a$, independently of whether
$X^a$ is timelike, spacelike or null. Furthermore, writing
$N=\dim\mathcal T$ for the dimension of the target manifold,
the rank of the pullback tensor satisfies
\begin{equation}
 \operatorname{rank}M
 =\operatorname{rank}\dd\Phi\leq N,
\end{equation}
since the positive-definiteness of $H$ implies that
the kernel of $M$ coincides with the kernel of the
differential of the scalar field.

Suppose that two admissible pullback tensors have identical
contractions with every null vector and therefore satisfy
\begin{equation}
 M^{(1)}_{ab}-M^{(2)}_{ab}=cg_{ab}.
\end{equation}
If $c>0$, restriction of this relation to a
$d$-dimensional spacelike subspace gives
\begin{equation}
 M^{(1)}(X,X)
 =M^{(2)}(X,X)+cg(X,X)>0
\end{equation}
for every nonzero vector $X$ in that subspace, where
the strict inequality follows from the positivity of
the spacetime metric on spacelike subspaces and the
positive-semidefiniteness of $M^{(2)}$. Consequently,
$M^{(1)}$ must have rank at least $d$, while for $c<0$
the same argument applies after interchanging the two
tensors.

It follows that, whenever the target dimension satisfies
\begin{equation}
 N<D-1,
\end{equation}
the positivity and rank restrictions are incompatible
with any nonzero value of $c$, so that the complete
angular dependence of the null energy flux uniquely determines the
pullback tensor at the spacetime point.

This dimension threshold is sharp as a universal algebraic
criterion, as can be seen by considering, in a local
orthonormal coframe, the two positive-semidefinite tensors
\begin{equation}
 M^{(1)}=\sum_{i=1}^{d}\dd x^i\otimes\dd x^i,
 \qquad
 M^{(2)}=\dd t\otimes\dd t.
\end{equation}
Although their ranks are respectively $d$ and $1$, their
difference is precisely the Lorentzian metric,
\begin{equation}
 M^{(1)}-M^{(2)}=g,
\end{equation}
so that they produce identical contractions with every
null vector. Both tensors can be realized pointwise as
pullbacks of a positive-definite target metric whenever
$N\geq d$, demonstrating that uniqueness is no longer
guaranteed above the stated dimension threshold.

The reconstruction problem thus involves two logically
distinct questions, namely whether complete null energy-flux
data determine the pullback tensor and whether knowledge
of this tensor determines the scalar field itself.
The positivity and rank properties of the sigma model
provide a sharp universal criterion for the first
question, whereas the plane-wave example demonstrates
that even a uniquely reconstructed pullback tensor need
not determine the underlying scalar field configuration.

\medskip
\noindent\textit{Identical metrics for scalar fields with
different gradient ranks.---}
The algebraic ambiguity described above becomes physically
more significant if it can be realized by distinct exact
solutions of a single matter theory, rather than merely
by admissible tensors at an isolated spacetime point.
To construct such an example, consider a bounded causal
diamond whose closure is contained in the regular region
$t>0$ of a spatially flat Friedmann--Robertson--Walker
spacetime,
\begin{equation}
 \dd s^2=-\dd t^2+a(t)^2\delta_{ij}\dd x^i\dd x^j,
 \qquad
 a(t)=v_0t,
 \qquad
 c_0^2=\frac{d-1}{8\pi G},
\end{equation}
where $v_0>0$, $d=D-1$, and the bare cosmological constant
is set to zero. We take the target manifold to be flat
and of dimension $N=d$, and consider the two scalar field configurations
\begin{equation}
 \begin{aligned}
 \Phi_{\rm sp}^i&=v_0c_0x^i,\qquad i=1,\ldots,d,\\
 \Phi_{\rm tm}^1&=\chi_*+c_0\log(t/t_*),\qquad
 \Phi_{\rm tm}^{i>1}=\mathrm{const.},
 \end{aligned}
\end{equation}
where $t_*>0$ and $\chi_*$ specifies the value of the
nonconstant component of the second field configuration at $t=t_*$.
The subscripts ${\rm sp}$ and ${\rm tm}$ distinguish the
configuration with purely spatial scalar field gradients from
the configuration whose variation is entirely temporal.

To realize both configurations within the same matter
theory, choose a smooth nonnegative potential that
vanishes on a neighborhood of the target-space values of the spatial
field configuration and coincides, on a neighborhood of the temporal
trajectory, with
\begin{equation}
 V_{\rm tm}(\chi)
 =\frac{(d-1)c_0^2}{2t_*^2}
 \exp[-2(\chi-\chi_*)/c_0],
\end{equation}
where $\chi$ denotes the first target-space coordinate
along the temporal trajectory. Since the spacetime region
is bounded and its closure remains away from $t=0$,
constant offsets in target space can be chosen so that
the two images have disjoint neighborhoods. A smooth
cutoff that is constant on these neighborhoods then
combines the two local potential prescriptions into a
single smooth potential without altering the field
equations satisfied by either configuration within the
diamond.

Introducing the unit comoving timelike vector
$t^a=(\partial_t)^a$, the pullback tensors associated
with the two scalar field configurations are
\begin{equation}
 M^{\rm sp}_{ab}
 =\frac{c_0^2}{t^2}(g_{ab}+t_at_b),
 \qquad
 M^{\rm tm}_{ab}
 =\frac{c_0^2}{t^2}t_at_b.
\end{equation}
The first tensor has rank $d$, while the second has rank
one, and their difference is proportional to the
spacetime metric. Consequently, the two configurations
have identical energy fluxes in every null direction,
despite possessing fundamentally different distributions
of scalar field gradients.

More strongly, the corresponding complete stress tensors
coincide and take the perfect-fluid form
$T_{ab}=(\rho+P)t_at_b+Pg_{ab}$, with energy density
$\rho$ and pressure $P$ given by
\begin{equation}
 \rho=\frac{dc_0^2}{2t^2},
 \qquad
 P=\frac{(2-d)c_0^2}{2t^2}.
\end{equation}
 The difference between the two
kinetic tensors, $(c_0^2/t^2)g_{ab}$, is compensated in
the stress tensor by the difference in their potential
energies, illustrating explicitly how identical geometry
can arise from inequivalent kinetic and potential
contributions.

Since the rank of the differential of a scalar field is
invariant under invertible spacetime and target-space
coordinate transformations, the two configurations
cannot be identified through such transformations,
despite having identical complete spacetime metrics
and stress tensors throughout the diamond. This example
therefore establishes an exact classical nonuniqueness
within the coupled theory, although the existence of
geometrically indistinguishable classical configurations
does not by itself determine the multiplicities of the corresponding
quantum states.

\medskip
\noindent\textit{Bounds on the target-space path length.---}
Although the preceding examples establish limitations
on reconstructing the scalar field configuration from geometric
observables, nonuniqueness of the inverse problem does not
exclude quantitative control over certain properties of
the matter profiles. In particular, the exponential
dependence of the gravitational clock on the focusing
integral allows one to constrain the length of the field trajectory
in target space, even when its detailed
form remains undetermined.

Let $d_H$ denote the geodesic distance associated with the
target metric $H$, and consider a single null generator between two finite cuts
parametrized by $v\in[b,1]$, where $0<b<1$ is the initial
value of the areal coordinate and the clock is normalized at this
cap. Introducing
\begin{equation}
 \begin{gathered}
 \kappa=\frac{8\pi G}{n},\qquad
 L_0=1-b,\qquad B=\frac{u_*}{R},\\
 E(v)=\int_b^v s|\Phi_s|_H^2\dd s,
 \qquad \Phi_s=\partial_s\Phi,
 \end{gathered}
\end{equation}
we distinguish the dimensionless clock reading without focusing
$L_0$, the actual dimensionless reading $B$, and the
weighted integral of the squared scalar derivative $E(v)$.
The nonnegativity of the gravitational shear implies
$\Xi(v)\geq\kappa E(v)$, so that the exact clock relation
gives
\begin{equation}
 B=\int_b^1e^{\Xi(v)}\dd v
 \geq\int_b^1e^{\kappa E(v)}\dd v\geq L_0.
\end{equation}

Since the geodesic distance between two target-space
points cannot exceed the length of the curve traced by the scalar field in target space
connecting them, weighted Cauchy--Schwarz and the
monotonicity of $E(v)$ yield, for $b\leq c<1$,
\begin{equation}
 \begin{aligned}
 d_H(\Phi(b),\Phi(c))^2
 &\leq E(c)\log(c/b),\\
 E(c)&\leq\frac1\kappa\log\frac{B}{1-c}.
 \end{aligned}
\end{equation}
The second estimate follows from
$B\geq(1-c)e^{\kappa E(c)}$ and controls the weighted integral of the squared scalar field derivative on every subinterval ending
strictly before the final cut, although its divergence
as $c\to1$ prevents it from furnishing uniform control
over the complete generator.

A stronger global statement can nevertheless be obtained
for the total length of the curve traced by the scalar field in target space,
\begin{equation}
 \mathcal D=\int_b^1|\Phi_v|_H\dd v,
\end{equation}
by exploiting the full exponential dependence of the
clock rather than estimating $E(v)$ pointwise. Since
$E'=v|\Phi_v|_H^2$, where the prime now denotes
differentiation with respect to $v$, exponentially
weighted Cauchy--Schwarz, followed by H\"older's inequality
and direct integration, gives, for an auxiliary parameter
$0<t\leq1$,
\begin{equation}
 \begin{aligned}
 \mathcal D^2
 &\leq\frac1b
 \left(\int_b^1e^{t\kappa E}\dd v\right)
 \left(\int_b^1E'e^{-t\kappa E}\dd v\right)\\
 &\leq\frac{L_0}{t\kappa b}
 \left(\frac B{L_0}\right)^t.
 \end{aligned}
\end{equation}
For $B/L_0\geq e$, choosing
$t=1/\log(B/L_0)$ yields the logarithmic estimate
\begin{equation}
 \mathcal D^2
 \leq\frac{eL_0}{\kappa b}\log\frac{B}{L_0},
\end{equation}
while in the regime where the excess of the clock reading above its value without focusing
$B-L_0$ is small, the complementary estimate
\begin{equation}
 \mathcal D^2
 \leq\frac{\pi\sqrt2}{\kappa b}
 \sqrt{L_0(B-L_0)}
\end{equation}
is more informative. Together, these inequalities show
that a bound on the normalized clock reading controls
the total target-space path length along a null generator
between two finite cuts, even though it need not control the
integrated squared scalar field derivative in the areal
parametrization.

These bounds imply a compactness result when
the target manifold is complete and finite dimensional.
Suppose that the initial scalar field value $\Phi(b)$ is fixed
and that a family of field profiles satisfies
the uniform upper bound on the clock reading $B\leq B_*<\infty$.
The target-space path-length bound confines the images of
all profiles to a common closed bounded ball in target
space, which is compact by the Hopf--Rinow theorem.

To establish equicontinuity, consider an arbitrary
subinterval $I=[x,x+\delta]\subseteq[b,1]$ and introduce
the weighted integral of the squared field derivative measured from the initial endpoint of the subinterval,
\begin{equation}
 E_x(v)=E(v)-E(x).
\end{equation}
Since $0\leq E_x(v)\leq E(v)$ throughout the subinterval,
the exponential integral obeys
$\int_Ie^{\kappa E_x}\dd v\leq B_*$, and repeating
the preceding weighted estimate on $I$ gives
\begin{equation}
 \begin{aligned}
 \left(\int_I|\Phi_v|_H\dd v\right)^2
 &\leq\frac1b
 \left(\int_Ie^{t\kappa E_x}\dd v\right)
 \left(\int_I E_x'e^{-t\kappa E_x}\dd v\right)\\
 &\leq\frac{\delta}{t\kappa b}
 \left(\frac{B_*}{\delta}\right)^t.
 \end{aligned}
\end{equation}
For $0<\delta\leq B_*/e$, the choice
$t=1/\log(B_*/\delta)$ consequently yields the uniform
modulus of continuity
\begin{equation}
 d_H(\Phi(x),\Phi(x+\delta))^2
 \leq\frac{e\delta}{\kappa b}
 \log\frac{B_*}{\delta}.
\end{equation}
Since the right-hand side vanishes as $\delta\to0$,
uniform equicontinuity together with the compact
containment of the images implies relative compactness
of the family in $C^0([b,1],\mathcal T)$ by the
Arzel\`a--Ascoli theorem.

The resulting compactness statement concerns the scalar
field profiles themselves in the topology of uniform
convergence, rather than their derivatives, and the
limiting profiles need not retain the smoothness of the
original field configurations. In particular,
the argument establishes neither an $H^1$ bound in the
areal coordinate nor compactness of the angular
dependence, and it does not imply finite rank of a
corresponding quantum spectral projection of the clock. Moreover, for
a noncompact target, some restriction on the initial
scalar field value is essential to prevent the entire
trajectory from escaping to infinity, while the
dependence of the estimates on $b$ prevents a direct
uniform extension to the limit in which the initial cut approaches a regular vertex
$b\to0$.
For related vacuum gravitational localization estimates, see
\eqref{bh:localization} and \eqref{bh:symplectic-localization}
in Appendix~\ref{app:bhfocusing}.

\medskip
\noindent\textit{Focusing concentrated near the final
cut.---}
The distinction between a bound on the target-space
path length and a bound on the scalar field derivatives along
the null generators becomes particularly important near the
final cut, where the gravitational clock can remain bounded
even when the focusing integral becomes arbitrarily
large.

Using the inequality $e^\Xi\geq1+\Xi$ in the exact
clock relation \eqref{cl:clock} and interchanging the
order of integration in the focusing
integral, we obtain
\begin{equation}
 \begin{aligned}
 \frac{u_*}{R}-(1-\epsilon)
 &\geq\int_\epsilon^1\Xi(v)\dd v\\
 &=\frac1n\int_\epsilon^1
 s(1-s)\mathcal Q_s\dd s,
 \end{aligned}
\end{equation}
where $\mathcal Q_s$ denotes the focusing
term expressed in the areal coordinate $s$.
Thus, a bound on the excess of the clock reading above its value without focusing controls
a weighted integral of the focusing term, but the
weight $s(1-s)$ degenerates at the final cut and,
in the limit in which the initial cut approaches a regular vertex, also at the initial
endpoint. This degeneracy indicates that sufficiently
concentrated gradients near the endpoints may contribute
substantially to the local focusing term without
producing a correspondingly large clock reading.

The loss of control near the final cut is not merely
a consequence of replacing the exponential clock by
its linear lower bound, but persists when the full
nonlinear expression is retained. To demonstrate this,
consider a sequence of smooth field profiles
whose focusing is entirely concentrated within a
small interval adjacent to the final cut
\begin{equation}
 1-\delta_{\mathfrak h}\leq v\leq1,
 \qquad
 \delta_{\mathfrak h}=e^{-2\mathfrak h},
\end{equation}
where $\mathfrak h>0$ parametrizes the sequence and
will be taken to infinity. For sufficiently large
$\mathfrak h$, the layer is contained in
$[\epsilon,1]$, and the profiles are chosen such that
\begin{equation}
 \Xi(v)=0
 \quad\text{for}\quad
 v\leq1-\delta_{\mathfrak h},
 \qquad
 \Xi(1)=\mathfrak h.
\end{equation}
Since $\Xi(v)$ is nondecreasing, its value throughout
this interval is bounded above by $\mathfrak h$,
and the corresponding excess of the clock reading above its value without focusing satisfies
\begin{equation}
 \begin{aligned}
 0\leq\frac{u_*}{R}-(1-\epsilon)
 &\leq\delta_{\mathfrak h}
 \left(e^{\mathfrak h}-1\right)\\
 &=e^{-2\mathfrak h}
 \left(e^{\mathfrak h}-1\right)
 \longrightarrow0.
 \end{aligned}
\end{equation}
At the same time, the exact reconstruction formula
\eqref{cl:clockconstraint} gives the ratio of the final
and initial affine derivatives,
\begin{equation}
 \frac{p(1)}{p_i}
 =e^{-\Xi(1)}
 =e^{-\mathfrak h}
 \longrightarrow0.
\end{equation}
The clock can therefore approach its value in the absence of focusing
while the affine rate of growth of the local areal radius
at the final cut becomes arbitrarily small, and for
fixed local areal radius at the final cut $R$ and initial affine derivative $p_i$ of the local areal radius, the final expansion
$\theta(1)=np(1)/R$ likewise approaches zero.

This concentration mechanism can be realized by a
canonically normalized real scalar field on a shear-free
null hypersurface, choosing a smooth scalar field profile that differs from
its initial value only within this interval and returns to
that value before reaching the final cut.
By adjusting the amplitude of this change, one can
arrange the prescribed focusing integral
$\Xi(1)=\mathfrak h$, while maintaining identical scalar
field values at both endpoints. In this shear-free example,
\begin{equation}
 \int_\epsilon^1v|\partial_v\phi|^2\dd v
 =\frac{n}{8\pi G}\mathfrak h
 \longrightarrow\infty,
\end{equation}
so that the integrated squared derivative along the null generator
in the areal parametrization is unbounded, despite the
clock approaching its value in the absence of focusing.

Neither a bound on the clock reading nor fixed values of the scalar
field at the endpoints is therefore sufficient to control
the focusing integral or to keep the final expansion
uniformly separated from zero. This statement concerns
the integral of the squared derivative along the null generators in the areal
coordinate and must be distinguished from bounds on
the affinely parametrized scalar kinetic integral, for which the
measure and the scalar field derivative both transform with
the affine derivative. Although every member of the sequence
remains on the strictly expanding branch, the areal
parametrization need not remain uniformly nondegenerate
in the limit $\mathfrak h\to\infty$.

\medskip
\noindent\textit{Angular gradients not bounded by focusing along the
null generators.---}
A complementary obstruction arises from the angular
dependence of the scalar field profiles, since
the Raychaudhuri constraint contains only
derivatives along the null generators and is not directly
sensitive to variations tangent to the spacelike cuts.
Consequently, a family of scalar field profiles can develop
increasingly fine angular structure while its focusing along the
null generators remains uniformly bounded.

To illustrate this possibility, consider a four-dimensional
null hypersurface with spherical cuts and the family of
canonically normalized real scalar field profiles
\begin{equation}
 \phi_m(v,\theta,\varphi)
 =a f(v)\chi(\theta)\cos(m\varphi),
 \qquad m\in\mathbb N,
\end{equation}
where $a\neq0$ is a fixed amplitude, $f(v)$ is a fixed
smooth profile along the null generators, $(\theta,\varphi)$ are
standard spherical coordinates, and $\chi(\theta)$ is
a nonzero smooth angular function supported away from
the poles, ensuring that every member of the family
defines a smooth scalar field profile on the sphere.

The derivative along the null generator takes the form
\begin{equation}
 \partial_v\phi_m
 =a f'(v)\chi(\theta)\cos(m\varphi),
\end{equation}
where $f'(v)=\partial_vf$, and remains uniformly bounded
as the angular mode number $m$ tends to infinity.
For fixed conformal geometry of the null hypersurface and local areal
radius at the final cut, both the focusing integral along the generators
and the corresponding normalized clock readings
therefore remain uniformly bounded on every generator,
independently of the increasing angular mode number.

The behavior of the angular derivative is fundamentally
different, since differentiation with respect to the
azimuthal coordinate gives
\begin{equation}
 \partial_\varphi\phi_m
 =-am f(v)\chi(\theta)\sin(m\varphi).
\end{equation}
Consequently, on a nondegenerate cut $S_v$ of fixed
intrinsic metric with $f(v)\neq0$, the integral of the
squared angular gradient grows quadratically with $m$,
\begin{equation}
 \int_{S_v}|D\phi_m|^2\dd A
 \sim m^2,
 \qquad m\to\infty,
\end{equation}
demonstrating that a uniform bound on the gravitational clock
does not bound the integral of the squared angular gradient.

The two examples show that a bound on the clock reading
does not bound either the integrated squared derivative along the
null generator in the areal coordinate or the integral of the
squared angular gradient: the first can diverge when gradients along the null generators
are localized near the final cut, while the second can diverge
with increasing angular mode number at bounded focusing along the null generators. Both constructions
concern admissible data on a single
null hypersurface, and neither by itself establishes
the existence of a complete nonlinear causal diamond
whose boundary realizes the corresponding sequence
of profiles. Additional restrictions arising from
transverse transport and compatibility with the
other null boundary may therefore be relevant
for controlling such configurations on the physical
solution space.

\medskip
\noindent\textit{Bounds from the remaining null constraints.---}
The limitations of the gravitational clock suggest
that additional geometric information, particularly that
contained in the remaining field equations on the null hypersurface,
may provide control over the matter gradients that are
not constrained by the clock alone. The cross-focusing
equation \eqref{cl:crossfocusing} is especially useful
in this respect, since it relates the evolution of the
expansion in the other null direction directly to the squared angular
gradient of the scalar field and scalar potential.

Consider a null segment foliated by closed
spacelike cuts $S_u$ of constant affine parameter, where $u$ is a common affine
parameter along the generators and the boundary cuts
are located at $u=u_-$ and $u=u_+$. Define the integrated
expansion in the other null direction by
\begin{equation}
 I(u)=\int_{S_u}\bar\theta\dd A.
\end{equation}
Using the evolution equation for the area element,
$\partial_u\dd A=\theta\dd A$, the combination
$(\partial_u+\theta)\bar\theta$ appearing in the
cross-focusing equation becomes a total derivative
after integration over a cut. Since the cuts are closed,
the integral of the angular divergence $D_A\omega^A$
vanishes, and integration of
\eqref{cl:crossfocusing} over the null segment gives
\begin{equation}
 \begin{aligned}
 &4\pi G\int\dd u\dd A\,|D\Phi|_H^2
 +\int\dd u\dd A\,(|\omega|^2+8\pi GV)\\
 &\qquad=[I]_-^+
 +\int\dd u\dd A\left(\frac12R[q]-\Lambda\right),
 \end{aligned}
 \label{cl:angularbudget}
\end{equation}
where $[I]_-^+=I(u_+)-I(u_-)$ denotes the change of
the integrated expansion in the other null direction between the
boundary cuts, and the integration over the null segment
is defined by
\begin{equation}
 \int\dd u\dd A
 =\int_{u_-}^{u_+}\dd u\int_{S_u}\dd A.
\end{equation}
For cuts with the topology of a two-sphere, the intrinsic
curvature contribution simplifies considerably because
the Gauss--Bonnet theorem gives
$\frac12\int_{S_u}R[q]\dd A=4\pi$, independently of
the detailed shape of the cut.

If the scalar potential is bounded from below by a
constant $V_{\min}$ on the range of the scalar field,
the nonnegative normal-connection term can be discarded
from \eqref{cl:angularbudget}, yielding the angular
gradient bound
\begin{equation}
 \begin{aligned}
 4\pi G\int\dd u\dd A\,|D\Phi|_H^2
 \leq{}&[I]_-^+\\
 &+\int\dd u\dd A
 \left(\frac12R[q]-\Lambda-8\pi GV_{\min}\right).
 \end{aligned}
\end{equation}
The integral of the squared angular gradient can thus be
controlled by a combination of expansions in the other null direction
at the two cuts, integrated intrinsic curvature and the
affinely parametrized measure of the null segment,
provided that these geometric quantities themselves
satisfy suitable bounds.
The corresponding cross-focusing divergence identity used in
Hamiltonian reconstruction is \eqref{bh:divergence} of
Appendix~\ref{app:boundaryenergy}.

An analogous estimate for the null energy flux of
the scalar field follows directly from the Raychaudhuri
constraint by discarding the nonnegative gravitational
shear contribution and integrating along an individual
generator,
\begin{equation}
 \frac{8\pi G}{n}
 \int_{u_-}^{u_+}r|\partial_u\Phi|_H^2\dd u
 \leq r'(u_-)-r'(u_+),
 \label{cl:radialbudget}
\end{equation}
where the prime now denotes differentiation with respect
to the common affine parameter $u$. If the local areal
radius remains uniformly separated from zero throughout
the interval, $r\geq r_{\min}>0$, this implies the
unweighted bound on the affine scalar kinetic integral
\begin{equation}
 \int_{u_-}^{u_+}|\partial_u\Phi|_H^2\dd u
 \leq\frac{n}{8\pi Gr_{\min}}
 [r'(u_-)-r'(u_+)].
\end{equation}
The endpoint affine derivatives entering these estimates can
equivalently be expressed in terms of the local areal
radii and the expansions along the generators through
$r'=r\theta/n$, so that the bound is specified entirely
by geometric endpoint data and a positive lower bound
on the local areal radius.

Together, the bounds on derivatives along the generators and on angular derivatives
identify complementary geometric quantities capable of
controlling the scalar field gradients in directions along
and tangent to the null hypersurface, respectively.
In particular, the bound on the affine scalar kinetic integral is
consistent with the example of concentration near the final cut,
because an unbounded integral of the squared field derivative in the areal coordinate
does not necessarily produce an unbounded affine kinetic
integral when the affine derivative becomes small.
These estimates nevertheless require geometric
information beyond a restriction on the normalized
clock reading, and the common affine parametrization of the cuts
is essential for the integrated transverse identity,
since generator-dependent endpoints require the
corresponding cut and lapse contributions.
In vacuum, the positive lower bound on the quadratic form \eqref{bh:coercivity}
of Appendix~\ref{app:bhfocusing} applies to an auxiliary round causal
diamond in flat spacetime with spacelike caps and fixed endpoint shape and normal connection.

Whether the required geometric bounds hold uniformly
on the physical space of complete causal diamonds is
a separate dynamical question, which cannot be settled
by the Raychaudhuri constraint or constructions using data on
a single null hypersurface alone.

Within the class of minimally coupled nonlinear sigma
models considered here, the null geometry
therefore constrains particular projections, norms and
integrated properties of the matter configuration,
without generally determining the scalar field or
controlling all of its physical degrees of freedom.
The significance of these limitations for the quantum
theory cannot be assessed solely from the classical
focusing equations, but requires identifying the
independent degrees of freedom on the null hypersurface, their
reduced symplectic structure, and the algebra
of dressed observables defined on the corresponding
physical phase space, to which we now turn.

\section{Reduced phase space and dressed observables}
\label{letter:phase}

The preceding section shows that the gravitational clock is sensitive to only part
of the matter data on the null hypersurface. To understand the implications
for quantization, we must identify the phase space on which it is defined,
including the null constraints, corner degrees of freedom and boundary
conditions. The use of free null initial data and their Poisson brackets has a long history \cite{Reisenberger2008,Reisenberger2013}; the phase space on intersecting null surfaces, including relative corner data, is developed in Ref.~\cite{ChandrasekaranFlanagan2024}. In particular, we will distinguish canonical radiative
variables from dressed observables: the coordinate transformation
that defines the latter is a functional of the metric and matter data,
and can induce nontrivial brackets even between canonically decoupled
sectors.
The canonical construction for finite cuts and the treatment of boundary evolution
are developed in Appendices~\ref{app:canonical} and
\ref{app:boundary}, respectively.

\medskip
\noindent\textit{The null symplectic potential.---}
To identify the canonical degrees of freedom associated with
the null initial data, we begin with the symplectic potential
on a null hypersurface, retaining the dependence on both the
intrinsic geometry and the scalar field configuration. We use the
covariant phase-space formalism \cite{LeeWald1990,IyerWald1994}. Throughout,
we adopt the convention $\Omega=\delta\Theta$, where $\delta$
denotes the exterior derivative on field space, and choose
the orientation of the null hypersurface such that the scalar
contribution has the sign displayed below. We distinguish
variations $\delta_\lambda$, which are performed at fixed affine
parameter $\lambda$ and generator labels $y^A$, from variations
at fixed geometric coordinates that will be introduced subsequently,
while a prime denotes differentiation with respect to $\lambda$.

Using the decomposition $q_{AB}=r^2h_{AB}$ introduced in
Sec.~\ref{letter:geometry}, with the reference measure
$\dd\mu_0$ held fixed, the normalization of the conformal
metric implies
\begin{equation}
 \tr(h^{-1}\delta_\lambda h)=0,
 \qquad
 \tr(h^{-1}h')=0.
\end{equation}
Combining the gravitational null symplectic potential
\cite{HopfmullerFreidel2017} with the sigma-model contribution,
the bulk potential obtained from the Einstein--sigma-model action
can be expressed as
\begin{equation}
 \Theta_{\mathrm{bulk}}=\int\dd\lambda\dd\mu_0\,r^n
 \left[
 \frac{\tr(h^{-1}h'h^{-1}\delta_\lambda h)}{32\pi G}
 -\frac{n-1}{8\pi Gn}\theta\,\delta_\lambda\log r^n
 +\langle\Phi',\delta_\lambda\Phi\rangle_H
 \right].
 \label{cl:bulkpotential}
\end{equation}
The three terms in \eqref{cl:bulkpotential} describe,
respectively, the trace-free metric sector, the pairing
between the local area density and the null expansion,
and the scalar contribution. Although this decomposition
makes the different contributions to the bulk symplectic
structure explicit, the complete potential for a finite
region must also include the boundary and corner terms
associated with the chosen variational problem (see
\eqref{app:palatini:boundary} and \eqref{bh:extendedpotential}).

Introducing the local area density $a=r^n$ relative to
the fixed measure $\dd\mu_0$, the contribution of the scalar field
to the symplectic potential and the corresponding null
momentum density take the form
\begin{equation}
 \Theta_\Phi=\int\dd\lambda\dd\mu_0\,
 aH_{IJ}(\Phi)\Phi'^J\delta_\lambda\Phi^I,
 \qquad
 P_I^{\mathcal N}=aH_{IJ}(\Phi)\Phi'^J.
\end{equation}
Unlike the canonical momentum defined on a spacelike
hypersurface, the null momentum is not an independent
null initial datum, since it is determined by the
derivative of the scalar field along the generator and the local
area density. The appropriate symplectic structure is
therefore obtained by pulling the canonical potential
back to the surface defined by this momentum constraint,
rather than treating $\Phi^I$ and $P_I^{\mathcal N}$ as
independent canonical variables.
The corresponding null Legendre transform is given in
\eqref{bh:scalarhamiltonian} of Appendix~\ref{app:boundaryenergy}.

To express the resulting two-form in a target-covariant
manner, consider two commuting variations of the fields
$X$ and $Y$, whose scalar components
$X_\Phi=X(\Phi)$ and $Y_\Phi=Y(\Phi)$ are sections of the
pullback tangent bundle $\Phi^*T\mathcal T$. Taking the
exterior derivative on field space of $\Theta_\Phi$ and
using the metric compatibility of the target connection,
we obtain
\begin{equation}
 \begin{aligned}
 \Omega_\Phi(X,Y)=\int\dd\lambda\dd\mu_0\,\bigl\{&
 a[\langle D_\lambda X_\Phi,Y_\Phi\rangle_H
 -\langle D_\lambda Y_\Phi,X_\Phi\rangle_H]\\
 &+X(a)\langle\Phi',Y_\Phi\rangle_H
 -Y(a)\langle\Phi',X_\Phi\rangle_H\bigr\}.
 \end{aligned}
\end{equation}
Here $D_\lambda$ denotes covariant differentiation along
the target-space curve traced by the scalar field with respect to the pullback of
the target-space Levi-Civita connection, while $X(a)$
and $Y(a)$ describe the variations of the local area
density induced by the corresponding metric variations.
The first line determines the scalar symplectic pairing
at fixed geometry, whereas the second exhibits the
coupling between scalar and area variations that must
be retained when the geometry is allowed to fluctuate.
The expression above assumes that the integration domain
is fixed in affine coordinates, with additional endpoint
contributions arising when the boundary cuts are allowed
to move.

The structure of the scalar two-form is particularly
transparent for linearized fluctuations about a constant,
canonically normalized real scalar field on a fixed null
geometry. Denoting the fluctuation by $\varphi$, we
introduce the rescaled field
$\psi=\sqrt a\,\varphi$, which absorbs the local area
density appearing in the symplectic pairing. Since
$\delta a=0$ in this fixed-geometry calculation, the
two-form and its inverse on the full affine line reduce to
\begin{equation}
 \Omega_\Phi=\int\dd\lambda\dd\mu_0\,
 \delta\psi'\wedge\delta\psi,
 \qquad
 \{\psi(\lambda,y),\psi(\lambda',y')\}
 =-\frac14\operatorname{sgn}(\lambda-\lambda')
 \delta_{\mu_0}(y,y'),
\end{equation}
where $\delta_{\mu_0}(y,y')$ is the delta distribution
defined with respect to the reference angular measure,
and we use the Hamiltonian conventions
$\iota_{X_F}\Omega=-\delta F$ and
$\{O,F\}=X_FO$.

The displayed bracket corresponds to the inverse of the
derivative along the null generators on a line and does not
by itself specify the inverse on a finite null segment,
where the admissible endpoint variations and the treatment
of the zero mode of the derivative operator depend on the choice of boundary canonical variables held fixed.
This distinction is particularly important for scalar
transformations that leave the focusing constraint invariant,
since leaving the focusing constraint unchanged does not necessarily imply
degeneracy of the symplectic form. For example, on a fixed
integration domain, a constant shift of a canonical real
scalar field, generated by the vector on field space $X_c$ with
$X_c(\phi)=c$ and $X_c(a)=0$, satisfies
\begin{equation}
 J_{\rm sh}=\int a\phi'\dd\lambda\dd\mu_0,
 \qquad
 \iota_{X_c}\Omega_\Phi=-c\delta J_{\rm sh},
\end{equation}
including variations of the area density. Whenever the
boundary conditions admit this transformation, the scalar
shift is therefore generated by a nontrivial Hamiltonian charge,
despite leaving the focusing integral
unchanged.

For a general nonconstant trajectory in target space,
the inversion of the fixed-area scalar two-form involves
the first-order covariant differential operator
\begin{equation}
 \mathcal L_\Phi=2aD_\lambda+a'.
\end{equation}
On a segment with strictly positive area density, the
homogeneous solutions of $\mathcal L_\Phi X_\Phi=0$
are target-space vector sections that become parallel
along the target-space curve after multiplication by
$\sqrt a$. Their admissibility is consequently determined
by the endpoint conditions and, for periodic scalar
field profiles, by the holonomy of the target connection
along the corresponding closed target-space curve. 
whereas the coupled inverse on a finite null interval, which additionally
incorporates the response of the area density to variations
of the field profiles, is derived in
Appendix~\ref{app:canonical} (see \eqref{pc:operator} in
Appendix~\ref{pc:coupledinverse}).

\medskip
\noindent\textit{The reduced symplectic form in the areal coordinate.---}
The affine representation \eqref{cl:bulkpotential}
provides a natural starting point for the symplectic
analysis, but does not yet exploit the solution of the
Raychaudhuri constraint obtained in
Sec.~\ref{letter:geometry}. On an expanding null
hypersurface, the areal coordinate $v=r/R(y)$ provides
an alternative description in which the dependence of
the affine parametrization on the gravitational and
matter profiles can be reconstructed explicitly.
Since this change of coordinate along the null generator is itself
field dependent, its implementation at the level of
the symplectic potential requires retaining the variation
of the affine embedding.

We first consider a cone emanating from a regular vertex,
with the reference angular measure and initial affine
normalization fixed as in Sec.~\ref{letter:geometry},
so that $v\in[0,1]$ and $\delta p_i=0$. Introducing the
notation
\begin{equation}
 K=\frac{R^n}{8\pi G},\qquad
 M=h^{-1}h_v,\qquad
 Z=(h,\Phi),\qquad
 f=\frac{\delta_v\lambda}{\lambda_v},
\end{equation}
we collect the conformal metric and scalar field into the
pair of metric and matter fields $Z$, while $M$
denotes the derivative of the conformal metric along the
generator expressed as a trace-free endomorphism of the
tangent space of the cut. The quantity $K$ is the local density
of the charge generating relative boosts, measured relative to $\dd\mu_0$, normalized
such that its integral over the space of generators is
$A/(8\pi G)$, and subscripts $v$ denote differentiation
with respect to the areal coordinate.

The one-form on field space $f$ characterizes the variation
of the affine embedding $\lambda=\lambda(v,y)$ at fixed
areal coordinate, with $\delta_v$ denoting variations
performed at fixed $(v,y)$. Since fixing the affine
coordinate instead requires a compensating displacement
$\delta_\lambda v=-f$, the two prescriptions for varying
the field profiles are related by
\begin{equation}
 \begin{aligned}
 \delta_\lambda Z&=\delta_vZ-fZ_v,\\
 \delta_\lambda\log r^n
 &=\delta\log R^n-\frac{nf}{v},\\
 f_v&=\delta\log\lambda_v-\Xi_vf,
 \end{aligned}
\end{equation}
where the last identity follows from the definition
of $f$ together with the affine reconstruction formulas
\begin{equation}
 \lambda_v=\frac{R}{p_i}e^\Xi,
 \qquad
 \Xi_v=\frac{v}{n}\mathcal Q_v.
\end{equation}
In particular, the variation of the affine embedding
contains contributions from both the local areal radius at the final cut
$R(y)$ and the focusing integral $\Xi$, the latter
depending on the conformal metric and the scalar field
derivatives along the null generators through $\mathcal Q_v$.

Substituting these identities into
\eqref{cl:bulkpotential}, transforming the integration
measure from $\lambda$ to $v$, and integrating the
terms from displacements along the null generators by parts, one finds
that the explicit bulk terms involving $f$ cancel,
leaving a focusing term proportional to the area density and
endpoint terms. At the regular vertex, the lower
endpoint contribution vanishes because $f=O(v)$,
including in the case $n=1$, while the upper endpoint
term $nKf(1)$ is canceled by the displacement contribution
associated with the prescribed displacement of the final cut.
The corresponding expression with a finite initial cap, including the conversion between affine normal frames and normal frames defined by the areal coordinate, is given in \eqref{pc:finiteaffine}--\eqref{pc:frameconversion}
of Appendix~\ref{app:finitecuts}.

To express the resulting potential, define the
one-form on field space $\alpha_n$ associated with the
radiative profiles and the weighted focusing integral
$J_n$. Retaining the canonical pairing of the corner area and relative boost angle and
the contribution from variations of the reference
normal frame, the reduced potential and its exterior
derivative take the form
\begin{equation}
 \begin{aligned}
 \alpha_n&=\int_0^1v^n\left[
 \frac14\tr(Mh^{-1}\delta_vh)
 +8\pi G\langle\Phi_v,\delta_v\Phi\rangle_H
 \right]\dd v,\\
 J_n&=n\int_0^1v^{n-1}\Xi(v)\dd v
     =\frac1n\int_0^1v(1-v^n)\mathcal Q_v\dd v,\\
 \Theta_{\mathrm{red}}
 &\simeq\int\dd\mu_0\,K
 (\alpha_n-\delta J_n+\delta\Gamma+\Upsilon_{\mathrm{fr}}),\\
 \Omega_{\mathrm{red}}
 &=\int\dd\mu_0\left\{
 K(\delta\alpha_n+\delta\Upsilon_{\mathrm{fr}})
 +\delta K\wedge
 (\alpha_n-\delta J_n+\delta\Gamma+\Upsilon_{\mathrm{fr}})
 \right\}.
 \end{aligned}
 \label{cl:arealpotential}
\end{equation}
Here $\simeq$ denotes equality up to exact variations of
the fields within the specified boundary prescription,
and all quantities inside the angular integral are
understood as functions or differential forms on field space associated
with the generator labeled by $y$. Although both $J_n$
and the dimensionless gravitational clock
$\int_0^1e^\Xi\dd v$ originate from the same Raychaudhuri
constraint, they represent distinct functionals
of the field profiles: the former enters the
reduced symplectic potential through a weighted integral
of the focusing integral, whereas the latter
determines the normalized affine interval.

The corner variable $\Gamma$ denotes the relative
boost angle of the normal frames, with its sign chosen
according to the canonical pairing of the area and relative boost angle displayed in
\eqref{cl:arealpotential}; see Refs.~\cite{ChandrasekaranFlanagan2024,FreidelGeillerPranzetti2020} for related corner symplectic structures. When the null normals $k$
and $\ell$ are themselves allowed to vary, their
contribution to the corner potential is described by
the one-form on field space
\begin{equation}
 \Upsilon_{\rm fr}
 =\frac{k\cdot\delta\ell-\ell\cdot\delta k}
 {2(-k\cdot\ell)}.
\end{equation}
This contribution cannot in general be discarded solely
on the basis of the normalization of the null pair,
since its vanishing requires an appropriate prescription
for variations of the reference normal frame (see
\eqref{bh:frame} in Appendix~\ref{app:movingreferences}).

A similar qualification applies to the focusing term
$-K\delta J_n$ in the reduced potential, which might
appear to be removable as an exact variation of the fields
if the dependence of the corner boost charge on the area
density were overlooked. In fact,
\begin{equation}
 -K\delta J_n=-\delta(KJ_n)+J_n\delta K,\qquad
 \delta(-K\delta J_n)=-\delta K\wedge\delta J_n,
\end{equation}
so that only the exact term $-\delta(KJ_n)$ can be
discarded without modifying the symplectic structure.
In particular, the contribution of the scalar field to the weighted
focusing integral,
\begin{equation}
 J_n^\Phi=\frac{8\pi G}{n}
 \int_0^1v(1-v^n)|\Phi_v|_H^2\dd v,
\end{equation}
participates directly in the mixed pairing between
variations of the corner area density and variations
of the scalar field profile. Together with the term
$\delta K\wedge\alpha_n$, this contribution prevents
the reduced symplectic form from acquiring a simple
product structure between the radiative and corner
sectors in the variables used in
\eqref{cl:arealpotential}.

If both the local area density and the corner frame
are held fixed, the radiative symplectic form reduces
to
\begin{equation}
 \left.\Omega_{\mathrm{red}}\right|_{\mathrm{rad}}
 =\int\dd\mu_0\,K\,\delta\alpha_n,
\end{equation}
in which the conformal metric and scalar contributions
are explicitly separated. Fixing only the integrated
corner area $A$, however, does not generally suffice
to eliminate the mixed terms, since on a nonspherical
cut the local momentum density $K(y)$ can fluctuate
while its integral remains unchanged (see the canonical
area decomposition \eqref{pc:areachart}). Moreover, even
when the radiative symplectic structure separates into
gravitational and scalar sectors at fixed local area
density, observables dressed by the geometry at prescribed
affine distances can retain a nontrivial coupling through
the shared focusing dependence of the affine embedding.

The assumption of a regular vertex plays an essential role
in the endpoint reduction leading to
\eqref{cl:arealpotential}. For a finite initial cap
located at $v=\epsilon>0$, the lower endpoint
contribution no longer vanishes in general, and
variations of the affine reconstruction factor
$R/p_i$ must be retained, including the possible
variation of the initial derivative of the local areal radius with respect to affine parameter. Consequently,
the symplectic structure with a finite initial cap cannot be obtained
merely by replacing the lower integration limit in
\eqref{cl:arealpotential} with $\epsilon$.

The complete construction with finite cuts is developed in
Appendix~\ref{app:canonical}, where the endpoint
contributions are incorporated consistently with the
boundary prescription (see \eqref{pc:finitepotential} and
\eqref{pc:finitetwoform}), the conversion between affine
and normal frames associated with the areal coordinate is established, and canonical
radiative variables are constructed together with the
induced shifts of their conjugate corner momenta.
The auxiliary action \eqref{pc:auxaction} and the resulting
canonical potential \eqref{pc:canonicalshift}, including the
shifts of the cap momenta \eqref{pc:capshift}, are given in
Appendix~\ref{pc:canonicalpairs}.
This construction also supplies the higher-dimensional,
matter-coupled counterpart of the corner coordinates
introduced in Ref.~\cite{Chandrasekaran2026} (see \eqref{pc:angularchart}), providing
the canonical framework required for the subsequent
analysis of boundary charges and dressed observables.

\medskip
\noindent\textit{The reduced symplectic form in a coordinate adapted to the area density.---}
While the areal parametrization provides an explicit description
of the reduced symplectic structure on the expanding branch
of a null hypersurface, an alternative reduction can be obtained
by introducing a coordinate along the null generator adapted to the evolution
of the area density itself. This formulation is particularly
useful for organizing the gravitational and matter profiles within
a common geometry of the space of fields and for analyzing the
symplectic structure without requiring the expansion to remain
strictly positive.

To this end, we regard the pair of metric and matter fields
$Z=(h,\Phi)$ as taking values in the product of the space of
positive-definite conformal metrics with fixed determinant and
the target manifold $\mathcal T$. On this configuration space,
we introduce the positive-definite metric
\begin{equation}
 \gamma_Z(X,Y)=\frac12\tr(h^{-1}X_hh^{-1}Y_h)
 +16\pi G\langle X_\Phi,Y_\Phi\rangle_H,
\end{equation}
where $X=(X_h,X_\Phi)$ and $Y=(Y_h,Y_\Phi)$ are tangent
vectors at the configuration $Z$, with their metric components
satisfying the trace-free conditions associated with the fixed
determinant of $h$. We denote the corresponding squared norm
by $|X|_\gamma^2=\gamma_Z(X,X)$, so that the gravitational
and matter contributions to focusing along the null generators are incorporated
into a single positive quadratic form.

In this discussion, $v$ denotes a general coordinate along the null generator,
not necessarily the dimensionless areal coordinate introduced
previously, and primes denote differentiation with respect to $v$.
The corresponding null tangent vector $k=\partial_v$ satisfies
$\nabla_k k=\kappa k$, where $\kappa$ is the nonaffinity of the null generators and should not be confused with the focusing
coupling introduced in Sec.~\ref{letter:geometry}. Defining
\begin{equation}
 a=r^n,\qquad
 \theta=\frac{a'}{a},\qquad
 \mu=\kappa+\frac{n-1}{n}\theta,\qquad
 \mathcal C=a''-\mu a'+\frac a2|Z'|_\gamma^2,
\end{equation}
we can express the nonaffine Raychaudhuri equation in the
compact form $\mathcal C=0$, since
$|Z'|_\gamma^2/2=\mathcal Q_v$. The variable $\mu$ thus
combines the nonaffinity coefficient of the null generators with their
expansion, while $\mathcal C$ denotes the Raychaudhuri
constraint expressed in terms of the local
area density. See Ref.~\cite{CiambelliFreidelLeigh2024a} for the canonical treatment of the Raychaudhuri equation and the dressing time.

With the corresponding boundary prescription, the symplectic
potential in a general nonaffine parametrization takes the form
\begin{equation}
 \Theta\simeq\frac1{8\pi G}\int\dd\mu_0\dd v
 \left[\frac a2\gamma_Z(Z',\delta_vZ)-\mu\delta_va\right]
 +\Theta_\partial,
\end{equation}
where $\delta_v$ denotes variations at fixed coordinate along the
null generator and generator labels, while $\Theta_\partial$
collects the boundary and corner contributions required by
the chosen variational problem. In the affine limit $\kappa=0$,
the bulk part of this expression reduces to
\eqref{cl:bulkpotential}, with the configuration metric
$\gamma_Z$ combining the gravitational and scalar contributions.

The coordinate adapted to the area density is obtained by introducing
a field-dependent coordinate along the null generator $V=V(v,y)$ satisfying
\begin{equation}
 (\log V')'=\mu,\qquad V'>0,
\end{equation}
whose origin and normalization on each generator are specified
by the initial data. Here the coordinate $V$ is distinct from
the scalar potential $V(\Phi)$ appearing in the matter action.
Denoting differentiation with respect to the new coordinate by
a dot, the defining equation for $V$ absorbs the term involving
the first derivative of the area density, allowing the
Raychaudhuri constraint to be rewritten as
\begin{equation}
 \mathcal C
 =V'^2\left(\ddot a+\frac a2|\dot Z|_\gamma^2\right).
\end{equation}
Consequently, in the new coordinate the
Raychaudhuri equation becomes a second-order equation for
the area density, with its source determined by the squared norm
of the derivative of the combined gravitational and
matter fields with respect to the new coordinate.

Since the coordinate transformation is itself a functional
of the null initial data, variations at fixed $v$ and
fixed $V$ are related through the displacement of the
coordinate along the null generator,
\begin{equation}
 \delta_vZ=\delta_VZ+\dot Z\delta V,\qquad
 \delta_va=\delta_Va+\dot a\delta V,
\end{equation}
where $\delta V$ denotes the variation of the coordinate
map at fixed $(v,y)$. Substituting these identities into
the nonaffine potential and integrating the area term by
parts yields
\begin{equation}
 \begin{aligned}
 \Theta\simeq{}&
 \frac1{8\pi G}\int\dd\mu_0\dd v\,
 \frac{\mathcal C}{V'}\delta V\\
 &+\frac1{16\pi G}\int\dd\mu_0\dd V\,
 a\gamma_Z(\dot Z,\delta_VZ)\\
 &+\frac1{8\pi G}\int\dd\mu_0
 [a\delta\log V'-\dot a\delta V]_-^+
 +\Theta_\partial.
 \end{aligned}
 \label{cl:volumeadapted}
\end{equation}
The notation $[\cdot]_-^+$ denotes the difference between
the contributions evaluated at the final and initial
endpoints of each generator. Upon pulling back the potential
to the Raychaudhuri constraint surface, the first term in
\eqref{cl:volumeadapted} vanishes, whereas the endpoint
pairing and the implicit dependence of the area density
$a$ on the field profiles must still be retained.

The geometric meaning of the new coordinate becomes
particularly transparent in an affine frame, where its
defining relation integrates to
\begin{equation}
 \frac{\dd V}{\dd\lambda}=c_V(y)r^{n-1},
\end{equation}
with $c_V(y)>0$ fixed by the normalization prescription.
For a cone without focusing emanating from a regular vertex,
$r$ is linear in the affine parameter, and the area density
$a=r^n$ is consequently linear in $V-V_i$, where $V_i$
denotes the coordinate value at the vertex. More generally,
the departure from this linear evolution is governed by
the combined gravitational and matter focusing encoded
in $|\dot Z|_\gamma^2$.

Although the new coordinate simplifies the
explicit form of the potential, it does not eliminate
the coupling between the radiative profiles and the
area density. To make this dependence explicit, consider
variations at fixed initial endpoint $V_-$, initial area
density and initial derivative $\dot a$. Linearizing the
Raychaudhuri constraint gives
\begin{equation}
 \left(\partial_V^2+\frac12|\dot Z|_\gamma^2\right)
 \delta_Va
 =-\frac a2\delta_V|\dot Z|_\gamma^2.
\end{equation}
Variations of both the metric and the scalar field therefore induce
a response of the area density, which contributes to the
reduced symplectic two-form through the mixed pairing
$\delta_Va\wedge\gamma_Z(\dot Z,\delta_VZ)$.

 It is important, however, to
distinguish the Green function that reconstructs the
variation of the area density from the inverse of the
complete reduced symplectic form, since the latter must
also incorporate the radiative pairing and the admissible
endpoint variations. The inverse of the coupled symplectic form,
including its boundary pairing and the domain of Hamiltonian vector fields
selected by the cut data, is derived in
Appendix~\ref{app:canonical}.
In particular, Appendix~\ref{pc:coupledinverse} gives the
Dirichlet Green function on a finite interval \eqref{pc:dirichletgreen},
the inverse obtained by solving the triangular system \eqref{pc:triangularinverse}--\eqref{pc:inversequadratures},
and the boundary conditions required for the Hamiltonian vector field in \eqref{pc:inversedomain}.

\medskip
\noindent\textit{Boundary charges and evolution.---}
The reduced symplectic structure provides the starting
point for identifying the Hamiltonian generators of
transformations acting on the boundaries of a finite
spacetime region. In the presence of boundaries, a
transformation that represents a gauge redundancy in
the interior can acquire a nontrivial action on the
corner data, while transformations that displace the
boundary need not admit integrable Hamiltonian generators
because of the symplectic flux associated with such
displacements \cite{WaldZoupas2000,ChandrasekaranFlanaganPrabhu2018,HarlowWu2020}. The role of surface terms in differentiable Hamiltonians is familiar from the asymptotic construction of Ref.~\cite{ReggeTeitelboim1974}; here the variational problem is instead specified at finite null boundaries and caps.

Let $\Sigma$ be a hypersurface with boundary
$S=\partial\Sigma$, and let $\xi$ denote the spacetime
vector field generating the transformation under
consideration, which may itself depend on the dynamical
fields. On the space of solutions, the adjusted covariant charge variation takes the form \cite{IyerWald1994,FreidelOliveriPranzettiSpeziale2021}
\begin{equation}
 \mathfrak h_\xi(\delta)=\int_{\partial\Sigma}
 \bigl(\delta Q_\xi-Q_{\delta\xi}
 -\iota_\xi(\theta_g+\theta_\Phi)\bigr),\qquad
 Q_\xi=-\frac{*\dd\xi^\flat}{16\pi G},
 \label{cl:adjustedcharge}
\end{equation}
Here $\theta_g$ and $\theta_\Phi$ are the gravitational
and scalar spacetime symplectic potential forms,
respectively, $Q_\xi$ is the Noether charge $(D-2)$-form,
$\xi^\flat=g_{ab}\xi^b\dd x^a$ is the metric dual of $\xi$,
and $*$ denotes the spacetime Hodge dual. The subtraction
of $Q_{\delta\xi}$ removes the contribution arising from
the field dependence of the generator itself, thereby
implementing a variation at fixed transformation generator.
A Hamiltonian $H_\xi$ exists on the chosen phase space
when the resulting one-form on field space is exact,
$\mathfrak h_\xi=\delta H_\xi$.

Consider first a local boost of the corner normal frame,
parametrized by a prescribed rapidity function $a(y)$,
where $a$ in this discussion denotes the boost parameter
rather than the local area density $r^n$. Its infinitesimal
action changes the relative boost angle according
to $\delta_a\Gamma=a(y)$, while leaving the induced
corner metric invariant. In the choice of fixed reference frame
and orientation adopted in \eqref{cl:arealpotential},
contraction of the canonical pairing of the area and relative boost angle yields the
integrable charge variation
\begin{equation}
 \mathfrak h_a=\int\dd\mu_0\,a(y)\delta K(y),\qquad
 H_a=\frac1{8\pi G}\int_S a\dd A,\qquad
 \{\Gamma(y),H_a\}=a(y).
\end{equation}
In particular, a uniform unit boost is generated by
$A/(8\pi G)$, independently of the spacetime dimension
and of the presence of minimally coupled scalar matter.
The normalization factor $1/(8\pi G)$ originates from
the Einstein symplectic structure and characterizes
the canonical pairing between area and relative boost angle,
rather than providing a normalization of the scalar
phase space or a determination of its state multiplicities.

The complementary corner transformations are tangential
diffeomorphisms, whose generators, in the same frame and
with the stated charge prescription, take the form
\begin{equation}
 H_Y=\frac1{8\pi G}\int_S\omega_A Y^A\dd A,
\end{equation}
where $Y^A(y)$ is a prescribed smooth vector field tangent
to the corner and $\omega_A$ is the normal connection
introduced in the analysis of the remaining null constraints.
Although the charge has the same geometric form as in
vacuum gravity, its value can depend on the matter
configuration through the transport equation
\eqref{cl:codazzi} for the normal connection.

Since the area measure transforms as a density under
tangential diffeomorphisms, the bracket between the boost
charge and the tangential charge can be evaluated by
integrating the Lie derivative of $\dd A$ against the
fixed boost smearing function. For a closed corner,
integration by parts gives
\begin{equation}
 \begin{aligned}
 \{H_a,H_Y\}
 &=\frac1{8\pi G}\int_S a\mathcal L_Y(\dd A)
 =-H_{Y^A\partial_Aa},\\
 \{H_a,H_b\}&=0,
 \end{aligned}
\end{equation}
where $b(y)$ denotes a second prescribed boost parameter.
Local boosts therefore form an abelian subalgebra,
with their smearing functions transformed by tangential
diffeomorphisms. The existence of these Hamiltonian
generators and the displayed charge algebra rely on
the specified corner-frame and boundary prescriptions (see
\eqref{pc:cornerregistration} and \eqref{bh:relativecorner}).

The adjusted charge variation becomes particularly
important when the transformation parameter depends
on the canonical data. For example, consider a boost
whose rapidity is determined by a prescribed function
$a=a(K)$ of the local density of the corner boost charge. Since
the adjusted variation does not differentiate the
transformation parameter itself, the charge one-form
remains
\begin{equation}
 \mathfrak h_a
 =\int\dd\mu_0\,a(K)\delta K,
\end{equation}
and its Hamiltonian is consequently given by
\begin{equation}
 H_{a(K)}=\int\dd\mu_0\int^{K(y)}a(x)\dd x,
\end{equation}
up to a field-independent integration constant.
This expression must be distinguished from the
functional $\int Ka(K)\dd\mu_0$, whose variation
contains the additional contribution
$Ka'(K)\delta K$ and therefore generates a different
transformation of the corner variables.

When two spacetime regions are joined across a common
interface, the distinction between common and relative
boundary transformations becomes essential. For
compatible matching conditions and opposite boundary
orientations, the charge contributions associated
with a common displacement cancel, whereas relative
displacements of the matched boundary data can
retain nontrivial surface momenta \cite{DonnellyFreidel2016}
(see the matching construction \eqref{bh:gluedspace} in Appendix~\ref{app:sewing}).

Unlike the corner boosts considered above, displacements
of a cut along its null normal can encounter an
integrability obstruction arising directly from the
matter symplectic flux. To illustrate this, consider
a canonically normalized real scalar field and a prescribed
null displacement generated by $\xi=fk$, where $f$
is a field-independent smearing function, distinct
from the one-form on field space describing displacements introduced
in the areal-coordinate reduction. The contribution of the scalar field
to the corresponding charge variation is
\begin{equation}
 \mathfrak h^{\Phi}_{fk}
 =-\int_S f r^n\phi'\delta\phi\dd\mu_0,
\end{equation}
where the prime denotes differentiation along the affine
null generator $k$. Even when the area density and
smearing function are held fixed, the exterior derivative
on field space of this one-form is generically
nonvanishing,
\begin{equation}
 \delta\mathfrak h^{\Phi}_{fk}
 =-\int_S f r^n
 \delta\phi'\wedge\delta\phi\dd\mu_0.
\end{equation}
Allowing the area density to fluctuate introduces the
additional contribution
\begin{equation}
 -\int_S f\phi'\delta(r^n)\wedge\delta\phi\dd\mu_0,
\end{equation}
which further couples the scalar flux to variations
of the boundary geometry.

The scalar contribution thus exhibits a direct
obstruction to integrability that must be addressed
in constructing the complete boundary Hamiltonian,
whether through suitable boundary conditions, an
extended description of the edge degrees of freedom,
or the remaining contributions to the charge variation.
In particular, the quadratic generator with compactly supported smearing,
$\int f(\phi')^2\dd\lambda\dd A$, on a fixed null segment
should not be identified with the complete generator
of a spacetime diffeomorphism, which also acts on
the reference geometry and incorporates the relevant
gravitational constraints and boundary terms.

The boundary charge entering the reduced Hamiltonian construction
is obtained by combining the first-order decomposition~\eqref{app:palatini:split}
of Appendix~\ref{app:palatini} with the matter-coupled
transverse reconstruction developed in
Appendix~\ref{app:boundaryenergy}. These constructions
determine how the surface energy is related to the
cap and joint contributions of the chosen variational
prescription, providing the necessary ingredients
for the subsequent reduction of the Hamiltonian
dynamics.
The boundary charge and its relation to the constrained
bulk Hamiltonian are given in \eqref{bh:surfaceenergy},
\eqref{bh:divergence} and \eqref{bh:legendredivergence}.

\medskip
\noindent\textit{Time-dependent symplectic reduction.---}
The preceding construction identifies the boundary
contribution to the Hamiltonian on the gravitational
constraint surface, but an additional issue arises
when the reconstruction of the spacetime fields from
the reduced canonical data depends explicitly on
time. This dependence is particularly relevant when
the boundary cuts or reference frames are allowed
to move, since the pullback of the canonical kinetic
term then contains contributions that are not
captured by the boundary energy alone.

Let $\iota_t$ denote a time-dependent reconstruction
map from reduced canonical variables $(q,p)$ to
the ADM constraint surface, where $(q,p)$ collectively
denote the reduced configuration variables and their
conjugate momenta. Suppose that, at each fixed value
of $t$, the pullback of the symplectic potential
satisfies
\begin{equation}
 \iota_t^*\Theta=p\delta q+\delta\chi_t,
\end{equation}
where $\chi_t=\chi_t(q,p)$ is a function on phase space
that accounts for the exact contribution to the
pulled-back potential. This condition ensures that
the reconstructed symplectic structure agrees with
the canonical two-form on the reduced phase space
at fixed time.

Assume further that the unreduced Hamiltonian,
restricted to the constraint surface, is given by
the boundary functional $B_\xi$ associated with
the chosen lapse and shift. Along a time-dependent
trajectory in the reduced phase space, the
reconstructed fields vary both through the evolution
of $(q,p)$ and through the explicit time dependence
of $\iota_t$, so that the pulled-back action takes
the form
\begin{equation}
 \begin{aligned}
 I_{\rm red}=\int\dd t\,\bigl[
 &p\dot q+\frac{\dd\chi_t}{\dd t}
 -\partial_t\chi_t\\
 &+\Theta(\partial_t\iota_t)-B_\xi\circ\iota_t
 \bigr].
 \end{aligned}
\end{equation}
Here the dot denotes differentiation with respect
to the evolution parameter $t$, while the partial
time derivatives of $\chi_t$ and $\iota_t$ are
evaluated at fixed reduced canonical variables.
The term $\Theta(\partial_t\iota_t)$ denotes the
evaluation of the unreduced symplectic potential
on the explicit time variation of the reconstructed
fields.

After discarding the total time derivative
$\dd\chi_t/\dd t$, the reduced action assumes
canonical Hamiltonian form, with
\begin{equation}
 H_{\mathrm{red}}
 =B_\xi\circ\iota_t
 -\Theta(\partial_t\iota_t)
 +\partial_t\chi_t.
 \label{cl:reducedhamiltonian}
\end{equation}
The reduced Hamiltonian therefore contains, in addition
to the pullback of the boundary energy, contributions
associated with the explicit motion of the reconstruction
map and the time dependence of the exact term in the
canonical potential. Equation \eqref{cl:reducedhamiltonian}
is conditional on the existence of a differentiable
Hamiltonian and a reconstruction satisfying the stated
symplectic pullback property, and does not by itself
construct such a map for general moving caps.

For the canonical variables for finite cuts introduced
in Appendix~\ref{app:canonical}, the endpoint,
normal frame and canonical-coordinate contributions
entering \eqref{cl:reducedhamiltonian} are evaluated
in Appendix~\ref{app:movingreferences} (see
\eqref{bh:endpointvelocity}, \eqref{bh:frame} and
\eqref{bh:canonicalshift}), while
Appendix~\ref{app:sewing} establishes the corresponding
interface matching conditions and relative corner
potential. These constructions retain the boundary
integrability requirements and the compatibility
conditions necessary for interpreting the reconstructed
data as restrictions of a common physical solution.

The distinction between the reduced boundary Hamiltonian
and the gravitational clock is particularly significant in
the presence of matter, since the former can retain
explicit information about the scalar potential and
transverse derivatives of the scalar field even when these quantities
do not contribute directly to focusing along the null generators.

Having identified the symplectic structure on the null hypersurface
and the conditions under which boundary transformations
admit Hamiltonian generators, we can now examine the
algebra of observables defined relative to the dynamical
geometry. In particular, the field dependence of the
embedding along the null generators, which enters both coordinate
reductions discussed above, will play an essential role
in distinguishing canonical brackets of the fields at fixed
null coordinates from brackets of dressed observables.

\medskip
\noindent\textit{Exact Poisson brackets of dressed observables.---}
The distinction between observables at fixed null coordinates and dressed observables
originates from the different prescriptions used to identify
the spacetime points at which the fields are evaluated.
Whereas canonical brackets at fixed null coordinates refer to fields evaluated
at fixed coordinate labels, a dressed observable specifies
its insertion through the geometry of the spacetime itself,
so that a variation of the gravitational configuration generally
induces a displacement of the insertion point
\cite{DonnellyGiddings2016}. Treating boundary reference frames as gravitational edge modes is closely related to the extended phase-space constructions in Refs.~\cite{CarrozzaEcclesHoehn2024,ChandrasekaranFlanagan2026}.

To formulate this distinction more precisely, consider a
corner with a specified embedding and a normalized reference frame $e$, and
suppose that these reference data determine a smooth and
unambiguous geodesic embedding $X[g,e]$ from a space of reference
labels $z$ into the spacetime. For a real scalar field $\phi$
and a prescribed smearing density $f(z)$ on the reference space,
we define the dressed observable
\begin{equation}
 O_f[g,\phi,e]
 =\int\dd z\,f(z)\phi(X[g,e](z)).
\end{equation}
Since the embedding depends on the metric and the reference
data, the variation of this observable contains both the
variation of the scalar field at a fixed spacetime point and
the displacement of the point at which the field is evaluated,
\begin{equation}
 \delta O_f=\int\dd z\,f(z)
 \left[
 \delta\phi(X(z))
 +\delta X^a(z)\nabla_a\phi(X(z))
 \right].
\end{equation}
Under a simultaneous infinitesimal diffeomorphism of the fields
and the reference data, generated by a spacetime vector field
$\xi^a$, the transformations
$\delta_\xi\phi=\mathcal L_\xi\phi$ and
$\delta_\xi X^a=-\xi^a(X)$ ensure that the two contributions
cancel. The choice of reference frame and embedding must therefore be varied
together with the dynamical fields when evaluating the
variation of a dressed observable, rather than treating
the embedding as an independently fixed coordinate map (cf.~\eqref{bh:extendedpotential} in
Appendix~\ref{app:movingreferences}).

In the formulation on null hypersurfaces developed above, the
Raychaudhuri constraint provides an explicit
determination of this displacement of the insertion point for observables
defined at prescribed affine distances. This makes it possible
to examine the difference between canonical brackets and the brackets
of dressed observables directly, without introducing a perturbative
expansion of the Raychaudhuri constraint.

Consider first the spherically symmetric reduction of a null
cone emanating from a regular vertex, with fixed corner area
$A=\Omega_nR^n$, a canonically normalized real scalar field,
and fixed angular metric. We adopt the observer normalization
$p_i=1$ at the vertex, so that the affine parameter coincides
with the normalized affine distance defined in
Sec.~\ref{letter:geometry}. Under these assumptions, the
contribution of the scalar field to the reduced symplectic structure
\eqref{cl:arealpotential} takes the form
\begin{equation}
 \Theta_\phi
 =A\int_0^1v^n\phi'\delta\phi\dd v,
 \qquad
 \Omega_\phi
 =A\int_0^1v^n\delta\phi'\wedge\delta\phi\dd v,
\end{equation}
where primes now denote differentiation with respect to the
dimensionless areal coordinate $v$, and variations of the fields
are performed at fixed $v$ and $A$.

To construct an explicit Hamiltonian transformation of the
scalar field profile, let $f$ be a real smooth test
function of compact support in $(0,1)$ and introduce the
functional
\begin{equation}
 B_f=A\int_0^1v^n(f\phi'-f'\phi)\dd v.
\end{equation}
Since $f$ vanishes in neighborhoods of both endpoints,
integration by parts gives
\begin{equation}
 \delta B_f
 =-A\int_0^1(2v^nf'+nv^{n-1}f)\delta\phi\dd v.
\end{equation}
With the Hamiltonian convention $\iota_{X_f}\Omega_\phi
=-\delta B_f$, this variation identifies the Hamiltonian
vector field of $B_f$ as $X_f\phi=f$, and hence
\begin{equation}
 \{\phi(v),B_f\}=f(v).
\end{equation}
The generator $B_f$ thus produces an additive deformation
of the scalar field profile at fixed areal coordinate labels,
with the compact support of $f$ ensuring that the
transformation introduces no additional endpoint
contributions in this reduction at fixed area.

The action of the same generator on a scalar observable
defined at a fixed affine distance from the vertex is
more involved, because the relation between the affine
and areal coordinates changes under the deformation of the
scalar field profile. Introducing the dimension-dependent coupling
$c_n=8\pi G/n$, the exact affine reconstruction in the
shear-free reduction is given by
\begin{equation}
 \Xi(v)=c_n\int_0^v t\phi'(t)^2\dd t,
 \qquad
 \lambda(v)=R\int_0^v e^{\Xi(s)}\dd s,
 \qquad
 O_\lambda=\phi(v(\lambda)),
\end{equation}
where $v(\lambda)$ denotes the inverse of the field-dependent
affine coordinate map, and $O_\lambda$ is the scalar field
evaluated at the prescribed affine distance $\lambda$.

Under the Hamiltonian flow generated by $B_f$, the
focusing integral changes according to
\begin{equation}
 X_f\Xi(s)
 =2c_n\int_0^s t\phi'(t)f'(t)\dd t,
\end{equation}
which in turn induces a variation of the affine embedding.
Maintaining the affine distance of the insertion point
requires a compensating displacement of its areal coordinate
label, determined by the condition
$X_f[\lambda(v(\lambda))]=0$. Using
$\partial_v\lambda=Re^{\Xi(v)}$ and the fact that the local areal
radius at the final cut $R$ is fixed, we obtain
\begin{equation}
 X_fv\big|_\lambda
 =-e^{-\Xi(v)}
 \int_0^v e^{\Xi(s)}X_f\Xi(s)\dd s.
\end{equation}
The variation of the dressed scalar field observable therefore
contains both the direct deformation of the field profile on the
null hypersurface and the contribution induced by the displacement
of its argument,
\begin{equation}
 X_fO_\lambda
 =f(v)+\phi'(v)X_fv\big|_\lambda,
 \qquad v=v(\lambda).
\end{equation}
Substituting the variation of the focusing integral and
interchanging the order of the integrations along the null generator
yields the exact Poisson bracket of the dressed observable
\begin{equation}
 \{O_\lambda,B_f\}
 =f(v)-2c_n\phi'(v)e^{-\Xi(v)}
 \int_0^v t\phi'(t)f'(t)
 \left(\int_t^v e^{\Xi(s)}\dd s\right)\dd t.
 \label{cl:dressedbracket}
\end{equation}
The second term represents the geometric displacement
of the insertion point and is therefore absent from
the canonical bracket at fixed area labels. In particular,
its dependence extends over the portion of the null
generator preceding the insertion, reflecting the
integrated effect of the Raychaudhuri constraint.

To demonstrate explicitly that this contribution need
not vanish even when the direct canonical variation is
zero, consider a scalar field profile of the form
$\phi(v)=q+bv$, where $q$ is a constant scalar field value
and $b\neq0$ is a constant slope in the areal coordinate.
For this profile, the focusing integral is
$\Xi(v)=c_nb^2v^2/2$. Choose a nonzero, nonnegative
test function $f$ with compact support in $(0,v/2)$,
where $v$ is the area label of the insertion in the
background configuration. Although $f(v)=0$, the bracket of the dressed observable receives a nontrivial contribution
from the preceding portion of the generator.

The nonvanishing of this contribution can be established
without assuming weak focusing. Introducing the kernel
\begin{equation}
 W_v(t)=t\int_t^v e^{\Xi(s)}\dd s,
 \qquad
 W_v'(t)=\int_t^v e^{\Xi(s)}\dd s-t e^{\Xi(t)},
\end{equation}
where the derivative of $W_v$ is taken with respect to
$t$ at fixed $v$, the monotonicity of $\Xi$ implies
\begin{equation}
 W_v'(t)\geq(v-2t)e^{\Xi(t)}>0
\end{equation}
throughout the support of $f$. Integration by parts in
\eqref{cl:dressedbracket} consequently gives
\begin{equation}
 \{O_\lambda,B_f\}
 =2c_nb^2e^{-\Xi(v)}
 \int_0^v W_v'(t)f(t)\dd t>0.
\end{equation}
In the regime of weak focusing, the leading contribution
reduces to
\begin{equation}
 \{O_\lambda,B_f\}
 \simeq 2c_nb^2\int_0^v(v-2t)f(t)\dd t.
\end{equation}
A deformation of the scalar field profile supported away from
the original insertion can therefore change the scalar
measured at a later affine distance, even though its
value at the corresponding fixed area label remains
unchanged. This effect is a direct consequence of the
dependence of the affine parametrization on the
matter data on the null hypersurface.

The same mechanism gives rise to mixed gravity--matter
brackets of dressed observables, even in a reduction where the
gravitational and scalar contributions to the canonical
symplectic form are separated. To illustrate this,
consider a four-dimensional null hypersurface patch
($n=2$) and retain a single gravitational shear
polarization in a fixed angular frame, parametrized by
\begin{equation}
 h=\operatorname{diag}(e^s,e^{-s}),
 \qquad
 s=\sqrt{16\pi G}\,Z.
\end{equation}
Here $Z$ denotes the canonically normalized shear
amplitude, rather than the combined configuration
$(h,\Phi)$ introduced in the nonaffine reduction.
The determinant of $h$ is fixed, and the gravitational
contribution to the focusing term
satisfies
\begin{equation}
 \frac14\tr[(h^{-1}h')^2]
 =\frac12(s')^2
 =8\pi G(Z')^2.
\end{equation}
Consequently, the normalized shear amplitude and the
canonically normalized scalar field enter the focusing integral
symmetrically,
\begin{equation}
 \Xi(v)=4\pi G\int_0^v
 t\bigl[Z'(t)^2+\phi'(t)^2\bigr]\dd t.
\end{equation}
The same normalization appears in the radiative symplectic
potential at fixed area, since the shear contribution to $K\alpha_2$ is proportional to
$v^2Z'\delta Z$, with the same area normalization
as the corresponding scalar contribution.

Within this restricted radiative phase space, let
$B_f^Z$ denote the Hamiltonian generator of an additive
deformation of the shear amplitude,
\begin{equation}
 \{Z(v),B_f^Z\}=f(v),
 \qquad
 \{\phi(v),B_f^Z\}=0.
\end{equation}
Its expression is obtained from the scalar generator
$B_f$ by replacing $\phi$ with $Z$ and using the area
normalization appropriate to the null hypersurface patch.
Although the scalar field profile has vanishing canonical
variation under this transformation, the affine
embedding changes because of the gravitational
contribution to the focusing constraint. In particular,
denoting the Hamiltonian vector field of $B_f^Z$ by
$X_f^Z$, we have
\begin{equation}
 X_f^Z\Xi(s)
 =8\pi G\int_0^s tZ'(t)\partial_tf(t)\dd t.
\end{equation}
Repeating the calculation of the displacement of the insertion point,
we obtain the mixed Poisson bracket
\begin{equation}
 \{O_\lambda,B_f^Z\}
 =-8\pi G\phi'(v)e^{-\Xi(v)}
 \int_0^v tZ'(t)\partial_tf(t)
 \left(\int_t^v e^{\Xi(w)}\dd w\right)\dd t.
 \label{cl:mixedbracket}
\end{equation}
For a shear slope $Z'=b_g$ constant on the support of
$f$, and a scalar slope $\phi'(v)=b_m$ at the insertion,
the leading weak-focusing contribution, with $f$
supported in $(0,v)$, is
\begin{equation}
 \{O_\lambda,B_f^Z\}
 \simeq 8\pi Gb_mb_g
 \int_0^v(v-2t)f(t)\dd t.
\end{equation}
This mixed bracket originates entirely from the
dependence of the affine embedding on the shared
focusing constraint, rather than from an explicit
shear--scalar cross term in the radiative
symplectic form at fixed area. The example is formulated on a
null hypersurface patch, since a nonzero constant
shear slope need not satisfy the smoothness conditions
required at a regular vertex.

The calculations above establish that a separation
of the gravitational and matter sectors at the level
of canonical Poisson brackets on the null hypersurface does not imply
a corresponding separation of their dressed
observables. Their coupling can instead arise through
the geometric prescription that identifies the
insertion points, even when the underlying radiative
symplectic structure is block diagonal. These results
concern brackets in the specified reductions of the
null phase space and should not be interpreted as a
calculation of unrestricted spacelike commutators
in the full coupled theory.

\medskip
\noindent\textit{Exact quantization of a single scalar canonical pair.---}
The distinction between the gravitational clock, which depends
on the focusing along the null generators, and dressed scalar
field observables, which retain information about the scalar
field configuration itself, can be examined explicitly in a
finite-dimensional reduction that admits an exact
quantization. Consider the two-parameter family of
spherically symmetric field profiles
\begin{equation}
 \phi(v)=q+bv,
\end{equation}
where $q$ denotes the scalar field value at the vertex and
$b$ is its constant slope with respect to the areal
coordinate. Keeping the corner area fixed and pulling
back the scalar symplectic structure to this family
gives
\begin{equation}
 \Omega_\phi
 =AI_n\,\delta b\wedge\delta q
 =\delta P\wedge\delta q,
 \qquad
 I_n=\int_0^1v^n\dd v=\frac1{n+1},
 \qquad
 P=AI_nb.
\end{equation}
The contribution to the symplectic potential arising
from the variation $v\delta b$ is exact at fixed area
and therefore does not contribute to the two-form.
The variables $(q,P)$ consequently form a canonical
pair satisfying $\{q,P\}=1$, with $P$ representing
the momentum conjugate to the scalar field value at the vertex.

In terms of these canonical variables, the focusing
integral depends only on the momentum, and the
gravitational clock between the vertex and the
final cut becomes
\begin{equation}
 U(P)=R\int_0^1
 \exp\left(\frac{c_nb(P)^2v^2}{2}\right)\dd v,
 \qquad
 b(P)=\frac{P}{AI_n}.
\end{equation}
The clock is an even function of $P$, attaining its
minimum value $U(0)=R$ in the absence of scalar
focusing, and increasing strictly with $|P|$ away
from this minimum, with $U(P)\to\infty$ as
$|P|\to\infty$. Its independence of the canonical
coordinate $q$ expresses the insensitivity of
focusing along the null generators to constant shifts of the
canonically normalized scalar field.

Unlike the final gravitational clock, a dressed scalar
field observable at a prescribed affine distance retains
a dependence on both canonical variables. For
$0<\lambda<R$, the insertion is well defined for
every momentum, because the affine interval to the
final cut satisfies $U(P)\geq R$ throughout the
reduced phase space. Writing the dressed observable
as
\begin{equation}
 O_\lambda=q+g_\lambda(P),
 \qquad
 g_\lambda(P)=b(P)v(\lambda;P),
\end{equation}
where $v(\lambda;P)$ denotes the momentum-dependent
inverse affine embedding, a change of integration
variable in the exact focusing relation gives
\begin{equation}
 \int_0^{g_\lambda(P)}e^{c_nw^2/2}\dd w
 =\frac{b(P)\lambda}{R}.
\end{equation}
The integral on the left-hand side is a smooth,
strictly increasing function of its upper limit
and maps the real line onto itself, ensuring that
$g_\lambda(P)$ is single-valued and smooth for all
$P\in\mathbb R$, including the configuration without focusing
$P=0$. Differentiation of this implicit relation
with respect to the canonical momentum yields
\begin{equation}
 \partial_Pg_\lambda(P)
 =\frac{\lambda}{RAI_n}
 e^{-c_ng_\lambda(P)^2/2}.
\end{equation}
This expression determines the momentum dependence
of the dressed observable entirely in terms of
the inverse focusing relation.

The reduced system can now be quantized in the
Schr\"odinger momentum representation on the Hilbert
space $\mathcal H=L^2(\mathbb R,\dd P)$, where
$\widehat P$ acts by multiplication and the
canonical coordinate operator is represented by
$\widehat q=i\hbar\partial_P$. The gravitational clock
$\widehat U$ is the self-adjoint multiplication
operator associated with the positive function
$U(P)$, whereas the dressed scalar field operator is
given by
\begin{equation}
 \widehat O_\lambda
 =i\hbar\partial_P+g_\lambda(P).
\end{equation}
Since $g_\lambda(P)$ is real and smooth, a self-adjoint
realization of this differential operator can be
obtained explicitly by conjugation by a unitary multiplication operator.
Let $F_\lambda$ be a real primitive of $g_\lambda$,
so that $F_\lambda'(P)=g_\lambda(P)$, and define the
unitary multiplication operator
$W_\lambda=\exp(iF_\lambda(P)/\hbar)$. We then have
\begin{equation}
 \widehat O_\lambda
 =W_\lambda(i\hbar\partial_P)W_\lambda^*,
 \qquad
 \operatorname{Dom}(\widehat O_\lambda)
 =W_\lambda H^1(\mathbb R),
\end{equation}
where $H^1(\mathbb R)$ is the Sobolev domain of
the self-adjoint momentum-space derivative operator.
The space $C_c^\infty(\mathbb R)$ of smooth compactly
supported functions provides a common invariant core
for these dressed operators.

Because the functions $g_\lambda(P)$ act by
multiplication, the commutator of two dressed
scalar field observables is determined entirely by their
momentum derivatives. Using the exact expression
obtained above, we find
\begin{equation}
 [\widehat O_\lambda,\widehat O_{\lambda'}]
 =\frac{i\hbar}{RAI_n}
 \left[
 \lambda'e^{-c_ng_{\lambda'}^2/2}
 -\lambda e^{-c_ng_\lambda^2/2}
 \right].
 \label{cl:exactcommutator}
\end{equation}
This identity holds on the common invariant core
of the reduced quantization, and its nontrivial
momentum dependence is induced by the focusing
constraint through the inverse affine embedding.
The result provides an exact realization of the
algebra of dressed observables in this two-dimensional phase
space, without requiring a perturbative treatment
of the contribution of the scalar field to the geometry.

The same reduced system also allows us to examine
whether restricting the gravitational clock is sufficient
to obtain a finite-dimensional quantum sector.
For any finite cutoff $L>R$, the monotonicity of
$U(P)$ as a function of $|P|$ ensures the existence
of a unique positive momentum $P_L$ satisfying
$U(P_L)=L$. The spectral projection onto clock
readings bounded by $L$ therefore selects the
subspace
\begin{equation}
 \mathbf1_{[0,L]}(\widehat U)
 L^2(\mathbb R,\dd P)
 =L^2([-P_L,P_L],\dd P).
\end{equation}
Although the geometric restriction bounds the
allowed momentum, this subspace remains
infinite dimensional, since a bounded interval
of continuous momentum values does not define
a finite-rank spectral projection. The noncompact
canonical coordinate, on which the
gravitational clock does not depend, remains a physical degree of freedom
of the reduced quantization.

Furthermore, the self-adjointness of the dressed
operator $\widehat O_\lambda$ on the full momentum
line does not imply that it preserves the
allowed spectral subspace. Restricting or
compressing this operator to the bounded momentum
interval requires an additional specification of
its domain and endpoint conditions, which is not
provided by the spectral restriction on the clock
alone.

The situation changes if the target space of the scalar field is
compact, even though the classical focusing
integral retains the same local form. Consider
instead a scalar taking values on a circle of
circumference $2\pi\ell$, so that the vertex value
$q$ is identified modulo $2\pi\ell$. In the
untwisted quantization of this canonical pair,
the conjugate momentum has the discrete spectrum
\begin{equation}
 P_j=\frac{\hbar j}{\ell},
 \qquad j\in\mathbb Z.
\end{equation}
Since the gravitational clock is again a strictly
increasing function of the absolute momentum,
the restriction $U(P_j)\leq L$ selects precisely
the momentum eigenstates satisfying
\begin{equation}
 |j|\leq J,
 \qquad
 J=\left\lfloor\frac{\ell P_L}{\hbar}\right\rfloor,
 \qquad
 \dim\mathcal H_L=2J+1.
\end{equation}
In contrast to the quantization with a noncompact target space of the scalar field, the
allowed subspace is now finite dimensional,
with its dimension determined by the upper bound on the clock reading
and the circumference of the target circle.

The compactness of the target also changes the
appropriate algebra of observables of the scalar field value,
since the angular coordinate $q$ is not a globally
defined real-valued function. The globally defined
unitary phase $T=e^{iq/\ell}$ acts on the momentum
eigenstates according to
\begin{equation}
 T|j\rangle=|j+1\rangle.
\end{equation}
Writing $\mathsf P_L$ for the spectral projection of the clock and
$S=\mathsf P_LT\mathsf P_L$ for the compressed phase
operator, its failure to act unitarily within the
allowed subspace is characterized by
\begin{equation}
 S^*S=\mathsf P_L-|J\rangle\langle J|,
 \qquad
 SS^*=\mathsf P_L-|-J\rangle\langle-J|.
\end{equation}
The missing endpoint states reflect the fact that
a momentum translation can take a state outside the
range admitted by the geometric restriction.

The restricted momentum operator has distinct
eigenvalues, allowing its spectral projectors to
resolve the individual momentum states, while the
compressed phase operator and its adjoint connect
neighboring states throughout the allowed interval.
Together, these operators generate all matrix units
on $\mathcal H_L$, and hence the full matrix algebra
$\operatorname{Mat}_{2J+1}(\mathbb C)$, rather than
a regular representation of the Weyl relations.

The comparison between the real and compact scalar
targets demonstrates that the finite-rank property
of a spectral projection onto a bounded interval of clock readings depends not only on
the classical focusing integral, but also on
the global structure of the matter phase space
and its quantum representation. In particular,
the same type of geometric restriction can select
an infinite-dimensional momentum band for a
noncompact target and a finite-dimensional sector
for a compact one. These conclusions concern the
specified restricted quantizations and do not,
by themselves, establish the corresponding spectral
properties of the unrestricted Einstein--sigma-model
field theory.

\medskip
\noindent\textit{Corner boosts and the positive area spectrum.---}
The dependence of dressed observables on their
choices of reference frame and embedding is also important for
understanding the action of the corner symmetry
algebra. In particular, a relative boost of the
normal frames acts differently on an observable
whose insertion is defined using the boosted
frame than on an observable whose reference
data remain unchanged.

Consider a uniform relative corner boost generated
by the total corner boost charge
$K=A/(8\pi G)$, where $K$ in this discussion denotes
the integrated charge rather than the local density
used in \eqref{cl:arealpotential}. Let $s$ be an
affine reference label defined with respect to the
right normal frame, and suppose that this reference
label is held fixed while the frame is boosted.
Under a boost of rapidity $a$, the corresponding
reference tangent is rescaled by $e^a$, so that
the scalar evaluated at label $s$ in the transformed
frame coincides with the scalar evaluated at label
$e^as$ in the original frame.

The infinitesimal boost action on such a dressed scalar
field observable is therefore generated by the differential operator
along the null generator $s\partial_s$. A derivative along the
null generator or a shear component carries an additional
factor of $e^a$, corresponding to boost weight one,
and its infinitesimal transformation is consequently
generated by $1+s\partial_s$. More generally, for
a quantity $\mathcal O_w(s)$ of boost weight $w$
whose insertion is defined using the
transformed frame, the corresponding action takes
the form
\begin{equation}
 \mathcal O_w(s)\longmapsto
 e^{wa}\mathcal O_w(e^as),
 \qquad
 \delta_{\rm boost}\mathcal O_w
 =a(w+s\partial_s)\mathcal O_w.
\end{equation}
By contrast, an observable whose reference frame
is left unchanged under the relative boost can
commute with $K$. Thus, the boost transformation
of a dressed observable depends both on the
tensorial character of the field being measured
and on the prescription used to define its
spacetime insertion.

At the quantum level, the geometric positivity
of the corner area imposes an additional restriction
on representations of the boost algebra. Suppose
that a unitary operator $T_k$ were to implement
a spectral translation of the self-adjoint corner
boost charge $\widehat K$ by a nonzero amount
$\hbar k$, with $k\in\mathbb R$, so that
\begin{equation}
 [\widehat K,T_k]=\hbar kT_k
\end{equation}
holds in the sense of a spectral translation.
Unitarity would then imply
\begin{equation}
 T_k^*\widehat KT_k=\widehat K+\hbar kI,
\end{equation}
and therefore invariance of the spectrum of
$\widehat K$ under translation by $\hbar k$.
Such an invariance is incompatible with a nonempty
spectrum bounded from below, since repeated
translations in the two opposite directions
would produce arbitrarily negative spectral values.

A concrete realization of the resulting restriction
is provided by the representation with positive area spectrum
on $L^2(\mathbb R_+,\dd K)$, where $\widehat K$
acts by multiplication by the positive coordinate in
the spectral representation $K$. For $k>0$, the operator shifting the area charge upwards
can be represented by the isometry
\begin{equation}
 (T_k\psi)(K)
 =\mathbf1_{K>\hbar k}\psi(K-\hbar k),
 \qquad
 T_k^*T_k=I,
 \qquad
 T_kT_k^*=\mathbf1_{K>\hbar k}.
\end{equation}
Although this operator increases the corner
boost charge by the prescribed amount, its range
excludes states supported in the interval
$0<K<\hbar k$, preventing it from being unitary
on the entire positive-area Hilbert space.
The adjoint operator shifting the area charge downwards correspondingly
annihilates the part of a state supported below
the translation threshold.

A self-adjoint generator of spectral transformations
that is compatible with strict positivity of the
area is instead provided by the dilation operator
\begin{equation}
 D=i\hbar(K\partial_K+1/2),
 \qquad
 [D,\widehat K]=i\hbar\widehat K.
\end{equation}
Its self-adjoint realization can be understood by
introducing the logarithmic coordinate in the spectral representation
$x=\log(K/K_0)$, where $K_0>0$ is a fixed reference
value with the same dimensions as $K$. The
unitary map from $L^2(\mathbb R_+,\dd K)$ to
$L^2(\mathbb R,\dd x)$ is given by
\begin{equation}
 \psi(K)\longmapsto
 \widetilde\psi(x)=\sqrt K\,\psi(K),
 \qquad K=K_0e^x,
\end{equation}
under which the dilation generator becomes the
ordinary self-adjoint derivative operator
$i\hbar\partial_x$ on the real line. Its unitary
flow consequently rescales positive spectral
values of $K$, rather than translating them
through the boundary at $K=0$.

These examples distinguish the quantum corner
algebra associated with positive geometric area
from the regular Weyl algebra of a canonical pair
whose momentum has an unrestricted real spectrum.
Although the classical corner symplectic structure
pairs the area with a relative boost
angle, positivity of the area obstructs the
direct realization of this pairing as an
unrestricted unitary translation algebra.

The preceding constructions therefore identify
several logically distinct requirements in the
quantization of a finite gravitational region:
the existence of a reduced symplectic structure,
the construction of dressed operators with
appropriate domains, and the spectral properties
of the projections associated with geometric
restrictions. In particular, neither the
existence of a positive self-adjoint clock nor
the presence of a canonical pairing of the area and relative boost angle
is sufficient to establish finite-dimensionality
of an allowed quantum sector.

With these distinctions in place, we now turn
to the vacuum black-hole saddle, where the
geometric restriction defined by the gravitational clock
and the Einstein corner charge provide the
starting point for a Lorentzian statistical
construction. Restricting the following calculation
to vacuum gravity allows the Lorentzian trace
and its one-loop normalization to be analyzed
separately from the quantization of the full
Einstein--sigma-model theory, while the additional
spectral assumptions and the obstructions arising
in the matter sector will be discussed subsequently.

\section{Black-hole entropy from higher-dimensional null cones}
\label{sec:bhentropy}

In the preceding sections, we have constructed geometric
observables that characterize the size of a finite spacetime
region, identified their dependence on the gravitational and matter
data on the null hypersurface, and derived the symplectic pairing
between the area of a spacelike corner and the relative boost
of its normal frames. We now investigate how these ingredients
can be used to assign a statistical entropy to a black hole.
The central question is whether a geometric restriction on
the size of its interior selects a finite number of independent
quantum states, and how the statistical weights of these states
are determined by the gravitational action.

Following the Lorentzian approach developed in
Ref.~\cite{Chandrasekaran2026}, we formulate this question in terms
of data on a finite null hypersurface, rather
than beginning with a thermal ensemble defined by the
Hamiltonian of a stationary exterior. The construction involves
two distinct geometric quantities: the gravitational clock, which
restricts the admissible field configurations through
the focusing constraint, and the corner area, which generates
relative boosts of the normal frames and thereby determines
the weight appearing in the Lorentzian trace.
Although these quantities are related by the Raychaudhuri
equation, they play different roles in the resulting
quantum theory.

Throughout this section, we restrict the entropy calculation
to vacuum Einstein gravity with vanishing cosmological
constant in $D=m+2\geq4$ spacetime dimensions, so that the
scalar fields introduced in Sec.~\ref{letter:geometry} are
not included among the quantum fluctuations considered below.
We use $m$ for the dimension of the spacelike cuts, reserving
$n$ for the replica number that will be introduced subsequently,
and adopt units in which $c=k_B=1$. The gravitational coupling
in $D$ dimensions is denoted by $G_D$, and we define the Planck
length and dimensionless corner area by
\begin{equation}
 \ell_P^m=G_D\hbar,\qquad
 s=\frac{A}{4\ell_P^m}.
\end{equation}
Our semiclassical calculation concerns a large, neutral,
spherically symmetric black hole in equilibrium, with a
regular freely falling preparation and a cap whose dimensionless geometry is held fixed in the large-area limit.
While the geometric restriction and corner construction apply
more generally, the logarithmic corrections derived below
refer specifically to the one-loop expansion about this
stationary saddle.

\subsection{The gravitational clock and the Lorentzian trace}
\label{sec:bhstate}

\medskip
\noindent\textit{A geometric restriction on the black-hole
interior.---}
To formulate an entropy that counts states associated with
the interior of a black hole, we first need a geometric
criterion that identifies its boundary without requiring a
specification of the entire exterior spacetime. The event
horizon is not suitable for this purpose, since its location
depends on the global causal structure and can change when
the same interior data are matched to different exterior
developments. We instead consider a closed spacelike
codimension-two surface $S$ that is marginally outer trapped,
so that its two future-directed null expansions satisfy
\begin{equation}
 \left.\theta_l\right|_S=0,\qquad
 \left.\theta_k\right|_S<0,
\end{equation}
where $l$ and $k$ are, respectively, the outgoing and ingoing
null normals, normalized by $k\cdot l=-1$. These conditions
provide a local characterization of the surface using only
the intrinsic geometry and null expansions at $S$.

The region of interest is bounded by the inward null
hypersurface generated from $S$, which we truncate by a
spacelike cap before its generators reach a caustic or a
curvature singularity. As in the preceding null-cone
construction, the affine parameter is normalized at the
intersection of the null hypersurface with the cap, and its
orientation is chosen so that the generators are followed
from the cap towards $S$. The change of this normalized
affine parameter defines a gravitational clock along each
generator, while a suitable angular average of these readings
provides a collective measure of the size of the region.

For general expanding vacuum null initial data, let $y^A$
label the null generators and write the induced metric on
their spacelike cuts as $q_{AB}=r^2h_{AB}$, where the conformal
metric $h_{AB}$ has fixed area measure
$\dd\mu_0=\dd\Omega_m$. Denoting the local areal radius on the
corner by $R(y)$, we introduce the dimensionless areal coordinate
$v=r/R(y)$ and place the initial cap and the final corner at
$v=\epsilon$ and $v=1$, respectively, with $0<\epsilon<1$.
The total area of the corner is consequently
\begin{equation}
 A=\int_S R(y)^m\dd\mu_0,
 \qquad
 \int_S\dd\mu_0=\Omega_m,
\end{equation}
where $\Omega_m$ denotes the volume of the unit $m$-sphere.

The exact solution of the Raychaudhuri constraint derived in
Sec.~\ref{letter:geometry} determines the affine interval
between the cap and the corner in terms of the conformal metric
on the null hypersurface. Specializing \eqref{cl:clock} to vacuum
gravity, and using the weighted angular average introduced
in \eqref{cl:areabound}, we obtain
\begin{equation}
 \begin{aligned}
 \Xi_y(v)
 &=\frac1{4m}\int_\epsilon^v
 t\,\tr[(h^{-1}\partial_t h)^2]\dd t,\\
 u_*(y)
 &=R(y)\int_\epsilon^1e^{\Xi_y(v)}\dd v,\\
 U
 &=\frac{\int_S R^{m-1}u_*\dd\mu_0}
 {\int_S R^{m-1}\dd\mu_0}
 \geq(1-\epsilon)(A/\Omega_m)^{1/m}.
 \end{aligned}
 \label{bh:clock-vacuum}
\end{equation}
Here $\Xi_y(v)$ is the accumulated gravitational focusing
along the generator labeled by $y$, $u_*(y)$ is the normalized
affine interval from the cap to the corner, and $U$ is the
corresponding averaged clock reading.

The significance of this construction is that a restriction
on $U$ constrains both the size of the corner and the
gravitational radiation propagating along the null hypersurface.
Indeed, for a prescribed corner geometry, shear can only
increase the affine interval required for a generator to
reach its local areal radius at the final cut, whereas a redistribution of the
area density among the generators is constrained by the
angular H\"older estimate. The weight $R^{m-1}$ in
\eqref{bh:clock-vacuum} is the minimal power-law weight that
provides the sharp area bound for general data on
a single null hypersurface, reducing to the weight $R$ in four
spacetime dimensions.

Consequently, a prescribed maximum clock reading $L$ imposes
the geometric restriction
\begin{equation}
 U\leq L
 \quad\Longrightarrow\quad
 A\leq\Omega_m
 \left(\frac{L}{1-\epsilon}\right)^m.
\end{equation}
This restriction is defined entirely by the null
geometry and therefore does not require the introduction
of an asymptotic time coordinate or an energy measured by
an observer at infinity.

To identify the equilibrium configuration about which we
will subsequently expand, consider the Schwarzschild--Tangherlini
solution in an ingoing null coordinate chart \cite{Tangherlini1963},
\begin{equation}
 \begin{aligned}
 \dd s_g^2
 &=-f(r)\dd w^2+2\dd w\dd r+r^2\dd\Omega_m^2,
 \qquad
 f(r)=1-(b/r)^{m-1},\\
 A_b&=\Omega_m b^m,\qquad
 M_0=\frac{m\Omega_m b^{m-1}}{16\pi G_D},
 \qquad
 \kappa_H=\frac{m-1}{2b},
 \end{aligned}
 \label{bh:static-saddle}
\end{equation}
where $w$ is the advanced null coordinate, $b$ is the horizon
radius, $A_b$ is the corresponding horizon area, $M_0$ is
the classical mass, and $\kappa_H$ is the surface gravity
associated with the asymptotically normalized stationary
Killing field. The volume of the unit sphere is
\begin{equation}
 \Omega_m=\frac{2\pi^{(m+1)/2}}
 {\Gamma((m+1)/2)}.
\end{equation}
Choosing the normalized null normals
\begin{equation}
 k=-\partial_r,\qquad
 l=\partial_w+\frac{f(r)}2\partial_r,
 \qquad k\cdot l=-1,
\end{equation}
their expansions are
\begin{equation}
 \theta_k=-\frac mr,\qquad
 \theta_l=\frac{mf(r)}{2r}.
\end{equation}
The cut at $r=b$ is therefore marginally outer trapped,
and the invariant identity
\begin{equation}
 (\nabla r)^2
 =-\frac{2r^2}{m^2}\theta_k\theta_l
 =f(r)
\end{equation}
shows that its identification is independent of the
relative normalization of the two null normals.

Although the outgoing expansion vanishes on the horizon,
the inward null congruence remains nondegenerate there.
Following this congruence in the reverse direction, from
the cap at $r=\epsilon b$ towards the horizon, gives the
expanding null hypersurface used in the definition of the clock.
Since the metric satisfies $\Gamma^a_{rr}=0$, the radial
coordinate itself is an affine parameter along these
generators, and the unit normalization of the initial radial derivative
gives
\begin{equation}
 U_{\rm eq}=(1-\epsilon)b.
\end{equation}
The equilibrium solution thus saturates the classical
inequality \eqref{bh:clock-vacuum}, as expected for a round
corner and a shear-free null congruence. In particular,
the clock entering the statistical construction measures
a normalized affine interval within the black-hole
geometry, rather than a coordinate-time interval
associated with the stationary exterior.

\medskip
\noindent\textit{The Hilbert space of a region of bounded size.---}
The classical inequality \eqref{bh:clock-vacuum} restricts
the admissible geometries, but does not by itself determine
the number of quantum states compatible with that restriction.
To formulate the corresponding quantum problem, let $\cH$
be a physical Hilbert-space representation of the reduced
vacuum algebra, without assuming at this stage that the
representation is finite dimensional or that its area
spectrum is discrete.

We suppose that this representation admits a positive
self-adjoint gravitational clock operator $\widehat U$ and a nonnegative
dimensionless area operator $\hat s$, which strongly
commute, in the sense that their spectral projections
commute. This assumption allows the restriction on the
clock to be imposed simultaneously with a spectral
restriction on the corner area. We additionally require
that the quantum clock satisfy the operator form of the
classical lower bound,
\begin{equation}
 \widehat U\geq
 (1-\epsilon)
 \left(\frac{4\ell_P^m\hat s}{\Omega_m}\right)^{1/m},
\end{equation}
where the inequality is understood in the sense of
quadratic forms.

One possible prescription for realizing this inequality
is suggested by the positive structure of the classical
expression \eqref{bh:clock-vacuum}. Suppose that the local
areal radii at the corner are represented by a strongly commuting
family of positive operators $\widehat R(y)$, with
\begin{equation}
 \widehat A=\int_S\widehat R(y)^m\dd\mu_0,
 \qquad
 \widehat{\mathsf a}
 =\int_S\widehat R(y)^{m-1}\dd\mu_0.
\end{equation}
On the positive spectral support of $\widehat{\mathsf a}$,
define the operators formed from the local areal radii
\begin{equation}
 B_y=\widehat R(y)^{m/2}
 \widehat{\mathsf a}^{-1/2}.
\end{equation}
The natural symmetric ordering of the focusing exponential
then suggests defining the clock through the positive
quadratic form
\begin{equation}
 \mathfrak q_U[\psi]
 =\int_S\dd\mu_0\int_\epsilon^1\dd v\,
 \left\|e^{\widehat\Xi_y(v)/2}B_y\psi\right\|^2,
\end{equation}
where $\widehat\Xi_y(v)$ denotes a nonnegative operator
representing the focusing integral along the generator.

Provided that this form is densely defined and closed,
it determines a positive self-adjoint operator
$\widehat U$ by the representation theorem for closed positive forms \cite{Kato1995}. Moreover, the nonnegativity of the focusing
operators implies
\begin{equation}
 \mathfrak q_U[\psi]
 \geq(1-\epsilon)\int_S\|B_y\psi\|^2\dd\mu_0,
\end{equation}
and the H\"older inequality in the joint area representation
then gives the required lower bound on the clock.
The existence of a suitable common form domain, the
nonnegativity of the renormalized focusing operators, and
the strong commutation of the resulting clock with the
total area are separate requirements that do not follow
merely from writing down a formally positive exponential.
We retain these requirements as assumptions of the
quantum construction, whose status is discussed further
in Sec.~\ref{sec:bhdiscussion}; see also the analyses of continuum focusing and clock renormalization in
Refs.~\cite{Mogni2026,Silva2026}.

Under these assumptions, the restriction to clock readings
not exceeding $L$ selects the closed subspace
$\cH_L=P_L\cH$, where
\begin{equation}
 P_L=\mathbf1_{[0,L]}(\widehat U),\qquad
 0\leq\hat s|_{P_L\cH}\leq s_*(L),\qquad
 s_*(L)=\frac{\Omega_m}{4\ell_P^m}
 \left(\frac{L}{1-\epsilon}\right)^m.
 \label{bh:clock-projection}
\end{equation}
For the semiclassical preparations considered below, we
choose the cutoff so that the stationary configuration
lies within the allowed range of clock readings, with
$U_{\rm eq}<L$.

The geometric restriction thus confines the area spectrum
of the allowed subspace to a bounded interval, but neither
this confinement nor the existence of the spectral
projection establishes that $\cH_L$ contains only finitely
many independent states. As the matter examples discussed
previously demonstrate, bounded geometric observables can
remain compatible with infinitely many orthogonal states.
To investigate whether this occurs in the present vacuum
construction, we must specify how the selected states
enter the amplitudes obtained by joining gravitational
regions across their boundaries.

\medskip
\noindent\textit{Gluing to the reflected geometry and the corner boost.---}
Consider the amplitude associated with a portion of the
black-hole interior bounded by the spacelike cap, the null
hypersurface, and the marginally trapped corner $S$.
We join this region to an orientation-reversed copy along the cap,
so that the propagation from the corner to the cap is
paired with its adjoint. Before closing the remaining
cut at $S$, the two copies carry independent normal
frames whose relative orientation is part of the
gravitational corner data.

As established in Sec.~\ref{letter:phase} and
Appendix~\ref{app:boundary}, the transformations of an
oriented and time-oriented normal frame belong to the
connected Lorentz boost group $SO^+(1,1)$, independently
of the dimension of the spacelike corner. The Einstein
corner symplectic structure pairs the relative boost angle
$\Gamma$ with the area density divided by $8\pi G_D$
\cite{CarlipTeitelboim1995},
so that the generator of a uniform relative boost is
\begin{equation}
 K_S=\frac{A}{8\pi G_D}.
\end{equation}
In the quantum representation, the corresponding
one-parameter unitary group and its analytic continuation
are therefore
\begin{equation}
 K_S=\frac{A}{8\pi G_D},\qquad
 B(\eta)=\exp(i\eta\hat s/(2\pi)),\qquad
 B(2\pi i)=e^{-\hat s},
 \label{bh:boost-weight}
\end{equation}
where $\eta$ is the relative boost angle and the relation
$K_S/\hbar=s/(2\pi)$ follows directly from the definition
of the dimensionless area.

When the two branches are joined, integration over their
common real normal frame boost parameter imposes equality
of the conjugate boost momenta, and hence equality of
the area labels carried by the two copies. The relative
orientation of the normal frames, however, remains available
for specifying the amplitude obtained by reflection. Continuing the relative boost angle by an imaginary half-turn on each branch produces a total imaginary boost of
$2\pi i$ around the corner, yielding precisely the
factor $e^{-\hat s}$ in \eqref{bh:boost-weight}.

The essential point is that this factor originates
from the Einstein corner charge rather than from
thermal evolution generated by the Hamiltonian of
the stationary exterior. Its construction requires
an analytic continuation of the relative boost, but
does not require an independent Wick rotation of
the entire black-hole spacetime.

To implement this prescription in the Hilbert-space
description, let $T$ denote the propagation from the
corner to the cap, assumed to act isometrically on
the prepared states. Including the imaginary half-turn
and the restriction on the gravitational clock, we define
the preparation map
\begin{equation}
 W_L=T e^{-\hat s/2}P_L.
\end{equation}
The map $W_L$ incorporates the geometric restriction
and the corner contribution before the state is propagated
to the cap, while reflection pairs $T$ with its adjoint.
The resulting prescription is an additional quantum
input, which is more restrictive than the classical
matching conditions of Appendix~\ref{app:boundary}. The reconstruction of algebras and Hilbert spaces from gluing properties of Euclidean gravitational path integrals is studied in Ref.~\cite{ColafranceschiDongMarolfWang2024}. The Lorentzian composition condition used here is an additional requirement on the present representation, not a consequence of that Euclidean construction.

It is useful at this point to distinguish the composition
of open amplitudes from the trace of an amplitude glued
to its reflected copy. For normalizable incoming and outgoing vectors,
inserting a complete orthonormal basis on an intermediate
cut produces an absolutely convergent composition sum
by the Cauchy--Schwarz inequality, even when the
intermediate Hilbert space is infinite dimensional.
Closing the cut in the reflected geometry, by contrast, requires summing
the squared preparation amplitudes over all independent
states admitted by the clock.

More precisely, if $\{e_i\}$ is an orthonormal basis
of $\cH_L$, the doubled preparation is formally represented
by
\begin{equation}
 |\Psi_L\rangle
 =\sum_i W_Le_i\otimes\overline{e_i},
\end{equation}
where the second factor belongs to the conjugate Hilbert
space associated with the boundary of the reflected region. This sum
defines a vector in the Hilbert tensor product precisely
when $W_L$ is a Hilbert--Schmidt operator, since its
squared norm is given by the sum of
$\|W_Le_i\|^2$ over the complete basis.

Using the isometry of $T$, together with
the strong commutation of the clock and area operators,
the corresponding Lorentzian trace is
\begin{equation}
 \begin{aligned}
 Z(L)&=\|W_L\|_2^2
 =\Tr(P_Le^{-\hat s}),\\
 e^{-s_*}\operatorname{rank}P_L
 &\leq Z(L)\leq\operatorname{rank}P_L.
 \end{aligned}
 \label{bh:reflected-trace}
\end{equation}
Before establishing finiteness, the trace and the
Hilbert--Schmidt norm in this expression are understood
as extended nonnegative quantities.

The lower estimate follows from the uniform area bound
on $\cH_L$, which prevents the statistical weight of
any allowed state from becoming arbitrarily small at
fixed $L$. Consequently, finiteness of the norm of the
reflected state implies that the allowed subspace has finite
dimension. This conclusion would not follow for a
general compact preparation operator whose singular
values could approach zero sufficiently rapidly, since
such an operator can be Hilbert--Schmidt on an
infinite-dimensional space. The role of the closed norm and the independent convergence requirement is also discussed in
Sec.~5 of Ref.~\cite{Mogni2026}.

The lower estimate can also be obtained without strong
commutation if $\langle\hat s\rangle\leq s_*$ holds
uniformly for normalized vectors in the selected
subspace, by applying Jensen's inequality to the
expectation value of $e^{-\hat s}$. For the spectral
analysis below, however, we retain strong commutation
and the sharper operator restriction
\eqref{bh:clock-projection}.

Thus, if finiteness of the amplitude obtained by reflection is
postulated independently, \eqref{bh:reflected-trace}
already establishes finite dimensionality. We next
examine a complementary consistency condition on the
construction of the Lorentzian trace, based on the response of
radiative observables to a relative boost of the
normal frames.

\medskip
\noindent\textit{Graviton correlators across the
corner.---}
The relative boost that produces the statistical
weight also acts nontrivially on observables whose
insertion points are defined using the normal
frames. To understand why this action is relevant to
the state-counting problem, consider two radiative
insertions situated on opposite sides of the corner of the
glued geometry. Keeping the left reference frame fixed while
boosting the right one changes the affine separation
between the insertion points, and a regular freely
falling preparation must reproduce the corresponding
change in their correlation (see Appendix~D.2 of Ref.~\cite{Chandrasekaran2026}).

We can evaluate this response locally without requiring
a perturbative description of the entire black-hole
interior. Introduce a freely falling null coordinate
$u$ near the corner, with $u=0$ at the joining surface,
and choose an orthonormal transverse frame parallel
transported along its generators. In the leading
locally flat approximation, let $\delta h_{AB}$ denote
a trace-free perturbation of the transverse metric,
so that the linearized shear is
\begin{equation}
 \sigma_{AB}(u,y)
 =\frac12\partial_u\delta h_{AB}(u,y).
\end{equation}
The shear provides a natural radiative observable
for this calculation because it measures the
propagating degrees of freedom on the null hypersurface that
enter the Raychaudhuri constraint.

In $D=m+2$ dimensions, the independent polarizations
are represented by symmetric trace-free tensors on
the $m$-dimensional transverse space. The identity operator on
this polarization space and its trace are
\begin{equation}
 \begin{aligned}
 {\cal P}_{AB,CD}
 &=\frac12(\delta_{AC}\delta_{BD}
 +\delta_{AD}\delta_{BC})
 -\frac1m\delta_{AB}\delta_{CD},\\
 \tr{\cal P}
 &=\frac{m(m+1)}2-1
 =\frac{D(D-3)}2.
 \end{aligned}
 \label{bh:polarizations}
\end{equation}
Choosing an orthonormal polarization basis
$e^I_{AB}$ satisfying
$\sum_Ie^I_{AB}e^I_{CD}={\cal P}_{AB,CD}$,
we write the metric perturbation as
\begin{equation}
 \delta h_{AB}
 =\sqrt{32\pi G_D}
 \sum_I e^I_{AB}\varphi_I,
\end{equation}
where the normalization is chosen so that each
$\varphi_I$ has the canonical free-field kinetic
term in the quadratic Einstein action.

Since fields restricted to a null hypersurface are
operator-valued distributions, the radiative insertions
must be smeared before their correlations are used
in the statistical argument. Let $F^{AB}(y)$ be a
real smooth tensor tangent to the cut with nonvanishing trace-free
part, and parallel transport it along the generators
throughout the local neighborhood of the corner.
The corresponding transversely smeared shear current
is defined by
\begin{equation}
 \sigma_F(u)
 =\int_S F^{AB}(y)\sigma_{AB}(u,y)\dd A.
\end{equation}
This smearing selects a radiative polarization profile
while avoiding products of unsmeared fields at
coincident transverse points.

To determine its leading two-point function, denote
by $\omega>0$ the null momentum conjugate to $u$,
and by $k_\perp$ the transverse momentum of the
corresponding canonically normalized field. The
positive-frequency mass-shell measure is
\begin{equation}
 \frac{\dd\omega\dd^m k_\perp}
 {4\pi\omega(2\pi)^m},
\end{equation}
and the derivatives along the null generators appearing in the
two shear insertions contribute a factor of
$\omega^2$. The transverse momentum integral
produces a transverse delta distribution, whose
contraction with the two smooth transverse smearing tensors
is finite. The effective null momentum
measure is consequently proportional to
$\omega\dd\omega$, independently of the transverse
dimension.

Denoting the freely falling leading Wightman function
by $W_F$ and its real part by $G_F$, we obtain
\begin{equation}
 \begin{aligned}
 W_F(u,u')
 &=c_F\lim_{\delta\downarrow0}
 \int_0^\infty
 \omega e^{-\delta\omega-i\omega(u-u')}\dd\omega,\\
 c_F
 &=2G_D\hbar
 \int_S F^{AB}{\cal P}_{AB,CD}F^{CD}\dd A,\\
 G_F(u,u')
 &=-\frac{c_F}{(u-u')^2},
 \qquad u\neq u'.
 \end{aligned}
 \label{bh:shear-current}
\end{equation}
The coefficient $c_F>0$ contains the normalization
and transverse polarization dependence of the
correlator, whereas its inverse-square singularity along
the null generator has the same form in every spacetime
dimension under consideration.

Now consider two insertions centered at the affine
locations $u=-a$ and $u=a$, where $a>0$ denotes
their distance from the corner of the glued geometry. Under a
relative boost of rapidity $\eta$, the right insertion
transforms according to
\begin{equation}
 \sigma_R(u)\longmapsto
 e^\eta\sigma_R(e^\eta u),
\end{equation}
with the prefactor $e^\eta$ arising from the
derivative along the null generator contained in the shear.
The left insertion is held fixed, so the normalized
change in the leading cross-correlation is
\begin{equation}
 \frac{G_{LR}(\eta)}{G_{LR}(0)}
 =\frac{e^\eta G_F(-a,e^\eta a)}
 {G_F(-a,a)}
 =\frac{4e^\eta}{(1+e^\eta)^2}.
 \label{bh:boost-response}
\end{equation}
This ratio is strictly smaller than unity for
nonzero real $\eta$, demonstrating that the
relative boost changes the correlation even
though the intrinsic corner area is unaffected
by the transformation. Since the polarization
normalization cancels from the ratio, the
leading response is independent of the number
of transverse dimensions.

For the subsequent Hilbert-space argument, it is
important to replace the formally unbounded shear
insertions by a bounded observable whose expectation
value retains this sensitivity to the boost.
Let $p_L$ and $p_R$ be real smooth smearing functions
of the affine parameter of width $\Delta u$, supported
near $-a$ and $a$, respectively, and write
\begin{equation}
 \sigma_F[p]=\int\dd u\,p(u)\sigma_F(u).
\end{equation}
The boost of the right insertion can equivalently
be incorporated into its smearing function,
$p_{R,\eta}(u)=p_R(e^{-\eta}u)$, with the
Jacobian accounting for the derivative weight
of the shear. For real source parameters $j_L$
and $j_R$, chosen so that the arguments of the
sine functions are dimensionless, define the
bounded two-sided observable
\begin{equation}
 O_\eta
 =\sin(j_L\sigma_F[p_L])
 \sin(j_R\sigma_F[p_{R,\eta}]),
 \qquad \|O_\eta\|\leq1.
\end{equation}
The original two-point function is recovered by
differentiating its expectation value with respect
to the two sources at vanishing source strength.

In the leading freely falling Gaussian state,
the expectation value of this bounded observable
is
\begin{equation}
 \langle O_\eta\rangle_0
 =\exp\left[
 -\frac12(j_L^2G_{LL}+j_R^2G_{RR})
 \right]\sinh(j_Lj_RG_{LR,\eta}),
\end{equation}
where $G_{LL}$ and $G_{RR}$ denote the smeared
self-correlations, and $G_{LR,\eta}$ is the
cross-correlation after the relative boost.
At leading order, the self-correlations are
unchanged by the corresponding affine rescaling,
while the cross-correlation retains the
dependence exhibited in \eqref{bh:boost-response}.
For sufficiently narrow, disjoint smearing functions of
the affine parameter and an appropriate choice of the source
parameters, the freely falling expectation value
therefore satisfies
\begin{equation}
 \Delta_\eta
 =\langle O_\eta-O_0\rangle_0\neq0.
\end{equation}

The approximations entering this calculation are
controlled by the semiclassical hierarchy
\begin{equation}
 \ell_P\ll\Delta u\ll a\ll b,
\end{equation}
where $b$ also sets the order of the local curvature
radius near the horizon. The widths of the smearing functions are
therefore large compared with the Planck length,
small compared with their separation, and localized
within a neighborhood in which curvature corrections
to the freely falling correlator are small.
The transverse smearing profiles and the geometry
of the cap are held fixed in dimensionless units
as the black-hole radius is increased.

The smeared positive-frequency estimates in
Appendix~\ref{app:bhfocusing} further relate the
suppression of this boost response to an excitation
of the shear polarization common to the two
insertions. Under the regularity and semiclassical
control conditions stated there, the state prepared
without an intermediate cut reproduces a nonzero response without
the additional shear excitation that would be
required to suppress it. This provides a local
consistency test for the quantum gluing
prescription, rather than a construction of the
full nonperturbative Hilbert-space representation.

\medskip
\noindent\textit{Finite dimensionality from invariance
under gluing.---}
We now compare the geometric response of the
radiative correlator with the action of relative
boosts in the allowed Hilbert space. The
central observation is that if infinitely many
orthogonal states were admitted within a bounded
area interval, then infinitely many of them could
be supported in a sufficiently narrow spectral
interval on which the relative boost acts
approximately as a common phase. A common phase
cannot produce the nontrivial change of a bounded
two-sided observable established in the local
calculation.

To make this comparison precise, we first specify
a preparation concentrated near the stationary
corner area without excluding any spectral values
within the allowed range. Let
$g_b(s)$ be a strictly positive continuous
function on $[0,s_*]$, bounded above by unity
and peaked near
\begin{equation}
 s_b=\frac{\Omega_m b^m}{4\ell_P^m}.
\end{equation}
For example, one may take
\begin{equation}
 g_b(s)=
 \exp\left[-\frac{(s-s_b)^2}{2\sigma_s^2}\right],
\end{equation}
where $\sigma_s>0$ specifies the width
of the area window. Including this window, define
\begin{equation}
 C_{L,b}=W_Lg_b(\hat s)^{1/2}.
\end{equation}
The corresponding positive weight in the preparation
on the allowed subspace is
\begin{equation}
 C_{L,b}^\dagger C_{L,b}
 =P_Le^{-\hat s}g_b(\hat s)P_L,
\end{equation}
which satisfies
\begin{equation}
 c_*P_L\leq C_{L,b}^\dagger C_{L,b}\leq P_L,
 \qquad
 c_*=\min_{0\leq s\leq s_*}e^{-s}g_b(s)>0.
\end{equation}
The strict positivity of the area window is
essential for the argument, since it ensures that
no state admitted by the geometric restriction
is assigned zero or arbitrarily small weight in
the preparation at fixed $L$ and fixed $b$.

Before taking the full trace, choose a finite
orthonormal set $\{e_i\}$ in $\cH_L$ and denote
the corresponding finite-rank projection by
\begin{equation}
 P=\sum_i|e_i\rangle\langle e_i|.
\end{equation}
Summing over only these states on the intermediate cut
gives the normalized doubled vector
\begin{equation}
 |\Psi_P\rangle
 =\frac{
 \sum_i C_{L,b}e_i\otimes\overline{e_i}
 }{
 \sqrt{\Tr(PC_{L,b}^\dagger C_{L,b}P)}
 }.
\end{equation}
Under the identification of the reflected copy
with the conjugate Hilbert space, the corresponding
density operator on the reference copy is
represented by
\begin{equation}
 \rho_P
 =\frac{PC_{L,b}^\dagger C_{L,b}P}
 {\Tr(PC_{L,b}^\dagger C_{L,b}P)}.
\end{equation}
The action of the relative boost on this copy is
determined entirely by the spectral phases
$e^{i\eta s/(2\pi)}$ associated with the area
operator.

Suppose that the area distribution of $\rho_P$
is concentrated near some value $s_0$. Replacing
the relative boost by the constant phase
$e^{i\eta s_0/(2\pi)}$ leaves the expectation
value of every two-sided observable unchanged,
while the departure from this constant phase
is controlled by the dispersion of the area
distribution. In particular, using
$|e^{ix}-1|\leq|x|$ and the Cauchy--Schwarz
inequality, the response of a bounded observable
with norm at most one satisfies
\begin{equation}
 |\langle O_\eta-O_0\rangle_P|
 \leq\frac{|\eta|}{\pi}
 \sqrt{\Tr\bigl(\rho_P(\hat s-s_0)^2\bigr)}.
\end{equation}
Thus a sufficiently narrow area distribution
forces the relative boost response to become
small, independently of the detailed form of
the radiative observable.

Assume now, for contradiction, that the separable
Hilbert space $\cH_L$ is infinite dimensional.
Since its area spectrum is contained in the
bounded interval $[0,s_*]$, partitioning this
interval into finitely many subintervals of
width at most $\delta s$ implies that at least
one of them, denoted by $I$, has an
infinite-dimensional spectral subspace.
Choose an orthonormal basis adapted to the
decomposition into this spectral subspace and
its orthogonal complement.

The basis can then be grouped into finite
blocks such that every block contains at least
$r$ vectors and at most one vector belonging
to the complementary spectral subspace,
where $r\geq2$ is an arbitrarily large integer
specifying the block size. The infinite number
of available basis vectors in $I$ makes such
a grouping possible, while the union of all
blocks still exhausts the complete basis of
$\cH_L$.

For a finite union of these blocks, let $P$
denote the corresponding projection onto the states included in the partial sum and
choose $s_0\in I$. The relative contribution
of the complementary vectors to the normalized
preparation is bounded by $1/(rc_*)$, because
each state carries a weight between $c_*$ and
one. Consequently,
\begin{equation}
 \begin{aligned}
 |\langle O_\eta-O_0\rangle_P|
 &\leq\frac{|\eta|}{\pi}
 \sqrt{\Tr\bigl(\rho_P(\hat s-s_0)^2\bigr)},\\
 \Tr\bigl(\rho_P(\hat s-s_0)^2\bigr)
 &\leq(\delta s)^2+\frac{s_*^2}{r c_*}.
 \end{aligned}
 \label{bh:boost-spectral}
\end{equation}
The first term in the second inequality controls
the contribution of the states within the narrow
spectral interval, while the second controls
the contribution of the complementary states.

For fixed nonzero rapidity $\eta$, the right-hand
side of \eqref{bh:boost-spectral} can be made
arbitrarily small by choosing the interval
sufficiently narrow and the block size sufficiently
large. Nevertheless, every orthonormal basis
vector belongs to one of the blocks, so completing
this sequence of partial sums still inserts the
identity on the entire allowed
Hilbert space.

The physical requirement on the gluing
prescription is that closing an intermediate
cut in this way reproduce the amplitude
obtained directly on the geometry without an intermediate cut, with
the external preparation and radiative
insertions held fixed. This is a requirement
of invariance under gluing across an intermediate cut and
of the completeness prescription used in
composing the gravitational amplitudes.
In particular, the amplitude should not depend
on a preferred ordering or regulator of the
intermediate basis.

To formulate the contradiction directly at the
level of unnormalized amplitudes, choose the
sign of the radiative sources so that the
nonzero response of the regular state prepared
without an intermediate cut is positive, and let $\delta_0>0$
be a constant strictly smaller than that
response. Introduce the bounded insertion
\begin{equation}
 X_\eta=O_\eta-O_0-\delta_0 I.
\end{equation}
The state prepared without an intermediate cut then gives a strictly
positive amplitude obtained by reflection with this
insertion. On the other hand, by choosing
$\delta s$ and $r$ appropriately in
\eqref{bh:boost-spectral}, every finite union
of the blocks satisfies
\begin{equation}
 \begin{aligned}
 Z_P[X_\eta]
 ={}&\Tr(PC_{L,b}^\dagger C_{L,b}P)\\
 &\times
 \bigl(\langle O_\eta-O_0\rangle_P-\delta_0\bigr)
 \leq0.
 \end{aligned}
\end{equation}
Since the partial sums include every state
as the intermediate cut is completed, they
cannot reproduce a strictly positive amplitude computed
without an intermediate cut under the stated convergence prescription (see Sec.~5 of Ref.~\cite{Mogni2026}).

The assumption of an infinite-dimensional
allowed subspace is therefore incompatible
with the simultaneous requirements of bounded
area, uniformly positive weight in the preparation,
a nonvanishing freely falling boost response,
and gluing to the reflected geometry independent of the intermediate cut. Under
these assumptions, the higher-dimensional
extension of the spectral argument of
Ref.~\cite{Chandrasekaran2026} yields
\begin{equation}
 \dim\cH_L=\operatorname{rank}P_L<\infty.
\end{equation}
In particular, the area operator restricted
to $\cH_L$ has a discrete spectrum with
finite multiplicities.

The scope of this conclusion should be
distinguished from that of the classical
focusing inequality. The latter establishes
the boundedness of the area within the
geometrically allowed subspace, whereas the
finite-dimensionality argument additionally
requires a physical representation and a
prescription for gluing to the reflected geometry satisfying the
stated regularity and convergence conditions.
Reproducing the normalized response along
only one preferred sequence of regulators
would not be sufficient for the argument,
and the local shear calculation does not
independently construct the required
continuum representation.

\medskip
\noindent\textit{The density matrix and its
entropy.---}
Having identified the conditions under which the
geometric restriction selects a finite-dimensional
quantum sector, we can return to the preparation without the auxiliary area window.
The propagation to the cap cancels against
its adjoint, leaving the statistical weight
determined by the Einstein corner boost and
the spectral restriction imposed by the
gravitational clock.

On a nonempty allowed subspace $\cH_L$, the
density matrix defined by the Lorentzian trace and its von Neumann
entropy are consequently
\begin{equation}
 \begin{aligned}
 \rho_L&=\frac{P_Le^{-\hat s}}{Z(L)},\\
 S_L&=-\Tr(\rho_L\log\rho_L)
 =\langle s\rangle_L+\log Z(L),
 \end{aligned}
 \label{en:projectedstate}
\end{equation}
where the expectation value of the dimensionless
area is
\begin{equation}
 \langle s\rangle_L=\Tr(\rho_L\hat s).
\end{equation}
The entropy therefore separates into a term
proportional to the expectation value of the
corner area and a contribution from the
value of the Lorentzian trace.

This decomposition already identifies the
coefficient of the area term directly from the
Einstein symplectic normalization, since
\begin{equation}
 \langle s\rangle_L
 =\frac{\langle A\rangle_L}{4G_D\hbar}.
\end{equation}
It does not, however, establish that this term
is the complete leading entropy, because the
growth of the normalization $Z(L)$ with the
black-hole area has not yet been determined.
To obtain the entropy of the stationary
black-hole saddle, we must therefore examine
how the density of admissible states is
related to their corner boost factors.

Since the clock and area operators strongly
commute, we may choose a joint orthonormal
eigenbasis on the finite-dimensional allowed
subspace and denote the corresponding spectral
values by $u_i$ and $s_i$. Each independent
state is counted separately, including states
that share the same area and clock eigenvalues.
The counting measure of the allowed states
and its statistically weighted counterpart
are defined by
\begin{equation}
 \begin{aligned}
 \dd N_L(s)
 &=\sum_{u_i\leq L}\delta_{s_i}(\dd s),\\
 \dd\mu_L(s)&=e^{-s}\dd N_L(s),\\
 Z(L)&=\int_0^{s_*}\dd\mu_L(s),
 \end{aligned}
 \label{bh:counting-measure}
\end{equation}
where $\delta_{s_i}$ denotes the point measure
supported at the area eigenvalue $s_i$.
The measure $\dd N_L$ counts independent
quantum states admitted by the geometric
restriction, whereas $\dd\mu_L$ incorporates
the relative statistical weight assigned to
each state by the corner of the glued geometry.

The distinction between these two measures
is particularly transparent when the area
is fixed exactly. If an area eigenvalue
$s_0$ has multiplicity $d_0$ within the
allowed subspace, the contribution of
that eigenspace to the Lorentzian trace is
\begin{equation}
 Z_{s_0}=d_0e^{-s_0}.
\end{equation}
Since the factor from the imaginary corner boost is constant on the
eigenspace, the normalized state obtained
by conditioning on this area is maximally
mixed,
\begin{equation}
 \rho_{s_0}=\frac{1}{d_0}P_{s_0},
 \qquad
 S_{s_0}=\log d_0
 =s_0+\log Z_{s_0},
\end{equation}
where $P_{s_0}$ denotes the projection onto
the allowed states of area $s_0$.

The Einstein corner charge thus fixes the
relative statistical weights of the states,
but does not by itself determine their
multiplicities. In particular, obtaining
the Bekenstein--Hawking entropy \cite{Bekenstein1973,Hawking1975} at leading
order requires establishing that the
remaining normalization contributes only
subleading terms in the large-area limit.

We now address this question by evaluating
the fixed-area replica trace about the
Schwarzschild--Tangherlini saddle. This
calculation will determine the semiclassical
behavior of the weighted counting measure
and, in particular, the logarithmic
contribution to the entropy arising from
the one-loop gravitational fluctuations.

\subsection{The Lorentzian replica trick at fixed area and logarithmic corrections}
\label{sec:bhreplica}

The density matrix defined by the Lorentzian trace constructed in the preceding
subsection assigns to each admissible quantum state of
dimensionless area $s_i$ the weight $e^{-s_i}$, with the
geometric restriction on the gravitational clock determining which
states enter the trace. Although the Einstein corner charge
thereby fixes the relative statistical weights exactly,
the entropy \eqref{en:projectedstate} also depends on the
normalization $Z(L)$, whose growth with the maximum clock
reading cannot be determined from the corner algebra alone.
To evaluate this contribution, we now resolve the trace
according to the area of the common corner and compute
its semiclassical density by means of the Lorentzian
replica construction.

Throughout this calculation, we consider the stationary
Schwarzschild--Tangherlini saddle introduced in
\eqref{bh:static-saddle}, with the sources for gravitational
radiation set to zero and the dimensionless geometry of the cap
held fixed as the horizon radius is increased. Our objective
is to determine the logarithmic dependence of the weighted
counting measure $\dd\mu_L(s)$ defined in
\eqref{bh:counting-measure}, from which the corresponding
distribution of area eigenvalues and the normalization
of the state defined by the trace can subsequently be inferred.

\medskip
\noindent\textit{Resolving the Lorentzian trace by area.---}
Since the spectrum of the area operator need not be
continuous, we begin by preparing a state with an area filter
that probes the counting measure without requiring any
assumption about the spacing of its individual eigenvalues.
Let $s_0>0$ denote the central value of dimensionless area in
the window, and choose a Gaussian filter
\begin{equation}
 f_{s_0}(s)
 =\exp\left[-\frac{(s-s_0)^2}{2\sigma_0^2}\right],
 \qquad
 \sigma_0^2=\lambda s_0,
\end{equation}
where $\lambda>0$ is a fixed dimensionless parameter.
The corresponding width $\sigma_0$ grows with the area
while its fractional width $\sigma_0/s_0$ vanishes in
the large-area limit, allowing the preparation to probe
a macroscopically well-defined geometry without resolving
individual area eigenvalues.

Including this filter in the preparation
constructed in Sec.~\ref{sec:bhstate}, we obtain the
unnormalized density operator
\begin{equation}
 C_{s_0}
 =P_Le^{-\hat s}f_{s_0}(\hat s),
\end{equation}
whose trace gives the contribution of the chosen area
window to the amplitude obtained by reflection. The associated
normalized state is $\rho_{s_0}=C_{s_0}/\Tr C_{s_0}$,
and its entropy can be calculated by comparing two
different ways of joining $n$ copies of the preparation.

If the copies are closed separately, each carries an
independent sum over the admissible states, giving the
product $(\Tr C_{s_0})^n$. If they are instead joined
cyclically, the outgoing state of each copy is identified
with the incoming state of the next, so that a single
state label is carried through all $n$ copies. In
particular, the area is common to the cyclically joined
copies rather than being integrated independently on
each of them.

Using the strong commutation of the clock and area
operators, the cyclic trace can be written exactly
in terms of the weighted counting measure introduced
in \eqref{bh:counting-measure}. Completing the square
in the area-dependent exponential gives
\begin{equation}
 \begin{aligned}
 Z_{s_0,n}
 &=\Tr\bigl(P_Le^{-n\hat s}f_{s_0}(\hat s)^n\bigr)\\
 &=e^{-(n-1)s_0+(n-1)^2\sigma_0^2/(2n)}
 \int_0^{s_*}
 \exp\left[-\frac{n(s-s_n)^2}{2\sigma_0^2}\right]
 \dd\mu_L(s),\\
 s_n&=s_0-\frac{n-1}{n}\sigma_0^2,\\
 \int_0^\infty
 \frac{\dd s_0}{\sqrt{2\pi\lambda s_0}}
 f_{s_0}(s)&=1.
 \end{aligned}
 \label{bh:area-window}
\end{equation}
The shift from $s_0$ to $s_n$ reflects the additional
factor from the imaginary corner boost acquired by the common state as the
number of replicas is increased, while the effective
Gaussian width decreases to $\sigma_0/\sqrt n$.

The last identity in \eqref{bh:area-window} ensures
that the insertion of the area filter does not
discard any information about the original trace.
For $s>0$, it follows by substituting $s_0=x^2$ and
combining the resulting Gaussian integral with its
image under $x\mapsto s/x$, while the value at $s=0$
follows directly. Consequently, the full
Lorentzian trace can be recovered by integrating
over the centers of the area windows,
\begin{equation}
 Z(L)=\int_0^\infty
 \frac{\dd s_0}{\sqrt{2\pi\lambda s_0}}Z_{s_0,1}.
\end{equation}
This identity holds for the exact spectral measure
and therefore does not require the introduction of
a continuous approximation to the area spectrum.

For integer $n$, the two ways of joining the copies
determine the replica ratio $Z_{s_0,n}/Z_{s_0,1}^n$,
whose analytic continuation to a neighborhood of
$n=1$ gives the von Neumann entropy
\begin{equation}
 S(\rho_{s_0})
 =-\left.\partial_n
 \log\frac{Z_{s_0,n}}{Z_{s_0,1}^n}\right|_{n=1}.
\end{equation}
Equivalently, evaluating the entropy directly from
the eigenvalues of $\rho_{s_0}$ gives
\begin{equation}
 S(\rho_{s_0})
 =\langle\hat s\rangle_{s_0}
 +\frac{\langle(\hat s-s_0)^2\rangle_{s_0}}
 {2\sigma_0^2}
 +\log Z_{s_0,1},
\end{equation}
where the expectation values are taken in the
state prepared with the area filter. This expression separates the area
contribution determined by the corner boost from
the contribution of the preparation itself and the
normalization of the trace with the area filter inserted.

In the semiclassical expansion about a macroscopic area
interval away from the endpoints, we assume that the window
probes sufficiently many eigenvalues for the weighted
counting measure to admit a smoothed description,
\begin{equation}
 \dd\mu_L(s)\simeq{\cal W}_L(s)\dd s.
\end{equation}
Here ${\cal W}_L(s)$ denotes the weighted spectral density per unit dimensionless area, rather than the multiplicity
of an individual area eigenvalue. At a prescribed
common area $s$, every additional copy in the cyclic
trace contributes another factor of $e^{-s}$, without
introducing a new independent state sum. The density
associated with the cyclic trace and the corresponding
replica derivative are therefore
\begin{equation}
 {\cal W}_{L,n}(s)=e^{-(n-1)s}{\cal W}_L(s),
 \qquad
 -\left.\partial_n
 \log\frac{{\cal W}_{L,n}(s)}
 {{\cal W}_L(s)^n}\right|_{n=1}
 =s+\log{\cal W}_L(s).
 \label{bh:density-replica}
\end{equation}
The quantity on the right-hand side is the entropy
associated with the local spectral density in the integral over the
common corner area, and should not be identified with the
entropy of an individual area eigenstate.

When the area is subsequently integrated over a
window of finite width, the cyclic and separately
closed preparations also differ in the number of
independent area integrations. The ratio of their
Gaussian normalization factors gives the contribution
\begin{equation}
 \begin{aligned}
 &-\left.\partial_n\log
 \frac{(2\pi\sigma_0^2/n)^{1/2}}
 {(2\pi\sigma_0^2)^{n/2}}\right|_{n=1}\\
 &\hspace{2cm}
 =\frac12\log(2\pi e\sigma_0^2)
 =\frac12\log s_0+O(1).
 \end{aligned}
\end{equation}
For a nonconstant density, this factor must be
combined with the displacement of the window center
in \eqref{bh:area-window}, rather than treating the
density as independent of the replica number after
integration.

The distinction between the density per unit $s$
and the trace over a finite area interval will be
important below, since a narrow semiclassical window
contributes a logarithm of its width $\sigma_0$,
whereas a macroscopic interval of width
proportional to $s_*$ contributes $\log s_*+O(1)$.
Our immediate task is therefore to determine the
density ${\cal W}_L(s)$ itself, before introducing
either of these integration factors.

\medskip
\noindent\textit{The classical replica action at the
corner.---}
The two spectral traces entering
\eqref{bh:density-replica} have a direct geometric
interpretation in the gravitational amplitude. For the variational formulation of real-time gravitational replicas, see Ref.~\cite{ColinEllerinDongMarolfRangamaniWang2021}. We use the continuation of the corner boost specified above.
In the separately closed configuration, the normal frame is continued through a full imaginary boost around the corner on each copy, whereas cyclic gluing produces
a single normal plane with total opening angle
$2\pi n$. The continuation is performed only in
the relative boost angle associated with
the Einstein corner charge, while the remainder
of the construction retains its Lorentzian origin.

To evaluate the contribution localized at the
corner, introduce a smooth regulator for the
continued normal disk \cite{FursaevSolodukhin1995,FursaevPatrushevSolodukhin2013} with metric
\begin{equation}
 \dd s_\perp^2
 =\dd\rho^2+a_n(\rho)^2\dd\vartheta^2,
 \qquad
 \vartheta\sim\vartheta+2\pi,
\end{equation}
where $\rho$ is the proper radial distance from
the center of the disk. Smoothness at the origin
requires $a_n(0)=0$ and $a_n'(0)=1$, while outside
the smoothing region the slope approaches
$a_n'=n$, thereby reproducing the opening angle
of the cyclically joined geometry.

The integrated scalar curvature of the regulated
normal plane is consequently
\begin{equation}
 \int_{\rm disk}\mathscr R_\perp\dd A_\perp
 =-4\pi\int a_n''(\rho)\dd\rho
 =4\pi(1-n).
\end{equation}
Multiplying by the area of the common corner and
using the Einstein action sign on the continued
normal plane gives the relative dimensionless
corner action
\begin{equation}
 \mathcal I_{S,n}
 -n\mathcal I_{S,1}
 =\frac{(n-1)A}{4G_D\hbar}
 =(n-1)s.
\end{equation}
All contributions from the caps and Lorentzian bulk terms
that occur independently on each copy cancel in
the difference between the cyclic and separately
closed amplitudes.

The resulting classical contribution to the replica
derivative is precisely $s$, in agreement with the
spectral relation \eqref{bh:density-replica}. This
agreement reflects the common origin of the
continued corner action and the boost generator
derived from the reduced symplectic structure.
The remaining quantity $\log{\cal W}_L(s)$ must
therefore be obtained from the fluctuations about
the fixed-area saddle, rather than inferred from
the classical corner action alone.

\medskip
\noindent\textit{The quadratic action on the reduced
phase space.---}
To determine the one-loop contribution, we return
to the canonical description with finite cuts developed
in Appendix~\ref{app:canonical}, where the
null constraints along the generators and the dependence on
the boundary reference frames and embeddings have already been
incorporated into the reduced variables. Let
$\varphi^I$ collectively denote these canonical
variables, including the admissible corner data,
and let $\mathcal C$ denote the contour along which
the amplitudes obtained by reflection are composed.

The action on this contour consists of the
canonical kinetic term, the reduced Hamiltonian
derived in \eqref{cl:reducedhamiltonian}, and the
boundary contributions specifying the preparation
and matching conditions. Expanding about the
stationary configuration, the corresponding
quadratic fluctuation operator on the contour and its
generating functional with linear sources take the schematic form
\begin{equation}
 \begin{aligned}
 {\cal K}_{IJ}(t,t')
 &=
 \bigl[\Omega_{IJ}\partial_t-H_{{\rm red},IJ}\bigr]
 \delta_{\cal C}(t-t')
 +({\cal K}_\partial)_{IJ}(t,t'),\\
 \frac{{\cal Z}[J]}{{\cal Z}[0]}
 &=
 \exp\left[
 -\frac{i\hbar}{2}
 J_I({\cal K}^{-1})^{IJ}J_J
 \right].
 \end{aligned}
 \label{bh:lorentzian-gaussian}
\end{equation}
Here $\Omega_{IJ}$ denotes the canonical symplectic
matrix, $H_{{\rm red},IJ}$ is the Hessian of the
reduced Hamiltonian at the saddle, and
$({\cal K}_\partial)_{IJ}$ incorporates the second
variation of the boundary preparation and the
gluing terms. The source $J_I$ couples linearly to
the fluctuations, with integration over the
contour understood in the contraction appearing
in the second line of
\eqref{bh:lorentzian-gaussian}.

At finite regulator, the boundary and contour
prescriptions determine both the admissible
inverse of ${\cal K}$ and the phase of its
Gaussian determinant. While the normalized
generating functional determines the propagators
of the reduced variables, the unnormalized
amplitude additionally contains the induced
functional measure and the factor
$(\det_{\cal C}{\cal K})^{-1/2}$, which are required
for the replica normalization.

An invertible linear change of fluctuation
variables leaves the Gaussian integral invariant
when the measure is transformed together with
the quadratic form, but eliminating constrained
variables requires additional care because both
the Jacobian and the admissible fluctuation domain
can change. The measure determinant for second-class constraints in Hamiltonian path integrals \cite{Senjanovic1976} illustrates why elimination at the level of the action need not determine the reduced quantum measure. In particular, if an action $I$ is
stationary subject to constraints $C_a=0$, with
stationary Lagrange multipliers $\lambda_a$, its
Hessian on the physical tangent space is obtained
by restricting
\begin{equation}
 I''+\lambda_a C_a''
\end{equation}
to variations tangent to the constraint surface.
This follows by differentiating the constraints
twice along admissible curves and using the
stationarity of the augmented action.

The same principle applies to the geometric
constraints in the present calculation, including
the requirement of fixed corner area and the
field-dependent embeddings of the boundary cuts.
It is therefore necessary to identify the
constrained Hessian before comparing the reduced
Gaussian integral with a covariant fluctuation
determinant.

\medskip
\noindent\textit{First-order gravitational fluctuations
in arbitrary dimension.---}
The bulk contribution to the quadratic action
can be obtained directly from the higher-dimensional
first-order formulation introduced in
Appendix~\ref{app:palatini}, without introducing
a simplicity action formulated in terms of
four-dimensional two-forms.

Let $e^a$ and $\omega^{ab}$ denote the background
coframe and Lorentz connection, respectively,
and introduce their fluctuations through
\begin{equation}
 e^a\mapsto e^a+\alpha f^a,
 \qquad
 \omega^{ab}\mapsto\omega^{ab}+\alpha w^{ab},
\end{equation}
where $\alpha$ is a formal expansion parameter.
Writing $\boldsymbol\Sigma_j$ for the coefficient
of $\alpha^j$ in the expansion of the
$(D-2)$-form $\boldsymbol\Sigma(e+\alpha f)$,
the coefficient of $\alpha^2$ in the vacuum
bulk action is
\begin{equation}
 16\pi G_D I^{(2)}_{\rm bulk}
 =\int_M\bigl(
 \boldsymbol\Sigma_{0,ab}\wedge w^a{}_c\wedge w^{cb}
 +\boldsymbol\Sigma_{1,ab}\wedge D_\omega w^{ab}
 +\boldsymbol\Sigma_{2,ab}\wedge F^{ab}
 \bigr).
 \label{bh:palatiniquadratic}
\end{equation}
Here $F^{ab}$ is the curvature of the background
connection, $D_\omega$ denotes its Lorentz-covariant
exterior derivative, and the indices on
$\boldsymbol\Sigma$ and $w$ are internal Lorentz
indices. Since $\boldsymbol\Sigma$ contains
$m=D-2$ factors of the coframe, the coefficients
with one and two varied coframes carry the
combinatorial factors $1/(m-1)!$ and
$1/[2(m-2)!]$, respectively, in their epsilon
contractions.

On the invertible coframe branch, variation of
the connection imposes the torsion constraint,
whose linearization about the background is
\begin{equation}
 D_\omega f^a+w^a{}_b\wedge e^b=0.
\end{equation}
Once the Lorentz-frame redundancy has been fixed,
this equation determines the connection
fluctuation in terms of the coframe fluctuation.
The associated spacetime metric perturbation is
\begin{equation}
 \gamma_{ab}=2e_{(a}{}^I f_{b)I},
\end{equation}
where $I$ is an internal Lorentz index and $a,b$
now denote spacetime indices.

Eliminating the connection fluctuation thus
reproduces the bulk Einstein metric Hessian,
providing a direct relation between the
first-order and metric descriptions in arbitrary
dimension. This equivalence of the bulk quadratic
actions does not, by itself, establish equality
of the corresponding functional integrals,
since the determinant of the elimination and
the boundary terms involving the normal frames
and cut embeddings must also be included in
the physical measure.

\medskip
\noindent\textit{Imposing the constraint of equal fixed area on the replicas.---}
The cyclic trace at fixed area requires all
replica geometries to share a corner of
prescribed dimensionless area $s$, while the
remaining radiative and geometric data are
allowed to fluctuate. To impose this condition
in the gravitational integral, let $s[\varphi]$
denote the area functional of the complete
configuration, including the embedding of the
corner, and introduce the Fourier representation
\begin{equation}
 \delta(s[\varphi]-s)
 =\int_{\mathbb R}\frac{\dd\beta}{2\pi}
 \exp[-i\beta(s[\varphi]-s)].
\end{equation}
Because the continued corner action has first
variation $(n-1)\delta s[\varphi]$, stationarity
with respect to variations of the common area
fixes the saddle value of the area multiplier
to $1-n$.

Accordingly, we deform the multiplier contour
to $\nu=1-n+i\beta$, so that the augmented
dimensionless action at the saddle is
\begin{equation}
 \mathcal I_n+(1-n)(s[\varphi]-s).
\end{equation}
The second variation of the corner contribution
is then canceled by the corresponding second
variation of the multiplier term, since their
coefficients add to zero. More explicitly,
the corner and multiplier contributions satisfy
\begin{equation}
 \begin{aligned}
 \delta^2\bigl[
 \mathcal I_{S,n}+\nu(s[\varphi]-s)
 \bigr]
 &=(n-1+\nu)\delta^2s[\varphi]
 +2\delta\nu\,\delta s[\varphi]\\
 &=2\delta\nu\,\delta s[\varphi]
 \end{aligned}
\end{equation}
at the stationary multiplier, with its remaining
fluctuation imposing the linearized area
constraint.

The cancellation is particularly important
because $s[\varphi]$ denotes the area of a
cut defined by the boundary embedding, whose position varies
with the gravitational fields, as described
in Appendix~\ref{app:boundary}. Fixing the
area therefore does not mean that the corner
embedding is held fixed independently of
the metric, and adding a separate area
Hessian to the resulting constrained Gaussian
would count the same contribution twice.

Before fixing the common area, the augmented
action admits a stationary family of geometrically
similar solutions $\varphi_{n,s}$, parametrized
by the Schwarzschild--Tangherlini radius or,
equivalently, by the dimensionless corner area.
The tangent to this family defines the variation of the
radius along the family of stationary solutions
\begin{equation}
 v_n=\partial_s\varphi_{n,s},
\end{equation}
which satisfies
\begin{equation}
 \mathcal H_n(v_n,\delta\varphi)=0,
 \qquad
 \delta_{v_n}s=1.
 \label{bh:scale-null-mode}
\end{equation}
Here $\mathcal H_n$ is the augmented Hessian
evaluated at the fixed-area saddle, before
the scale integration is removed by the
linearized area constraint. The second identity
expresses the normalization of $v_n$ as a
variation per unit dimensionless area.

The variation of the radius along the family of stationary solutions is therefore a null mode
of the augmented quadratic action, but it is
not tangent to the subspace of fluctuations
with fixed total area. Its contribution must
be treated through the collective-coordinate
measure rather than as an ordinary mode of the
quadratic fluctuation operator. We return to this contribution after
evaluating the local fluctuation determinant,
while the detailed cancellation of the area
Hessian and its check at fixed boundary embedding are
presented in Appendix~\ref{app:bhheat}.

\medskip
\noindent\textit{Graviton and ghost operators
and the logarithmic correction.---}
To evaluate the local part of the one-loop
determinant, we adopt a covariant prescription with a smooth
conical regulator, in which the continued normal geometry
is regulated before taking the limit to first order in
the deficit angle. After the explicit area
Hessians have canceled as described above,
we use the Einstein Hessian for the linear parametrization
of metric fluctuations in de Donder gauge, together with
the complex vector Faddeev--Popov ghosts
associated with this gauge fixing.

Let $\mathcal D_2$ act on symmetric metric
perturbations $\gamma_{ab}$ and let
$\mathcal D_1$ act on vector ghost fields.
Writing these Laplace-type operators as
\begin{equation}
 \mathcal D_j=-(\nabla^2+E_j),
\end{equation}
the endomorphism $E_j$ contains the algebraic
curvature couplings appropriate to each
fluctuation bundle. With the abbreviations
$P_{ab}=R_{ab}$ and $\mathscr R=R[g]$, the
off-shell endomorphisms at $\Lambda=0$ in the stated convention are given by Eqs.~(14)--(15) of Ref.~\cite{BH_BastianelliBonezziMelis2022}
\begin{equation}
 \begin{aligned}
 (E_2\gamma)_{ab}
 &=
 2R_{acbd}\gamma^{cd}
 +(P\gamma+\gamma P)_{ab}
 -\mathscr R\gamma_{ab}
 -P_{ab}\tr\gamma\\
 &\quad
 +\frac{g_{ab}}{D-2}
 \left(\mathscr R\tr\gamma-2\tr(P\gamma)\right),\\
 (E_1V)_a&=P_a{}^bV_b.
 \end{aligned}
 \label{bh:off-shell-operators}
\end{equation}
Here $V_a$ denotes a vector in the ghost bundle,
and the traces and matrix contractions are
performed with the background metric.

Although the Schwarzschild--Tangherlini geometry
is Ricci flat, it is essential to retain the
terms linear in the Ricci curvature in
\eqref{bh:off-shell-operators} until after
the replica derivative has been evaluated.
Indeed, the smooth regulators of the replicated
normal disk are not generally Ricci flat,
and the variation of a term that vanishes
on the unreplicated background can contribute
at first order in the deficit angle.

We use the conventional contour treatment
of the conformal mode of the metric
\cite{GibbonsHawkingPerry1978} and impose the same compatible graviton and
ghost domains at the matched caps. Under
this prescription, the combined heat trace
on the continued replicated geometry is
\begin{equation}
 k_n(t)=\Tr_2e^{-t\mathcal D_{2,n}}
 -2\Tr_1e^{-t\mathcal D_{1,n}},
\end{equation}
where $t>0$ is the proper-time parameter and
the subscripts on the traces specify the
corresponding fluctuation bundles. The relative
factor of $-2$ follows because a real bosonic
Gaussian contributes with proper-time measure
$\dd t/(2t)$, whereas the complex Grassmann
ghost contributes with the opposite sign
and twice the weight of a real vector field.

At this stage, $k_n(t)$ denotes the unprimed
heat trace, before removing the collective
radius mode. Since the eigenvalues of the
fluctuation operators scale as $b^{-2}$ when
the dimensionless geometry is held fixed,
the term independent of $t$ in the heat
trace produces a logarithm upon integration
between a fixed microscopic scale and a
proper time of order $b^2$.

The logarithmic coefficient in the replica derivative of the weighted spectral density at fixed area is consequently
\begin{equation}
 K_D^{\rm cone}
 =-\left.\partial_n
 [k_n(t)-nk_1(t)]_{t^0}\right|_{n=1},
 \qquad
 \Delta S_{\rm loc}
 =K_D^{\rm cone}\log(b/\ell_P).
 \label{bh:local-coefficient}
\end{equation}
The notation $[\cdot]_{t^0}$ denotes extraction
of the constant term in the short-proper-time
expansion. The subtraction of $nk_1(t)$ removes
all local contributions associated with
geometry occurring independently on each
copy, leaving the contribution localized at
the replicated corner.

For a stationary closed cut with matched
caps, the contribution at first order in the deficit angle has
a local surface expansion of the form
\cite{Fursaev1994}
\begin{equation}
 (4\pi t)^{-m/2}
 \sum_{j\geq0}b_jt^j,
\end{equation}
where the coefficients $b_j$ are integrated
local invariants of the corner geometry.
Since $m=D-2$, a term of order $t^0$ can
occur in this series only when the spacetime
dimension is even. The local logarithmic contribution from
the conical geometry therefore vanishes in odd dimensions
under the stated matching and regulator
prescriptions, although an unmatched physical
boundary, an additional collective mode or
a surviving boundary anomaly can still
produce scale-dependent contributions.

\medskip
\noindent\textit{Heat-kernel coefficients on the
replica geometry.---}
For even spacetime dimension $D=2k$, the
constant bulk heat coefficient is determined
by the $k$th coefficient of the local heat
kernel expansion. To specify a prescription
that applies uniformly in arbitrary even
dimension, consider the off-diagonal heat
kernel of a Laplace-type operator
$\mathcal D$ in the form \cite{BH_Vassilevich2003}
\begin{equation}
 K(t;x,x')
 \sim\frac{e^{-\sigma(x,x')/(2t)}}{(4\pi t)^k}
 \Delta(x,x')^{1/2}
 \sum_{j\geq0}t^ja_j(x,x'),
\end{equation}
where $\sigma(x,x')$ is Synge's world
function, equal to one half of the squared
geodesic distance, $\Delta(x,x')$ is the
van Vleck determinant, and $a_0(x,x')$
is the parallel propagator in the
corresponding fluctuation bundle.

Substituting this expansion into the heat
equation gives the transport recurrence
and the combined graviton--ghost invariant
\begin{equation}
 \begin{aligned}
 (j+\sigma^{;a}\nabla_a)a_j
 &=-\Delta^{-1/2}
 \mathcal D(\Delta^{1/2}a_{j-1}),\\
 F_{2k}
 &=\tr_2[a_k(\mathcal D_2)]
 -2\tr_1[a_k(\mathcal D_1)].
 \end{aligned}
 \label{bh:heat-recursion}
\end{equation}
Square brackets in this expression denote
the coincidence limit $x'\to x$, so that
$F_{2k}$ is a local scalar invariant of
curvature and its covariant derivatives,
with length dimension $-2k$.

With the stipulated smooth regulator, the
replica derivative of the integrated local
coefficient can be evaluated through the
curvature variation supported in the
normal plane of the stationary corner.
Let $k_{01}=R_{0101}$ denote the sectional
curvature of this plane in an orthonormal
frame on the continued geometry. The
curvature perturbation produced by the
replica opening angle satisfies
\begin{equation}
 \int_{\rm disk}\delta k_{01}
 =2\pi(1-n).
\end{equation}
For a local invariant algebraic in the
Riemann tensor, the associated contribution
to \eqref{bh:local-coefficient} therefore
takes the form
\begin{equation}
 K_{2k}^{\rm cone}[F_{2k}]
 =
 \frac{2\pi\Omega_m b^m}{(4\pi)^k}
 \left.
 \frac{\partial F_{2k}}{\partial k_{01}}
 \right|_{r=b}.
 \label{bh:normal-insertion}
\end{equation}
In taking this derivative, a variation of
$k_{01}$ includes the simultaneous variation
of all Riemann components related to
$R_{0101}$ by its algebraic symmetries.

When $F_{2k}$ contains covariant derivatives
of curvature, the partial derivative in
\eqref{bh:normal-insertion} is replaced by
the corresponding variational derivative with respect to the curvature,
contracted with the two normal binormals
\cite{IyerWald1994}. The integrations by parts defining this
derivative are performed on the smooth
regulated geometries before taking the
stationary limit at first order in the deficit angle. Smooth total
divergences cancel at the common boundaries,
whereas the Euler density is retained as a
contribution to the curvature response.

Equations \eqref{bh:heat-recursion} and
\eqref{bh:normal-insertion} thus provide
a general prescription for the local
logarithmic coefficient in any even
spacetime dimension, without requiring the
explicit higher heat coefficients to be
listed in every dimension.

The four- and six-dimensional contractions
are evaluated in Appendix~\ref{app:bhheat},
where the integrated smooth coefficient in
six dimensions is also checked independently.
In the covariant prescription specified
above, the resulting local coefficients are
\begin{equation}
 K_4^{\rm cone}=\frac{212}{45},\qquad
 K_5^{\rm cone}=0,\qquad
 K_6^{\rm cone}=-\frac{2279}{1260},\qquad
 K_{2k+1}^{\rm cone}=0
 \quad (2k+1\geq5).
 \label{bh:K-numbers}
\end{equation}
We do not assume numerical values for the
even-dimensional coefficients above six
dimensions, although the recurrence and
prescription for the curvature response determine
the calculation that would be required
to obtain them.

The six-dimensional result illustrates
why the conical calculation contains
information that is not accessible from
the smooth on-shell determinant alone.
For example, defining
\begin{equation}
 T_{ab}=R_{acde}R_b{}^{cde},
 \qquad
 \mathcal X=
 \left(R_{ab}-\frac16\mathscr Rg_{ab}\right)T^{ab},
\end{equation}
the scalar invariant $\mathcal X$ vanishes
on every smooth six-dimensional Einstein
metric. Nevertheless, its variation with respect to the curvature
in the normal plane, evaluated on the
Schwarzschild--Tangherlini saddle according
to \eqref{bh:normal-insertion}, is
\begin{equation}
 K_6[\mathcal X]=\frac{25}{3}.
\end{equation}
Thus two expressions that agree identically
on smooth Einstein backgrounds can have
different replica derivatives, demonstrating
the importance of specifying the off-shell
fluctuation operators before evaluating the
conical heat coefficient.

\medskip
\noindent\textit{Matching the covariant and reduced
replica measures.---}
The preceding calculation determines the
local logarithmic correction in the specified covariant
Gaussian integral, whereas the quantity
entering \eqref{bh:density-replica} is the
one-loop amplitude of the physical reduced
phase space. Although the first-order
reduction relates the bulk quadratic
actions, it does not automatically identify
their functional measures, particularly in
the presence of moving boundaries and
constraints on the common corner.

To characterize the remaining matching
problem, let $Z_{n,s}^{\rm red}$ denote
the fixed-area Gaussian amplitude constructed
from the reduced canonical variables, and
let $Z_{n,s}^{\rm cov}$ denote the
corresponding covariant gauge-fixed
amplitude, with identical prescriptions
for the area mode and the matched boundaries.
Define the difference between their replica
normalizations and its logarithmic
coefficient by
\begin{equation}
 \begin{aligned}
 \mathcal R_n(s)
 &=
 \log\frac{Z_{n,s}^{\rm red}}
 {(Z_{1,s}^{\rm red})^n}
 -
 \log\frac{Z_{n,s}^{\rm cov}}
 {(Z_{1,s}^{\rm cov})^n},\\
 \Delta K_D
 &=-\operatorname{Coeff}_{\log(b/\ell_P)}
 \left.\partial_n\mathcal R_n(s)\right|_{n=1}.
 \end{aligned}
 \label{bh:measure-matching}
\end{equation}
The quantity $\Delta K_D$ therefore
measures any difference in logarithmic contributions that
survives in the replica ratio after the
collective area mode and boundary
prescriptions have been aligned.

For the identification of
\eqref{bh:K-numbers} with the complete
reduced one-loop logarithm, we assume
that $\Delta K_D=0$ and that no further
factors depending on the overall length scale arise from the
physical measure. The canonical construction
in Appendices~\ref{app:palatini}--\ref{app:boundary}
provides the classical constrained Hessian
and the boundary data necessary for this
comparison, but does not constitute a
proof of equality of the two functional
measures.

In particular, the six-dimensional
off-shell example given above shows why
agreement of the smooth determinants, or
successful recovery of the four-dimensional
coefficient, is not sufficient to settle
this matching problem in higher dimensions.
Should the physical measure produce a
nonzero value of $\Delta K_D$, the local
coefficient entering the reduced statistical
density must instead be taken to be
\begin{equation}
 K_D^{\rm phys}=K_D^{\rm cone}+\Delta K_D.
\end{equation}

We also isolate the logarithmic correction
within a two-derivative Einstein prescription,
with fixed renormalized couplings and local
terms with power-law scale dependence subtracted. This
qualification is important for $D>4$,
where finite higher-curvature couplings
can produce contributions that grow more
rapidly with the horizon radius than
$\log b$, such as a term proportional
to $b^{D-4}$ from a curvature-squared
interaction. Such contributions are not
included in the Einstein ensemble whose
logarithmic normalization is considered
here.

\medskip
\noindent\textit{The radius
zero mode and its measure.---}
The local heat-kernel calculation does
not yet determine the weighted spectral density per unit dimensionless area, because the cyclically joined
geometry contains collective coordinates that
are shared by the replicas. Their
integration differs from that of the
ordinary Gaussian fluctuations and must
be treated consistently with the matching
conditions at the common corner.

For the spherical saddle, the relative rotations
of the angular frames preserving the
corner metric belong to $SO(m+1)$.
With the angular frame on the first
copy fixed, let $\mathsf R_i$ denote
the rotation identifying the frame on
copy $i$ with that on copy $i+1$.
Cyclic closure requires
$\mathsf R_n\cdots\mathsf R_1=\mathbf1$,
and integration with normalized Haar
measure gives
\begin{equation}
 \int_{SO(m+1)^n}
 \prod_{i=1}^n\dd\mathsf R_i\,
 \delta_{SO(m+1)}
 (\mathsf R_n\cdots\mathsf R_1)=1.
\end{equation}
With this prescription for identifying angular frames,
the angular identifications do not
supply an additional scale-dependent
collective-coordinate factor. This does
not remove the physical rotational
fluctuations from the gravitational
trace, and we assume that there are
no further independent scale-dependent
collective coordinates.

The collective radius mode is different,
since varying the radius changes the
intrinsic area shared by the replicas.
To determine its measure, consider
the family of stationary geometries
obtained by rescaling
\begin{equation}
 g_{ab}=b^2\bar g_{ab},
 \qquad
 s=\frac{\Omega_m}{4}
 \left(\frac b{\ell_P}\right)^m,
\end{equation}
where $\bar g_{ab}$ is dimensionless
and independent of $b$, and the
corresponding displacements of the
boundary caps are included in the
rescaling.

The metric component of the variation of the
radius along the family of stationary solutions introduced in
\eqref{bh:scale-null-mode} is then
\begin{equation}
 v_{ab}=\partial_sg_{ab}
 =\frac{2}{ms}g_{ab}.
\end{equation}
Using the ultralocal DeWitt norm
with the prescribed contour for the
trace mode, the absolute squared
normalization of this mode is
proportional to
\begin{equation}
 \frac{\operatorname{Vol}(\mathscr D_n)}
 {\ell_P^D s^2},
\end{equation}
where $\mathscr D_n$ denotes the
replicated region with the specified
dimensionless boundary geometry.

Since its volume scales as $b^D$,
the relation between the coefficient of the normalized radius mode and the
dimensionless area is characterized
by the Jacobian
\begin{equation}
 J_n=j_n(\epsilon)
 \frac{(b/\ell_P)^{D/2}}s
 \propto(b/\ell_P)^{(4-D)/2}.
 \label{bh:radius-jacobian}
\end{equation}
The factor $j_n(\epsilon)$ contains
the dimensionless dependence on the
replica number, cap geometry and
normalization convention, while the
remaining factor gives the complete
scale dependence of this
collective-coordinate measure.

The role of the Jacobian can be
seen directly by separating a
general fluctuation into the variation of the
radius along the family of stationary solutions and its orthogonal
complement,
\begin{equation}
 \delta\varphi=\frac{z}{J_n}v_n+\gamma_\perp,
\end{equation}
where $z$ is the coefficient of
the normalized radius mode and
$\gamma_\perp$ denotes the remaining
fluctuations. Orthogonality to $v_n$
with respect to the fluctuation norm
does not necessarily imply vanishing
area variation, so the complete
linearized area constraint takes
the form
\begin{equation}
 \delta s=\frac z{J_n}
 +L_\perp\gamma_\perp,
\end{equation}
with $L_\perp$ denoting the linearized
area functional restricted to the
orthogonal complement.

The Fourier multiplier that imposes
the fixed-area condition can now be
integrated together with the scale
coefficient, giving
\begin{equation}
 \int\dd z\,\frac{\dd\beta}{2\pi}
 \exp[-i\beta(z/J_n+L_\perp\gamma_\perp)]
 =J_n.
 \label{bh:radius-fourier}
\end{equation}
The result is independent of the
mixed area variation
$L_\perp\gamma_\perp$, demonstrating
that the collective-coordinate factor
is obtained even when the orthogonal
Gaussian fluctuations themselves
carry a nonzero first variation
of the area.

Since cyclic gluing identifies the
areas on all copies, the cyclic
integral contains a single factor
$J_n$, whereas separately closing
the copies produces $n$ factors
of $J_1$. The corresponding
contribution to the replica
derivative is
\begin{equation}
 -\left.\partial_n
 \log\frac{J_n}{J_1^n}\right|_{n=1}
 =\log J_1+O(1),
\end{equation}
where the derivative of the
factor depending on the dimensionless geometry contributes
only to the normalization independent of the
overall length scale.

At the same time, the radius zero mode
must be excluded from the ordinary
Gaussian determinant, since its
integration has already been
performed explicitly in
\eqref{bh:radius-fourier}. Denoting
the heat trace with this mode
removed by $k_{n,\perp}(t)$, we have
\begin{equation}
 \begin{aligned}
 k_{n,\perp}(t)-nk_{1,\perp}(t)
 &=(k_n(t)-1)-n(k_1(t)-1)\\
 &=k_n(t)-nk_1(t)+n-1.
 \end{aligned}
\end{equation}
The additional constant term $n-1$
contributes $-\log(b/\ell_P)$ to
the replica entropy, which must be
combined with the Jacobian rather
than interpreted as the complete
effect of fixing the radius.

Using \eqref{bh:radius-jacobian},
the total contribution of the
collective radius mode becomes
\begin{equation}
 \begin{aligned}
 \Delta S_{\rm radius}
 &=-\log(b/\ell_P)+\log J_1+O(1)\\
 &=\frac{2-D}{2}\log(b/\ell_P)+O(1)\\
 &=-\frac12\log s+O(1).
 \end{aligned}
 \label{bh:radius-log}
\end{equation}
Although the Jacobian is independent
of the black-hole radius in four
dimensions, this property does not
extend to higher-dimensional gravity.
The combined contribution of the radius mode,
expressed in terms of the dimensionless
area, nevertheless takes the same
form in every dimension considered
here.

\medskip
\noindent\textit{The weighted spectral density and the density of states.---}
Combining the classical corner action,
the local logarithmic correction
\eqref{bh:local-coefficient}, and the
collective-coordinate contribution
\eqref{bh:radius-log}, we can now
evaluate the fixed-area replica
derivative introduced in
\eqref{bh:density-replica}.

The classical contribution reproduces
the term $s$ fixed by the exact
Einstein boost charge, while the
remaining logarithmic dependence is
determined by the fluctuation
normalization. In the covariant
one-loop prescription, with the
assumption stated above that the reduced and covariant
measures match at logarithmic order, we obtain
\begin{equation}
 \log{\cal W}_L(s)=w_D\log s+O(1),
 \qquad
 w_D=\frac{K_D^{\rm cone}}m-\frac12,
 \label{bh:density-power}
\end{equation}
where we have used
$\log(b/\ell_P)=m^{-1}\log s+O(1)$.
If the reduced and covariant
replica measures differ logarithmically,
$K_D^{\rm cone}$ must be replaced
by $K_D^{\rm phys}$ in this expression.

In particular, the specified
prescription gives
\begin{equation}
 w_4=\frac{167}{90},\qquad
 w_5=-\frac12,\qquad
 w_6=-\frac{4799}{5040},
\end{equation}
with $w_D=-1/2$ in odd spacetime
dimensions whenever no additional
scale-dependent contributions survive.
The four-dimensional coefficient
reproduces the fixed-area weighted spectral
density obtained in
Ref.~\cite{Chandrasekaran2026}, whereas
the higher-dimensional result
includes the nontrivial scaling
of the collective radius measure.

Since $\dd\mu_L(s)=e^{-s}\dd N_L(s)$,
the corresponding smoothed unweighted
counting measure satisfies
\begin{equation}
 \dd N_L(s)
 \simeq e^s{\cal W}_L(s)\dd s,
 \qquad
 \log\frac{\dd N_L}{\dd s}
 =s+w_D\log s+O(1).
\end{equation}
The leading exponential growth of
the number of admissible states
with area has therefore not been
introduced through a postulated
microscopic degeneracy, but follows
from the combination of the
weight from the Einstein corner charge and the
semiclassical calculation of the
replica normalization.

The density obtained here is
understood uniformly on fixed
macroscopic area intervals away from the endpoints,
where the assumed smoothing and
stationary expansion are applicable,
rather than at a spectral endpoint
or within a bin containing a
single eigenvalue. 

The dependence of the entropy on the area resolution of the
state preparation can now be made explicit. Consider a Gaussian
window of width $\sigma_0\propto s_0^\alpha$, with
$0\leq\alpha<1$, centered within a macroscopic interval away from the endpoints.
Provided that the smoothed density remains applicable at
this resolution and the Gaussian tails are negligible,
the integration over the common area contributes
$\alpha\log s_0+O(1)$ to the logarithm of the normalization.
The entropy consequently takes the form
\begin{equation}
 S(\rho_{s_0})=\langle s\rangle_{s_0}
 +\left(\frac{K_D^{\rm cone}}{D-2}
 -\frac12+\alpha\right)\log s_0+O(1).
 \label{bh:window-entropy}
\end{equation}
In particular, a preparation with $\sigma_0^2=\lambda s_0$
has no logarithmic correction in five dimensions, despite
the nonzero correction in the macroscopic ensemble with bounded clock readings. The difference originates from the resolution
of the area filter in the state preparation rather than from a change in the
local gravitational determinant.

To determine
the entropy of the complete
allowed subspace, we must
now integrate this density over
the allowed areas and examine
how the resulting normalization
scales with the maximal gravitational
clock reading. This step will
also distinguish the entropy of
the geometrically restricted region
from the density of black-hole
states at fixed mass.

\subsection{Entropy, the area spectrum and the number of states}
\label{sec:bhstatistics}

The fixed-area replica calculation developed in the preceding
subsection determines the semiclassical behavior of the weighted
counting measure $\dd\mu_L(s)$ within a macroscopic area interval.
To obtain the entropy of the complete allowed subspace,
however, we must determine how this local density contributes
to the normalization $Z(L)$ when all admissible areas are
included in the Lorentzian trace. This requires understanding
the equilibrium scaling of the ensemble, since the geometric
restriction bounds the area from above without requiring the
statistical distribution to be concentrated near that bound.

We will see that, under an appropriate equilibrium scaling
assumption, the large-area behavior of the normalization also
determines the limiting distributions of the gravitational clock and
the corner area. These distributions subsequently allow us to
distinguish the von Neumann entropy of the state defined by the trace
from the logarithm of the total number of admissible states,
and to characterize the dimension of a subspace required to
retain a prescribed fraction of its statistical weight.

\medskip
\noindent\textit{Equilibrium scaling of the ensemble of bounded size.---}
Consider a family of geometric restrictions obtained by
increasing the maximum clock reading $L$, while keeping
the microscopic couplings, the dimensionless geometry of the cap,
and the underlying quantum representation fixed. In particular,
we assume that the corresponding projections
$P_L=\mathbf1_{[0,L]}(\widehat U)$ form a nested family of
subspaces of the same Hilbert space, and that the unnormalized
statistical weight $e^{-\hat s}$ assigned to an individual
state is independent of the cutoff $L$. This assumption is
essential for comparing the statistical ensembles associated
with different maximal clock readings.

To describe their large-area behavior, introduce the
dimensionless spectral variables
\begin{equation}
 X=\frac{U}{L},\qquad
 Y=\frac{s}{s_*(L)},\qquad
 \Omega_m r_h^m=\langle A\rangle_L,
\end{equation}
where $s_*(L)$ is the maximal dimensionless area permitted
by the geometric restriction \eqref{bh:clock-projection},
and $r_h$ is the radius associated with the expectation
value of the corner area in the state defined by the trace. Notice
that $r_h$ is defined through the mean area rather than
through the mean of the local areal radius, so that its
definition does not presuppose a sharply peaked area
distribution. Throughout this subsection, expectation
values and probabilities labeled by $L$ are evaluated
in the normalized state $\rho_L$ defined by the trace in
\eqref{en:projectedstate}.

The joint spectral bound inherited from the Raychaudhuri
constraint implies
\begin{equation}
 0\leq Y^{1/m}\leq X\leq1.
\end{equation}
The difference between $X$ and $Y^{1/m}$ therefore measures
the additional affine interval, in units of $L$, relative to
the shear-free configuration with the same corner area.
Although this difference is nonnegative, the geometric
inequality alone does not determine its magnitude in the
statistical ensemble.

We accordingly impose an equilibrium scaling assumption:
as $L$ and the mean corner area become large, the ratio
$L/r_h$ approaches a finite limit strictly greater than
$1-\epsilon$, the mean normalized clock reading approaches
a limit $\langle X\rangle_L\to q$, and the average additional
affine interval satisfies
\begin{equation}
 0\leq
 \left\langle
 U-(1-\epsilon)(A/\Omega_m)^{1/m}
 \right\rangle_L=o(r_h).
 \label{bh:small-delay}
\end{equation}
The last condition states that the additional affine
interval associated with departures from the spherical
shear-free saddle is subleading compared with the
radius defined by the mean area.

It is important that \eqref{bh:small-delay} is a condition
on the difference between the clock and the shear-free
reading at the corresponding area, rather than a condition
on the magnitude of the area fluctuations themselves.
In particular, an ensemble can satisfy this condition
while containing configurations whose areas differ by
macroscopic fractions of the maximal allowed area.
The assumption that this additional affine interval is subleading is therefore
an independent equilibrium assumption, and does not follow directly
from the operator inequality \eqref{bh:clock-projection}.

Introducing the ratio
\begin{equation}
 h_L=\frac{(1-\epsilon)r_h}{L},
 \qquad
 h_L^m=\langle Y\rangle_L,
\end{equation}
the joint spectral bound, together with $0\leq X\leq1$,
gives
\begin{equation}
 h_L^m
 =\langle Y\rangle_L
 \leq\langle X^m\rangle_L
 \leq\langle X\rangle_L.
\end{equation}
On the other hand, the concavity of $Y^{1/m}$ and the
assumption that the additional affine interval is subleading imply
\begin{equation}
 \langle X\rangle_L
 =\langle Y^{1/m}\rangle_L+o(1)
 \leq h_L+o(1).
\end{equation}
Since the assumed limit of $L/r_h$ places the limiting
value of $h_L$ strictly between zero and one, these
inequalities imply $0<q<1$. The mean normalized clock
reading thus remains a nontrivial fraction of its
maximal allowed value in the equilibrium scaling limit.

\medskip
\noindent\textit{The limiting clock and area distributions.---}
The existence of a limiting mean clock reading has
stronger consequences than might initially be expected,
because the statistical weights of the individual
states are unchanged as the geometric restriction
is relaxed. In particular, the cumulative Lorentzian
trace
\begin{equation}
 Z(L)=\sum_{u_i\leq L}e^{-s_i}
\end{equation}
simultaneously determines the normalization of the
ensemble and the distribution of its clock eigenvalues.

Rather than differentiating $Z(L)$ itself, which is a
staircase function of the cutoff when the allowed
subspace has finite rank, it is convenient to introduce
its integrated normalization
\begin{equation}
 F(L)=\int_0^L Z(t)\dd t,
\end{equation}
where $t$ is an auxiliary value of the maximum clock
reading. Each state with clock eigenvalue $u_i\leq L$
contributes to this integral over an interval of
length $L-u_i$, yielding the exact identities
\begin{equation}
 \begin{aligned}
 F(L)
 &=\int_0^L Z(t)\dd t\\
 &=\sum_{u_i\leq L}(L-u_i)e^{-s_i}\\
 &=LZ(L)(1-\langle X\rangle_L),\\
 \frac{\dd\log(F(L)/L)}{\dd\log L}
 &=\frac{\langle X\rangle_L}{1-\langle X\rangle_L}
 \longrightarrow
 \alpha=\frac{q}{1-q}.
 \end{aligned}
 \label{bh:staircase}
\end{equation}
The differential identity holds almost everywhere and
therefore accommodates discontinuities in the spectral
counting function without requiring a continuous
approximation to the underlying spectrum.

Integrating the last relation in \eqref{bh:staircase}
between $xL$ and $L$, for any fixed $0<x<1$, gives
\begin{equation}
 \frac{F(xL)/(xL)}{F(L)/L}
 \longrightarrow x^\alpha.
\end{equation}
Since $\langle X\rangle_L$ and
$\langle X\rangle_{xL}$ approach the same limiting
value $q$, the algebraic relation between $F$ and $Z$
then implies
\begin{equation}
 \frac{Z(xL)}{Z(L)}\longrightarrow x^\alpha.
\end{equation}
Thus the value of the Lorentzian trace is regularly varying
with index $\alpha$, which is a stronger statement than
the logarithmic scaling of $Z(L)$ alone, since it
determines the asymptotic ratio of the normalizations
at any two cutoffs related by a fixed fractional
rescaling.

The significance of this ratio becomes apparent upon
noting that the probability of finding a clock reading
below a fraction $x$ of the maximal allowed value is
\begin{equation}
 \Pr_L(X\leq x)=\frac{Z(xL)}{Z(L)}.
\end{equation}
Consequently, the equilibrium scaling assumption
determines the complete limiting distribution of
the normalized clock, rather than merely its first
moment.

The corresponding distribution of the area follows
from the assumption that the additional affine interval is subleading
\eqref{bh:small-delay}. Indeed, dividing that condition
by $L$ and using the spectral bound gives
\begin{equation}
 \left\langle|X-Y^{1/m}|\right\rangle_L
 =\langle X-Y^{1/m}\rangle_L
 \longrightarrow0.
\end{equation}
The difference between the two normalized observables
therefore vanishes in probability, so that the limiting
joint distribution is supported on the curve
$Y=X^m$ in the unit square.

Writing $c=\alpha/m>0$, we obtain the limiting joint
distribution, its marginal distributions, and its
mixed moments:
\begin{equation}
 \begin{aligned}
 \Pr_L(X\leq x,Y\leq y)
 &\longrightarrow[\min(x^m,y)]^c,\\
 \Pr_L(X\leq x)
 &\longrightarrow x^{mc},\\
 \Pr_L(Y\leq y)
 &\longrightarrow y^c,\\
 \langle X^jY^k\rangle_L
 &\longrightarrow\frac{mc}{mc+j+mk},
 \qquad j,k\geq0,
 \end{aligned}
 \label{bh:joint-law}
\end{equation}
where $0\leq x,y\leq1$. Equivalently, the limiting
probability density of the normalized area is
$c\,y^{c-1}$, with the normalized clock determined
by $X=Y^{1/m}$.

The clock and area fluctuations are therefore not
independent in this scaling limit, even though neither
observable is required to become sharply concentrated.
Their joint statistics are controlled by a single
positive exponent $c$, whose value remains to be
determined from the gravitational fluctuation
calculation.

\medskip
\noindent\textit{The equilibrium
exponent from the replica trick.---}
We now connect the equilibrium scaling argument to
the fixed-area replica calculation of
Sec.~\ref{sec:bhreplica}. The latter determines the
weighted spectral density within a macroscopic interval away from the
endpoints, where the semiclassical expansion can be
performed without resolving individual area levels
or approaching the endpoints of the allowed spectrum.

Choose two fixed numbers $0<a_1<a_2<1$ and define
the contribution to the value of the Lorentzian trace from
the corresponding area interval by
\begin{equation}
 Z_{\rm band}(L)
 =\int_{a_1s_*}^{a_2s_*}\dd\mu_L(s).
\end{equation}
According to the limiting distribution
\eqref{bh:joint-law}, this band carries a nonzero
fraction of the total statistical weight,
\begin{equation}
 \frac{Z_{\rm band}(L)}{Z(L)}
 \longrightarrow a_2^c-a_1^c>0.
\end{equation}
This observation allows us to infer the asymptotic
scaling of the complete value of the Lorentzian trace
from a region of the area spectrum in which the
one-loop density is under semiclassical control.

Using \eqref{bh:density-power} and changing variables
to $s=ys_*$ in the band integral, we find
\begin{equation}
 \begin{aligned}
 Z_{\rm band}(L)
 &\simeq\int_{a_1s_*}^{a_2s_*}
 {\cal W}_L(s)\dd s,\\
 \log Z_{\rm band}(L)
 &=(w_D+1)\log s_*+O(1).
 \end{aligned}
\end{equation}
Here the additional unit in the coefficient arises
from the integration over a macroscopic interval
of the dimensionless area, rather than from an
additional local gravitational fluctuation.
Since the band retains a nonzero limiting fraction
of the total weight in the Lorentzian trace, the same asymptotic
expression holds for the full normalization,
\begin{equation}
 \log Z(L)=(w_D+1)\log s_*+O(1).
\end{equation}

On the other hand, the regular variation established
in \eqref{bh:staircase}, together with
$s_*(L)\propto L^m$, implies
\begin{equation}
 \log Z(L)=\frac{\alpha}{m}\log s_*+o(\log s_*).
\end{equation}
Comparing these two expressions determines the
previously undetermined equilibrium exponent,
\begin{equation}
 c=c_D=w_D+1
 =\frac12+\frac{K_D^{\rm cone}}{D-2}.
\end{equation}
In particular, positivity of $c_D$ is a necessary
consistency condition for the equilibrium scaling
ensemble assumed above. As in the preceding
subsection, this expression uses the specified
covariant prescription with a smooth conical regulator and assumes
matching of the reduced and covariant replica
measures; a nonzero difference in logarithmic contributions requires
the replacement $K_D^{\rm cone}\mapsto K_D^{\rm phys}$.

The limiting distribution \eqref{bh:joint-law}
also determines the mean area through
\begin{equation}
 \frac{\langle s\rangle_L}{s_*}
 \longrightarrow\frac{c_D}{1+c_D}.
\end{equation}
Consequently, $\log s_*=\log\langle s\rangle_L+O(1)$,
and substituting the resulting normalization into
the exact entropy identity \eqref{en:projectedstate}
gives
\begin{equation}
 \begin{aligned}
 S_L&=\frac{\langle A\rangle_L}{4G_D\hbar}
 +c_D\log\left(
 \frac{\langle A\rangle_L}{4G_D\hbar}\right)+O(1),\\
 c_D&=\frac12+\frac{K_D^{\rm cone}}{D-2},\\
 \lim\langle Y\rangle_L
 &=\frac{c_D}{1+c_D},
 \qquad
 \lim\langle X\rangle_L
 =\frac{mc_D}{1+mc_D}.
 \end{aligned}
 \label{bh:entropy-main}
\end{equation}

The leading entropy is thus determined by the
Einstein corner contribution, while the logarithmic
term combines the local graviton--ghost determinant,
the collective radius measure, and the integration
over the admissible area distribution. The $O(1)$
remainder in \eqref{bh:entropy-main} relies on the
uniform one-loop estimate within the stated Einstein
prescription; without that estimate, the clock
scaling argument would establish the coefficient
of the logarithm only up to a remainder
$o(\log\langle s\rangle_L)$.

It is also useful to distinguish the entropy of the
full allowed subspace from that of a state
conditioned on a macroscopic area interval away from the endpoints.
For the latter, its own band normalization and the
fact that its mean area is proportional to $s_*$
already suffice to obtain the same logarithmic
coefficient, without requiring the band to carry a
nonzero limiting fraction of the unrestricted
Lorentzian trace. The global clock and area
distributions, by contrast, require the nested
scaling hypothesis and the equilibrium assumption that the additional
affine interval is subleading \eqref{bh:small-delay}.

\medskip
\noindent\textit{Dimension dependence of the equilibrium
statistics.---}
The explicit heat coefficients obtained in
Sec.~\ref{sec:bhreplica} now determine both the
logarithmic entropy correction and the macroscopic
statistics of the Lorentzian ensemble. Table
\ref{tab:bhclock} collects these quantities in
the dimensions for which the local coefficient
has been evaluated, together with the general
odd-dimensional result under the stated boundary
and measure prescriptions.

\begin{table}[htbp]
 \centering
 \caption{Predictions of vacuum Einstein gravity in the
 smooth conical regularization prescription, assuming matching of the reduced and covariant measures at logarithmic order
 and the equilibrium scaling conditions of
 Sec.~\ref{sec:bhstatistics}. The exponents $w_D$ and $c_D$
 determine the logarithmic dependence of the weighted spectral
 density and the entropy, respectively, while the final two
 columns characterize the limiting statistics of the
 normalized clock and area.}
 \label{tab:bhclock}
 \begin{tabular}{@{}ccccc@{}}
 \toprule
 $D$ & $w_D$ & $c_D$
 & $\lim\Pr_L(X\leq x)$
 & $\lim\langle Y\rangle_L$\\
 \midrule
 $4$ & $167/90$ & $257/90$
 & $x^{257/45}$ & $257/347$\\
 $5$ & $-1/2$ & $1/2$
 & $x^{3/2}$ & $1/3$\\
 $6$ & $-4799/5040$ & $241/5040$
 & $x^{241/1260}$ & $241/5281$\\
 odd $D\geq5$ & $-1/2$ & $1/2$
 & $x^{(D-2)/2}$ & $1/3$\\
 \bottomrule
 \end{tabular}
\end{table}

The nonzero logarithmic entropy correction in five
dimensions illustrates the importance of distinguishing
the local heat-kernel logarithm from the logarithm
of the complete normalization of the trace. Although
the local conical coefficient vanishes in this
dimension, the contribution from removing and
normalizing the collective radius mode does not
cancel the additional factor arising from the
integration over the macroscopic area interval, leaving
$c_5=1/2$.

In six dimensions, the negative local conical
coefficient nearly cancels these remaining
contributions, resulting in the small positive
exponent $c_6=241/5040$. Since the normalized
area distribution is governed by the density
$c_Dy^{c_D-1}$, this produces substantially more
statistical weight at small fractional areas than
in four dimensions. In particular, the limiting
mean area is $241/5281$ of the maximal allowed
area in six dimensions, compared with $257/347$
in four dimensions.

These fractions characterize the Lorentzian
ensemble with bounded clock readings and should not be identified
with the thermodynamic area of a black hole at
prescribed ADM mass. The small value of $c_6$
also means that a large fraction of the limiting
statistical weight lies near the lower relative
area endpoint, so that convergence to the
macroscopic distribution need not be rapid.
The limiting probability distribution should therefore not be
extrapolated into the microscopic small-area
regime at finite cutoff.

The asymmetry of the limiting area distribution can be
quantified by comparing its mean with its quantiles.
For a prescribed probability $0<p<1$, the corresponding
fractional area threshold and, in particular, the median
are given by
\begin{equation}
 y_p=p^{1/c_D},\qquad
 \frac{s_{\rm median}}{s_*}=2^{-1/c_D},\qquad
 \frac{\langle s\rangle_L}{s_*}
 \longrightarrow\frac{c_D}{1+c_D}.
 \label{bh:area-quantiles}
\end{equation}
In six dimensions the limiting median is approximately
$5.07\times10^{-7}$, whereas the mean fractional area is
approximately $0.0456$. The mean area is therefore poorly
representative of a typical measurement in this ensemble,
even in the macroscopic scaling limit.

For completeness, the dimensionless maximal areas
in five and six spacetime dimensions are
\begin{equation}
 \begin{aligned}
 s_*^{(5)}
 &=\frac{\pi^2}{2}
 \left(\frac{L}{(1-\epsilon)\ell_P}\right)^3,\\
 s_*^{(6)}
 &=\frac{2\pi^2}{3}
 \left(\frac{L}{(1-\epsilon)\ell_P}\right)^4,
 \end{aligned}
\end{equation}
which follow from the corresponding unit-sphere
volumes and the general geometric bound
\eqref{bh:clock-projection}.

\medskip
\noindent\textit{The number of states admitted by
the geometric restriction.---}
Having determined the statistical distribution of
the area in the state defined by the trace, we can address
a different question concerning the total number
of independent quantum states compatible with
the geometric restriction. The distinction is
important because the Lorentzian ensemble weights
states by $e^{-s}$, whereas the dimension of the
allowed Hilbert space counts every admissible
state with equal weight.

The relation between these two prescriptions is
contained in the weighted and unweighted measures
introduced in \eqref{bh:counting-measure},
\begin{equation}
 \dd N_L(s)=e^s\dd\mu_L(s).
\end{equation}
Although the semiclassical calculation does not
resolve the microscopic level spacings of the
area operator, the limiting weighted distribution
is sufficient to determine the leading exponential
growth of the cumulative state count.

For a fixed fractional area $0<y_0\leq1$, define
\begin{equation}
 N_L(y_0)=N_L([0,y_0s_*]),
\end{equation}
which counts the states satisfying both the
restriction on the clock reading $U\leq L$ and the additional
area restriction $s\leq y_0s_*$. Choosing
$0<\delta<y_0$, the contribution from the
interval $(y_0-\delta)s_*<s\leq y_0s_*$
provides a lower bound, while replacing the
factor $e^s$ by its maximal value throughout
the counted interval gives an upper bound.
Consequently,
\begin{equation}
 Z(L)e^{(y_0-\delta)s_*}
 \Pr_L(y_0-\delta<Y\leq y_0)
 \leq N_L(y_0)
 \leq Z(L)e^{y_0s_*}.
 \label{bh:count-bounds}
\end{equation}
The probability appearing in the lower bound
approaches the strictly positive quantity
$y_0^{c_D}-(y_0-\delta)^{c_D}$, while the
logarithm of the normalization grows only
logarithmically with $s_*$. Taking the large-area
limit at fixed $\delta$, and subsequently
letting $\delta\downarrow0$, therefore yields
\begin{equation}
 \log N_L(y_0)=y_0s_*+o(s_*),
 \qquad
 \log\dim P_L\cH=s_*+o(s_*).
 \label{bh:count-exponent}
\end{equation}
The second relation follows by setting $y_0=1$,
since the geometric bound ensures that every
state with bounded clock readings has area at most $s_*$.

The result establishes a leading exponential growth of the
cumulative state count at any fixed macroscopic fraction of
the allowed area, rather than a degeneracy
formula for an individual area eigenvalue.
In particular, the logarithm of the total
Hilbert-space dimension is controlled by the
maximal admissible area, whereas the von
Neumann entropy of the state defined by the trace is
controlled at leading order by its mean area.

This difference can be expressed more directly
by comparing the state defined by the trace $\rho_L$
with the uniform state on the same allowed Hilbert
space,
\begin{equation}
 \omega_L=\frac{P_L}{\operatorname{rank}P_L}.
\end{equation}
For a fixed $0<\delta<1$,
\eqref{bh:count-exponent} implies
\begin{equation}
 \Pr_{\omega_L}(Y\leq1-\delta)
 =\frac{N_L(1-\delta)}{N_L(1)}
 =\exp[-\delta s_*+o(s_*)].
\end{equation}
Uniform state counting is therefore
asymptotically concentrated near the maximal
relative area, despite the broad area
distribution of the state defined by the trace, for
which
\begin{equation}
 \Pr_{\rho_L}(Y\leq1-\delta)
 \longrightarrow(1-\delta)^{c_D}.
\end{equation}

Since the probability difference for any
set of spectral outcomes provides a lower bound on
the trace distance between the corresponding
states, taking $\delta\downarrow0$ after the
large-area limit gives
\begin{equation}
 \lim_{s_*\to\infty}
 \frac12\|\rho_L-\omega_L\|_1=1.
\end{equation}
Thus the state defined by the trace and the maximally
mixed state become perfectly distinguishable
in this ordered limit, even though they are
supported on precisely the same geometrically
allowed Hilbert space.

The nested family of allowed subspaces provides a
natural setting for examining how the density matrix
changes under a more restrictive condition on the size
of the gravitational region. Reducing the maximum clock
reading from $L$ to $\zeta L$, with $0<\zeta<1$, leaves
the relative statistical weights of the retained states
unchanged and amounts to conditioning the original state
on the smaller spectral subspace. The resulting density
operator and the probability of satisfying the stronger
geometric restriction are therefore given by
\begin{equation}
 \rho_{\zeta L}
 =\frac{P_{\zeta L}\rho_LP_{\zeta L}}{p_\zeta(L)},
 \qquad
 p_\zeta(L)=\frac{Z(\zeta L)}{Z(L)}
 \longrightarrow\zeta^{mc_D}.
 \label{bh:nested-state}
\end{equation}
Since the two density operators differ on their common
support only by an overall normalization, their relative
entropy, trace distance and squared fidelity can be
expressed entirely in terms of the retained probability.
In the macroscopic scaling limit at fixed $\zeta$, we obtain
\begin{equation}
 \begin{aligned}
 S_{\rm rel}(\rho_{\zeta L}\Vert\rho_L)
 &=-\log p_\zeta(L)\longrightarrow-mc_D\log\zeta,\\
 \frac12\|\rho_{\zeta L}-\rho_L\|_1
 &=1-p_\zeta(L)\longrightarrow1-\zeta^{mc_D},\\
 \mathsf F(\rho_{\zeta L},\rho_L)
 &=p_\zeta(L)\longrightarrow\zeta^{mc_D}.
 \end{aligned}
 \label{bh:nested-distances}
\end{equation}
The dimension-dependent exponent $mc_D$ thus governs
not only the distribution of clock readings but also
the statistical distinguishability of states associated
with different geometric restrictions. In contrast to
information measures obtained by tracing over spatial
subsystems, the quantities in \eqref{bh:nested-distances}
describe the consequences of changing the admissible
range of a dressed observable within a common
physical Hilbert space.

\medskip
\noindent\textit{The nonuniform replica limit and
R\'enyi statistics.---}
The broad area distribution of the Lorentzian
ensemble also has consequences for the replica
limit itself. In the fixed-area construction
of Sec.~\ref{sec:bhreplica}, the area is shared
by the cyclically joined copies and treated
as a prescribed collective variable. Once
the area is integrated over its full statistical
distribution, however, changing the replica
number changes the relative weight assigned
to macroscopically different areas.

This dependence can be examined directly from
the spectral representation, without constructing
additional gravitational replica saddles.
For the normalized state defined by the trace
$\rho_L=P_Le^{-\hat s}/Z(L)$, consider replica
numbers approaching unity according to
\begin{equation}
 n=1+\frac{\tau}{s_*},
\end{equation}
where $\tau$ is held fixed as $s_*$ becomes
large. This scaling compensates for the
macroscopic magnitude of the dimensionless
area, so that the change in the statistical
weight remains finite throughout the allowed
range of $Y=s/s_*$.

Using the spectral form of $\rho_L$, we obtain
the exact identity and its limiting value,
\begin{equation}
 \begin{aligned}
 \Tr\rho_L^{\,1+\tau/s_*}
 &=Z(L)^{-\tau/s_*}
 \left\langle e^{-\tau Y}\right\rangle_L\\
 &\longrightarrow
 \mathcal F_D(\tau)
 =c_D\int_0^1y^{c_D-1}e^{-\tau y}\dd y,
 \end{aligned}
 \label{bh:critical-replica}
\end{equation}
for every fixed real $\tau$. The normalization
factor tends to unity because
$\log Z(L)=o(s_*)$, and the remaining integral
is the Laplace transform of the limiting
normalized area distribution.

Introducing the R\'enyi entropies
\begin{equation}
 S_n=\frac{1}{1-n}\log\Tr\rho_L^n,
\end{equation}
the scaling relation
\eqref{bh:critical-replica} determines the
limiting crossover near replica number one.
Furthermore, on the support of $\rho_L$ the
modular Hamiltonian is
\begin{equation}
 -\log\rho_L=\hat s+\log Z(L),
\end{equation}
so that its fluctuations coincide with those
of the dimensionless area. The corresponding
large-area limits are
\begin{equation}
 \begin{aligned}
 \lim_{s_*\to\infty}
 \frac{S_{1+\tau/s_*}}{s_*}
 &=-\frac{\log\mathcal F_D(\tau)}{\tau},\\
 \lim_{s_*\to\infty}
 \frac{\operatorname{Var}_{\rho_L}(-\log\rho_L)}
 {s_*^2}
 &=\frac{c_D}{(1+c_D)^2(2+c_D)}.
 \end{aligned}
 \label{bh:critical-renyi}
\end{equation}
At $\tau=0$, the first expression is interpreted
by continuity and reduces to $c_D/(1+c_D)$,
in agreement with the leading von Neumann
entropy in \eqref{bh:entropy-main}. The
nonzero limiting variance shows that the
modular fluctuations remain macroscopic,
despite the existence of a well-defined
equilibrium scaling limit.

The behavior is qualitatively different
when the replica number is held fixed away
from unity. For fixed $n>0$, the exact
spectral relation
\begin{equation}
 \Tr\rho_L^n
 =Z(L)^{1-n}
 \left\langle e^{(1-n)s_*Y}\right\rangle_L
\end{equation}
contains an exponential reweighting whose strength
grows with the maximal allowed area. For
$n<1$, this reweighting favors configurations near
the upper area endpoint, whereas for $n>1$
it favors configurations near the lower
endpoint. Using the nonzero limiting
probabilities of macroscopic neighborhoods
of the corresponding endpoints gives
\begin{equation}
 \frac1{s_*}\log\Tr\rho_L^n
 \longrightarrow(1-n)_+,
\end{equation}
where $(x)_+=\max(x,0)$. It follows that
\begin{equation}
 \lim_{s_*\to\infty}\frac{S_n}{s_*}
 =
 \begin{cases}
 1, & 0<n<1,\\[2pt]
 \dfrac{c_D}{1+c_D}, & n=1,\\[6pt]
 0, & n>1.
 \end{cases}
\end{equation}
The limits $n\to1$ and $s_*\to\infty$
therefore do not commute, and the transition
between the fixed-$n$ regimes occurs within
a neighborhood of replica number one whose
width is of order $s_*^{-1}$.

This nonuniformity follows from the broad
area distribution of the Lorentzian ensemble
and does not require the assumption of a
singular change in the local gravitational
fluctuation operator. In particular, the
ordered limits above determine the leading
extensive R\'enyi behavior, but do not
establish the subleading asymptotics at
fixed replica number, which can depend
on the detailed spectral behavior near
the area endpoints.

The same scaling also determines the
limiting joint statistics in the
state reweighted by the replica power
\begin{equation}
 \rho_{L,\tau}
 =\frac{\rho_L^{\,1+\tau/s_*}}
 {\Tr\rho_L^{\,1+\tau/s_*}}.
\end{equation}
Since the ratio of statistical weights in this
state and the original state defined by the trace
depends only on the common area variable,
the limiting relation $Y=X^m$ is unchanged.
Writing $a=\min(x^m,y)$, we obtain
\begin{equation}
 \Pr_{L,\tau}(X\leq x,Y\leq y)
 \longrightarrow
 \frac{a^{c_D}\mathcal F_D(\tau a)}
 {\mathcal F_D(\tau)}.
\end{equation}
Thus the replica deformation reweights the
common clock--area distribution rather than
introducing independent fluctuations of the
two geometric observables.

\medskip
\noindent\textit{The dimension required to retain
a prescribed probability.---}
The distinction between the full Hilbert-space
dimension and the von Neumann entropy suggests
a further notion of dimension adapted directly
to the statistical preparation. Instead of
retaining every state compatible with the
geometric restriction, suppose that we wish
to identify the smallest subspace carrying
a prescribed probability $p$, with $0<p<1$,
in the state defined by the trace.

For an orthogonal projector $Q$ acting on
the allowed Hilbert space, the probability
retained by restricting to its range is
$\Tr(\rho_LQ)$. At fixed rank, this probability
is maximized by choosing the eigenvectors
associated with the largest eigenvalues of
$\rho_L$, which in the present ensemble are
ordered by increasing area. The optimal
subspace is therefore obtained by retaining
states in order of increasing $s$, with a
possible partial inclusion of the degeneracy
at the final retained area level.

According to the limiting distribution
$\Pr_L(Y\leq y)\to y^{c_D}$, the fractional
area threshold required to retain probability
$p$ approaches $p^{1/c_D}$. More precisely,
for sufficiently small $\delta>0$ and large
$s_*$, the cumulative probability below
$p^{1/c_D}-\delta$ is less than $p$, whereas
the cumulative probability below
$p^{1/c_D}+\delta$ exceeds $p$. Applying
the leading exponential growth of the state count \eqref{bh:count-exponent}
at these two thresholds and subsequently
letting $\delta\downarrow0$ gives
\begin{equation}
 \begin{aligned}
 r_p(L)
 &=\min_{Q:\,\Tr(\rho_LQ)\geq p}
 \operatorname{rank}Q,\\
 \log r_p(L)
 &=s_*p^{1/c_D}+o(s_*).
 \end{aligned}
 \label{bh:operational-rank}
\end{equation}
This minimum subspace dimension quantifies how
many independent states must be retained
to account for a prescribed fraction of
the state prepared by reflection,
without requiring the full Hilbert-space
dimension to be used.

The three measures of the size of the state space considered
in this subsection consequently differ
already at leading order in the maximal
dimensionless area:
\begin{equation}
 \begin{aligned}
 \frac{\log\dim P_L\cH}{s_*}
 &\longrightarrow1,\\
 \frac{S_L}{s_*}
 &\longrightarrow\frac{c_D}{1+c_D},\\
 \frac{\log r_p(L)}{s_*}
 &\longrightarrow p^{1/c_D}.
 \end{aligned}
\end{equation}
Their differences reflect the distinction
between counting every geometrically
admissible state, evaluating the statistical
entropy of the preparation, and
retaining a specified fraction of that
preparation's probability.

Within the equilibrium scaling ensemble,
the local replica determinant therefore
determines more than the logarithmic
correction to the black-hole entropy:
through the coefficient $c_D$, it also
fixes the macroscopic clock and area
statistics, the leading cumulative state
count, the crossover of the R\'enyi
entropies near replica number one, and
the minimum dimension of a subspace retaining a prescribed
probability in the selected quantum sector. The spectral consequences
\eqref{bh:critical-replica}--
\eqref{bh:operational-rank} hold for any
positive coefficient satisfying the
scaling assumptions above, and do not
constitute an independent evaluation of
additional interacting gravitational
replica saddles.

\subsection{Density of states at fixed mass and comparison with the stationary exterior calculation}
\label{sec:bhmass}

The entropy obtained in Sec.~\ref{sec:bhstatistics} characterizes
the density matrix associated with a geometrically restricted
region, in which the area is allowed to fluctuate subject to the
upper bound on the gravitational clock. Conventional calculations of
black-hole entropy, by contrast, usually characterize the number
of states at a prescribed mass, possibly with additional restrictions
on the angular momenta and other conserved charges. To compare our
Lorentzian construction with these calculations, we must therefore
translate the geometrically defined counting measure into a density
of states in the corresponding mass ensemble.

The conversion involves more than a change of variables between
the Schwarzschild--Tangherlini radius and the mass, since fluctuations
about the spherical saddle can carry nonvanishing angular momentum,
and configurations with the same mass need not have the same area.
Furthermore, once quantum corrections are included, the classical
relation between the geometric horizon area and the physical ADM
mass need not remain unchanged. Both effects must be distinguished
from the logarithmic contribution already contained in the
spectral density obtained from the fixed-area replica calculation.

\medskip
\noindent\textit{Identification of angular frames and physical angular
momentum.---}
Throughout this subsection, we consider the neutral rest-frame
ensemble in which the mass is specified and all angular-momentum
states are included in the counting measure. More precisely, the
quantity of interest is the smoothed number of states per unit mass,
$\dd N_L/\dd M$, with the mass interval measured in fixed microscopic
units and its location lying within the macroscopic interior of the
allowed subspace. This prescription differs both from an
ensemble in which the angular-momentum charges are fixed and from
one in which the trace is restricted to rotationally invariant states (see Sec.~3.2 of Ref.~\cite{BH_Sen2013}).

To understand how the angular degrees of freedom enter this
counting measure, recall that the cyclic replica construction
requires an identification of the geometric data carried by
neighboring copies across their common corner. At the spherical
stationary saddle, the residual relative rotations of the angular frames
that preserve the intrinsic corner metric belong to the rotation
group
\begin{equation}
 G_{\rm rot}=SO(m+1).
\end{equation}
The nonvanishing expansion in the other null direction fixes the relative
boost normalization once the transverse data have been matched,
so that there is no additional freedom in the relative boost
between the frames at fixed matched transverse geometry.

Let $R_j\in G_{\rm rot}$ denote the rotation identifying the
angular frames on the $j$th and $(j+1)$th replica copies, with
the final copy identified cyclically with the first. Since the
composition of these identifications must return the original
angular frame, their product satisfies
$R_n\cdots R_1=\mathbf 1$. Integrating over the relative rotations
with normalized Haar measure consequently gives
\begin{equation}
 \int_{G_{\rm rot}^n}
 \prod_{j=1}^n\dd R_j\,
 \delta_{G_{\rm rot}}(R_n\cdots R_1)=1,
\end{equation}
where $\delta_{G_{\rm rot}}$ is the group delta distribution
normalized with respect to the same Haar measure.

Thus, with the prescription for identifying angular frames adopted in
Sec.~\ref{sec:bhreplica}, the integration over relative angular
frames does not introduce an additional factor that scales with
the black-hole radius. In particular, identifying the product of
the relative rotations with the identity is not equivalent to
projecting the physical Hilbert space onto its rotational-singlet
sector. For a representation $\mathcal R$ of the rotation group,
the character evaluated at the identified group element is
$\chi_{\mathcal R}(\mathbf 1)=\dim\mathcal R$, so that the magnetic
multiplicities of the physical angular-momentum states remain
included in the trace.

The physical angular momenta must therefore be distinguished from
the relative rotations of the angular frames used to join the replica
geometries. Whereas the latter specify how the angular frames are
identified across the common corner, the former are dynamical
charges determined by the null geometry and, in
particular, by the normal connection $\omega_A$.

\medskip
\noindent\textit{Angular-momentum fluctuations about the spherical
saddle.---}
The generators of tangential corner transformations were obtained
in Sec.~\ref{letter:phase} from the reduced symplectic structure.
Specializing these transformations to the rotational symmetries
of a round $m$-sphere, let $X_I^A$ denote a basis of rotational
Killing vector fields, where
$I=1,\ldots,m(m+1)/2$, normalized according to the standard
generators of rotations in the spatial coordinate planes.
Since the Schwarzschild--Tangherlini background carries no angular
momentum, the leading variation of the corresponding charges
is
\begin{equation}
 \delta J_I
 =\frac1{8\pi G_D}\int_S X_I^A\delta\omega_A\dd A,
 \qquad
 \partial_v\delta J_I=0.
 \label{bh:angular-charge}
\end{equation}
Here $\delta\omega_A$ is the linearized normal connection,
and the second relation expresses the conservation of the
linearized rotational charges along the spherical null boundary.

This conservation property follows directly from the
transport equation for the normal connection \eqref{cl:codazzi}.
Upon linearizing about the static background, contracting
the equation with $X_I^A$, and integrating over a round cut,
the term proportional to the expansion along the generators combines
with the derivative of the area measure to produce the total
derivative along the null generator of $\delta J_I$. The angular-gradient
terms integrate to zero because the rotational Killing fields
are divergence free, while the shear-divergence term vanishes
after integration by parts by virtue of the Killing equation
$D_{(A}X_{I,B)}=0$.

The magnitude of these charge fluctuations can be determined
from the scaling of the quadratic gravitational action.
Let $\bar\gamma$ collectively denote the dimensionless
fluctuations about the spherical saddle after the radius zero mode has been separated. In the Gaussian approximation,
the dimensionless quadratic action takes the schematic form
\begin{equation}
 \mathcal I^{(2)}
 =\frac{s}{2}
 (\bar\gamma,\bar H_\perp\bar\gamma),
\end{equation}
where $\bar H_\perp$ denotes the dimensionless fluctuation
operator with the boundary and contour prescriptions of
Sec.~\ref{sec:bhreplica}. Consequently, the typical
dimensionless fluctuations are of order $s^{-1/2}$.

Since the angular-momentum charges are linear in the metric
perturbations and inherit the overall normalization of the
Einstein symplectic structure, their leading dependence on the
fluctuations can be written as
\begin{equation}
 \frac{J_I}{\hbar}=sB_I\bar\gamma,
\end{equation}
where $B_I$ is the dimensionless linear functional obtained
from \eqref{bh:angular-charge}. It follows that the natural
variables describing the angular-momentum fluctuations are
\begin{equation}
 j_I=\frac{J_I}{\hbar\sqrt{s}},
\end{equation}
which remain of order unity in the large-area limit.

For the regular nondegenerate Gaussian preparation considered
here, these variables possess a finite, scale-independent
covariance matrix $C$, determined by the contour propagator
and the boundary state. Thus the typical angular momenta
grow as $\hbar\sqrt{s}$, even though their corresponding
dimensionless rotational deformation of the stationary
geometry becomes small.

Although the rotation group is nonabelian, the commutators
of the scaled charges $j_I$ are suppressed by $s^{-1/2}$
in this semiclassical regime. Their leading Gaussian
distribution can therefore be described in terms of
commuting charge components, without interpreting this
description as an exact simultaneous quantum measurement
of all the rotation generators.

\medskip
\noindent\textit{Density of states from the classical area--mass relation.---}
Having identified the scale of the angular-momentum
fluctuations, we can determine how they affect the relation
between the geometric area appearing in the Lorentzian trace
and the mass assigned to a stationary black hole.

For a prescribed mass $M$, let $b$ denote the radius of the
nonrotating Schwarzschild--Tangherlini solution with that
mass, and introduce the corresponding dimensionless reference
area
\begin{equation}
 s_M=\frac{\Omega_m b^m}{4G_D\hbar},
 \qquad
 M=\frac{m\Omega_m b^{m-1}}{16\pi G_D}.
\end{equation}
The quantity $s_M$ therefore represents the maximal
stationary horizon area at the prescribed mass within
the small-angular-momentum family considered below, whereas $s$ denotes
the actual geometric area of a configuration contributing
to the counting measure.

To determine their difference, consider the small-angular-momentum
limit of the Myers--Perry family of asymptotically flat vacuum
black holes \cite{MyersPerry1986,BH_Myers2011}. In its canonical rotation
planes, the angular momenta $J_i$ are related to the rotation
parameters $a_i$ by
\begin{equation}
 a_i=\frac{mJ_i}{2M},
 \qquad
 i=1,\ldots,\left\lfloor\frac{m+1}{2}\right\rfloor.
\end{equation}
Writing $r_+$ for the outer horizon radius of the rotating
solution, the horizon equation and area are
\begin{equation}
 b^{m-1}
 =r_+^{m-1}\prod_i
 \left(1+\frac{a_i^2}{r_+^2}\right),
 \qquad
 A=\Omega_m b^{m-1}r_+.
\end{equation}
At fixed mass, and hence fixed $b$, expanding the horizon
equation to quadratic order in the rotation parameters gives
\begin{equation}
 \frac{r_+}{b}
 =1-\frac1{m-1}\sum_i\frac{a_i^2}{b^2}
 +O\left(\frac{(\sum_i a_i^2)^2}{b^4}\right).
\end{equation}
Consequently, the rotating solution has a smaller horizon
area than the nonrotating solution of the same mass, with
the leading deficit given by
\begin{equation}
 \begin{aligned}
 s_M-s
 &=\frac{4\pi^2}{(m-1)s_M}
 \sum_I(J_I/\hbar)^2\\
 &\quad
 +O\left(
 \frac{(\sum_I(J_I/\hbar)^2)^2}{s_M^3}
 \right),\\
 \frac{\dd s_M}{\dd M}
 &=\frac{4\pi b}{(m-1)\hbar}.
 \end{aligned}
 \label{bh:spin-mass}
\end{equation}
The sum over $I$ denotes the rotation-invariant squared norm
of the antisymmetric angular-momentum tensor, normalized
such that it equals the sum of the squared angular momenta
in the canonical rotation planes.

The scaling established in the preceding discussion now
becomes important. In the Gaussian fluctuation regime,
$J_I/\hbar=O(\sqrt{s_M})$, so that the difference $s_M-s$
is of order unity, while the quartic correction in
\eqref{bh:spin-mass} is of order $s_M^{-1}$. Hence the
physical angular-momentum fluctuations produce a finite
shift in the dimensionless area at fixed mass, rather
than a shift that grows logarithmically or as a positive
power of the area.

In particular, replacing the fixed-area constraint in
the replica integral by the corresponding mass constraint,
expressed in units of $s_M$, does not change the scaling
of the collective radius measure to logarithmic order.
The exponential factor $e^s$ appearing in the unweighted
counting measure can instead be written as
$e^{s_M}e^{s-s_M}$, with the second factor accounting for
the reduction of the horizon area by angular momentum.

Introducing the scaled Gaussian charge vector
$\mathbf j=\mathbf J/(\hbar\sqrt{s_M})$ and the decrease in area
due to rotation $\Delta=s_M-s$, the same quadratic calculation
determines their joint generating function. For a real
vector source $\mathbf h$ and $t\geq0$, its leading
Gaussian expression is
\begin{equation}
 \begin{aligned}
 \left\langle e^{\mathbf h^T\mathbf j-t\Delta}\right\rangle_A
 &=\frac{\exp(\frac12\mathbf h^TC_t\mathbf h)}
 {\sqrt{\det(I+8\pi^2tC/(D-3))}},\\
 C_t&=\left(C^{-1}+\frac{8\pi^2t}{D-3}I\right)^{-1}.
 \end{aligned}
 \label{bh:spin-generating}
\end{equation}
Here the subscript $A$ denotes the fixed-area preparation.
The conversion to fixed mass corresponds to an exponential
reweighting of the decrease in area due to rotation, giving
\begin{equation}
 \dd P_M=\frac{e^{-\Delta}}
 {\langle e^{-\Delta}\rangle_A}\dd P_A,
 \qquad
 C_M=\left(C^{-1}+\frac{8\pi^2}{D-3}I\right)^{-1}.
 \label{bh:spin-tilt}
\end{equation}
Thus the fixed-mass constraint suppresses rotational
fluctuations relative to the fixed-area ensemble.
The normalization of this change of measure is obtained
from \eqref{bh:spin-generating} at $t=1$ and
$\mathbf h=0$, and contributes no additional logarithm
when the covariance $C$ is independent of the overall
black-hole scale.

It is important here that the angular-momentum states
were already included in the fixed-area trace, so that
the Gaussian average describes the change in their
statistical weight under the mass constraint rather than
a new independent integration over uncounted rotational
degrees of freedom.

The only additional scale-dependent factor in the
conversion to a density per unit mass is consequently
the Jacobian $\dd s_M/\dd M$ in
\eqref{bh:spin-mass}. Combining this factor with the
density of states per unit dimensionless area obtained in
Sec.~\ref{sec:bhreplica}, and using
$b\propto s_M^{1/m}$ at fixed microscopic couplings,
we obtain
\begin{equation}
 \begin{aligned}
 \log\frac{\dd N_L}{\dd M}
 &=s_M+c_M^{\rm cl}\log s_M+O(1),\\
 c_M^{\rm cl}
 &=w_D+\frac1m
 =\frac{K_D^{\rm cone}}m-\frac12+\frac1m.
 \end{aligned}
 \label{bh:mass-classical}
\end{equation}
The superscript ${\rm cl}$ indicates that the mass is
assigned to the field configuration through the
classical stationary area--mass relation, including the
small-angular-momentum correction. The result nevertheless incorporates
the one-loop gravitational fluctuations through the
fixed-area spectral density and the collective-coordinate measure.

The distinction between the entropy coefficient $c_D$
of the complete state with bounded clock readings and the coefficient
$c_M^{\rm cl}$ of the density of states per unit mass is therefore
\begin{equation}
 c_M^{\rm cl}=c_D-1+\frac1m.
\end{equation}
The subtraction of one removes the factor associated with
integrating the density over a macroscopic area interval,
while the contribution $1/m$ arises from expressing the
remaining density per unit mass rather than per unit
dimensionless area.

\medskip
\noindent\textit{The density at fixed physical ADM mass.---}
The mass conversion above is formulated in terms of the
geometric horizon area and the classical stationary
relation between area, mass and angular momentum.
To compare it with a conventional stationary-exterior
calculation, however, one must also account for the fact
that the physical ADM mass is defined by the asymptotic
charges of the quantum-corrected geometry.

Suppose that a stationary asymptotically flat exterior of
the same renormalized gravitational theory is attached to
the null-cone region, and that the dimensionless boundary
geometry is scaled while the local renormalized couplings
are held fixed. In this setting, the one-loop effective
action can modify the relation between the geometric
horizon area and the physical ADM mass, potentially
introducing a logarithmic correction that contributes
at the same order as the explicit logarithm of the
spectral density obtained from the fixed-area replica calculation.

To distinguish the two contributions, let $K_D^{\rm ext}$
denote the integrated on-shell local heat coefficient
evaluated on the smooth stationary exterior with the
period $2\pi/\kappa_H$ required for regularity in the continued
normal plane. Unlike
$K_D^{\rm cone}$, which measures the response of the
local fluctuation determinant to a conical deformation
at fixed geometric area, $K_D^{\rm ext}$ is determined
by the integrated local heat-kernel invariant on the smooth stationary
solution.

The relation between these coefficients follows from
the stationary first-law identity with varying couplings derived in
Appendix~\ref{app:bhmass}. In the same off-shell metric
variables as those used in the conical calculation, and
in the absence of an additional macroscopic scale, the
induced logarithmic shift of the geometric area at fixed
physical mass is
\begin{equation}
 \left.\delta s_{\rm geom}\right|_M
 =(K_D^{\rm ext}-K_D^{\rm cone})
 \log(b/\ell_P).
\end{equation}
Here $s_M$ continues to denote the classical reference
area associated with the specified mass, whereas
$\delta s_{\rm geom}|_M$ describes the logarithmic
correction to the actual dimensionless geometric
horizon area relative to that reference value.

The explicit conical contribution and the area shift
must therefore be combined before expressing the
state count in terms of the physical mass. Assuming
the stated matching condition for the reduced and covariant measures in
\eqref{bh:measure-matching}, the result is
\begin{equation}
 \begin{aligned}
 \left.\delta s_{\rm geom}\right|_M
 &=(K_D^{\rm ext}-K_D^{\rm cone})
 \log(b/\ell_P),\\
 c_M^{\rm ADM}
 &=c_M^{\rm cl}
 +\frac{K_D^{\rm ext}-K_D^{\rm cone}}m\\
 &=\frac{K_D^{\rm ext}}m
 -\frac{D-4}{2(D-2)}.
 \end{aligned}
 \label{bh:mass-adm}
\end{equation}
The logarithmic correction to the area--mass relation
does not modify the leading scaling of the collective
radius Jacobian or the mass Jacobian, so that these
contributions remain unchanged at the logarithmic
order considered here.

This conversion has an important conceptual consequence.
The separate assignment of the logarithm to the geometric
area shift and to the explicit local entropy correction
depends on the off-shell metric convention, since terms
that vanish on the smooth Einstein background can still
contribute to the variation of the heat-kernel coefficient under a conical deformation. Their
combined contribution at fixed physical ADM mass,
however, is determined by the integrated coefficient
on the smooth stationary exterior within the stated
renormalized theory.

In four dimensions the smooth and conical coefficients
coincide, so that the distinction between the classical
mass conversion and the fixed-ADM-mass calculation
does not affect the local logarithmic correction. Under the same
boundary assumptions, both local coefficients vanish
in odd spacetime dimensions. In six dimensions, by
contrast, the integrated smooth coefficient obtained
in Appendix~\ref{app:bhmass} is
\begin{equation}
 K_6^{\rm ext}=-\frac{739}{1260},
 \qquad
 K_6^{\rm cone}=-\frac{2279}{1260},
\end{equation}
and their difference produces the nonvanishing shift
\begin{equation}
 \left.\delta s_{\rm geom}\right|_M
 =\frac{11}{9}\log(b/\ell_P).
\end{equation}
The distinction between the geometric-area description
of the interior and the stationary description at fixed
physical mass consequently becomes quantitative in six
dimensions, even though both calculations are performed
within the same gravitational theory.

\begin{table}[htbp]
 \centering
 \caption{Logarithmic coefficients of the density of states
 per unit mass, summed over angular momenta and expressed per
 $\log s_M$, for the classical mass conversion and
 the stationary ensemble at fixed physical ADM mass.
 The results assume matching of the reduced and covariant measures at logarithmic order
 and the conditions on the stationary exterior stated in the text.}
 \label{tab:bhmass}
 \begin{tabular}{@{}cccc@{}}
 \toprule
 $D$ & $K_D^{\rm ext}$ & $c_M^{\rm cl}$ & $c_M^{\rm ADM}$\\
 \midrule
 $4$ & $212/45$ & $106/45$ & $106/45$\\
 $5$ & $0$ & $-1/6$ & $-1/6$\\
 $6$ & $-739/1260$ & $-3539/5040$ & $-1999/5040$\\
 odd $D\geq5$ & $0$
 & $(4-D)/(2(D-2))$ & $(4-D)/(2(D-2))$\\
 \bottomrule
 \end{tabular}
\end{table}

\medskip
\noindent\textit{Comparison with the macroscopic
entropy calculation.---}
We are now in a position to compare the Lorentzian
null-cone result with the independent macroscopic
calculation of logarithmic corrections to nonextremal
black-hole entropy. In the terminology of
Sec.~3.2 of Ref.~\cite{BH_Sen2013}, the ensemble considered here
corresponds to the mixed ensemble in which the
mass and any nonrotational conserved charges are
specified, while the angular momenta are summed.

For neutral vacuum black holes in their rest frame,
the macroscopic calculation gives a logarithmic
contribution of the form
\begin{equation}
 \Delta S_{\rm mixed}
 =\left(C_{\rm local}-\frac{D-4}{2}\right)
 \log(b/\ell_P),
\end{equation}
where $C_{\rm local}$ is determined by the integrated
local heat coefficient of the massless gravitational
fluctuations on the smooth stationary exterior.
Since $s_M\propto b^{D-2}$, this result can equivalently
be written as
\begin{equation}
 S_{\rm mixed}(M)
 =s_M+
 \left[
 \frac{C_{\rm local}}{D-2}
 -\frac{D-4}{2(D-2)}
 \right]\log s_M+O(1).
\end{equation}
Identifying the heat-kernel coefficient on the smooth stationary exterior
$C_{\rm local}$ with $K_D^{\rm ext}$, we recover
precisely the formula for converting between ensembles
\eqref{bh:mass-adm}.

In particular, the four-dimensional result
$c_M^{\rm ADM}=106/45$ reproduces the benchmark
obtained in Ref.~\cite{Chandrasekaran2026} and agrees
with the macroscopic calculation of
Ref.~\cite{BH_Sen2013}. The odd-dimensional result
also agrees with the absence of a local logarithmic contribution from the heat
kernel, leaving only the contributions from
the collective radius measure and the conversion
to a density per unit mass.

The six-dimensional comparison is more informative,
since it requires distinguishing the variation of
the heat-kernel coefficient under a conical deformation from the integrated smooth
on-shell coefficient. The latter is obtained from
the smooth one-loop divergence and its integral
over the stationary exterior, rather than by
importing a numerical conical coefficient from
the macroscopic entropy formula. Agreement at
fixed physical ADM mass therefore provides a
consistency check of the area--mass conversion
and of the treatment of the collective measure,
but does not independently establish the matching
between the reduced Lorentzian and covariant
conical functional measures.

The relation between the two descriptions may
thus be summarized as follows. The null-cone
construction assigns a statistical meaning to
the geometric area through the Einstein corner
boost, while the stationary-exterior calculation
characterizes the density of states in terms
of an asymptotically defined conserved mass.
At leading order these descriptions are related
by the classical stationary geometry, whereas
at logarithmic order their comparison requires
both the statistical conversion of ensembles
and the quantum correction to the area--mass
relation. It is precisely this latter distinction,
not resolved by the four-dimensional local
calculation, that becomes essential in higher
even spacetime dimensions.

\section{Discussion: state counting in vacuum and with matter}
\label{sec:bhdiscussion}

The entropy calculation uses the physical geometric observables and canonical reduction of the first two sections, but makes additional assumptions about their quantum realization. In particular a bound on the gravitational clock reading need not constrain every transverse mode, a formally positive exponential need not define an operator on a dense domain, and a self-adjoint operator can have bounded spectral intervals of infinite multiplicity. These are distinct issues from the one-loop evaluation of a specified Lorentzian trace \cite{Chandrasekaran2026,Mogni2026,Silva2026}. Other quantization proposals for null geometry, including the quantum Raychaudhuri construction and the algebra obtained by gluing quantized null hypersurfaces \cite{CiambelliFreidelLeigh2024b,CiambelliKlinger2026}, address related questions without establishing the clock spectrum in the representation considered here. To delimit the conclusions of Sec.~\ref{sec:bhentropy}, we describe the radiative estimate available in vacuum and the principal obstructions that survive in the more general Einstein--scalar theory.

In higher-dimensional vacuum gravity the transverse constraint supplies information absent from the gravitational clock. For closed affine cuts it gives $\partial_u\int\bar\theta\dd A=-\tfrac12\int R[q]\dd A+\int|\omega|^2\dd A+\Lambda A$. In four dimensions the curvature integral of a spherical cut is topological, whereas for $m>2$ it has a nontrivial Hessian of indefinite sign on volume-preserving shape variations. Appendix~\ref{app:bhfocusing} combines this Hessian with the radial shear and normal-connection constraints on an auxiliary round causal diamond in flat spacetime, truncated by caps, with the conformal metric and normal connection fixed at the endpoints. In particular the potentially negative quadratic form for scalar-type metric harmonics becomes positive after the transport equation has been used. For a finite dimensionless bound $Q_*$ on the quadratic functional determined by the endpoint expansions, quantization gives the following bounds on the number of one-particle eigenvalues of the resulting operator below $\nu$ and on the number of radiative states satisfying the bound:
\begin{equation}
 N_{\rm rad}(\nu)\lesssim_{m,\epsilon}(s\nu)^{m+1},\qquad
 \log d_{\rm rad}\lesssim_{m,\epsilon}1+(sQ_*)^{(m+1)/(m+2)}.
 \label{bh:radiative-summary}
\end{equation}
The new exponents are $4/5$ and $5/6$ in five and six dimensions, respectively, compared with $3/4$ in four dimensions for states satisfying this bound on the quadratic operator. The derivation is not a count of the full black-hole Hilbert space, and this bound is not implied by the affine cutoff alone. It uses endpoint data and a fixed nonzero ratio of the initial and final local areal radii, with no assertion of a uniform bound when the cap is removed or of the same positive lower bound controlling radial and angular derivatives at the Tangherlini horizon. The latter is a different background with a different radial coefficient. A complementary nonlinear localization estimate in the same appendix follows from the clock and the nonpositive curvature of the space of positive-definite unimodular transverse metrics; it constrains the symplectic area of profiles localized in shrinking angular patches without proving that the spectral subspaces selected by a finite upper bound on the clock reading are finite dimensional in the continuum theory.

For the coupled theory a particularly direct obstruction is the physical global shift symmetry of a canonical massless scalar field. Let $V(a)$ implement scalar shifts by $a\in\mathbb R$ and suppose a measurement of the scalar field value, defined using geometric reference data, has a normalized covariant positive operator-valued measure (POVM) $E$, so $V(a)E(B)V(a)^*=E(B+a)$. A nonzero geometric projector $P$ commuting with every $V(a)$ cannot have finite rank $d$. Indeed, if it did, $\nu(B)=d^{-1}\Tr(PE(B)P)$ would be a translation-invariant probability measure on $\mathbb R$, which is impossible by partition into unit intervals. Thus under the stated covariance,
\begin{equation}
 [P,V(a)]=0\quad(\forall a),\qquad E(\mathbb R)=I,\qquad P\ne0
 \quad\Longrightarrow\quad\operatorname{rank}P=\infty.
 \label{qu:shift-obstruction}
\end{equation}
This conclusion does not depend on the detailed form of the clock or on a sharp observable for the scalar field value. For a bounded-area sector it also makes the norm of the reflected state in \eqref{bh:reflected-trace} divergent if the statistical weight determined by the Einstein corner charge is assigned to all such states. Fixing the boundary value of the scalar field, compactifying the target or gauging the shift symmetry changes the hypotheses, rather than proving the finite-rank property for the original unrestricted theory. In particular the exact reduced scalar family at the end of Sec.~\ref{letter:phase} gives a concrete self-adjoint clock with an infinite-dimensional spectral subspace for a bounded momentum interval. No contribution of the scalar field to the black-hole determinant is assumed in this work.

The continuum clock also involves a composite-operator problem. The local covariant construction of Wick polynomials \cite{HollandsWald2001} does not by itself imply that such composite fields can be restricted to a null hypersurface. Even at fixed geometry a free null current $J=\partial_v\phi$ has covariance $-\hbar\delta^{(m)}(y)/(4\pi(v-i0)^2)$, whereas the connected two-point function of the normal-ordered square is proportional to the square of this distribution. The existence of smeared currents therefore does not guarantee that the stress tensor can be smeared only within a sharply defined null hypersurface; smearing in the second null direction or a specified measurement with finite resolution is needed; for the related discussion of smearing in the proposed smeared null energy condition, see Ref.~\cite{FreivogelKrommydas2018}. Even if a positive clock operator can be constructed at fixed resolution, its spectral subspaces below a finite cutoff need not be finite dimensional, because a compact family of one-particle smearing vectors in an infinite-dimensional one-particle space has orthogonal directions with arbitrarily small overlaps. Even in reductions to finitely many canonical pairs, the individual exponential operators need not have a nontrivial common domain. As a simple illustration, for $[Q,P]=i\hbar I$ the form $u\|e^{\alpha Q^2/2}\psi\|^2+v\|e^{\beta P^2/2}\psi\|^2$ with $u,v,\alpha,\beta>0$ has a dense domain for $\hbar^2\alpha\beta<1$, by using Hermite functions of an intermediate Gaussian width, but a trivial common domain for $\hbar^2\alpha\beta\geq1$ by the Gaussian-weighted Fourier uniqueness theorem \cite{HormanderBeurling}. In the subcritical case the oscillator bound obtained from $e^x\geq1+x$ implies compact resolvent for this specified operator for one canonical pair. These examples distinguish existence of the gravitational clock operator from finite dimensionality of its bounded spectral subspaces and explain why neither follows from a formal positive classical expression. Even monotone convergence of nonnegative closed forms can lead to a limit with a nondense domain, for which the general representation is by a self-adjoint relation rather than a densely defined operator \cite{BehrndtHassiDeSnooWietsma2010}. In fixed-background linearized gravity, the analyses in Refs.~\cite{Mogni2026,Silva2026} illustrate distinct difficulties with the removal of the cutoff and the positivity of vacuum-subtracted focusing. Neither result establishes the continuum properties of the nonlinear clock assumed here.

Finally, the nonlinear Raychaudhuri constraint permits large focusing concentrated in a sufficiently narrow interval near the final cut, and it does not measure angular gradients directly, as demonstrated in Sec.~\ref{letter:geometry}. Regular propagation between the two null boundaries can strengthen such bounds, but neither a fixed-background radial argument nor a finite-mode regulator proves uniform bounds on angular derivatives throughout the physical solution space of the coupled theory. These limitations do not remove the usefulness of the vacuum equilibrium calculation; they specify the assumptions needed to interpret it as a physical state count. In the vacuum calculation the area-dependent statistical weight, the replica normalization and the macroscopic clock distribution have separate roles. The main quantitative results are the dimension-dependent local coefficient, the measure for the radius mode, the logarithmic entropy correction and spectral statistics for the ensemble with bounded clock readings, and the six-dimensional distinction between geometric area and physical mass. Establishing the comparison of the reduced and covariant measures \eqref{bh:measure-matching}, as well as a continuum representation with the stated clock and reflection properties, remains necessary for deriving the proposed higher-dimensional extension from the algebraic quantization without the additional assumptions stated above.

\section{Conclusions}
\label{sec:conclusions}

In this work, we have taken a step towards a generalization of the null-cone formulation of gravity to the presence of matter and to arbitrary spacetime dimension. For Einstein gravity coupled to a nonlinear sigma model in $D\geq3$, we have developed the characteristic formulation and reduced phase-space description, incorporating the contributions of matter to gravitational focusing, the transverse transport equations, and the boundary and corner structures associated with finite null hypersurfaces. An important aspect of this construction is the distinction between the canonical description of the radiative degrees of freedom and the algebra of gravitationally dressed observables. Even when the gravitational and scalar contributions to the radiative symplectic structure decouple at fixed local area density, their dressed observables remain coupled through the dependence of the affine embedding on the dynamical fields.

The inclusion of matter raises a more fundamental question concerning the extent to which geometric restrictions can constrain the quantum state space of a finite spacetime region. Our analysis demonstrates that, although a bound on the gravitational clock restricts the corner area and certain integrated properties of the matter profiles, it need not determine the underlying scalar field configuration or provide sufficient control over its independent degrees of freedom. This distinction becomes particularly significant upon quantization, where the global structure of the matter configuration space can play a decisive role in determining the spectral properties of geometrically restricted observables. The examples of compact and noncompact scalar targets illustrate why the finite dimensionality of the allowed quantum sector cannot, in general, be inferred from gravitational focusing alone. These observations complement the recent investigations of the continuum realization of the null-cone proposal \cite{Chandrasekaran2026,Mogni2026,Silva2026} and identify additional questions that arise in extending the construction beyond vacuum gravity.

Turning to vacuum Einstein gravity, we have developed the higher-dimensional generalization of the Lorentzian black-hole entropy calculation, distinguishing the statistical weight associated with the Einstein corner charge from the contributions of the local gravitational fluctuation determinant and the collective-coordinate measure. Within the specified one-loop prescription, and subject to the assumptions concerning measure matching and equilibrium scaling, these contributions determine the dimension dependence of the logarithmic corrections to the entropy, together with the macroscopic statistics of the geometric observables and the spectral properties of the corresponding quantum ensembles. The comparison between five and six spacetime dimensions reveals a substantially different statistical behavior, while the conversion to the ensemble at fixed physical ADM mass highlights the importance of distinguishing the conical response of the fluctuation determinant from its integrated value on the smooth stationary exterior. In particular, accounting for the quantum correction to the relation between geometric horizon area and physical mass allows us to recover the conventional mixed-ensemble result \cite{BH_Sen2013} within the assumptions adopted here.

Several questions remain open on the way towards a more complete quantum formulation. Among the most important are the construction of a continuum representation of the coupled observable algebra with well-defined geometric restrictions, the establishment of consistent quantum gluing conditions, and the derivation of the relation between the reduced and covariant replica measures. More generally, understanding which additional geometric or dynamical conditions are necessary to constrain the matter degrees of freedom may be essential for extending the finite-dimensionality argument beyond pure gravity. The classical and semiclassical constructions developed in this work provide a starting point for addressing these questions and clarify the extent to which the relation between null geometry, quantum state counting and gravitational entropy depends on the matter content and dimensionality of spacetime.

\appendix
\numberwithin{equation}{section}

\section{First-order action and boundary Hamiltonian}
\label{app:palatini}

The formulation for a finite spacetime region of \eqref{cl:action} admits a first-order description in
every $D=n+2\geq3$, which is useful for identifying the gravitational constraints and
the Hamiltonian associated with the motion of the spacelike caps. We work in the
invertible coframe sector, where $g_{ab}=\eta_{\alpha\beta}e_a^\alpha e_b^\beta$ with
internal Lorentz metric $\eta_{\alpha\beta}$, and impose simplicity by constructing the
gravitational momentum directly from exterior products of the coframe rather than
introducing an independent form and a separate simplicity multiplier.

\textit{First-order bulk action.---} Let $e^\alpha$ be the coframe one-forms and
$\omega^{\alpha\beta}=-\omega^{\beta\alpha}$ an independent Lorentz connection, with
internal indices $\alpha,\beta$ distinguished from the target-space indices $I,J$ of the
scalar field $\Phi$. The natural $n$-form constructed from the coframe and the curvature
two-form of the connection are
\begin{equation}
 \begin{aligned}
 \boldsymbol\Sigma_{\alpha\beta}
 &=\frac1{n!}\epsilon_{\alpha\beta\gamma_1\cdots\gamma_n}
 e^{\gamma_1}\wedge\cdots\wedge e^{\gamma_n},\\
 F^{\alpha\beta}&=\dd\omega^{\alpha\beta}
 +\omega^\alpha{}_{\gamma}\wedge\omega^{\gamma\beta}.
 \end{aligned}
\end{equation}
Here $\epsilon_{\alpha\beta\gamma_1\cdots\gamma_n}$ is the internal alternating tensor
with orientation chosen consistently with the spacetime volume form. Writing
$\epsilon_e$ for the oriented coframe volume and $*$ for the spacetime Hodge dual
determined by $e$, the bulk action corresponding to \eqref{cl:action} is
\begin{equation}
 I_0=\frac1{16\pi G}\int_M
 \bigl(\boldsymbol\Sigma_{\alpha\beta}\wedge F^{\alpha\beta}
       -2\Lambda\epsilon_e\bigr)
 -\int_M\left(\frac12H_{IJ}\dd\Phi^I\wedge*\dd\Phi^J
                   +V\epsilon_e\right).
 \label{app:palatini:action}
\end{equation}
The scalar action depends on the coframe through the metric, volume form and Hodge dual,
but not on the independent Lorentz connection; the connection of the target metric $H$
appearing in the scalar field equation is a distinct geometrical object.

Consequently, the scalar fields introduce no Lorentz spin current into the connection
equation. Using $\delta F=D_\omega\delta\omega$, with $D_\omega$ the exterior
Lorentz-covariant derivative, the connection variation of the gravitational action can
be written as
\begin{equation}
 \begin{aligned}
 16\pi G\,\delta_\omega I_0={}&
 \int_M\delta\omega^{\alpha\beta}\wedge
                 D_\omega\boldsymbol\Sigma_{\alpha\beta}\\
 &+\int_{\partial M}\delta\omega^{\alpha\beta}
                       \wedge\boldsymbol\Sigma_{\alpha\beta}.
 \end{aligned}
\end{equation}
The resulting bulk equation $D_\omega\boldsymbol\Sigma_{\alpha\beta}=0$ is algebraic in
the torsion $T^\alpha=D_\omega e^\alpha$, since differentiating the coframe expression
for $\boldsymbol\Sigma$ gives
\begin{equation}
 D_\omega\boldsymbol\Sigma_{\alpha\beta}
 =\frac{\epsilon_{\alpha\beta\gamma_1\cdots\gamma_n}}{(n-1)!}
 T^{\gamma_1}\wedge e^{\gamma_2}\wedge\cdots\wedge e^{\gamma_n}.
\end{equation}
For an invertible coframe in $D>2$, this equation implies $T^\alpha=0$, uniquely
determining the torsion-free metric-compatible connection $\omega(e)$. Substituting it
into the curvature term gives $\boldsymbol\Sigma_{\alpha\beta}\wedge
F^{\alpha\beta}=R[g]\epsilon_e$ and recovers \eqref{cl:equations} without a
four-dimensional Pleba\'nski multiplier construction \cite{Plebanski1977}. For a related analysis of constraints in first-order gravity on a null hypersurface, see Ref.~\cite{AlexandrovSpeziale2015}. The equivalence of the bulk
equations must, however, be supplemented by a consistent choice of boundary terms for a
finite region.

\textit{Boundary prescription and normal frames.---} Before varying the cuts and
reference frames, we specify the Dirichlet boundary action with fixed normalization of the null
generators, following the construction with spacelike caps in Ref.~\cite{Chandrasekaran2026}.
For related boundary and joint terms in metric and tetrad formulations, see also
Refs.~\cite{Hayward1993,LehnerMyersPoissonSorkin2016,JubbSamuelSorkinSurya2017}. The null boundaries $N_p,N_q$,
with future-directed generators $k_p,k_q$, meet at the common spacelike corner $S$,
while the initial and final spacelike caps $\Sigma_0,\Sigma_1$, with future unit normals
$u_0,u_1$, intersect the corresponding faces at $C_0,C_1$. With $k_j=\partial_{s_j}$ and
$s_j$ increasing along each generator, we use the positive measure $\eta_j=\dd s_j\dd A$
and encode the boundary orientations separately by $\epsilon_p=+1$ and $\epsilon_q=-1$,
writing $A(C)=\int_C\dd A$ for the area of a cut.

To express the boundary action before imposing the connection equation, it is useful to
define the first-order analogues of the nonaffinity coefficient, the null expansion and the
trace of the spacelike extrinsic curvature,
\begin{equation}
 \kappa_\omega=-m_\alpha D_k k^\alpha,\qquad
 \vartheta_\omega=E_\alpha{}^A D_Ak^\alpha,\qquad
 K_{i,\omega}=h_i^{ab}e_{b\alpha}D_a u_i^\alpha.
\end{equation}
Spacetime vectors are converted into internal Lorentz vectors using the coframe, $D_a$
is formed with the independent connection, and $m^\alpha$ is the auxiliary null normal
satisfying $m\cdot k=-1$. The inverse cut vielbein $E_\alpha{}^A$ is constructed from
the induced metric on the cut, while $h_i^{ab}$ is the inverse induced metric on the cap viewed as a
spacetime tangential projector. On the torsion-free surface these expressions become the
usual nonaffinity coefficient in $\nabla_k k=\kappa_\omega k$, the null expansion and the mean
curvature computed with the future-directed normal $u_i$.

With these definitions, the boundary action is
\begin{equation}
 \begin{aligned}
 I_{\partial M}=\frac1{8\pi G}\bigg[&
 \sum_{j=p,q}\epsilon_j\left\{
 \int_{N_j}\eta_j(\kappa_\omega+\vartheta_\omega)
                    -[A(C)]_{j,-}^{j,+}\right\}\\
 &+\int_{\Sigma_0}K_{0,\omega}\dd V_0
                  -\int_{\Sigma_1}K_{1,\omega}\dd V_1\\
 &+\int_{C_0}\log(-u_0\cdot k_p)\dd A
                  +\int_{C_1}\log(-u_1\cdot k_q)\dd A\\
 &-\int_S\log\bigl[(-k_p\cdot k_q)/2\bigr]\dd A\bigg].
 \end{aligned}
 \label{app:palatini:boundary}
\end{equation}
Here $\dd V_i$ is the positive volume measure on $\Sigma_i$, and $[A(C)]_{j,-}^{j,+}$ is
the difference of the final and initial cut areas in the direction of increasing
$s_j$. The first two lines contain the null and spacelike boundary terms, while the
logarithmic terms describe the joints where adjacent normal frames meet. The dependence
of the joint terms on the normalization of the null generators is therefore part of the
specified boundary prescription.

The induced geometries, boundary scalar field values and parametrized generators are fixed in
the Dirichlet variational principle, whose on-shell response to variations of these data
defines the boundary potential. The scalar kinetic variation contributes
$\theta_\Phi=-H_{IJ}\delta\Phi^I*\dd\Phi^J$, whose pullback vanishes under the scalar
Dirichlet condition. The chosen boundary action has neither an independent scalar corner
kinetic term nor a counterterm making the action invariant under arbitrary
rescalings of the null generators.

There is a useful simplification of \eqref{app:palatini:boundary} after the connection
equation has been imposed, because the torsion-free expansion satisfies
\begin{equation}
 \mathcal L_{k_j}\dd A=\vartheta_\omega\dd A,
 \qquad
 \int_{N_j}\eta_j\vartheta_\omega=[A(C)]_{j,-}^{j,+}.
\end{equation}
Although the expansion integral cancels its endpoint subtraction on this surface, the
two expressions have different variations with respect to the independent connection. In
particular, at fixed coframe and null frame,
\begin{equation}
 \delta_\omega\vartheta_\omega
 =E_\alpha{}^A\delta\omega_A{}^\alpha{}_\beta k^\beta,
 \qquad \delta_\omega A(C)=0,
\end{equation}
where $\omega_A$ is the pullback of the connection to the cut. The expansion term must
therefore be retained during the first-order variation, rather than eliminated using an
identity that holds only after solving the torsion equation. Other boundary ensembles
must instead be equipped with the corresponding Legendre terms.

When cuts move, the boundary fields are first pulled back to their reference hypersurfaces before
taking the variation of the fields. For a spacetime tensor $\mathcal F$ and an embedding
$X$, this gives $\delta(X^*\mathcal F)=X^*(\delta\mathcal F+\mathcal L_\chi\mathcal F)$,
where $\chi=\delta X\circ X^{-1}$ is the displacement field extended locally off the
face when necessary. The internal variations of the normal frame must likewise be retained, so
that the resulting potential describes changes of the geometry specified relative to the reference data rather than
only variations at fixed coordinate locations
\cite{DonnellyFreidel2016,Speranza2018}.

\textit{The physical solution space.---} The boundary prescription specifies the
admissible region, but its boundary data must still arise from a solution of the coupled
field equations. For $0<\epsilon<1$, let $\mathscr B_\epsilon$ denote regular geometries
with spacelike caps, positive area density, no crossing of distinct generators, and area
densities on the intersections of the caps and null hypersurfaces $\epsilon^n\dd A_S$ after angular identification with the common corner $S$.
This fixes the ratio of the local areal radii generator by generator, rather than only the total
cut area. Denoting the embeddings by $X$ and the reference frames by $\mathfrak e$, we
define
\begin{equation}
 \mathcal P_{\rm ES}(\mathscr D)=
 \left\{(e,\omega(e),\Phi,X,\mathfrak e):
 \eqref{cl:equations},\ (e,X,\mathfrak e)\in\mathscr B_\epsilon\right\}/\sim .
 \label{pc:physicalspace}
\end{equation}
The equivalence relation $\sim$ identifies simultaneous spacetime diffeomorphisms and
internal Lorentz transformations acting on the fields, embeddings and reference frames,
while changes of the reference data relative to the fields can carry physical corner
charges. The null constraints are necessary for membership in this solution
space, but agreement of the induced metric and scalar field values at a common cut is not
sufficient. Compatible cap Cauchy and incoming null data require the appropriate local
existence and regularity hypotheses, in the null initial value formulation of
Refs.~\cite{Rendall1990,Cabet2014}; neither a global development with a prescribed opposite
vertex nor the existence of solutions for independently chosen null initial data agreeing at a cut follows from these local statements. The
overlap conditions for gluing local descriptions of physical solutions are given in
Appendix~\ref{app:sewing}.

\textit{Canonical decomposition of the bulk action.---} Having specified the region
and its boundary action, we identify the canonical variables and multipliers on a
spacelike cap by using the bulk symplectic potential current of the connection
\begin{equation}
 \theta_P=\frac1{16\pi G}
 \delta\omega^{\alpha\beta}\wedge\boldsymbol\Sigma_{\alpha\beta}.
\end{equation}
The wedge order must be retained for odd $n$, since interchanging the one-form
$\delta\omega$ and the $n$-form $\boldsymbol\Sigma$ introduces $(-1)^n$. Choosing a time
function $t$ with spacelike slices $\Sigma_t$ and orientation $\dd
t\wedge\epsilon_\Sigma$, we decompose the fields into temporal and spatial parts,
\begin{equation}
 \begin{aligned}
 \omega&=\dd t\,\omega_t+\omega_\Sigma,&
 \boldsymbol\Sigma&=\dd t\wedge\boldsymbol\Sigma_t
                         +\boldsymbol\Sigma_\Sigma,\\
 F&=F_\Sigma+\dd t\wedge
                 (\dot\omega_\Sigma-D_\Sigma\omega_t),&
 \epsilon_e&=\dd t\wedge\epsilon_t.
 \end{aligned}
\end{equation}
Here $D_\Sigma$ and $F_\Sigma$ are constructed from $\omega_\Sigma$, and the dot denotes
differentiation with respect to $t$. The forms $\boldsymbol\Sigma_t$ and
$\boldsymbol\Sigma_\Sigma$ have respective spatial degrees $n-1$ and $n$, while
$\omega_t$ is a Lorentz-algebra-valued zero-form. Substitution into the curvature term
gives
\begin{equation}
 \begin{aligned}
 \boldsymbol\Sigma_{\alpha\beta}\wedge F^{\alpha\beta}
 =\dd t\wedge\big[&
 \boldsymbol\Sigma_{t,\alpha\beta}\wedge F_\Sigma^{\alpha\beta}\\
 &+(\dot\omega_\Sigma^{\alpha\beta}-D_\Sigma\omega_t^{\alpha\beta})
                         \wedge\boldsymbol\Sigma_{\Sigma,\alpha\beta}
 \big].
 \end{aligned}
\end{equation}
Moving $\dd t$ and then the spatial one-form past $\boldsymbol\Sigma_\Sigma$ produces
two factors of $(-1)^n$, which cancel, so the kinetic term is
$\dot\omega_\Sigma\wedge\boldsymbol\Sigma_\Sigma$ in every dimension. The term
containing $D_\Sigma\omega_t$ is integrated by parts using the identity (with Lorentz
indices contracted)
\begin{equation}
 \dd(\omega_t\boldsymbol\Sigma_\Sigma)
 =D_\Sigma\omega_t\wedge\boldsymbol\Sigma_\Sigma
 +\omega_t D_\Sigma\boldsymbol\Sigma_\Sigma.
\end{equation}
Keeping the resulting surface term, and performing the ordinary scalar Legendre
transformation, yields the bulk canonical potential and Hamiltonian,
\begin{equation}
 \begin{aligned}
 \Theta_\Sigma^0={}&\frac1{16\pi G}
 \int_\Sigma\delta\omega_\Sigma^{\alpha\beta}
                  \wedge\boldsymbol\Sigma_{\Sigma,\alpha\beta}
       +\int_\Sigma\dd^{n+1}x\,P_I\delta\Phi^I,\\
 H_\Sigma^0={}&\frac1{16\pi G}\bigg[
       -\int_\Sigma\boldsymbol\Sigma_{t,\alpha\beta}
                                      \wedge F_\Sigma^{\alpha\beta}
       -\int_\Sigma\omega_t^{\alpha\beta}
                                  D_\Sigma\boldsymbol\Sigma_{\Sigma,\alpha\beta}\\
 &\hspace{35mm}+2\Lambda\int_\Sigma\epsilon_t
       +\int_{\partial\Sigma}\omega_t^{\alpha\beta}
                                      \boldsymbol\Sigma_{\Sigma,\alpha\beta}
                                      \bigg]+H_\Phi.
 \end{aligned}
 \label{app:palatini:split}
\end{equation}
The superscript $0$ identifies the action without the additional boundary terms, for which $I_0=\int\dd
t[\Theta_\Sigma^0(\dot{\mathfrak h})-H_\Sigma^0]$, with $\mathfrak h$ denoting the
canonical fields. Since $\boldsymbol\Sigma_\Sigma$ is constructed from the coframe, the
connection and an arbitrary independent momentum form are not unconstrained canonical
data. Furthermore, the displayed surface term is not yet the Hamiltonian of a moving
cap, for which the full pair $(\Theta_t,H_t)$ must include \eqref{app:palatini:boundary}
and its embedding variations.

\textit{Scalar canonical data and the Einstein constraints.---} Let $h_{ij}$ be the
induced metric on the cap, $h=\det h_{ij}$, and $u$ its future unit normal, so the evolution
vector decomposes as $\partial_t=N_\perp u+N^i\partial_i$ with lapse $N_\perp$ and shift
$N^i$. The normal derivative of the scalar field is $u\Phi^I=(\dot\Phi^I-N^i\partial_i\Phi^I)/N_\perp$,
while the spacetime kinetic contraction decomposes as
$g^{ab}\partial_a\Phi^I\partial_b\Phi^J=-(u\Phi^I)(u\Phi^J)+h^{ij}\partial_i\Phi^I\partial_j\Phi^J$.
Using $\sqrt{-g}=N_\perp\sqrt h$ (equivalently, $\epsilon_t=N_\perp\dd V_\Sigma$), the
scalar Legendre transformation gives
\begin{equation}
 \begin{aligned}
 P_I&=\sqrt h\,H_{IJ}u\Phi^J,\\
 H_\Phi&=\int_\Sigma\dd^{n+1}x\,\bigg[
 N_\perp\left(\frac{H^{IJ}P_IP_J}{2\sqrt h}
 +\frac{\sqrt h}{2}h^{ij}H_{IJ}\partial_i\Phi^I\partial_j\Phi^J
 +\sqrt h\,V\right)+N^iP_I\partial_i\Phi^I\bigg].
 \end{aligned}
\end{equation}
Unlike the constrained null momentum, $P_I$ is an independent canonical datum on a
spacelike cap because the scalar Legendre transformation is invertible for nonzero lapse
and positive-definite $H$. The lapse and shift couple respectively to the normal energy
and tangential momentum densities, including a potential contribution to the energy even
when the null energy flux vanishes.

Variation of $\omega_t$, with the boundary prescription accounted for, imposes the Gauss
constraint $D_\Sigma\boldsymbol\Sigma_\Sigma=0$, while variation of $e_t^\alpha=N_\perp
u^\alpha+N^ie_i^\alpha$ gives the normal and tangential Einstein constraints, since
$\boldsymbol\Sigma_t$ is not an independent multiplier. After eliminating torsion, we
write $K_{ij}=\mathcal L_u h_{ij}/2$, $K=h^{ij}K_{ij}$ and $\pi=h_{ij}\pi^{ij}$;
inversion of the momentum definition gives $K_{ij}=(16\pi G/\sqrt
h)(\pi_{ij}-h_{ij}\pi/n)$, explaining the dimension-dependent trace coefficient in the
following matter-coupled constraints:
\begin{equation}
 \begin{aligned}
 \mathcal H_\perp={}&\frac{16\pi G}{\sqrt h}
       \left(\pi_{ij}\pi^{ij}-\frac{\pi^2}{n}\right)
       -\frac{\sqrt h}{16\pi G}(R[h]-2\Lambda)
       +\frac{H^{IJ}P_IP_J}{2\sqrt h}\\
 &+\frac{\sqrt h}{2}h^{ij}H_{IJ}\partial_i\Phi^I\partial_j\Phi^J
       +\sqrt h\,V=0,\\
 \mathcal H_i={}&-2h_{ij}D_k\pi^{jk}+P_I\partial_i\Phi^I=0,
 \qquad \pi^{ij}=\frac{\sqrt h}{16\pi G}(K^{ij}-Kh^{ij}).
 \end{aligned}
 \label{app:palatini:constraints}
\end{equation}
Here $R[h]$ is the intrinsic curvature of the cap and $D_k$ is the connection on the cap, including
its action on the weight-one momentum density. The metric symplectic potential
$\int_\Sigma\dd^{n+1}x\,(\pi^{ij}\delta h_{ij}+P_I\delta\Phi^I)$ agrees with the
torsion-free first-order potential once the exact and corner terms have been assigned
consistently; see Refs.~\cite{DePaoliSpeziale2018,OliveriSpeziale2020} for the
relation between metric and tetrad symplectic potentials. Restricting the Hamiltonian
to the constraint surface removes the bulk multiplier contributions and leaves the boundary energy for this choice of boundary terms,
but does not remove the interior Cauchy data or their symplectic form on a cap of
nonzero extent.

\textit{Boundary charges and the reduced Hamiltonian.---} The first-order surface
term in \eqref{app:palatini:split} depends on the internal frame and must be improved by
removing simultaneous Lorentz rotations consistently with \eqref{pc:physicalspace},
while retaining the assigned corner terms. The metric Noether charge for a spacetime
vector field $\xi$ is then $Q_\xi=-*\dd\xi^\flat/(16\pi G)$ entering
\eqref{cl:adjustedcharge}, with $\xi^\flat=g(\xi,\cdot)$. Matter affects its
reconstruction through the constraints and contributes $-\iota_\xi\theta_\Phi$ to the
charge variation, without introducing an independent Lorentz charge. Integrability of
the Hamiltonian also requires controlling boundary flux and field-dependent generator
variations, so the Noether charge alone is not the physical evolution generator.

For a time-dependent reconstruction $\iota_t$ into the full constraint surface, write
the action as $\int\dd t[\Theta_t(\dot{\mathfrak h})-H_t]$ and assume
$\iota_t^*\Theta_t=p\delta q+\delta\chi_t$. If $z=(q,p)$ denotes the reduced variables
and $\mathfrak h(t)=\iota_t(z(t))$, the kinetic term is
\begin{equation}
 \Theta_t(\dot{\mathfrak h})
 =p\dot q+\frac{\dd\chi_t}{\dd t}-\partial_t\chi_t
 +\Theta_t(\partial_t\iota_t),
\end{equation}
where the explicit partial derivatives hold $z$ fixed. Removing the total derivative
then gives \eqref{cl:reducedhamiltonian}: the constrained boundary energy
$B_\xi\circ\iota_t$ is supplemented by $-\Theta_t(\partial_t\iota_t)+\partial_t\chi_t$.
This identity presupposes a differentiable Hamiltonian and a reconstruction with the
stated pullback property; the first-order decomposition does not construct such a map
for arbitrary moving caps.

Restricting the scalar field to a fixed critical point with $V=0$ removes its momentum,
energy and flux contributions, recovering for $n=2$ the first-order vacuum structure described in Sec.~3.4 of Ref.~\cite{Chandrasekaran2026}. The formulation in arbitrary dimension thereby
identifies the matter and boundary contributions without conflating the canonical
decomposition with the subsequent physical reduction.

\section{Reduced phase space with finite boundary cuts}
\label{app:canonical}

The reductions of Sec.~\ref{letter:phase} extend to finite cuts once
the boundary action and the independent endpoint data are retained
through the changes of coordinates, since the finite-cap potential
contains terms absent from the normalization at a regular vertex. We write
$C=(16\pi G)^{-1}$ and use the configuration metric $\gamma$ defined
there on $\mathcal Z=\operatorname{SPD}_1(n)\times\mathcal T$, whose
metric factor is a point when $n=1$; throughout this appendix, endpoint
variations are variations of the pulled-back fields, and angular densities are measured
relative to $\dd\mu_0$.

\subsection{Finite cuts and relative frames}
\label{app:finitecuts}

On a monotone segment with areal-coordinate limits
$b_-(y),b_+(y)>0$, we write $a=a_Sv^n$, $K=a_S/(8\pi G)$ and
$Z=(h,\Phi)$, so that the nonaffine focusing constraint determines
\begin{equation}
 \kappa=\frac{v}{2n}|Z_v|_\gamma^2,
 \qquad \mu=\frac{n-1}{v}+\kappa.
 \label{pc:areamu}
\end{equation}
After the face divergences have been assigned to the adjacent joints,
the bulk potential at fixed coordinates on the null hypersurface takes the form
\begin{equation}
 \Theta_N=C\int_S\dd\mu_0\int_{b_-}^{b_+}\dd v\,
 \left[a_Sv^n\gamma(Z_v,\eta)-2v^n\mu\delta a_S\right],
 \qquad \eta=\delta_vZ.
 \label{pc:finitepotential}
\end{equation}
This is the expression for the nonaffine potential in the frame defined by the areal coordinate in Sec.~\ref{letter:phase}, with the change in generator
normalization accompanied by the corresponding change in joint
rapidity. Introducing $e=\delta\log a_S$ and $X=\eta-v e Z_v/n$,
and writing $\gamma(B\wedge D)$ for the antisymmetrized pairing of
vector-valued one-forms, metric compatibility gives
$\delta\mu=v\gamma(Z_v,D_v\eta)/n$ and hence, after one integration
by parts,
\begin{equation}
 \begin{aligned}
 \Omega_N=C\int_S\dd\mu_0\bigg\{&a_S\int_{b_-}^{b_+}
 v^n\gamma(D_vX\wedge X)\dd v\\
 &+\left[a_Sv^n\left(\delta b_\pm+\frac vn e\right)
       \wedge\gamma(Z_v,\eta)
       -2v^n\mu\,\delta b_\pm\wedge\delta a_S
       \right]_{b_-}^{b_+}\bigg\}.
 \end{aligned}
 \label{pc:finitetwoform}
\end{equation}
The endpoint displacement $\delta b_\pm$ is evaluated at the indicated
cut, where its relation to the total area-density variation is
\begin{equation}
 \Delta a_\pm=b_\pm^n\delta a_S
        +na_Sb_\pm^{n-1}\delta b_\pm.
 \label{pc:cutvariation}
\end{equation}
Fixing the physical area density on the intersection of the cap and null hypersurface therefore imposes $\delta b=-be/n$
and removes that cap's contribution to the square bracket, whereas
fixing its fractional radius leaves
$C[v^{n+1}\delta a_S\wedge\gamma(Z_v,\eta)]_\epsilon^1/n$
on the interval from the cap to the corner $[\epsilon,1]$. In four-dimensional
vacuum the coefficient becomes $1/2$, with the orientation reversed
when the integral runs from the corner to the cap, in agreement with
the convention used in Appendix~A of Ref.~\cite{Chandrasekaran2026}.

To compare this potential with its expression in the affine frame on
the same interval $b\leq v\leq1$, we set $R=a_S^{1/n}$,
$p_b=(\partial_\lambda r)|_b>0$,
$\lambda_v=(R/p_b)e^{\Xi_b(v)}$ and
$f=\delta_v\lambda/\lambda_v$, where
\begin{equation}
 \begin{aligned}
 \Xi_b(v)&=\frac1{2n}\int_b^v t|Z_t|_\gamma^2\dd t,\\
 \alpha_b&=\frac12\int_b^1v^n\gamma(Z_v,\delta_vZ)\dd v,
 &J_b&=\frac1{2n}\int_b^1v(1-v^n)|Z_v|_\gamma^2\dd v.
 \end{aligned}
\end{equation}
Substitution in \eqref{cl:bulkpotential} and integration of the
displacement derivative give
\begin{equation}
 \begin{aligned}
 \Theta_{\rm bulk}^{\rm aff}=\int_S\dd\mu_0\big\{&
 K\alpha_b-K\delta J_b+nK[v^{n-1}f]_b^1\\
 &+K(1-b^n)\delta\log p_b-(1-b^n)\delta K\big\}.
 \end{aligned}
 \label{pc:finiteaffine}
\end{equation}
When the cap moves, the variation includes the lower limits of
$\Xi_b$ and $J_b$, and comparison with
\eqref{pc:finitepotential} then gives, modulo an exact variation of
the fields,
\begin{equation}
 \Theta_{\rm bulk}^{\rm aff}-\Theta_N\simeq
 \int_S\dd\mu_0\left\{nK[v^{n-1}f]_b^1+
 [\log|\lambda_v|\,\Delta(Kv^n)]_b^1\right\}.
 \label{pc:frameconversion}
\end{equation}
The first term records the cut displacement, while the logarithmic
term compares the joint normalizations and uses the total endpoint
variation, including $\delta b$; a constant change of the reference
inside the logarithm alters only an exact form. With the regular-vertex
prescription $p_0$ fixed and $f=O(v)$, cancellation of the moving
final-cut term recovers \eqref{cl:arealpotential}, while
\eqref{cl:volumeadapted} displays the corresponding endpoint shifts
in the coordinate adapted to the area density.

The angular identification enters through the pulled-back fields, with the conformal metric normalized to the fixed reference measure,
$h^{\rm mat}=J_s^{-2/n}s^*h$ and $\Phi^{\rm mat}=s^*\Phi$,
where $J_s$ is the measure Jacobian of the identification map $s$,
so its variation must be taken before differentiating the potential
in field space. Writing $w=\delta s\circ s^{-1}$, the induced
variation is the pullback of
\begin{equation}
 \mathcal L_w^{\rm conf}Z=
 \left(\mathcal L_wh-\frac2n(\operatorname{div}_{\mu_0}w)h,
                    w^A\partial_A\Phi\right).
 \label{pc:angularvariation}
\end{equation}
Together with the contribution
$w^A\partial_A\log a+\operatorname{div}_{\mu_0}w$ to the density
variation, these pulled-back fields in \eqref{pc:finitetwoform} supply
the angular--area and angular--radiative terms, including the scalar
flux. For two branches identified at $S$, choosing each second null normal
from the generator of the other boundary and writing
$\zeta=-\log|k_L\cdot k_R|$ gives
$\omega_L+\omega_R=-\dd_S\zeta$; the maps $s_j:S\to C_j$ then
determine the angular momenta through
\begin{equation}
 t_{L,R}=a_S(\dd_S\zeta\pm\omega_L\mp\omega_R),
 \qquad \widetilde t_{ji}\partial_As_j^i=(t_j)_A.
\end{equation}
In a fixed section of the normal bundle of the reference surface, the corner contribution
to the symplectic potential has the following form, with $o=+1$ for outward branch
integrals from $S$ to the caps and $o=-1$ for the reverse orientation:
\begin{equation}
 \Theta_S=2oC\int_S\dd\mu_0\,\zeta\delta a_S
       +oC\sum_{j=L,R}\int_S\dd\mu_0\,
                     \widetilde t_{ji}\delta s_j^i.
 \label{pc:cornerregistration}
\end{equation}
The identity $t_L+t_R=2a_S\dd_S\zeta$ removes the common
angular identification, leaving $Y=s_R$ and $p_i=oC\widetilde t_{Ri}$ after
$s_L=\mathrm{id}$ is fixed. The independent reference-normal
description in \eqref{cl:arealpotential} replaces the corresponding
relative orientation of normal frames in \eqref{pc:cornerregistration}, so these two
descriptions contribute the same pair only once. Since the null
angular constraint contains
$8\pi G\langle\Phi_v,\Phi_A\rangle_H$, the reconstructed $p_i$
already includes the scalar contribution.

\subsection{Inverting the symplectic form with boundary terms}
\label{pc:coupledinverse}

The coupled inverse is most directly obtained in the coordinate adapted to the area density
$s\in[0,1]$ running from the corner to the cap, with independent
positive area densities at the initial and final cuts $a_0,a_1$ and the endpoint terms of
\eqref{cl:volumeadapted} absorbed into their conjugate momenta.
The remaining radiative potential on branch $j$ is
$C_j\int_0^1a\gamma(T,\delta Z)\dd s$, where $T=Z_s$,
$C_j=\pm C$ records the orientation, and
\begin{equation}
 La=0,\qquad L=\partial_s^2+k,\qquad k=|T|_\gamma^2/2.
\end{equation}
For a profile variation $U=\delta Z$, the area response obeys
$LA_U=-a\gamma(T,D_sU)$ with its prescribed endpoint values;
strict positivity of $a$ excludes a Dirichlet zero mode and gives,
on writing $J(s)=\int_0^sa(t)^{-2}\dd t$, the Green function with homogeneous Dirichlet
boundary conditions
\begin{equation}
 G_L(s,t)=-a(s)a(t)
 \frac{J(\min(s,t))[J(1)-J(\max(s,t))]}{J(1)}.
 \label{pc:dirichletgreen}
\end{equation}
This expression remains regular at a zero of the expansion because
it depends on the positive area itself, and introducing the adjoint
solution $Lb=\gamma(T,U)$ with $b(0)=b(1)=0$ permits the
two-form against a second variation $Y$ to be written as
\begin{equation}
 \begin{aligned}
 C_j^{-1}\Omega_j(U,Y)
 &=\int_0^1\gamma(\mathcal D_ZU,Y)\dd s
       +[-a\gamma(U,Y)-b'A_Y]_0^1,\\
 \mathcal D_ZU&=(2aD_s+a')U+TA_U-D_s(abT).
 \end{aligned}
 \label{pc:operator}
\end{equation}
The endpoint term $-b'A_Y$ retains the boundary symplectic pairing involving the area variation that would
be lost by discarding a homogeneous area mode, while the substitutions
$w=U-bT/2$ and $y=A_U-a'b/2$ reduce
$\mathcal D_ZU=f$ to
\begin{equation}
 y''=-\tfrac12\gamma(T,f),\qquad
 (2aD_s+a')w=f-Ty,\qquad b''=\gamma(T,w).
 \label{pc:triangularinverse}
\end{equation}
The cancellations follow from $a''=-ka$ and
$k'=\gamma(T,D_sT)$ and therefore remain valid on the curved
product target, with the two scalar differential equations integrated subject to
$y(i)=A_U(i)$ and $b(0)=b(1)=0$ and the middle equation solved by
parallel transport:
\begin{equation}
 w(s)=\frac1{\sqrt{a(s)}}\left[
       \sqrt{a_1}\mathcal P(s,1)U(1)
       -\frac12\int_s^1\frac{\mathcal P(s,t)(f-Ty)(t)}{\sqrt{a(t)}}
                  \dd t\right].
 \label{pc:inversequadratures}
\end{equation}
Here $\mathcal P(s,t)$ transports along $Z$, after which
$U=w+bT/2$ and $A_U=y+a'b/2$ recover the original variations.
For a Hamiltonian differential with bulk source $j$, cap source
$e_1$ and common corner source $e_0$, with configuration indices
raised using $\gamma$, the convention
$i_{X_F}\Omega=-\delta F$ fixes $f=-j/C_j$ and
$C_ja_1U_j(1)=e_{1j}$, together with the common-corner conditions
\begin{equation}
 U_L(0)=U_R(0),\qquad
 \sum_jC_ja_0U_j(0)=-e_0.
 \label{pc:inversedomain}
\end{equation}
The variations of the momenta conjugate to the area densities at the initial and final cuts are determined by
$[-C_jb'A_Y]_0^1$, while a different endpoint polarization
restricts the same boundary pairing and the corresponding allowed
variations. The resulting inverse is defined on the Hamiltonian
range of the weak symplectic form, since injectivity of that form
does not ensure that an arbitrary profile or endpoint functional
satisfies the tangency and regularity conditions. This regulated
construction does not assert an inverse for arbitrary functionals on
the unrestricted physical diamond phase space.

\subsection{Radiative canonical pairs and corner variables}
\label{pc:canonicalpairs}

A different approach to simplifying the Poisson brackets of free vacuum null data uses integrable structures \cite{FuchsReisenberger2017}. Here we use the auxiliary evolution of Ref.~\cite{Chandrasekaran2026}, generalized to include the scalar fields and the higher-dimensional area density.

For expanding finite segments with $v=1$ at $S$ and
$v=b_j(y)$ at the caps, where $0<b_j<1$, the two pulled-back field profiles
obey $z_L(1,y)=z_R(1,y)$ and define null initial data on the
auxiliary triangle $T=\{r,l\geq0,\ r+l\leq1\}$ at each fixed $y$.
The weight and auxiliary action are
\begin{equation}
 d_j=1-b_j,\qquad w=1-d_Lr-d_Rl,\qquad
 W=\frac K2w^n,\qquad
 I=\int_TW\gamma(Z_r,Z_l)\dd r\dd l.
 \label{pc:auxaction}
\end{equation}
With the prescribed axis data $Z(r,0)=z_L(1-d_Lr)$ and
$Z(0,l)=z_R(1-d_Rl)$, variation at fixed weights yields
\begin{equation}
 D_lZ_r=D_rZ_l=\frac{n}{2w}(d_RZ_r+d_LZ_l).
 \label{pc:auxequation}
\end{equation}
The diagonal data $Q(r)=Z(r,1-r)$ and
$P_+=W\gamma_Q(Z_r+Z_l,\cdot)$ provide the canonical variables,
as follows by integrating the on-shell action by parts with
$v_j(s)=1-d_js$, $Z_j(s)=z_j(v_j(s))$ and $W_j=Kv_j^n/2$
on axis $j$:
\begin{equation}
 \begin{aligned}
 \delta I&=\int_0^1P_+\delta Q\dd r-A_{\rm ax}+B_W,\\
 A_{\rm ax}&=\sum_j\int_0^1W_j\gamma(Z_{j,s},\delta Z_j)\dd s,
 \qquad B_W=\int_T\gamma(Z_r,Z_l)\delta W\dd r\dd l,\\
 \delta W&=\tfrac12w^n\delta K+\tfrac{nK}{2}w^{n-1}
                         (r\delta b_L+l\delta b_R).
 \end{aligned}
 \label{pc:generating}
\end{equation}
For the orientation from the cap to the corner used in the main text we take
$o=-1$, with $o=+1$ for the reverse orientation and $P=oP_+$;
the inverse then supplies the diagonal derivatives
$Z_r=(Q'+o\gamma^{-1}P/W)/2$ and
$Z_l=(-Q'+o\gamma^{-1}P/W)/2$ before evolving
\eqref{pc:auxequation} backwards. Since $w\geq\min_jb_j>0$,
the identities $D_l(w^{n/2}Z_r)=(n/2)d_Lw^{n/2-1}Z_l$ and
$D_r(w^{n/2}Z_l)=(n/2)d_Rw^{n/2-1}Z_r$ give a Gronwall
bound on both derivatives. The factor consisting of positive-definite unimodular transverse metrics is
complete, so completeness of the finite-dimensional target $\mathcal T$
permits continuation across the auxiliary triangle, while compact containment
of the image suffices for an incomplete target. This auxiliary
continuation establishes the canonical change of variables without
identifying it with physical propagation between independently
prescribed past and future null boundaries of the diamond.

The same generating differential determines the corner boost charge
shifts because a variation $\chi_j$ of the angular labels changes
the fixed-$v$ radiative variation to
$\delta Z_j-\mathcal L_{\chi_j}^{\rm conf}Z_j
-z_{j,v}(s\delta b_j-\chi_j^A\partial_Av_j)$, whose subtraction
from the variation of the pulled-back fields contributes
\begin{equation}
 B_{\rm lab}=\sum_j\int_0^1W_j\left[
 \gamma(Z_{j,s},\mathcal L_{\chi_j}^{\rm conf}Z_j)
 +\gamma(Z_{j,s},z_{j,v})(s\delta b_j-\chi_j^A\partial_Av_j)
 \right]\dd s.
 \label{pc:labelshift}
\end{equation}
Denoting the independent corner and cut coordinates by $x^i$ and
their trace, frame and joint potential by $\pi_i\delta x^i$,
including the trace term of \eqref{pc:finitepotential}, the
generating identity therefore gives
\begin{equation}
 \Theta\simeq\int_S\dd\mu_0\left[
 \int_0^1P\delta Q\dd r+(\pi_i+\mathcal A_i)\delta x^i\right],
 \qquad \mathcal A_i\delta x^i=o(B_W-B_{\rm lab}).
 \label{pc:canonicalshift}
\end{equation}
After omitting the exact form $-o\delta I$, the radiative
coefficients at fixed angular labels include $\mathcal A_K=oI/K$
and the shifts of the cap momenta
\begin{equation}
 \mathcal A_{b_j}=o\frac{nK}{2}\int_Tt_jw^{n-1}
 \gamma(Z_r,Z_l)\dd r\dd l
 -o\int_0^1sW_j\gamma(Z_{j,s},z_{j,v})\dd s,
 \quad (t_L,t_R)=(r,l).
 \label{pc:capshift}
\end{equation}
The angular shifts follow from the coefficients of $\chi_j$ in
\eqref{pc:labelshift} after angular integration by parts on the
closed cut, with the joint coefficients included in $\pi_i$ before
the radiative shift is applied. These expressions treat $b_j$ as
independent coordinates, so a prescribed affine cap condition is
imposed by subsequently pulling back the one-form, including its
radiative derivative. For $n=2$ and constant matter, rescaling the
two axes reproduces the weighted hyperbolic-plane construction in Appendix~A.4 of Ref.~\cite{Chandrasekaran2026}.

To complete the corner parametrization in the form of Eq.~(A.48) of Ref.~\cite{Chandrasekaran2026}, we write the shifted area
potential as $\int_S\pi_a\delta a_S\dd\mu_0$ and separate the
total area $A=\int_Sa_S\dd\mu_0$ from its normalized logarithmic
profile, obtaining the coordinates and conjugate momenta
\begin{equation}
 \begin{gathered}
 a_S=\frac{Ae^u}{\int_Se^u\dd\mu_0},\qquad
 \int_Su\dd\mu_0=0,\qquad
 P_A=\frac1A\int_Sa_S\pi_a\dd\mu_0,\qquad
 \Pi_u=a_S(\pi_a-P_A),\\
 \int_S\pi_a\delta a_S\dd\mu_0
 =P_A\delta A+\int_S\Pi_u\delta u\dd\mu_0,
 \qquad\int_S\Pi_u\dd\mu_0=0.
 \end{gathered}
 \label{pc:areachart}
\end{equation}
At fixed $A$, its conjugate pair is omitted and the remaining
variables are expanded in dual mean-zero mode bases, while the
angular identification is parametrized about a diffeomorphism $Y_0$
using the exponential map of a fixed smooth reference metric on $S$
and smooth vector modes $e_k$ along $Y_0$, orthogonal in $H^s$ with
$s>1+n/2$, and positive bounds $b_k$ through
{\small
\begin{equation}
 Y=\exp_{Y_0}\!\left(\sum_k\eta_ke_k\right),\qquad
 \eta_k=\frac{\xi_k}{\sqrt{1+\xi_k^2/b_k^2}},\qquad
 \sum_kb_k^2\|e_k\|_{H^s}^2<\varepsilon_0^2,\qquad
 \Pi_{\xi_k}=\left(1+\frac{\xi_k^2}{b_k^2}\right)^{-3/2}
                         \Pi_{\eta_k}.
 \label{pc:angularchart}
\end{equation}
}
For sufficiently small $\varepsilon_0$, Sobolev embedding makes
the differential invertible and keeps the map homotopic to $Y_0$,
so it remains a diffeomorphism, with the last identity preserving
the cotangent one-form. This provides canonical coordinates at
every finite mode cutoff and extends to continuum configurations
and conjugate sequences whenever the canonical sum converges;
the bounded angular family itself is not an open Sobolev chart
on the full diffeomorphism group. The matter variables are covered
by local configuration charts and their cotangent transition maps,
which retain the target topology without requiring global real
coordinates.

\section{The reduced Hamiltonian and matching across subregions}
\label{app:boundary}

Following the surface Hamiltonian and moving-reference construction in Eqs.~(3.53b)--(3.54) and Appendix~B.3 of Ref.~\cite{Chandrasekaran2026}, we
evaluate the boundary Hamiltonian entering \eqref{cl:reducedhamiltonian}
from the transport equations on the null hypersurface once the initial transverse
data have been supplied by the other null boundary or a compatible
spacelike cap. We use the fixed-normalization boundary action of
Appendix~\ref{app:palatini}, take the cuts to be closed, and orient
each endpoint difference along the displayed generator coordinate,
with all area densities on the cuts measured relative to $\dd\mu_0$. This
prescription permits the surface energy, the moving-reference terms
and the interface matching conditions to be compared within the same
variational problem.

\subsection{Transverse reconstruction and the surface energy}
\label{app:boundaryenergy}

The transverse connection and its surface charge can be reconstructed
in the null chart
\begin{equation}
 g=-F\dd t^2-2N\dd t\dd v+
 q_{AB}(\dd y^A+V^A\dd t)(\dd y^B+V^B\dd t),\qquad N>0.
 \label{bh:metric}
\end{equation}
Here the angular shift $V^A$ is distinguished from the scalar
potential $V(\Phi)$, and the normalized null pair is
$k=\partial_v$ and
$\ell=N^{-1}(\partial_t-V^A\partial_A-F\partial_v/(2N))$,
so that $k\cdot\ell=-1$, while $D_A$ denotes the cut connection
and derivatives of target vectors also include the pulled-back
connection of $H$. With primes denoting $\partial_v$, we
write $\dd A=a\dd\mu_0$, $B_{AB}=q'_{AB}/2$,
$\theta=a'/a$, $\sigma=B-\theta q/n$, $f=-\log N$ and
$\kappa=-f'$, and introduce
\begin{equation}
 w_A=-\frac{q_{AB}(V^B)'}{2N},\qquad
 \omega_A=w_A-\frac12D_Af,\qquad
 P_A=-2aw_A,\qquad p=\Phi_v,\qquad W=N\ell\Phi .
 \label{bh:variables}
\end{equation}
On an areal-coordinate patch $a=a_Sv^n$, Raychaudhuri and the
angular constraint give
\begin{equation}
 \begin{aligned}
 N(v)&=N(v_0)\exp\!\int_{v_0}^v
       \frac{|\sigma|^2+8\pi G|p|_H^2}{\theta}\,\dd s,\\
 P_A(v)&=P_A(v_0)+\int_{v_0}^v a
 \left[2D_B\sigma^B{}_A-\frac{2(n-1)}nD_A\theta
 +D_Af'-\theta D_Af-16\pi G\langle p,\Phi_A\rangle_H\right]\dd s,\\
 V^A(v)&=V^A(v_0)+\int_{v_0}^v\frac Na q^{AB}P_B\,\dd s .
 \end{aligned}
 \label{bh:lapseandshift}
\end{equation}
All integrands are evaluated at $s$, and the lapse exponent is
$\Xi(v)-\Xi(v_0)$, so its normalization is fixed at one cut rather
than specified independently along the generator. Outside area gauge,
the same reconstruction uses $N=N(v_0)\exp\int\kappa\dd v$ and the
nonaffine focusing equation, without dividing by the expansion.

The second fundamental form in the other null direction
$C_{AB}=(\mathcal L_\ell q)_{AB}/2$ is conveniently resolved into
$\vartheta=N\operatorname{tr}_qC$ and
$\eta=NC-\vartheta q/n$; in an orthonormal transverse frame parallel
along $k$, the sources are
\begin{equation}
 \begin{aligned}
 J_{AB}&=D_{(A}\omega_{B)}+\omega_A\omega_B
 -\frac12R_{AB}[q]+4\pi G\langle\Phi_A,\Phi_B\rangle_H
 +\frac{\Lambda+8\pi GV}{n}q_{AB},\\
 j&=-\frac12R[q]+D_A\omega^A+|\omega|^2+\Lambda
 +8\pi G\left(\frac12|D\Phi|_H^2+V\right).
 \end{aligned}
 \label{bh:transversesources}
\end{equation}
The transverse Einstein and sigma-model field equations then take the
triangular form
\begin{equation}
 \begin{aligned}
 (a\vartheta)'&=aNj,\\
 (\sqrt a\,\eta_{ij})'&=\sqrt a
       \left(NJ^{\mathrm{TF}}_{ij}-\frac12\vartheta\sigma_{ij}\right),\\
 (2D_v+\theta)W&=-\vartheta p+
       N\left(\tau_q\Phi+2\omega^A\Phi_A-\operatorname{grad}_HV\right).
 \end{aligned}
 \label{bh:transverse}
\end{equation}
The first two equations are ordinary integrals in the transported
transverse frame, while the last uses parallel transport in target space with
integrating factor $\sqrt a$ and the target-covariant Laplacian $\tau_q\Phi$ on the cut.
The remaining normal connection coefficient is determined by
\begin{equation}
 \begin{aligned}
 \mu_c&=(\partial_t-V^AD_A)f+\frac{F'}{2N},\\
 \mu_c'&=\sigma:\eta-\frac{n-1}{n}\theta\vartheta
       +8\pi G\langle p,W\rangle_H+N\mathcal M,\\
 \mathcal M&=-\frac12R[q]+3|w|^2+w\cdot Df-\frac14|Df|^2
       +4\pi G|D\Phi|_H^2
       +\left(1-\frac2n\right)(\Lambda+8\pi GV).
 \end{aligned}
 \label{bh:normalconnection}
\end{equation}
Its source follows from the contracted Gauss identity for
$R_{k\ell k\ell}$ and the trace-reversed Einstein equations,
which also explain why the explicit potential term in
$\mathcal M$ vanishes for $n=2$ while remaining present in $j$.
Once the values at $v_0$ and the foliation have been specified,
these quadratures determine the transverse fields; on a patch with
$\theta\ne0$, the resulting metric and matter evolution is
\begin{equation}
 \begin{aligned}
 b&=\frac{\partial_t\log a-D_AV^A-\vartheta}{\theta},
 &F&=2Nb,\\
 \partial_tq&=\mathcal L_Vq+2NC+2bB,
 &\partial_t\Phi&=V^A\Phi_A+W+bp,\\
 \partial_tf&=V^AD_Af+\mu_c-\frac{F'}{2N}.
 \end{aligned}
 \label{bh:reconstruction}
\end{equation}
In an affine chart $N=1$, the nonsingular alternative is
$F'=2\mu_c$, with $F(v_0)$ supplied by the foliation, and the
improved charge $Q_{\partial_t}$ on constant-coordinate cuts gives
the boundary charge entering the Hamiltonian construction
\begin{equation}
 B_{\partial_t}^{Q}=\frac1{16\pi G}
 \left[\int\dd\mu_0
 \left\{a\left(\mu_c+\frac{F'}{2N}\right)-V^AP_A\right\}\right]_-^+ .
 \label{bh:surfaceenergy}
\end{equation}
The matter dependence of this expression is encoded in
\eqref{bh:lapseandshift}--\eqref{bh:normalconnection}, since
minimal scalar coupling introduces no separate Komar form.
Before imposing the gravitational constraints, the scalar null
Legendre transform is instead
\begin{equation}
 H_\Phi^{\mathcal N}=\int\dd v\dd\mu_0\,a
 \left[V^A\langle p,\Phi_A\rangle_H+\frac F{2N}|p|_H^2
       +N\left(\frac12|D\Phi|_H^2+V\right)\right],
 \label{bh:scalarhamiltonian}
\end{equation}
with constrained momentum $P_I^{\mathcal N}=aH_{IJ}p^J$, whose
combination with the Einstein constraints produces the boundary
energy. In particular, cross focusing gives the exact divergence
\begin{equation}
 Na\left[-R[q]-\frac12|Df|^2+2|w|^2+2\Lambda
 +16\pi G\left(\frac12|D\Phi|_H^2+V\right)\right]
 =2(a\vartheta)'-2\operatorname{div}_{\mu_0}(Na\omega).
 \label{bh:divergence}
\end{equation}
This is the matter-coupled bulk cancellation underlying the
surface Hamiltonian. In an affine radial coordinate $r$, with
primes in the next two formulas denoting $\partial_r$, the
Lagrangian written in terms of first derivatives consequently satisfies
\begin{equation}
 \begin{aligned}
 16\pi G\,\mathcal H_0\big|_{\rm constr}
 ={}&\partial_r(2a\vartheta-V^AP_A-Fa')\\
 &+\operatorname{div}_{\mu_0}
       \left[2a(B^A{}_B-\theta\delta^A_B)V^B-2aw^A\right].
 \end{aligned}
 \label{bh:legendredivergence}
\end{equation}
The total divergence removed from the Einstein Lagrangian has
radial component $L^r=2a\vartheta-aF'-Fa'$, so on closed
constant-$r$ cuts one obtains
$B_{\partial_t}^{Q}-H_0|_{\rm constr}
=-(16\pi G)^{-1}[\int L^r\dd\mu_0]_-^+$.
Restoring this boundary contribution makes the two expressions
agree, while a tilted cut additionally retains the angular
divergence in \eqref{bh:legendredivergence}.

\subsection{Moving boundary reference frames and the reduced action}
\label{app:movingreferences}

For an embedding variation $\chi=\delta X\circ X^{-1}$, the
on-shell potential can be evaluated on a fixed reference hypersurface as follows \cite{Speranza2018}:
\begin{equation}
 \Theta_\Sigma^{(X)}
 =\int_\Sigma X^*(\theta+\iota_\chi L)
  +\int_{\partial\Sigma}X^*Q_\chi+\Theta_\partial,\qquad
 Q_\chi=-\frac{*\dd\chi^\flat}{16\pi G}.
 \label{bh:extendedpotential}
\end{equation}
Here $L$ is the full Einstein--sigma-model Lagrangian,
$\theta=\theta_g+\theta_\Phi$, and $\Theta_\partial$ follows
from the boundary action with each joint included once, as required
by the on-shell identity
$\theta(\mathcal L_\chi)-\iota_\chi L=\dd Q_\chi$.
The same prescription is obtained by inserting the variations induced by the pullback, $\delta g+\mathcal L_\chi g$ and
$\delta\Phi+\chi\Phi$ before pulling back the fields.

In the action written in terms of first derivatives underlying
\eqref{bh:legendredivergence}, moving endpoints $v=v_\pm(t,y)$
contribute
\begin{equation}
 H_{\rm end}=-\frac1{16\pi G}
 \left[\int\dd\mu_0\,\dot v_\pm(2a'-af')\right]_-^+ ,
 \label{bh:endpointvelocity}
\end{equation}
where the primes again denote $\partial_v$. This term belongs
to the conversion from pulled-back data to data at fixed spacetime coordinates and is
counted once when the potential is already expressed in pulled-back fields. To evaluate
the independent normal frame contribution in a common affine chart on the
reference hypersurface, write $k=c_L\partial_r$ and $\ell=d\,m$, with
$m^t=1$ and $-k\cdot\ell=c_Ld$; after separating the logarithmic
joint term, the remaining frame one-form becomes
\begin{equation}
 \Upsilon_{\rm fr}
 =\frac{k\cdot\delta\ell-\ell\cdot\delta k}{2(-k\cdot\ell)}
 =\frac12\delta\log|c_L/d|.
 \label{bh:frame}
\end{equation}
Equations \eqref{bh:endpointvelocity} and \eqref{bh:frame}
therefore identify the distinct contributions of cut displacement
and reference normalization within the same choice of boundary action.

Denoting the independent corner and cut coordinates by $x^i$ and
their momenta in the selected polarization by $\pi_i$, the
auxiliary transformation of Appendix~\ref{app:canonical} gives
\begin{equation}
 \Theta=\int_S\dd\mu_0
 \left[\int_0^1P_\alpha\delta Q^\alpha\,\dd r
       +(\pi_i+\mathcal A_i)\delta x^i\right]
       +\delta\mathcal F .
 \label{bh:canonicalshift}
\end{equation}
The momentum $\pi_i$ contains the trace, frame and joint terms,
whereas $\mathcal A_i$ contains the shifts of the conjugate momenta induced by changes in the radiative weight, angular identification
and cut positions evaluated in \eqref{pc:canonicalshift}. When a
coordinate $x^i=x^i(t)$ is prescribed, its contribution to the
canonical Hamiltonian is
$-\int(\pi_i+\mathcal A_i)\dot x^i\dd\mu_0$; an exact endpoint
action $B_S$ similarly changes $\Theta$ to $\Theta+\delta B_S$
and $H$ to $H-\partial_tB_S$. Combining these terms with the
embedding contribution \eqref{bh:extendedpotential} yields
\eqref{cl:reducedhamiltonian} on the chosen regular solution chart.
The resulting Hamiltonian vector remains subject to the
conditions on the adjusted charge and on the allowed boundary variations in
Sec.~\ref{letter:phase}, because the surface expression by itself
does not cancel the radiative flux through an open boundary.

\subsection{Matching fields and the relative corner boost}
\label{app:sewing}

The local solution spaces are glued by identifying the spacetime
coordinates on each overlap with a map $F_{+-}$ and the internal
frames with a Lorentz transition $L_{+-}$, so that smooth
matching requires
\begin{equation}
 \begin{aligned}
 e_+&=L_{+-}F_{+-}^*e_-,\qquad
 \Phi_+=F_{+-}^*\Phi_-,\\
 \boldsymbol\omega_+
 &=L_{+-}F_{+-}^*\boldsymbol\omega_-L_{+-}^{-1}
       -\dd L_{+-}L_{+-}^{-1}.
 \end{aligned}
 \label{bh:overlap}
\end{equation}
Here $\boldsymbol\omega$ is the spacetime Lorentz connection,
and the transitions satisfy the usual cocycle identities on triple
overlaps. A spacelike interface identifies
$(g^\Sigma_{ij},\pi^{ij},\Phi,P_I)$ with a common future normal,
or with opposite momenta when outward normals are used, retaining
the scalar and gravitational Cauchy data throughout a finite cap,
whose interior symplectic form is not determined by the boundary values of these Cauchy data.

On a null cut, continuation of the same pair of normal directions
across the interface gives $k_+=e^\gamma Y^*k_-$ and
$\ell_+=e^{-\gamma}Y^*\ell_-$, under which the induced metric,
second forms, normal connection and scalar field derivatives obey
\begin{equation}
 \begin{aligned}
 q_+&=Y^*q_-,&
 B_+&=e^\gamma Y^*B_-,&
 C_+&=e^{-\gamma}Y^*C_-,\\
 \omega_+&=Y^*\omega_-+\dd\gamma,&
 \Phi_+&=Y^*\Phi_-,\\
 k_+\Phi_+&=e^\gamma Y^*(k_-\Phi_-),&
 \ell_+\Phi_+&=e^{-\gamma}Y^*(\ell_-\Phi_-).
 \end{aligned}
 \label{bh:cutmatching}
\end{equation}
Matching the scalar field on an entire null hypersurface identifies
its constrained momentum form, while smooth continuation additionally
requires continuity of the transverse derivative. The incoming
profiles on an overlap therefore remain part of the matching data,
since they cannot be recovered from a finite list of quantities at
a single cut.

With $K=a_S/(8\pi G)$ and $J_A=K\omega_A$, interpreted as
densities, the corner constraints and relative potential are
\begin{equation}
 \begin{aligned}
 K_+&=Y^*K_-,&
 J_+&=Y^*J_-+(Y^*K_-)\dd\gamma,\\
 \Theta_{\rm rel}
 &=\int_S\dd\mu_0
 \left[(Y^*J_-)_Aw^A+K_+\delta\gamma\right],
 &w&=(DY)^{-1}\delta Y .
 \end{aligned}
 \label{bh:relativecorner}
\end{equation}
The density pullbacks include their Jacobian, and quotienting the
common frame motion leaves the displayed relative angular identification and boost of the normal frame
when an external reference system retains them. The inhomogeneous
term $K\dd\gamma$ follows from the transformation of the normal
connection and is required whenever the relative boost depends
on angle.

For matched variations of the pulled-back fields the outward scalar potentials
cancel as
$\int(\Pi_{\Phi,+}\widehat\delta\Phi_+
-\Pi_{\Phi,-}\widehat\delta\Phi_-)=0$, where
$\Pi_\Phi=X^*(*H\dd\Phi)$ and
$\widehat\delta\Phi=X^*(\delta\Phi+\chi\Phi)$ are compared in
a common flux orientation. The Palatini pair cancels in the same
manner in a common Lorentz frame, so exterior differentiation
removes the internal symplectic flux and the adjusted charge for
a common displacement cancels across the interface. The resulting
solution space is
\begin{equation}
 \mathcal P_{\rm ES}(\mathscr D_+\cup\mathscr D_-)
 \simeq
 \left.
 \bigl(\mathcal P_{\rm ES}(\mathscr D_+)
       \times\mathcal P_{\rm ES}(\mathscr D_-)\bigr)
 \right|_{\rm matching}\big/\mathcal G_{\rm interface}.
 \label{bh:gluedspace}
\end{equation}
For a cover, one imposes \eqref{bh:overlap} together with the
cocycle conditions and identifies descriptions related by common
refinement, which gives a gluing construction for compatible
physical solutions. The requirement of a common development remains
part of this construction, as specified in
\eqref{pc:physicalspace}; for $n=2$ and a constant critical scalar
with $V=0$, the displayed expressions reduce to the boundary
Hamiltonian and gluing construction of
Ref.~\cite{Chandrasekaran2026}.

\section{Vacuum focusing estimates and radiative state counting}
\label{app:bhfocusing}

We give the local shear estimate used in Sec.~\ref{sec:bhstate} and the transverse focusing calculation underlying \eqref{bh:radiative-summary}. The latter is a quadratic result on an auxiliary round flat diamond with a fixed fractional cap, not an estimate obtained by setting the intrinsic curvature of a black-hole horizon equal to that of a flat cone. The distinction is relevant to the choice of bound on the endpoint expansions.

\emph{The two-sided shear observable.} With the normalization in \eqref{bh:shear-current}, let $g$ be a real compactly supported smooth function which equals one on the support of the smearing functions of the affine parameter and on their relatively boosted images. Write $\sigma_F[p]=\int p(u)\sigma_F(u)\dd u$ and denote by normal ordering subtraction of the local freely falling vacuum covariance of this transversely resolved current. The following identity is understood in the free Gaussian theory on a null plane, or in its leading short-distance approximation after the subtraction,
\begin{equation}
 E_g=\int g^2\langle:\sigma_F^2:\rangle\dd u
       +\frac{c_F}{2}\|g'\|_2^2
    =\frac1\pi\int_0^\infty\dd k\,
       \langle\sigma_F[ge^{iku}]^*\sigma_F[ge^{iku}]\rangle\geq0.
 \label{bh:shear-positivity}
\end{equation}
Indeed, the vacuum term on the right is $(c_F/\pi)\int_0^\infty\dd k\int_0^\infty\dd\omega\,\omega|\widetilde g(k+\omega)|^2=c_F\|g'\|_2^2/2$, using Parseval in the convention $\widetilde g(k)=\int e^{-iku}g(u)\dd u$. The remaining state-dependent symmetric kernel yields the coincident subtracted expectation. This identity concerns the square of a resolved current; it does not assert existence of a sharply restricted transverse local composite operator.

For a real linear combination $h=j_Lp_L\pm j_Rp_{R,\eta}$ (including $\eta=0$), let $v_h=c_F\int_0^\infty k|\widetilde h(k)|^2\dd k$ and $h_+$ denote its positive-frequency part, so $h=h_++\overline{h_+}$. The cutoff $g$ is chosen to equal one on the support of $h$. Then the positive-frequency construction $a_h=\sigma_F[gh_+]$ obeys $a_h+a_h^*=\sigma_F[h]$ and $[a_h,a_h^*]=v_h$, since the symplectic pairing reduces to that of $h_+$ with $h$ on the support of $h$. Cauchy--Schwarz in the positive-frequency integral in \eqref{bh:shear-positivity} bounds $\langle a_h^*a_h\rangle$ by $\|h\|_2^2E_g/4$ in this Fourier convention. The trace distance of the state restricted to this oscillator from its vacuum is at most the square root of its occupation expectation. Applied to the norm-one cosine this gives
\begin{equation}
 \left|\langle\cos\sigma_F[h]\rangle-e^{-v_h/2}\right|^2
 \leq\frac{4\langle a_h^*a_h\rangle}{v_h}
 \leq\frac{\|h\|_2^2 E_g}{v_h}.
 \label{bh:shear-cosine}
\end{equation}
Expanding the difference of the two products of sines in the four cosine expectations bounds its deviation from the nonzero vacuum response $\delta_\eta=\langle O_\eta-O_0\rangle_0$ by
\begin{equation}
 \left|\langle O_\eta-O_0\rangle-\delta_\eta\right|^2
 \leq\frac{E_g}{4}\left(\sum_h\frac{\|h\|_2}{\sqrt{v_h}}\right)^2.
 \label{bh:shear-deviation}
\end{equation}
Choose the dimensionless smearing profiles and $\sqrt{c_F}j_L,\sqrt{c_F}j_R$ so that the $v_h$ and $\delta_\eta$ are fixed when the supports scale with their separation $a$, and choose $g(u)=g_0(u/B)$ with $a\ll B\ll b$. The squared sum in \eqref{bh:shear-deviation} is then of order $a/c_F$, while $\|g'\|_2^2$ is of order $1/B$. On a smooth scaled preparation whose locally subtracted two-point function has size $O(c_F/b^2)$, one obtains a bound of order $a/B+aB/b^2$ on the squared deviation. Thus the response can be distinguished from zero in the semiclassical short-distance hierarchy, whereas suppressing it requires a smeared normal-ordered shear expectation of order $c_F/a$. This supplies the local diagnostic used in \eqref{bh:boost-spectral}; its use in an exact spectral argument additionally presupposes that the physical state prepared without an intermediate cut retains a nonzero response and that the sums over intermediate states converge independently of the gluing cut at fixed nonzero $G_D\hbar$.

\emph{Nonlinear localization at fixed area and frames.} Equip the positive-definite unimodular transverse metrics with the Riemannian metric $|\delta h|_h^2=\tr[(h^{-1}\delta h)^2]$. It is the symmetric space $SL(m,\mathbb R)/SO(m)$ of nonpositive sectional curvature. On a radial interval $J\subseteq[\epsilon,1]$ of width $\delta$ and an angular patch $P$ of physical area $A_P$, let $d_J(y)=\int_J|h_v|_h\dd v$. For any profile satisfying the upper bound on the clock reading $U\leq L$ and with $\dd A=R(y)^m\dd\Omega_m$, \eqref{bh:clock-vacuum} gives
\begin{equation}
 \int_S\dd A\int_\epsilon^1e^{\Xi_y(v)}\dd v
 \leq L\int_S R^{m-1}\dd\Omega_m
 \leq (1-\epsilon)A_*,\qquad
 A_*=\Omega_m[L/(1-\epsilon)]^m.
 \label{bh:exponential-budget}
\end{equation}
The derivative of the focusing exponent is $\Xi'_y=v|h_v|_h^2/(4m)$. For $0<t\leq1$, weighted Cauchy--Schwarz applied to $\sqrt{\Xi'_y e^{-t\Xi_y}}$ and $\sqrt{e^{t\Xi_y}/v}$ gives
\begin{equation}
 d_J(y)^2\leq\frac{4m}{\epsilon}
       \left(\int_J\Xi'_ye^{-t\Xi_y}\dd v\right)
       \left(\int_J e^{t\Xi_y}\dd v\right)
 \leq\frac{4m}{\epsilon t}\int_J e^{t\Xi_y}\dd v .
 \label{bh:radial-path-bound}
\end{equation}
With $\mathcal L_P=(1-\epsilon)A_* /(A_P\delta)\geq1$, H\"older's inequality and \eqref{bh:exponential-budget} bound the last integral over $P\times J$ by $A_P\delta\mathcal L_P^t$. Taking $t=(1+\log\mathcal L_P)^{-1}$ yields the nonlinear localization estimate
\begin{equation}
 \int_P d_J^2\dd A\leq \frac{4me}{\epsilon}A_P\delta
                    [1+\log\mathcal L_P].
 \label{bh:localization}
\end{equation}
For four such profiles which agree outside $P\times J$ and at the ends of $J$, interpolate consecutive profiles by the pointwise target geodesic. Nonpositive curvature bounds the radial speed of the interpolant by the linear interpolation of its endpoint speeds; convexity of the square and then of the exponential keeps the clock within the same bound at fixed area and frames. Along each edge the interpolation speed is bounded by the sum of the two profile lengths on $J$, because the initial endpoint is common. The gravitational symplectic potential at fixed area density of Sec.~\ref{letter:phase} is $(32\pi G_D)^{-1}\int\dd A\int v^m\tr(h^{-1}h_vh^{-1}\delta h)\dd v$. Its integral around the resulting loop therefore satisfies
\begin{equation}
 \left|\oint\Theta_{\rm rad}\right|
 \leq C_{m,\epsilon}\frac{A_P\delta}{G_D}(1+\log\mathcal L_P).
 \label{bh:symplectic-localization}
\end{equation}
At fixed $L$ this tends to zero as $A_P\delta\to0$. This constrains the symplectic area of such localized loops but does not give a dimension theorem for arbitrary continuum profiles or all quantum states.

\emph{The higher-dimensional transverse quadratic form.} On an auxiliary flat cone with final round radius $b$, use the areal frame $k=b^{-1}\partial_v$ and its other normalized null normal $l$, with $q=b^2v^2\gamma e^H$ and $\gamma$ the round unit-sphere metric. The symmetric trace-free endomorphism $H$ satisfies $H(\epsilon)=H(1)=0$, and we fix the linearized normal connection at both endpoints. Here and below a prime denotes $\partial_v$. The nonaffinity coefficient of $k$ is $\Xi'/b$, its expansion is $m/(bv)$ and the affine frame is related to it by $(k_{\rm aff},l_{\rm aff})=(e^{-\Xi}k,e^\Xi l)$. In the vacuum specialization of \eqref{cl:crossfocusing}, the equation for $E=b\theta_l$, with the angular derivatives and contractions of $\bar q=\gamma e^H$ denoted by bars, is
\begin{equation}
 \partial_v\int v^m e^\Xi E\dd\Omega_m
 =\int v^{m-2} e^\Xi
      \left(-\tfrac12 R[\bar q]+\bar D_A\omega^A+|\omega|_{\bar q}^2\right)\dd\Omega_m.
 \label{bh:transverse-areal}
\end{equation}
This follows either from the nonaffine trace equation in Appendix~\ref{app:boundary} or by expressing the affine equation in the areal frame. The angular integral of the weighted divergence is cubic at leading nontrivial order since $\omega=O(H)$ and $\Xi=O(H^2)$. The flat background has $E_0=-m/(2v)$; the quadratic difference of the endpoint values of $\int v^m(E-E_0)\dd\Omega_m$ determines the dimensionless upper bound $Q_*$. Holding the endpoints at precisely the flat values would make this bound vanish, whereas a finite allowed deviation supplies a nonzero bound. Equivalently the endpoint $E$ at fixed geometry of the cut is fixed by the boost-invariant product of expansions, $E=(b^2v/m)\theta_k\theta_l$, not by independently fixing an affine-frame transverse expansion while varying its conjugate expansion.

Expand a single mode as $H=h(v)Y$ for a unit-normalized trace-free tensor harmonic $Y$ on $S^m$ of degree $j\geq2$. The linearized angular constraint gives
\begin{equation}
 (v^m\omega_A)'=-\frac12 v^m D_BY^B{}_A h',\qquad
 \omega_A=-\frac12 D_BY^B{}_A\,\mathcal T h,\qquad
 \mathcal T h=h-mv^{-m}\int_\epsilon^v t^{m-1}h(t)\dd t.
 \label{bh:normal-transport-mode}
\end{equation}
Here the integration constant is zero for fixed flat normal connection at the cap. The contribution of the lapse to \eqref{bh:transverse-areal} follows from integrating by parts, using $\int\Xi'\dd\Omega_m=v|h'|^2/(4m)+O(h^3)$, and is
\begin{equation}
 \frac m2\int_{S^m}\left[\Xi(1)-(m-1)\int_\epsilon^1 v^{m-2}\Xi(v)\dd v\right]\dd\Omega_m
 =\frac18\int_\epsilon^1v^m|h'|^2\dd v+O(h^3).
 \label{bh:lapse-quadratic}
\end{equation}
This term combines with the intrinsic curvature and connection contributions. Let $\lambda=j(j+m-1)$ and $t_Y^2=\int|D_BY^B{}_A|^2\dd\Omega_m$. The quadratic form at fixed endpoint data is
\begin{equation}
 Q_Y[h]=\int_\epsilon^1\left\{\frac{v^m}{8}|h'|^2
       +v^{m-2}\left[\frac{t_Y^2}{4}|\mathcal T h|^2+V_Y|h|^2\right]\right\}\dd v,
 \qquad \sum_Y Q_Y\leq Q_* .
 \label{bh:mode-quadratic}
\end{equation}
The coefficients $V_Y$ are minus one quarter of the second variation of the integrated cut curvature for the unit-normalized variation. For the scalar-, vector- and transverse trace-free tensor harmonics of the round sphere \cite{KodamaIshibashi2003,BH_IshibashiKodama2011} they are
\begin{equation}
 \begin{array}{c|cc}
 Y & t_Y^2 & V_Y\\ \hline
 \text{scalar-derived} & (m-1)(\lambda-m)/m & -(m-2)\lambda/(8m)\\
 \text{vector-derived} & (\lambda-m)/2 & 0\\
 \text{transverse trace-free} &0&\lambda/8
 \end{array}
 \label{bh:harmonic-data}
\end{equation}
The last family exists for $m\geq3$. In the vector sector the variation is an infinitesimal volume-preserving diffeomorphism and hence has zero Hessian for the fixed-volume curvature functional at the round critical metric. In the transverse trace-free sector its Hessian is $-\langle Y,(-D^2+2)Y\rangle/2$ and the eigenvalue of the rough tensor Laplacian is $\lambda-2$. In the scalar sector write $Y_0=D_AD_Bf+\lambda\gamma_{AB}f/m$ for $-D^2f=\lambda f$ and $\int f^2\dd\Omega_m=1$. Commuting covariant derivatives gives $D^BY_{0,AB}=-(m-1)(\lambda-m)D_Af/m$ and $\|Y_0\|_2^2=(m-1)\lambda(\lambda-m)/m$. Its Hessian part is a diffeomorphism and the remaining conformal tangent has the form $2\varphi\gamma$ with $\varphi=\lambda f/(2m)$. The second variation of the volume-constrained functional $\int R[q]\dd A_q-(m-1)(m-2)\operatorname{Vol}(q)$ along this tangent is $2(m-1)(m-2)\int(|D\varphi|^2-m\varphi^2)\dd\Omega_m$. Dividing by the tensor norm produces the scalar entry in \eqref{bh:harmonic-data}. The divergence norms in the vector sector follow by the same curvature commutators using the divergence-free vector eigenvalue $\lambda-1$. The intrinsic curvature contribution thus has a negative sign in the scalar sector of \eqref{bh:mode-quadratic} for $m>2$, unlike the special case of $S^2$.

The positivity of the full quadratic form becomes transparent in a logarithmic radial variable. Set $x=\log v$, $p=(m-1)/2$, $q=(m+1)/2$, $c=(m-3)/2$ and
\begin{equation}
 z=v^{-m}\int_\epsilon^v t^{m-1}h(t)\dd t,\qquad
 Z=e^{px}z,\qquad e^{px}h=(\partial_x+q)Z,\qquad
 e^{px}\mathcal T h=(\partial_x-p)Z .
 \label{bh:mode-transform}
\end{equation}
For scalar- and vector-derived modes fixing $\omega$ at the endpoints in addition to $h$ implies $Z=Z'=0$ there. Consequently $Z$ may be extended by zero to compute the Fourier representation of the quadratic form, with no distributional term in its second weak derivative. For the scalar sector the multiplier of $8Q_Y$ is
\begin{equation}
 \begin{aligned}
 &(\xi^2+p^2)(\xi^2+q^2)
 +\frac{2(m-1)(\lambda-m)}m(\xi^2+p^2)
 -\frac{(m-2)\lambda}{m}(\xi^2+q^2)\\
 &\hspace{35mm}=(\xi^2+p^2+\lambda)(\xi^2+c^2).
 \end{aligned}
 \label{bh:scalar-factorization}
\end{equation}
For $m=3$ this is $\xi^2(\xi^2+1+\lambda)$, and the finite interval $[\log\epsilon,0]$ gives the missing Poincar\'e estimate $\|Z\|_2\leq |\log\epsilon|\|Z'\|_2/\pi$. For $m=4$ the factors are $(\xi^2+9/4+\lambda)(\xi^2+1/4)$. In the vector sector the $\mathcal T h$ norm controls the $h$ norm through $\|(\partial_x-p)Z\|_2^2\geq(p^2/q^2)\|(\partial_x+q)Z\|_2^2$, and the radial term is separately positive. The tensor sector has a direct positive angular term. Thus for fixed $m,\epsilon$ all radiative sectors satisfy
\begin{equation}
 Q_Y[h]\geq C_{m,\epsilon}\int_\epsilon^1
     (v^m|h'|^2+\lambda v^{m-2}|h|^2)\dd v,\qquad C_{m,\epsilon}>0.
 \label{bh:coercivity}
\end{equation}
The integrations by parts use the fixed normal connection at the ends, so fluctuating corner data would require retaining their boundary terms. Similarly, the estimate is not uniform as $\epsilon\downarrow0$.

The symplectic pairing of two profiles for a fixed angular harmonic is proportional to $(b^m/G_D)\int v^m(h'g-g'h)\dd v$. On writing $H_1=v^{m/2}h$, $H_2=v^{m/2}g$, the antisymmetric derivative removes the derivative of the radial weight. By \eqref{bh:coercivity} the norm of the weighted profiles is bounded by $C Q_Y^{1/2}/j$ at high angular degree and their first derivative norm by $C Q_Y^{1/2}$. The same improvement by $1/J$ holds for radial profiles orthogonal to the first $J$ Dirichlet sine modes, by the radial Poincar\'e inequality. The number of angular modes through degree $J$ is $O(J^m)$ by the sphere Weyl bound, with $O(J)$ radial modes per angular mode. For example, the scalar, vector and tensor harmonic multiplicities on $S^3$ are $(j+1)^2$, $2j(j+2)$ and $2(j-1)(j+3)$; on $S^4$ they are $(2j+3)(j+1)(j+2)/6$, $j(j+3)(2j+3)/2$ and $5(j-1)(j+4)(2j+3)/6$. The low exceptional multipoles belong to background and frame data. Outside the resulting finite-rank cutoff of size $O(J^{m+1})$ the antisymmetric pairing in units of $\hbar$ is bounded by $C s Q[h]^{1/2}Q[g]^{1/2}/J$. Equivalently the skew operator defined by the polarized form $Q$ and this symplectic pairing has singular values bounded by the same finite-rank approximation. In the positive oscillator quantization of this quadratic form the contribution of one quantum to the quadratic form is inversely proportional to the corresponding symplectic singular value, yielding $N_{\rm rad}(\nu)\leq C(s\nu)^{m+1}$ after absorbing convention-dependent constants.

The occupation-number count with $\sum_i\nu_i n_i\leq Q_*$ is estimated using a positive parameter $\beta$. Expanding the bosonic product and integrating the one-particle counting estimate gives
\begin{equation}
 \begin{aligned}
 \log d_{\rm rad}&\leq\beta Q_*+\sum_{k\geq1}\frac1k\int_0^\infty e^{-k\beta\nu}\dd N_{\rm rad}(\nu)\\
 &\leq\beta Q_*+C_{m,\epsilon}\Gamma(m+2)\zeta(m+2)(s/\beta)^{m+1}.
 \end{aligned}
 \label{bh:radiative-gibbs}
\end{equation}
Optimization at $\beta\asymp(s^{m+1}/Q_*)^{1/(m+2)}$ gives \eqref{bh:radiative-summary}, with the vacuum retained also when the bound vanishes. The result is a count in the specified quadratic problem. It extends to small smooth perturbations of the flat background at fixed cap when their quadratic forms are bounded above and below by positive multiples of the flat-background form, but not simply by substituting the static black-hole expansion. For a Tangherlini cut at radius $R$, writing $a_0=(b/R)^{m-1}$, the corresponding radial term is proportional to $\int v(v^{m-1}-a_0)|h'|^2\dd v$ instead of $\int v^m|h'|^2\dd v$. At $R=b$ its sign does not give \eqref{bh:coercivity}. An extension of the bound to the entire horizon would therefore require a further estimate with its own transverse data.

\section{Local replica determinant and fixed-area constraint}
\label{app:bhheat}

This appendix evaluates the specified local heat-kernel response rather than an on-shell bulk determinant with the Ricci terms removed prematurely. We first record the area contact term, because the replica Hessian and the constraint Hessian must be combined before using the heat kernel.

For two independent variations of the induced metric on the cut pulled back to the reference cut, including the variation of its embedding, the area derivative is
\begin{equation}
 \begin{aligned}
 4G_D\hbar\,\delta'\delta s=\int_S\dd A\bigg[
 &\frac12q^{AB}\delta'\delta q_{AB}
 +\frac14(q^{AB}\delta' q_{AB})(q^{CD}\delta q_{CD})\\
 &-\frac12 q^{AC}q^{BD}\delta' q_{AB}\delta q_{CD}\bigg].
 \end{aligned}
 \label{bh:area-hessian}
\end{equation}
The common corner contributes $(n-1)\delta'\delta s$, and the fixed-area multiplier at its saddle contributes $(1-n)\delta'\delta s$. Their sum cancels including the first term of \eqref{bh:area-hessian}. The remaining multiplier variation fixes the common area as in \eqref{bh:radius-fourier}. For the variation of the radius along the family of stationary solutions $v_{ab}=2g_{ab}/(ms)$ the absolute value of the DeWitt quadratic form in the trace direction, with the conformal contour understood, gives
\begin{equation}
 J_n^2=\frac1{4\ell_P^D}\left|\int_{\mathscr D_n}
 \left(v_{ab}v^{ab}-\tfrac12(v^a{}_a)^2\right)\dd V\right|
 =\frac{D\operatorname{Vol}(\mathscr D_n)}{2m\ell_P^D s^2}.
 \label{bh:radius-norm}
\end{equation}
The quadratic fluctuation matrix on the integration contour in the variables $(z,\gamma_\perp,\beta)$ has nonzero off-diagonal blocks $i/J_n$ and $iL_\perp$ between the multiplier and the two fluctuation subspaces, and its determinant equals $J_n^{-2}\det\mathcal H_{n,\perp}$ with the phase fixed by the multiplier contour. This reproduces the single factor $J_n$ without requiring the orthogonal variation itself to have zero area variation.

An isolated area Hessian at fixed embedding provides a check on double counting. Let $P_T$ be the tangent projector extended to the full metric space, $Q_T\gamma=P_T\gamma P_T$, and let $\mathcal C\gamma=\gamma-g\tr\gamma/2$ be the DeWitt trace map. In linear metric variables, adding an isolated $(1-n)A/(4G_D\hbar)$ to the dimensionless quadratic action would shift $\mathcal D_2$ by $2\pi(1-n)\mathcal B\delta_S$ with $\mathcal B=\mathcal C^{-1}(|P_T\rangle\langle P_T|-2Q_T)$. Duhamel differentiation of the heat trace would then add
\begin{equation}
 \delta K_D=-\frac{2\pi}{(4\pi)^{D/2}}
            \int_S\tr_2\bigl(\mathcal B[a_{D/2-1}(\mathcal D_2)]\bigr)\dd A
 \label{bh:contact-test}
\end{equation}
in even dimension. This is a diagnostic of an isolated contact insertion, not an additional physical term. For example, on a Ricci-flat background $[a_1]=E_2$ and $[a_2]=(R_{abcd}R^{abcd}/180)I+\nabla^2E_2/6+E_2^2/2+\Omega_{ab}\Omega^{ab}/12$. With $b=1$, normal-tangent sectional curvature $k_t=R_{0i0i}$ and tangential curvature $k_s=R_{ijij}$, contraction in a basis of symmetric tensors gives
\begin{equation}
 \begin{aligned}
 \tr\mathcal B&=2-m(m+1),&\tr(\mathcal BE_2)&=4m(m-1)k_s,\\
 \tr(\mathcal BE_2^2)&=8m(m-2)k_t^2+4m(m-1)(m-4)k_s^2,\\
 \tr(\mathcal B\Omega_{ab}\Omega^{ab})&=8m^2k_t^2+4m(m-1)(m+2)k_s^2.
 \end{aligned}
 \label{bh:contact-traces}
\end{equation}
The rough Laplacian at the Euclidean horizon is $\nabla^2E_2=-(m^2-1)E_2$ in these units. In $D=4$ the trace with $[a_1]$ is $8$, yielding $\delta K_4=-4$; in $D=6$ the four contributions to the trace with $[a_2]$ are $-24,-120,72,48$, yielding $\delta K_6=2$. Both would be spurious changes if appended after the explicit cancellation of the Hessian of the area functional. They do not determine the other constraint and measure contributions in \eqref{bh:measure-matching}.

\emph{Four dimensions and the general curvature response.} We use the endomorphisms in \eqref{bh:off-shell-operators} and the standard Laplace-type heat invariants \cite{BH_Vassilevich2003}. Let $T_{abcd}=R_{abcd}$, $C_2=T_{abcd}T^{abcd}$, and write $\operatorname{Str}=\tr_{S^2}-2\tr_V$ for symmetric tensors minus twice vectors. On a smooth Ricci-flat background, $E_2\gamma=2T_{acbd}\gamma^{cd}$ and $E_1=0$. The number of symmetric-tensor components minus twice the number of vector components is $N=D(D-3)/2$, $\operatorname{Str} E^2=3C_2$ and $\operatorname{Str}\Omega_{ab}\Omega^{ab}=-DC_2$ where $\Omega_{ab}=[\nabla_a,\nabla_b]$. The last two identities follow by tracing the curvature action on the symmetric subspace and on vectors, and give the following smooth quadratic heat invariant (see Eq.~(33) of Ref.~\cite{BH_BastianelliBonezziMelis2022})
\begin{equation}
 F_4=\left(\frac{N}{180}+\frac32-\frac D{12}\right)C_2
       =\frac{D^2-33D+540}{360}C_2
 \label{bh:a4-invariant}
\end{equation}
up to Ricci-quadratic and total derivative terms, which have zero first conical variation on the smooth Ricci-flat saddle. At the four-dimensional horizon $\partial C_2/\partial k_{01}=8/b^2$. Multiplying by the factor from the curvature variation in the normal plane $2\pi(4\pi b^2)/(4\pi)^2$ gives $K_4^{\rm cone}=212/45$. In odd dimensions the local heat-kernel expansion without a boundary and its codimension-two linear response have half-integer powers of proper time, and the replica constant term is absent under the prescription for matching boundary data in the main text.

\emph{Six-dimensional curvature invariants.} For $D=6$ the relevant coefficient is the heat-kernel invariant cubic in curvature or containing derivatives of curvature. Write $X=b^3/r^5$. In a radially parallel orthonormal frame on the Euclidean continuation of the normal plane of the static solution the nonzero independent sectional curvatures and multiplicities are
\begin{equation}
 k_{01}=6X\ (1),\qquad k_{0i}=k_{1i}=-\tfrac32X\ (8),\qquad k_{ij}=X\ (6),
 \quad i,j=2,\ldots,5.
 \label{bh:sectional-six}
\end{equation}
These follow from $-f''/2$, $-f'/(2r)$ and $(1-f)/r^2$, with positive curvature on a unit sphere. For the algebraic calculation first vary $k_{01}$ holding the other sectional curvatures fixed, and set $P_{aa}=\sum_{b\ne a}k_{ab}$ and $\mathscr R=\tr P$ before specializing to Ricci flatness. Introduce the two cubic contractions $C_3=T_{abij}T_{abkl}T_{ijkl}$ and $J=T_{abij}T_{acik}T_{bcjk}$, which for diagonal sectional curvature are
\begin{equation}
 C_2=4\sum_{a<b}k_{ab}^2,\qquad C_3=8\sum_{a<b}k_{ab}^3,
 \qquad J=6\sum_{a<b<c}k_{ab}k_{bc}k_{ca} .
 \label{bh:cubic-invariants}
\end{equation}
At the Euclidean horizon $r=b=1$ the three quantities are $240,1560,510$. The connection matrices on vectors are $(U_{ab})_{ij}=k_{ab}(\delta_{ai}\delta_{bj}-\delta_{aj}\delta_{bi})$, while on symmetric matrices the action is $\gamma\mapsto[U_{ab},\gamma]$. In the six-dimensional symmetric-tensor representation use six diagonal and fifteen off-diagonal basis matrices. Equation \eqref{bh:off-shell-operators} multiplies each off-diagonal basis element by $-2k_{ab}+P_{aa}+P_{bb}-\mathscr R$. On diagonal matrices its matrix element from column $b$ to row $a$ is
\begin{equation}
 (E_2)^{\rm diag}_{ab}=2k_{ab}+(2P_{aa}-\mathscr R)\delta_{ab}
                 +\frac{\mathscr R-2P_{bb}}{D-2}-P_{aa},
 \label{bh:diagonal-matrix}
\end{equation}
where $k_{aa}=0$. This construction fixes the traces over the tensor and vector representations including the variations of the curvature in the normal plane of the off-shell endomorphisms.

For completeness the algebraic terms of the combined graviton and ghost trace of the $a_3$ coefficient that can contribute to the first variation are displayed in Table~\ref{tab:bhheat-six}. They follow from the integrated Laplace-type coefficient in Eq.~(4.29) of Ref.~\cite{BH_Vassilevich2003}, after translating its curvature convention to positive spherical sectional curvature. Terms quadratic in the Ricci tensor or scalar can be omitted only after establishing that their first variation vanishes. All numbers in the table are evaluated at $b=1$, with $\partial_{01}=\partial/\partial k_{01}$ taken before imposing the background values \eqref{bh:sectional-six}. The matrices above are sufficient for reproducing the contractions in the table without assuming a polarization count for the curvature endomorphism.

\begin{table}[htbp]
 \centering
 \caption{Algebraic terms of the six-dimensional heat invariant and their normal sectional-curvature derivatives. Derivative terms are evaluated separately in \eqref{bh:a6-derivative}.}
 \label{tab:bhheat-six}
 \small
 \begin{tabular}{@{}lrr@{}}
 \toprule
 Term $F$ & $F$ & $\partial_{01}F$\\
 \midrule
 $\frac9{5040}(\frac{14}3\mathscr R C_2-\frac{16}3P_{jk}T_{jnli}T_{knli}+\frac{44}9 C_3+\frac{80}9 J)$
      & $152/7$ & $374/35$\\[2pt]
 $-\frac{12}{360}\operatorname{Str}(\Omega_{ab}\Omega_{bc}\Omega_{ca})$
      & $-102$ & $-54/5$\\[2pt]
 $\frac1{360}\sum_{ab}(12k_{ab}-4P_{aa}+5\mathscr R)\operatorname{Str}(\Omega_{ab}^2)$
      & $-156$ & $-572/5$\\[2pt]
 $\frac{60}{360}\operatorname{Str}E^3$ & $420$ & $-252$\\[2pt]
 $\frac{30}{360}\operatorname{Str}(E\Omega_{ab}\Omega_{ab})$ & $390$ & $406$\\[2pt]
 $\frac1{360}\operatorname{Str}(30\mathscr R E^2+2C_2E)$ & $0$ & $224/3$\\
 \bottomrule
 \end{tabular}
\end{table}

To obtain the derivative terms, integrate by parts on the smooth regulator. At the Ricci-flat background the relevant traces of $|\nabla E|^2$ and $(\nabla\Omega)^2$ reduce to $3|\nabla T|^2$ and $-6|\nabla T|^2$ respectively up to terms quadratic in the Ricci tensor or scalar. The divergence of the bundle curvature vanishes there by the contracted Bianchi identity, and its square has zero linear response. Traces of derivatives of $E$ alone reduce to derivatives of $\mathscr R$. The integrated pure derivative part that contributes is consequently
\begin{equation}
 F_{6,\nabla}=\left[-\frac{3\cdot9}{5040}
                   +\frac{(-4)(-6)-30\cdot3}{360}\right]|\nabla T|^2
              =-\frac{317}{1680}|\nabla T|^2.
 \label{bh:a6-derivative}
\end{equation}
Its variational derivative with respect to the curvature in the $k_{01}$ direction uses $\delta |\nabla T|^2\simeq-2\nabla^2T^{abcd}\delta T_{abcd}$ after integration by parts. The four symmetry-related normal components therefore give $\partial_{01}|\nabla T|^2=-8(\nabla^2T)_{0101}$. On the static solution, the normal component of the tensor Laplacian is
{\small
\begin{equation}
 (\nabla^2T)_{0101}=f k''+(f'+4f/r)k'+\frac{8f}{r^2}(k_t-k),
 \quad k=6X,\quad k_t=-\tfrac32X,
 \qquad (\nabla^2T)_{0101}|_{b}=-90/b^4 .
 \label{bh:normal-tensor-laplacian}
\end{equation}
}
The last term comes from mixing the radial and tangential frame directions in the covariant derivatives and vanishes at the Euclidean horizon. The variational derivative of the term in \eqref{bh:a6-derivative} is thus $-720(317/1680)b^{-4}$. Restoring dimensions in Table~\ref{tab:bhheat-six} multiplies each derivative with respect to curvature in the normal plane by $b^{-4}$, which cancels against the horizon area. With $2\pi\Omega_4/(4\pi)^3=1/12$, the result is
\begin{equation}
 K_6^{\rm cone}=\frac1{12}\left[
    \frac{374}{35}-\frac{54}{5}-\frac{572}{5}-252+406+\frac{224}{3}
                         -\frac{317}{1680}\,720\right]
             =-\frac{2279}{1260}.
 \label{bh:K6-computation}
\end{equation}
The operation keeps the term first order in the deficit angle at fixed regulator, followed by removal of the regulator, and retains the Euler-density contribution. In particular it differs from first setting the Ricci tensor to zero in the fluctuation operator and then introducing a conical defect.

A short check of the latter distinction uses $\mathcal X=(P_{ab}-\mathscr Rg_{ab}/6)T^{acde}T^b{}_{cde}$. At the six-dimensional horizon the two normal diagonal components of $T_{acde}T_b{}^{cde}$ are $90/b^4$, and its trace is $240/b^4$. Its variation in $\mathcal X$ multiplies a tensor which vanishes on the Einstein background. Only the explicit Ricci variation remains, and yields
\begin{equation}
 \partial_{01}\mathcal X=(180-2\cdot240/6)b^{-4}=100/b^4,
 \qquad K_6[\mathcal X]=25/3.
 \label{bh:off-shell-check}
\end{equation}
The coefficient of this invariant is fixed in the stated off-shell operator, not a free adjustable constant of that operator. The example establishes the insufficiency of smooth on-shell heat-kernel coefficients to settle the quantum reduction with replica boundary conditions.

\section[Stationary exterior and mass ensemble]{The logarithmic correction in the stationary exterior and the mass ensemble}
\label{app:bhmass}

The local conical heat-kernel coefficient determines a trace at a prescribed geometric area. The comparison at prescribed ADM mass requires a separate calculation on a smooth exterior, even when both use the same local operator. In this appendix we compute the exterior coefficient in the renormalized Einstein theory with power terms subtracted and the local couplings held fixed and a stationary asymptotically flat continuation, and explain how it enters \eqref{bh:mass-adm}.

In six dimensions the algebraic rows of Table~\ref{tab:bhheat-six} scale on the smooth solution as $X^3$, with $X=b^3/r^5$. The integrated Ricci-flat curvature identity gives $\int|\nabla T|^2=\int(C_3+4J)$ up to boundary terms which vanish at the smooth Euclidean horizon and infinity. It can also be checked without an invariant reduction. For the warped round sphere, put $k=R_{0101}$, $p=R_{0i0i}=R_{1i1i}$ and $q=R_{ijij}$ in an orthonormal frame. Differentiating the radial eigenvalues and including the rotations of the radial frame into the $m$ angular directions gives
\begin{equation}
 |\nabla T|^2=4f\left[(k')^2+2m(p')^2+\frac{m(m-1)}2(q')^2\right]
       +\frac{8mf}{r^2}\left[(k-p)^2+(m-1)(p-q)^2\right].
 \label{bh:exterior-derivative}
\end{equation}
At $m=4$ this is $8400f X^2/r^2$. Direct integration with $r^4\dd r$ yields $\int_b^\infty r^4|\nabla T|^2\dd r=3600\int_b^\infty r^4X^3\dd r$, in agreement with $C_3+4J=3600X^3$. Summing the algebraic terms and \eqref{bh:a6-derivative} consequently gives an equivalent integrand for the integrated heat-kernel coefficient on the smooth solution $-739 X^3/7$, modulo the vanishing boundary terms. The same integrated coefficient is obtained by evaluating the Ricci-flat specialization of the $a_3$ invariant given in Eq.~(2.33) of Ref.~\cite{BH_BastianelliComberiatiFecitOri2023} on the present geometry, retaining its Euler term. The period in the continued normal plane is $\beta_H=4\pi b/3$. Thus
\begin{equation}
 \begin{aligned}
 K_6^{\rm ext}&=\frac{\beta_H\Omega_4}{(4\pi)^3}
               \int_b^\infty r^4\left(-\frac{739}{7}\frac{b^9}{r^{15}}\right)\dd r
               =-\frac{739}{1260},\\
 K_4^{\rm ext}&=\frac{4\pi b\,\Omega_2}{(4\pi)^2}
               \int_b^\infty r^2\frac{53}{45}\frac{12b^2}{r^6}\dd r
               =\frac{212}{45}.
 \end{aligned}
 \label{bh:exterior-values}
\end{equation}
The response on the smooth stationary exterior differs from the variation under a conical deformation in $D=6$, although the two happen to coincide in $D=4$. The period in this exterior integral is used to calculate the independent stationary correction, not as the time evolution or thermal input of the Lorentzian null-cone trace.

To convert the geometric area at a given mass into its value on the one-loop stationary solution, write the dimensionless Lorentzian Lagrangian form as $\mathcal L_0+t\mathcal L_{\log}$, where $t$ is a constant coupling for purposes of variation and $\mathcal L_{\log}$ is normalized so that its Euclidean scale coefficient is $F_D/(4\pi)^{D/2}$. Its logarithmic running is inserted as $t=\log(b/\ell_P)$ after computing the first-order response. With the sign convention in which this term gives $+tK_D^{\rm ext}$ in the logarithmic correction from the smooth exterior, the Noether identity with varying couplings on a static background takes the form (see Sec.~II.1 and Appendix~A of Ref.~\cite{BH_CaceresNguyenPedraza2017})
\begin{equation}
 \dd(\delta Q_\xi-\iota_\xi\Theta)=-\iota_\xi\mathcal L_{\log}\,\delta t,
 \qquad \frac{\delta M}{\hbar}-\frac{\kappa_H}{2\pi}\delta S_{\rm Wald}
        =-\delta t\int_{\Sigma}\iota_\xi\mathcal L_{\log} .
 \label{bh:coupling-first-law}
\end{equation}
Here the charge and potential are in units of $\hbar$, $\xi$ is the Killing field normalized at infinity, and $\Sigma$ runs from the bifurcation sphere to infinity. The first identity follows by varying the on-shell Noether current $\Theta(g,\mathcal L_\xi g)-\iota_\xi\mathcal L$ while holding $\xi$ fixed and allowing the explicit coupling variation. The horizon boundary term is the stationary entropy charge with normalization $\kappa_H/(2\pi)$ \cite{Wald1993,IyerWald1994}, while the asymptotic higher-curvature charge vanishes by falloff. Thus at fixed physical mass the derivative of the full stationary Wald entropy is $K_D^{\rm ext}=(2\pi/\kappa_H)\int_\Sigma\iota_\xi\mathcal L_{\log}$. The explicit local curvature contribution to this derivative is the variational derivative of the local curvature invariant contracted with the normal binormals, namely $K_D^{\rm cone}$ in the same metric convention. The difference is the derivative of the Einstein geometric area term,
\begin{equation}
 \left(\partial_t s_{\rm geom}\right)_M=K_D^{\rm ext}-K_D^{\rm cone},
 \qquad \delta s_{{\rm geom},6}|_M=\frac{11}{9}\log(b/\ell_P).
 \label{bh:area-shift-derivation}
\end{equation}
For a massless determinant on a stationary family with a single length scale the remaining nonlocal effective action is scale-independent after extracting the logarithm; the finite stationary couplings are fixed in the comparison. The displayed shift is the logarithmic part of the one-loop correction, and assumes a regular stationary exterior with no additional macroscopic scale introduced by the state preparation. A local field redefinition proportional to the classical equations can redistribute the geometric area and explicit local curvature terms without changing their sum on the smooth solution. This is why the equality of the final fixed-mass coefficient with the conventional expression does not verify the constrained conical measure.

At logarithmic accuracy the shift in \eqref{bh:area-shift-derivation} modifies the exponential $e^s$ in the unweighted density, while replacing the argument of $\log s_M$ by the shifted area changes it by $O(s_M^{-1}\log s_M)$. The factor from the angular-momentum fluctuations and mass Jacobian of Sec.~\ref{sec:bhmass} retain their powers of the radius under this shift. Consequently $c_M^{\rm ADM}=c_M^{\rm cl}+(K_D^{\rm ext}-K_D^{\rm cone})/m$ gives \eqref{bh:mass-adm} and Table~\ref{tab:bhmass}. The calculation relates two distinct ensembles and does not change the area variable in the interior restriction on the clock reading.

\bibliographystyle{JHEP}
\bibliography{references}
\end{document}